\documentclass[%
 reprint,
 amsmath,amssymb,
 aps,
]{revtex4-2}

\usepackage{graphicx}% Include figure files
\usepackage{dcolumn}% Align table columns on decimal point
\usepackage{bm}% bold math
\usepackage{comment} % added by Jonah
\usepackage{xcolor,colortbl} %added by Jonah
\definecolor{table_highlight}{RGB}{200,200,200} %added by Jonah
\usepackage{float} % added by Jonah
\usepackage{bm} %added by Jonah. For making 'bold' indices i and j for the summation over all 1-vertex diagrams

\usepackage[colorlinks = true, urlcolor = cyan, linkcolor=blue, citecolor=blue, filecolor=magenta]{hyperref} % for hyper-refs

\usepackage{multirow} % for tables

\usepackage{xcolor}% http://ctan.org/pkg/xcolor

\usepackage{amsmath} % for allowing page breaks on subequations block

\begin{document}

\preprint{APS/123-QED}

\title{
A Semiclassical Formalism for Computing Phase Shifts in Light-Pulse Atom Interferometers with Pulses of Finite Duration
}

\author{Jonah Glick}
\email{jonah.glick@gmail.com}
\affiliation{Department of Physics and Astronomy, Center for Fundamental Physics, and Center for Interdisciplinary Exploration and Research in Astrophysics, Northwestern University, Evanston, Illinois, USA}
\affiliation{Fermi National Accelerator Laboratory, Batavia, Illinois, USA}
\author{Tim Kovachy}
\affiliation{Department of Physics and Astronomy, Center for Fundamental Physics, and Center for Interdisciplinary Exploration and Research in Astrophysics, Northwestern University, Evanston, Illinois, USA}

\date{\today}

\begin{abstract}

We present a new semiclassical formalism for computing the dependence of light-pulse matter-wave interferometer phase shifts on the finite duration of light pulses.
The formalism enables the computation of finite-pulse corrections to interferometer phase shifts arising from external potentials with arbitrary spatial dependence, from velocity-dependent forces (e.g., Coriolis forces), from sequential light pulses that split the interferometer arms by many photon recoil momenta, and from laser pulses with arbitrary time-dependent amplitudes.
Finite-pulse-duration effects are treated perturbatively throughout this work. In this formalism, the interferometer phase shift is evaluated, in part, from the difference in classical action between interferometer arms. The finite duration of the light pulse modifies the Lagrangian under which each arm evolves, which ultimately leads to pulse-duration dependent contributions to the phase shift.
We apply this formalism, using both square and non-square light-pulse envelopes, to compute the phase shift of a Mach-Zehnder interferometer subject to a uniform acceleration, a Coriolis force, and a gravity gradient, and of a two-loop interferometer in the absence of an external potential or a Coriolis force. We compare our results to numerical simulations and to previous results in the literature, where available.

\end{abstract}

\maketitle

\section{introduction}

Matter-wave interferometers enable precise measurements of accelerations, rotations, and tests of fundamental physics.
Light-pulse atom interferometers, in particular, have been used for inertial navigation~\cite{geiger_high-accuracy_2020, cronin_optics_2009, dubetsky_atom_2006, sidorenkov_tailoring_2020, peters_high-precision_2001, mcguirk_sensitive_2002, durfee_long-term_2006}, measurements of gravitational acceleration and gravity gradients~\cite{canuel_exploring_2018, wu_gravity_2019, bongs_taking_2019, bidel_absolute_2020, canuel_exploring_2018},
and geophysical surveying and geodesy~\cite{bongs_high-order_2006, stockton_absolute_2011}.
They have also enabled tests
of the equivalence principle and searches for fifth forces~\cite{biedermann_testing_2015, fray_atomic_2004, schlippert_quantum_2014, zhou_test_2015, kuhn_bose-condensed_2014, tarallo_test_2014, bonnin_simultaneous_2013, hartwig_testing_2015, asenbaum_atom-interferometric_2020, williams_quantum_2016, battelier_exploring_2021, rosi_quantum_2017, barrett_dual_2016, wacker_using_2010, overstreet_observation_2022}, 
tests of quantum mechanics and its relationship to gravity~\cite{bassi_models_2013, nimmrichter_macroscopicity_2013, bassi_gravitational_2017, altamirano_gravity_2018, kovachy_quantum_2015, asenbaum_phase_2017, arndt_testing_2014, zych_quantum_2011, roura_gravitational_2020, overstreet_observation_2022}, and precision measurements of fundamental constants, such as Newton's gravitational constant~\cite{fixler_atom_2007, rosi_precision_2014, lamporesi_determination_2008} and the fine-structure constant~\cite{parker_measurement_2018, Bouchendira_new_2011, morel_determination_2020}. Atom interferometers have also been proposed as platforms for searches for gravitational waves\cite{abe_matter-wave_2021, badurina_aion_2020, zhan_zaiga_2020, el-neaj_aedge_2020, graham_resonant_2016, torres-orjuela_detecting_2023, baum_gravitational_2024, schubert_scalable_2024, dimopoulos_atomic_2008, yu_gravitational_2011, chaibi_low_2016, hogan_atomic_2011, graham_new_2013, canuel_exploring_2018, canuel_elgareuropean_2020, abdalla_terrestrial_2025, graham_mid-band_2017}, dark matter\cite{abe_matter-wave_2021, badurina_aion_2020, zhan_zaiga_2020, el-neaj_aedge_2020, arvanitaki_search_2018, graham_dark_2016, abend_terrestrial_2024, abdalla_terrestrial_2025, graham_spin_2018, di_pumpo_optimal_2024}, and dark energy\cite{chiow_multiloop_2018}, for which a search as already been carried out \cite{hamilton_atom-interferometry_2015}.
Light-pulse atom interferometers operate by using laser pulses to transfer photon momentum to the atoms. This transfer takes a finite time, which scales as the inverse of the Rabi frequency of the transition~\cite{metcalf_laser_1999}, which itself depends on the strength of the atom-light coupling and the laser intensity. We define the \textit{pulse area} of a given atom-light pulse (e.g., a $\pi$-pulse or $\pi/2$-pulse) as the time-integrated Rabi frequency over that pulse.

Increasing the sensitivity of a light-pulse matter-wave interferometer generally requires increasing the \textit{total} pulse area (the sum of pulse areas over multiple atom-optic operations) of the full interferometer sequence. As one example of this, the sensitivity of an interferometer generally increases with increased momentum separation between interferometer arms. 
This large momentum separation can be generated by
a sequence of many $\pi$-pulses, which is one example of large-momentum-transfer (LMT) atom optics \cite{mcguirk_large_2000, chiow_102ensuremathhbark_2011, rudolph_large_2020, beguin_atom_2023}. The imparted momentum separation between interferometer arms is proportional to the number of $\pi$-pulses performed, and therefore proportional to the total pulse area. Since the interferometer's sensitivity to many different signals (e.g., accelerations, rotations, photon recoils, etc.) increases with this momentum separation, greater sensitivity requires greater pulse area.
As a second example, resonant (i.e., multi-loop) interferometer sequences require additional $\pi$-pulses for each additional loop
\cite{wang_robust_2024, canuel_six-axis_2006, jaffe_efficient_2018, mcguirk_sensitive_2002, sidorenkov_tailoring_2020, kim_one_2022, coslovsky_ac_2017, dubetsky_atom_2006}, and since the interferometer's sensitivity to oscillating signals generally grows linearly with the number of loops, greater sensitivity again requires a greater total pulse area.
As a third example, composite-pulse techniques require an increased pulse for each effective $\pi$-pulse operation, and produce pulses that are more robust to errors in pulse amplitude or detuning \cite{berg_composite-light-pulse_2015, dunning_composite_2014}. Here, the resulting gain in robustness, and the associated increase in pulse area, can likewise be essential to enhancing the sensitivity of an interferometer.

The interferometer phase shift is sometimes computed in the limit of instantaneous atom-optic pulses~\cite{pippa_storey_feynman_1994, borde_atomic_1989, hogan_light-pulse_2008, bongs_high-order_2006}, for which the pulse area has a finite value (e.g., $\pi$ for a $\pi$-pulse, or $\pi/2$ for a $\pi/2$-pulse) but the pulse duration is treated as infinitesimally short.
This approximation is computationally convenient, and can be sufficient in interferometer operating modes where the leading signal-dependent contributions to the phase shift arise during free-evolution periods (when no laser pulses are applied) and where the total duration of the laser pulses is a small fraction of the total free-evolution time.
As interferometers are pushed to higher sensitivity, however, and the corresponding total pulse durations grow correspondingly, this instantaneous-pulse approximation can break down to the point that it no longer accurately predicts experimentally measured phase shifts.

A general formalism for computing these finite-pulse corrections is therefore broadly useful, since it can be applied to estimate the impact of finite pulse effects across a wide range of applications, including acceleration and rotation sensing, and tests of fundamental physics. That such corrections warrant this level of care is underscored by a substantial body of prior work attempting to compute them \cite{antoine_matter_2006, antoine_rotating_2007, peters_high_1998, stoner_analytical_2011, li_raman_2015, bertoldi_phase_2019, cheinet_measurement_2008, saywell_temporal_2025}.
These prior works share a common general strategy of modeling the atom-light interactions as an effective, coupled two-level system, and transforming the Hamiltonian into a frame where the dynamics can be conveniently solved perturbatively \footnote{Ref. \cite{augst_effects_2026} takes a similar approach to an effective three-level system.}. We adopt this same general strategy in this paper. Each of these previous approaches, however, is limited in one or more ways: in the external potentials or rotations it can accommodate, in its ability to describe LMT interferometry realized via sequential $\pi$-pulse operations, or in the pulse shapes it can treat, as we discuss below.

\textbf{External Potentials and Rotations.} Previous approaches are limited in the external potentials and rotations they consider, and even among the finite-pulse dependent phase shifts computed subject to these limited potentials, the results do not always agree, either with each other or with those presented in this paper. Many works~\cite{peters_high_1998, stoner_analytical_2011, li_raman_2015, cheinet_measurement_2008, saywell_temporal_2025, bertoldi_phase_2019} present phase shifts for the case of a uniform acceleration. Of these, we find agreement between our own result and that of Ref.~\cite{antoine_matter_2006} at second order in the pulse duration, but disagreement with the result of Ref.~\cite{stoner_analytical_2011}, a point we return to in Sec.~\ref{sec:second_order_mgz_calculation}. Refs.~\cite{li_raman_2015, bertoldi_phase_2019} further extend their treatments to a gravity-gradient term, with Ref.~\cite{bertoldi_phase_2019} claiming a general expression valid for arbitrary position-dependent potentials; however, we find disagreement among these two results and our own regarding the gravity-gradient-dependent phase shift (Sec.~\ref{sec:Mach_Zehnder_interferometer_calculation})
The finite-pulse-dependent phase response to rotations, meanwhile, is addressed in only a subset of this literature~\cite{antoine_rotating_2007, stoner_analytical_2011}, and Refs.~\cite{antoine_matter_2006, antoine_rotating_2007} employ a transformation valid only for potentials at most quadratic in position and momentum.

\textbf{Large Momentum Transfer (LMT) via Sequential $\pi$-Pulses.} Many previous works do not accommodate the possibility of realizing a large-momentum-transfer (LMT) beamsplitter or mirror from a sequence of individual $\pi$-pulses.
The atom-light dynamics are difficult to solve for directly while a pulse is on, which is why each of these works instead transforms into a frame in which the dynamics become tractable. However, this frame depends on the phase and wavevector $\mathbf{k}$ of the particular pulse being applied.

Accommodating an LMT beamsplitter or mirror realized via sequential $\pi$-pulses, in which successive pulses can have different wavevectors, therefore requires performing a new frame transformation for each such pulse.
One key reason successive pulses may have different wavevectors is that, for an LMT beamsplitter realized via a sequence of $\pi$-pulses, the sign of $\mathbf{k}$ is flipped between successive $\pi$-pulses.
Refs.~\cite{peters_high_1998, stoner_analytical_2011, li_raman_2015, bertoldi_phase_2019} instead solve directly in a single, pulse-specific frame associated with a fixed wavevector throughout the interferometer sequence, and so do not straightforwardly extend to this the case of an LMT interferometer operating on sequential $\pi$-pulse operations.
Refs.~\cite{antoine_matter_2006, antoine_rotating_2007}, like the formalism presented in this paper, transform back into a common frame after solving for the dynamics of each pulse, and so are not subject to this restriction.

\textbf{Arbitrary Pulse Shapes.} Previous works which present analytic expressions for the finite-pulse-dependent phase shift under arbitrary pulse shapes (e.g.,~\cite{cheinet_measurement_2008, saywell_temporal_2025}) are limited to linear external potentials and to a single, fixed frame corresponding to one wavevector, precluding LMT sequences composed of pulses with differing wavevectors. Other works~\cite{antoine_matter_2006, antoine_rotating_2007, peters_high_1998, stoner_analytical_2011, li_raman_2015, bertoldi_phase_2019} present explicit results only for square pulses.
Extending these formalisms to arbitrary pulse shapes may not be fundamentally impossible, but none of these papers describes an explicit procedure for doing so.
Accommodating non-square pulse shapes is of practical relevance to composite-pulse and optimal-control techniques used to realize atom-optic operation. Interferometers operating on two-photon Bragg transitions, for example, are often driven with Gaussian, rather than square, pulses to avoid off-resonantly exciting population into unwanted momentum states.

In this paper, we present a formalism for computing perturbative finite-pulse corrections to the semiclassical interferometer phase shift that accommodates a general external potentials, rotation effects, LMT atom-optic operations composed of sequential $\pi$ pulses, and arbitrary pulse shapes. To our knowledge, this is the first formalism to accommodate all of these effects simultaneously.
An additional benefit of this formalism is that it interfaces naturally with the traditional semiclassical phase-shift frameworks, in which the phase accumulated along a given trajectory is given by the classical action, the time integral of the Lagrangian, associated with that trajectory \cite{pippa_storey_feynman_1994, borde_theoretical_2001, antoine_quantum_2003, hogan_light-pulse_2008}. In this new formalism, finite-pulse effects are captured as modifications to the Lagrangian itself, which in turn modifies both the semi-classical trajectories and their action, so that this formalism relies on the same underlying assumptions as the traditional semiclassical phase-shift approach used widely in the field of atom interferometry.

The remainder of this paper is organized as follows. In Sec.~\ref{sec:finite_pulse_formalism}, we introduce the theoretical formalism underlying our approach. In Sec.~\ref{sec:building_the_effective_lagrangian}, we describe how finite-pulse effects are captured as modifications to the effective Lagrangian describing each interferometer arm. In Sec.~\ref{sec:outline_for_performing_phase_shift_calculations}, we outline an explicit procedure for using these modified Lagrangians to compute interferometer phase shifts, and in Sec.~\ref{sec:connection_to_instantaneous_pulse_semiclassical_formalism}, we connect our formalism to the traditional semiclassical formalism, which assumes instantaneous atom-optic operations, by recovering it in the instantaneous-pulse limit. In Sec.~\ref{sec:applications}, we apply this formalism to three examples: (1) first-order finite-pulse corrections to the phase shift of a Mach--Zehnder interferometer for square and $\sin^2$ pulse shapes, subject to rotations, accelerations, and a gravity gradient (Sec.~\ref{sec:Mach_Zehnder_interferometer_calculation}), (2) second-order corrections in the pulse duration for a Mach--Zehnder sequence with square pulses, subject to accelerations and a gravity gradient (Sec.~\ref{sec:second_order_mgz_calculation}), and (3) the impact of finite-pulse effects on the initial-velocity dependence of the phase shift for a two-loop interferometer (Sec.~\ref{sec:two_loop_section}).
We validate the finite pulse corrections to the phase shifts by comparing to numerical simulations and, where available, to previous literature.
We conclude in Sec.~\ref{sec:outlook} with a discussion of future extensions of this work.

\section{General Formalism for Finite-Pulse Corrections}
\label{sec:finite_pulse_formalism}

In this section, we develop the general formalism for computing finite-pulse corrections to interferometer phase shifts. 
This formalism can be used to compute finite pulse corrections to interferometers operating on a wide variety of atom-optics operations, including single-photon, or multi-photon Raman or Bragg atom-optics.
We model the dynamics associated with these atom-optics operations with a system whose Hilbert space is the tensor product of a space associated with multiple continuous degrees of freedom, and a space of a discrete degree of freedom (see Eq. \eqref{eq:wavefunction_tensor_product}).

The Hamiltonian describing the time evolution of the wavefunction includes contributions from the internal energy, the external center-of-mass (COM) motion, and the laser-induced coupling between the two discrete states:

\begin{equation}\label{eq:wavefunction_tensor_product}
|\Psi\rangle = |g\rangle \otimes|\psi_g\rangle + |e\rangle \otimes |\psi_e\rangle
\end{equation}

The continuous degrees of freedom correspond to the center-of-mass (COM) motion of the matter-wave in three-dimensional space, and position and momentum operators act only in this space.
The discrete degree of freedom corresponds to the state of having received a recoil kick from the light field or not. Since atoms can only ever absorb or emit photons in discrete quanta, the space associated with photon momentum recoil is discrete rather than continuous.
For single-photon transitions and for two-photon Raman transitions, the part of the wavefunction in this discrete space can label the wavefunction either by the total recoil momentum or the internal atomic state, since the internal state changes (e.g., between hyperfine sublevels, or between ground and excited electronic states) in one-to-one correspondence with the momentum transferred. For Bragg pulses, only the momentum-recoil label is available, since the internal state of the atom is unchanged after a photon momentum transfer pulse.

In this paper, we restrict our attention to systems for which only two discrete states are dynamically relevant. For single-photon transitions, this restriction is exact rather than approximate, because the atom exchanges momentum only with a single traveling-wave field. Absorption drives $|g,p\rangle \rightarrow |e, p+\hbar k\rangle$, and stimulated emission drives $|e,p+\hbar k\rangle \rightarrow |g,p\rangle$, with no process by which the same beam could drive the atom to any other momentum class, where we have labeled the states both by the internal state ($g$ or $p$) and by their external momentum state ($p$ or $p + \hbar k$, where $\hbar k$ is the photon momentum).
For two-photon transitions (Raman or Bragg), the two-level restriction is instead an approximation, valid when the two-photon detuning is large enough that the intermediate (excited) state can be adiabatically eliminated \cite{moler_theoretical_1992}. For two-photon Bragg pulses, the two-level restriction additionally requires the approximation that the Rabi frequency is small enough compared to the two-photon recoil frequency that population is not driven into additional momentum orders. More generally, for an $n$-photon Bragg or Raman pulse, the requirement is that every intermediate state connecting the initial and final discrete states be adiabatically eliminated, so that the relevant dynamics reduce to an effective two-level system \cite{muller_atom-wave_2008}.
The formalism we develop does here only relies on the existence of the two level system, and not on its physical origin, so it can be applied to compute phase shifts in atom interferometers operating on single photon, or multiphoton Raman or Bragg pulses in this limit\footnote{While extending this general procedure to multi-level systems is also possible, we don't explore it in this paper}.
Although we adopt the notation $|g\rangle$ and $|e\rangle$ throughout this paper for the states associated with the discrete degree of freedom (since we developed this formalism with single-photon transitions in mind) the results in this paper apply equally to two-photon or multi-photon Bragg or Raman transitions, so long as the light-pulse dynamics can be approximated as effective two-level systems. A reader working with Bragg or Raman transitions can reinterpret $|g\rangle$ and $|e\rangle$ as the two relevant momentum classes \footnote{
There is an important difference between the formalism of this paper (which considers single photon transitions) and its application to sequential multi-photon Bragg transitions. 
For single-photon or Raman transitions, continuing to kick the atom in the same direction across a sequence of pulses requires flipping the sign of $\mathbf{k}_{\text{eff}}$ between pulses, since the internal state genuinely changes with each pulse. For Bragg diffraction, by contrast, the internal state is unchanged after every pulse, so $\mathbf{k}_{\text{eff}}$ need not change sign to produce repeated kicks in the same direction. Instead, the pair of momentum classes coupled by the effective Hamiltonian shifts with each pulse, so that the momentum class labeled $|e\rangle$ in one pulse plays the role of $|g\rangle$ in the next. 
Accounting for this distinction requires a slight modification to the finite-pulse formalism presented here
}.

Consider a system with only a continuous degree of freedom, evolving under a Hamiltonain $\hat{H}[t]$. The time evolution operator for this system can be written as

\begin{equation}\label{eq:continuous_space_time_evolution_operator_general_form}
\hat{U} = \mathcal{T}\left[\exp\left[-\frac{i}{\hbar}\int \hat{H}[t] dt\right]\right]
\end{equation}

\noindent
where $\mathcal{T}$ denotes time-ordering. In Sec. \ref{sec:building_the_effective_lagrangian}, we show that the full time-evolution operator on the combined Hilbert space can be written as a sum of terms, each consisting of an outer product on the discrete state space, representing a particular internal-state transfer, tensored with an operator of the form of $\hat{U}$ (Eq. \eqref{eq:continuous_space_time_evolution_operator_general_form}), acting only on the continuous Hilbert space, with an effective Hamiltonian that depends on which transfer channel it belongs to

\begin{equation}
\begin{split}
\hat{U} =& \;
\;\;\;
|g\rangle\langle g|\otimes\hat{U}_{g\rightarrow g}
+|g\rangle\langle e|\otimes\hat{U}_{e\rightarrow g}
\\
&
+|e\rangle\langle g|\otimes\hat{U}_{g\rightarrow e}
+|e\rangle\langle e|\otimes\hat{U}_{e\rightarrow e}
\end{split}
\end{equation}

with

\begin{equation}\label{eq:Uij_in_terms_of_Hij}
\hat{U}_{i\rightarrow j} \propto \mathcal{T}\left[\exp\left[-\frac{i}{\hbar}\int \hat{H}_{i \rightarrow j}[t] dt\right]\right]
\end{equation}

In other words, during a pulse, a single interferometer arm can be taken to evolved under an effective Hamiltonian acting only on the continuous state-space, whose form depends on the arm's trajectory through the discrete state-space (i.e. on which of the two discrete states the arm occupies before and after the pulse). 
These four possible internal state transfer channels ($g \rightarrow g$, $e \rightarrow g$, $g \rightarrow e$, or $e \rightarrow e$) are associated with four distinct effective Hamiltonians which act only on the continuous part of the tensor product space.
Expressing the time-evolution operator in terms of effective Hamiltonians in this way lets us compute phase shifts using the same prescription as the traditional semiclassical formalism, in which the phase accumulated by an interferometer arm depends on the classical action of that arm's trajectory. In the formalism described here, the action associated with an interferometer arm is modified by the finite duration of the pulse.

In Sec.~\ref{sec:building_the_effective_lagrangian}, we derive the modified Lagrangians which compose the modified action, culminating in an expression for a Lagrangian governing a single interferometer arm's evolution, including first-order finite-pulse effects (Eq.~\eqref{eq:lagrangian_w_rotations_3_in_terms_of_Omega}), and the corresponding interferometer phase shift, arising in part from the difference between the finite-pulse-modified semiclassical actions of the two arms (Eq.~\eqref{eq:general_semiclassical_phase_shift_expression}).
In Sec.~\ref{sec:outline_for_performing_phase_shift_calculations}, we outline a procedure for using these modified Lagrangians to compute interferometer phase shifts to first order in the duration of the laser pulses.
Here, we separate the Lagrangian into an `inertial' component, which depends explicitly on position and/or momentum, and a `clock' component, which does not. The inertial contribution to the phase shift requires first solving the Euler-Lagrange equations for the atomic trajectories before integrating over time, while the clock contribution is obtained directly by time integration alone.
We provide general expressions for the `clock' component of the phase shift (Eqs.~\eqref{eq:clock_phase_shift_1}, \eqref{eq:clock_phase_shift_helper_1}, \eqref{eq:Sclock_equation_1}), and explicit expressions for the inertial component, perturbative in an external potential with arbitrary spatial dependence and a Coriolis force (Eqs.~\eqref{eq:DeltaphiA00_simplified_phase_shift}, \eqref{eq:phiA10_expression_simple}, \eqref{eq:phiA01_first_order_in_Omega}). In Sec.~\ref{sec:connection_to_instantaneous_pulse_semiclassical_formalism}, we connect our results to the traditional semiclassical formalism, which assumes instantaneous pulses.

\subsection{Building the Effective Semiclassical Lagrangian to First Order in the Pulse Duration}
\label{sec:building_the_effective_lagrangian}

We split this section into three parts. In Sec. \ref{sec:building_the_lab_frame_H}, we construct the lab-frame Hamiltonian $\hat{H}_\text{lab}$ governing the atom's internal and motional degrees of freedom in the presence of the light field. In Sec. \ref{sec:solving_for_U_lab}, we solve for the time-evolution operator associated with $\hat H_\text{lab}$ perturbatively in the pulse duration. In Sec. \ref{sec:building_Heff_and_finite_pulse_modified_Seff}, we use this result to construct a finite-pulse-dependent effective Hamiltonian associated with only the external degrees of freedom, and express the finite-pulse dependent, phase shifts in terms of the finite-pulse dependent effective semiclassical Lagrangians.

\subsubsection{Building the lab frame Hamiltonian $\hat{H}_{\text{lab}}$}\label{sec:building_the_lab_frame_H}

We will now construct the lab-frame Hamiltonian, $\hat{H}_{\text{lab}}$, from which we will describe how to compute finite pulse corrections to atom interferometer phase shifts. This description will consider the case of single photon transitions, but a similar method for building a structurally equivalent lab frame Hamiltonian for the case of a two level system is explored in Appendix \ref{sec:relating_multiphoton_H_to_two_level_H}. Similar argument can be applied to the case of a multi-photon transition in the limit that these systems can be approximated as two level systems. 

The Hamiltonian describing the time evolution of the wavefunction includes contributions from the internal energy, the external center-of-mass (COM) motion, and the laser-induced coupling between the two discrete states:

\begin{equation}
\label{eq:hamiltonian_decomposition}
\hat{H} = \hat{H}_\text{internal} + \hat{H}_\text{external} + \hat{H}_\text{interaction}
\end{equation}

We can express the matter wavefunction $|\Psi\rangle$ of Eq. \eqref{eq:wavefunction_tensor_product} with the two discrete internal states in matrix form:

\begin{equation}
|\Psi\rangle = \begin{pmatrix} |\psi_g\rangle \\ |\psi_e\rangle \end{pmatrix}
\end{equation}

where

\begin{equation}
|g\rangle = \begin{pmatrix}
1
\\
0
\end{pmatrix}
\quad
|e\rangle = \begin{pmatrix}
0
\\
1
\end{pmatrix}
\end{equation}

The part of the Hamiltonian associated with the internal energy of the atom is a diagonal  matrix, with the bare energies of the two discrete states along the diagonal. In matrix form, this can be written as

\begin{equation}\label{eq:H_internal}
\hat{H}_\text{internal} = 
\begin{pmatrix}
E_g & 0 \\
0 & E_e
\end{pmatrix}
\end{equation}

\noindent
where $E_{g/e}$ are the corresponding ground/excited state energies.
The contribution to the Hamiltonian associated with the external degrees of freedom is identical for both internal states, and is also diagonal in the internal state space, but depends on operators associated with the external degrees of freedom:

\begin{equation}\label{eq:H_external}
\hat{H}_\text{external} = \left(\frac{\hat{\mathbf{p}}^2}{2m} + V[\hat{\mathbf{r}}]\right)\hat{I}
\end{equation}

\noindent
where $\hat{\mathbf{p}}$ is a 3-D momentum operator, $\hat{\mathbf{r}}$ is a 3-D position operator, $\hat{\mathbf{p}}^2/2m$ is the kinetic energy operator, $V[\hat{\mathbf{r}}]$ is a spatially dependent external potential, and $\hat{I}$ is a $2$x$2$ identity matrix. In Appendix \ref{sec:more_details_calculation_rules}, we consider an $\hat{H}_\text{external}$ with a time dependent external potential, as well as a rotation term which generates the
Coriolis and centrifugal forces.

We now turn to building the interaction Hamiltonian. Consider a classical electric field of the form

\begin{equation}\label{eq:electric_field}
\mathbf{E}\left[\mathbf{r}, t\right] = \boldsymbol{\varepsilon} E_0[t]
\cos\left[\omega_{ge} t - \mathbf{k}\cdot\mathbf{r} + \phi_L[t]\right]
\end{equation}

where $\boldsymbol{\varepsilon}$ is a polarization vector, $E_0[t]$ is the amplitude of the wave, $\omega_{ge} = (E_e-E_g)/\hbar$ is the transition frequency between the two discrete states, $\mathbf{k} = (\omega_{ge}/c)\mathbf{e}_k$ is the wavevector of the electric field (pointing in the direction of $\mathbf{e}_k$), and $\phi_L[t]$ represents any evolution of the laser phase beyond the $\omega_{ge} t$ term. These laser phase contributions can include: (1) a constant detuning offset from resonance, arising either from an error in the set laser frequency or from an intentional offset chosen to compensate for the Doppler shift associated with a nonzero initial launch velocity of the matter-wave, (2) laser frequency changes occurring in discrete steps, required to remain resonant with a given interferometer arm as its velocity changes by discrete recoil kicks over the course of the sequence, (3) chirps, in which the laser frequency varies continuously in time, required to remain resonant with atoms undergoing a continuous change in velocity, such as free fall under gravity \cite{saywell_enhancing_2023}, (4) time-dependent laser phase noise, or (5) phase changes associated with composite-pulse sequences used to make matter-wave optics operations more robust to sources of error, such as constant detuning or laser intensity errors\cite{berg_composite-light-pulse_2015, dunning_composite_2014}.

The finite light travel time can contribute to atom interferometer phase shifts. 
For example, if the field changes at the location that the laser is generated, there will be a finite amount of time before that change is seen by the atoms some distance away, which can impact phase shifts.
Typical atom velocities are small relative to the speed of light, so relativistic effects associated with the atom's kinematics can be safely neglected. The light field itself, however, is fundamentally relativistic, and in Appendix \ref{sec:Hinteraction_specicial_relativity_approximations}, 
we explore the approximations associated with expressing the electric field in the form of Eq. \eqref{eq:electric_field} in the context of a more fully special-relativistic picture.

Consider that the classical electric field of Eq. \eqref{eq:electric_field} couples the $|g\rangle$ state to the $|e\rangle$ state via a dipole-coupling interaction, with the coupling strength given by a time-dependent Rabi frequency $\Omega[t] = E_0[t]\left|\boldsymbol{\varepsilon}\cdot\mathbf{d}_{ge}\right|/\hbar$, where $\mathbf{d}_{ge} = \langle e|(-e\hat{\mathbf{r}}_e)|g\rangle$ is the dipole matrix element of the transition, and $\hat{\mathbf{r}}_e$ is the position operator for the internal electron coordinate, distinct from the atomic center-of-mass position operator $\hat{\mathbf{r}}$ used elsewhere in this paper.
The part of the Hamiltonian describing the interaction between this field and the two-level system is

\begin{equation}\label{eq:H_interaction}
\hat{H}_{\text{interaction}} = \hbar \Omega[t] \cos \left[\omega_{ge} t - \mathbf{k} \cdot \hat{\mathbf{r}} + \phi_L[t]\right] \hat\sigma_x
\end{equation}

Summing the three contributions ($\hat{H}_{\text{internal}}+\hat{H}_{\text{external}}+\hat{H}_{\text{interaction}}$, from Eq. \eqref{eq:H_internal}, Eq. \eqref{eq:H_external}, and Eq. \eqref{eq:H_interaction}, respectively) gives the full Hamiltonian,

\begin{equation}\label{eq:starting_hamiltonian}
\begin{split}
& \hat{H} = 
\\
&
\begin{pmatrix}
E_g + \frac{\hat{\mathbf{p}}^2}{2m} + V[\hat{\mathbf{r}}] & \hbar \Omega[t] \!\cos \!\left[\omega_{ge} t \!-\! \mathbf{k} \!\cdot\! \hat{\mathbf{r}} \!+\! \phi_L[t]\right] \\
\hbar \Omega[t] \!\cos\! \left[\omega_{ge} t \!-\! \mathbf{k} \!\cdot\! \hat{\mathbf{r}} \!+\! \phi_L[t]\right] & E_e + \frac{\hat{\mathbf{p}}^2}{2m} + V[\hat{\mathbf{r}}]
\end{pmatrix}
\end{split}
\end{equation}

Consider a time-dependent frame transformation operator $\hat{Q}[t]$, which may also depend on position and momentum operators. The wavefunction in the transformed frame is related to the untransformed wavefunction by $|\Psi\rangle' = \hat{Q}[t] | \Psi \rangle$. The corresponding transformed Hamiltonian is $\hat{H}' = \hat{Q}[t] \hat{H} \hat{Q}^{\dagger} [t] + i \hbar \big(\partial_t \hat{Q}[t]\big) \hat{Q}^{\dagger}[t]$. We now choose a transformation $\hat{Q}[t]$ that shifts the internal-state energies, appearing in the diagonal matrix elements of the original frame, into the off-diagonal coupling terms in the new frame

\begin{equation}\label{eq:Q_transformation_for_Ege}
\hat{Q}[t] = 
\begin{pmatrix}
e^{\frac{i}{\hbar}E_g t} & 0 \\
0 & e^{\frac{i}{\hbar}E_e t}
\end{pmatrix}
\end{equation}

We then apply the rotating-wave approximation to obtain the Hamiltonian in what we will refer to as the `lab frame'.

\begin{equation}\label{eq:lab_frame_hamiltonian_2}
\hat{H}_{\text{lab}} = \begin{pmatrix}
\frac{\hat{\mathbf{p}}^2}{2m} + V[\hat{\mathbf{r}}] & \frac{\hbar}{2} \Omega[t] e^{-i \mathbf{k}\cdot\hat{\mathbf{r}}} e^{i\phi_L[t]} \\
\frac{\hbar}{2} \Omega[t] e^{i \mathbf{k}\cdot \hat{\mathbf{r}}} e^{-i\phi_L[t]}
 & \frac{\hat{\mathbf{p}}^2}{2m} + V[\hat{\mathbf{r}}]
\end{pmatrix}
\end{equation}

We have chosen to define our `lab frame' Hamiltonian to be rotating with respect to the Hamiltonian of Eq. \eqref{eq:starting_hamiltonian} for computational convenience. Within the rotating-wave approximation, only the difference between the laser phase and the phase accumulated by the atom's internal energy is ever physically measurable. Capturing this difference through a single parameter, $\phi_L[t]$, rather than than separately tracking the phases associated with the $E_g$ and $E_e$ of $\hat{H}_{\text{internal}}$ (Eq. \eqref{eq:H_internal}), and the laser phase, makes the resulting calculations more straightforward.

Although Eq.~\eqref{eq:lab_frame_hamiltonian_2} is written with single-photon transitions in mind, it applies also to multi-photon (e.g., two-photon Raman or Bragg) transitions once $\Omega[t]$,  $\mathbf{k}$, and $\phi_L[t]$ are reinterpreted as an effective two-photon Rabi frequency, wavevector, and phases, respectively (see Appendix \ref{sec:relating_multiphoton_H_to_two_level_H} for details).

\subsubsection{Solving for the time evolution operator associated with $H_{\text{lab}}$ perturbativly in the pulse duration}\label{sec:solving_for_U_lab}

The rest of this section is focused on solving for the time evolution operator associated with the Hamiltonian $\hat{H}_{\text{lab}}$ of Eq. \eqref{eq:lab_frame_hamiltonian_2} to first order in the pulse duration, rather than to first order in time. This section will culminate in an expression for the four possible effective Hamiltonians associated with Eq. \eqref{eq:Uij_in_terms_of_Hij}.

It is generally very challenging to compute the time-evolution operator $\hat{U}_{\text{lab}}$ associated with $\hat{H}_{\text{lab}}$, both because of the arbitrary time dependence of the Rabi frequency and laser phase, and because the position and momentum operators do not commute, which makes analytic computations of finite pulse corrections difficult. Our approach is to construct $\hat{U}_{\text{lab}}[t_f, t_i]$, where the pulse begins at time $t_i$ and ends at time $t_f$, perturbatively in the pulse duration $\left(t_f-t_i\right)$, as opposed to perturbatively in time $t$. The goal of this section is to formulate a perturbative expansion of the solution to $\hat{U}_{\text{lab}}$ in which the zeroth-order solution is the time evolution operator in the instantaneous pulse limit, $\left(t_f-t_i\right) \rightarrow 0$.
To achieve this perturbative expansion of $\hat{U}_{\text{lab}}$, we will transform the lab frame Hamiltonian, $\hat{H}_{\text{lab}}$, into a new frame called the `rotating and boosted', or `r+b' frame, insert a perturbative parameter $\epsilon$, solve for the time evolution order by order in $\epsilon$, then transform back into the `lab' frame. 
This approach provides a systematic way to generate finite pulse corrections perturbatively in the pulse duration while accommodating arbitrary pulse shapes associated with the arbitrary time dependence of the rabi frequency $\Omega[t]$ and laser phase $\phi_L[t]$. Another advantage is that the resulting solutions can be expressed as general functions of $V[\hat{\mathbf{r}}]$, rather than being restricted to at most quadratic order in $\mathbf{r}$ as in Refs. \cite{antoine_matter_2006} and  \cite{antoine_rotating_2007}.

We now transform $\hat{H}_{\text{lab}}$ into the `rotating and boosted' frame with respect to the laser, where it takes the form $\hat{H}_{\text{r+b}}$. 
This new frame is `rotating' in that it's internal state basis vectors acquire a relative phase $\phi_L[t]$, an $SU(2)$ rotation generated by the Pauli Z operator, relative to the basis states of the lab frame, and it is `boosted' by an internal-state-dependent momentum shift set by the light's wavevector. The latter is referred to as a boost because it arises from the operator $e^{\pm i\mathbf{k}\cdot \hat{\mathbf{r}}}$, which generates translations in momentum space.
This transformation is implemented by the operator $\hat{Q}_{\text{r+b}}[t]$, where

\begin{equation}\label{eq:definition_of_Q_r&b}
\hat{Q}_{\text{r+b}}[t]= 
\hat{Q}_r[t]
\hat{Q}_b
\end{equation}

\noindent
which is written in terms of the boost and rotation transformation operators,

\begin{equation}\label{eq:boost_and_rotation_transformation_operators}
\begin{split}
\hat{Q}_b &= 
\begin{pmatrix}
e^{i \frac{1}{2}\mathbf{k}\cdot \hat{\mathbf{r}}} & 0 \\
0 & e^{-i \frac{1}{2}\mathbf{k}\cdot \hat{\mathbf{r}}}
\end{pmatrix}
\\
\hat{Q}_r[t] &= 
\begin{pmatrix}
e^{-i\frac{1}{2}\phi_L[t]} & 0 \\
0 & e^{i\frac{1}{2}\phi_L[t]}
\end{pmatrix}
\end{split}
\end{equation}

\noindent
The key features of these operators are that they remove difficult factors in the off-diagonal of the lab frame Hamiltonian. The boost operator $\hat{Q}_b$ removes the $\hat{\mathbf{r}}$-dependent off-diagonal elements of $\hat{H}_{\text{lab}}$ and performs the internal-state-dependent shift of the momentum operator. The operator $\hat{Q}_r[t]$ similarly removes the time-dependent laser phase term from the off-diagonal of $\hat{H}_{\text{lab}}$.
The transformation operators of Eq. \eqref{eq:boost_and_rotation_transformation_operators} are not the only operators which remove these difficult factors from the off-diagonal.
For example, the operator

\begin{equation}
\hat{Q}_{r}[t] = \begin{pmatrix}
e^{-i \left(\frac{1}{2} + \xi_r\right) \phi_L[t]}
&
0
\\
0
&
e^{i \left(\frac{1}{2} - \xi_r\right) \phi_L[t]}
\end{pmatrix}
\end{equation}

\noindent
removes the $\phi_L[t]$-dependent term from the off-diagonal for any value of $\xi_r$. In this section, we set $\xi_r = 0$. Appendix \ref{sec:appendix_building_Hlab} performs these calculations for arbitrary $\xi_r$ and $\boldsymbol{\xi}_b$ (where $\boldsymbol{\xi}_b$ is the arbitrary vector associated with the $\hat{Q}_b$ transformation), and shows that the effective semiclassical Lagrangian which, we're building in this section, is independent of both.

In the `rotated and boosted' frame, our Hamiltonian can be written as

\begin{equation}\label{eq:hamiltonain_in_r_plus_b_frame}
\hat{H}_{\text{r+b}} =
\begin{pmatrix}
\hat{P}_1[t]
&
\frac{\hbar}{2}\Omega[t]
\\
\frac{\hbar}{2}\Omega[t]
 & \hat{P}_2[t]
\end{pmatrix}
\end{equation}

where

\begin{equation}\label{eq:P1_P2_expression_2}
\begin{split}
\hat{P}_1[t] &=
\frac{\hat{\mathbf{p}}^2}{2m}
- \frac{\hbar}{2m}\mathbf{k} \!\cdot\! \hat{\mathbf{p}} 
+ \frac{\left(\hbar \mathbf{k}\right)^2}{8m}
+ \!V\!\!\left[\hat{\mathbf{r}}\right]
+ \frac{\hbar}{2}\dot{\phi}_L[t]
\\
\hat{P}_2]t] &=
\frac{\hat{\mathbf{p}}^2}{2m}
+ \frac{\hbar}{2m}\mathbf{k} \!\cdot\! \hat{\mathbf{p}} 
+ \frac{\left(\hbar \mathbf{k}\right)^2}{8m}
+ \!V\!\!\left[\hat{\mathbf{r}}\right]
- \frac{\hbar}{2}\dot{\phi}_L[t]
\end{split}
\end{equation}

We now solve for the time evolution under $\hat{U}_{\text{r+b}}$ perturbatively in the diagonal matrix elements. We express the Hamiltonian as a sum of two parts: $\hat{H}_{\text{OD}}$, containing only the off-diagonal (OD) elements that drive population transfer between the $|g\rangle$ and $|e\rangle$ states, and $H_{\text{D}}$, containing only the diagonal (D) elements. We treat $\hat{H}_{\text{D}}$ as a perturbation by inserting the perturbative parameter $\epsilon$ which allows us to keep track of the orders of the expansion. 
The zeroth order solution in $\epsilon$ is the instantaneous pulse limit. Evolution under $\hat{H}_{\text{OD}}$ alone corresponds to a resonant Rabi oscillation between the internal states, where the dynamics depend only on the total pulse area, and not on the external degrees of freedom.
The full Hamiltonian can be written as

\begin{equation}
\hat{H}_{\text{r+b}} = \hat{H}_{\text{OD}} + \epsilon \hat{H}_{\text{D}}
\end{equation}

\noindent
with

\begin{equation}\label{eq:H_OD_and_H_D}
\begin{aligned}
\hat{H}_{\text{OD}} = \begin{pmatrix}
0 & \frac{\hbar}{2}\Omega[t]
\\
\frac{\hbar}{2}\Omega[t] & 0
\end{pmatrix}
\end{aligned},
\quad
\begin{aligned}
\hat{H}_{\text{D}} = \begin{pmatrix}
\hat{P}_1[t] & 0
\\
0 & \hat{P}_2[t]
\end{pmatrix}
\end{aligned}
\end{equation}

\noindent
We now solve for the time evolution operator $\hat{U}_{\text{r+b}}$ order by order in $\epsilon$. The perturbative expansion can be written as

\begin{equation}
\hat{U}_{\text{r+b}}[t_f, t_i] = \sum_{n=0}^{\infty} \epsilon^n \hat{U}^{(n)}[t_f, t_i]
\end{equation}

\noindent
where $t_i$ and $t_f$ denote the start and end times of the pulse. As derived in the Appendix \ref{sec:more_details_calculation_rules}, $U^{(n)}$ for $n \geq 1$ can be expressed in terms of the $U^{(n-1)}$ as

\begin{equation}\label{eq:Un_in_terms_of_Unm1}
\hat{U}^{(n)}[t_f, t_i] \! = \! -\frac{i}{\hbar} \! \int_{t_i}^{t_f} \!\! dt_1  \hat{U}^{(0)}[t_f, t_1] \hat{H}_{\text{D}}[t_1] \hat{U}^{(n-1)}[t_1, t_i]
\end{equation}

\noindent
where the zeroth order solution, corresponding to evolution under $\hat{H}_{\text{OD}}$ alone, is

\begin{equation}\label{eq:U0_expression}
\hat{U}^{(0)}[t_f, t_i] = \begin{pmatrix}
\cos\left[\frac{1}{2}A[t_f, t_i] \right]
&
-i \sin\left[\frac{1}{2}A[t_f, t_i]\right]
\\
-i \sin\left[\frac{1}{2}A[t_f, t_i]\right]
&
\cos\left[\frac{1}{2}A[t_f, t_i]\right]
\end{pmatrix}
\end{equation}

\noindent
where $A[t_f, t_i]$ is the pulse area

\begin{equation}\label{eq:pulse_area_definition}
A[t_2, t_1] = \int_{t_1}^{t_2}\Omega[t]dt
\end{equation}

\noindent
So that the pulse area satisfies $A[t_f,t_i] = \pi$ for mirror ($\pi$) pulses, and $A[t_f,t_i] = \pi / 2$ for beamsplitter ($\pi/2$) pulses.
Taking $\hat{U} = \hat{U}^{(0)}$ corresponds to the limit of instantaneous pulses, in which any change in laser phase or changes induced by the the kinetic terms governing intra-pulse dynamics (i.e. the diagonal elements of $\hat{H}_{\text{r+b}}$) are neglected.
From Eq. \eqref{eq:Un_in_terms_of_Unm1}, $U^{(n)}$, the $n^{\text{th}}$ order correction to the time evolution operator, can be expressed in terms of the zeroth order term $\hat{U}^{(0)}$
by recursively applying Eq. \eqref{eq:Un_in_terms_of_Unm1} $n\!-\!1$ times. The first and second order corrections can be written as

\begin{subequations}
\begin{align}
&
\hat{U}^{(1)}[t_f, t_i] = -\frac{i}{\hbar} \!\! \int_{t_i}^{t_f} dt_1 \hat{U}^{(0)}[t_f, t_1] \hat{H}_{\text{D}}[t_1] \hat{U}^{(0)}[t_1, t_i]
\label{eq:U1_integral_expression}
\\
\begin{split}
&
\hat{U}^{\!(2)\!}[t_f, t_i] \!=\!\! \left(\!\!-\frac{i}{\hbar}\!\right)^{\!\!2} 
\\
&
\times
\!\!\!
\int_{t_i}^{t_f} \!\!\! dt_2 \!\! \int_{t_i}^{t_2} \!\!\! dt_1  \hat{U}^{\!(0)\!}[t_f, t_2] \hat{H}_{\text{D}}[t_2] 
\hat{U}^{\!(0)\!}[t_2, t_1] \hat{H}_{\text{D}}[t_1] \hat{U}^{\!(0)}\![t_1, t_i]
\end{split}
\label{eq:U2_integral_expression}
\end{align}
\end{subequations}

We now express the time evolution operator $\hat{U}_{\text{r+b}}$ to first order in $\epsilon$, writing each discrete-state transfer channel as evolving under its own effective Hamiltonian, $(\hat{H}_{g \rightarrow e})_{\text{r+b}}$, $(\hat{H}_{e\rightarrow g})_{\text{r+b}}$, and  $(\hat{H}_{e\rightarrow e})_{\text{r+b}}$.
Although here we only compute corrections to $U_{\text{r+b}}[t_f, t_i]$ to first order in $\epsilon$, and therefore only capture corrections to the interferometer phase shift at first order in the pulse duration $(t_f - t_i)$, higher-order corrections can be computed following a similar set of steps (see Appendix~\ref{sec:second_order_in_epsilon_computation}). This first-order correction is a pure phase term rather than an amplitude term, and so does not account for pulse inefficiency due to laser detuning. Velocity-selective pulses, in particular, are not captured until second order in the pulse duration, where detuning-dependent corrections to the pulse efficiency first appear. 
Since here we work only to first order in the pulse duration, we restrict ourselves to computing phase shifts for interferometers with pulses operating in one of two limiting regimes:
(1) $\delta \ll \Omega$, fully resonant, pulses with efficiency set by pulse area, and (2) $\delta \gg \Omega$, completely off-resonant pulses that do not interact with the interferometer arm at all. Capturing finite pulse corrections in the intermediate regime of $\delta/\Omega \approx 1$\cite{wilkason_atom_2022}, where a pulse is neither fully resonant nor fully off-resonant, would require including these second-order corrections to the pulse efficiency, and we leave this for future work.

By performing the matrix multiplications involved the evaluation of $U^{(1)}$ (Eq. \eqref{eq:U1_integral_expression} with Eq.\eqref{eq:H_OD_and_H_D} and Eq.\eqref{eq:U0_expression}),
the time evolution operator can be expressed to first order in $\epsilon$ as

\begin{equation}
\hat{U}_{\text{r+b}}[t_f, t_i] = \begin{pmatrix}
\hat{U}_{g \rightarrow g}[t_f, t_i] & \hat{U}_{e \rightarrow g}[t_f, t_i]
\\
\hat{U}_{g \rightarrow e}[t_f, t_i] & \hat{U}_{e \rightarrow e}[t_f, t_i]
\end{pmatrix}
\end{equation}

\noindent
where the time evolution operators $\hat{U}_{i\rightarrow j}$ act only in the continuous space associated with the COM degrees of freedom, and

\begin{widetext}

{\allowdisplaybreaks
\begin{subequations}\label{eq:time_evolution_operator_elements_in_r&b_frame}
\begin{align}
\hat{U}_{g\rightarrow g}[t_f, t_i] &= \cos\left[
\frac{1}{2}A[t_f, t_i]
\right]
\underbrace{\left(
1 - \epsilon \frac{i}{\hbar}\int_{t_i}^{t_f}\left(
\frac{\hat{P}_1[t_1]+\hat{P}_2[t_1]}{2}
+
R_C[t_1 ; t_f, t_i]
\frac{\hat{P}_1[t_1]-\hat{P}_2[t_1]}{2}
\right)dt_1
\right)}_{
\displaystyle
\exp\left[-\epsilon\frac{i}{\hbar}\int_{t_i}^{t_f}\left(\hat{H}_{g \rightarrow g}[t_1]\right)_{\text{r+b}} dt_1\right] + \mathcal{O}[\epsilon^2]}
+ \mathcal{O}\left[\epsilon^2\right]
\label{eq:Ugtog_1}
\\
\hat{U}_{e \rightarrow g}[t_f, t_i] &= -i \sin\left[
\frac{1}{2}A[t_f, t_i]
\right]
\underbrace{
\left(
1 - \epsilon\frac{i}{\hbar}\int_{t_i}^{t_f}\left(
\frac{\hat{P}_1[t_1]+\hat{P}_2[t_1]}{2}
+
R_S[t_1 ; t_f, t_i]
\frac{\hat{P}_1[t_1]-\hat{P}_2[t_1]}{2}
\right)dt_1
\right)}_{
\displaystyle
\exp\left[-\epsilon\frac{i}{\hbar}\int_{t_i}^{t_f}\left(\hat{H}_{e \rightarrow g}[t_1] \right)_{\text{r+b}}dt_1\right]
+ \mathcal{O}\left[\epsilon^2\right]
} + \mathcal{O}\left[\epsilon^2\right]
\\
\hat{U}_{g \rightarrow e}[t_f, t_i] &= -i \sin\left[
\frac{1}{2}A[t_f, t_i]
\right]
\underbrace{
\left(
1 - \epsilon\frac{i}{\hbar}\int_{t_i}^{t_f}\left(
\frac{\hat{P}_1[t_1]+\hat{P}_2[t_1]}{2}
-
R_S[t_1 ; t_f, t_i]
\frac{\hat{P}_1[t_1]-\hat{P}_2[t_1]}{2}
\right)dt_1
\right)}_{
\displaystyle
\exp\left[-\epsilon\frac{i}{\hbar}\int_{t_i}^{t_f}\left(\hat{H}_{g \rightarrow e}[t_1]\right)_{\text{r+b}} dt_1\right]
+ \mathcal{O}\left[\epsilon^2\right]
}
+ \mathcal{O}\left[\epsilon^2\right]
\\
\hat{U}_{e \rightarrow e}[t_f, t_i] &=\cos\left[
\frac{1}{2}A[t_f, t_i]
\right]
\underbrace{
\left(
1 - \epsilon\frac{i}{\hbar}\int_{t_i}^{t_f}\left(
\frac{\hat{P}_1[t_1]+\hat{P}_2[t_1]}{2}
-
R_C[t_1 ; t_f, t_i]
\frac{\hat{P}_1[t_1]-\hat{P}_2[t_1]}{2}
\right)dt_1
\right)}_{
\displaystyle
\exp\left[-\epsilon\frac{i}{\hbar}\int_{t_i}^{t_f}\left(\hat{H}_{e \rightarrow e}[t_1] \right)_{\text{r+b}}dt_1\right]
+ \mathcal{O}\left[\epsilon^2\right]
}
+ \mathcal{O}\left[\epsilon^2\right]
\end{align}
\end{subequations}
}

\end{widetext}

\noindent
where 

\begin{equation}\label{eq:QS_QC_definition}
\begin{split}
R_S[t_1 ; t_f, t_i] &= -\frac{\sin\left[
\frac{1}{2}
A[t_f, t_1]
-
\frac{1}{2}
A[t_1, t_i]
\right]}
{\sin\left[\frac{1}{2}A[t_f, t_i]\right]}
\\
R_C[t_1 ; t_f, t_i] &= \frac{\cos\left[
\frac{1}{2}
A[t_f, t_1]
-
\frac{1}{2}
A[t_1, t_i]
\right]}
{\cos\left[\frac{1}{2}A[t_f, t_i]\right]}
\end{split}
\end{equation}

Note that the functions $R_C$ and $R_S$ have denominators that vanish at certain pulse areas, causing the effective Hamiltonians to diverge. For example, $R_C$, which enters the $g \rightarrow g$ and $e \rightarrow e$ channels, diverges for mirror pulses ($A[t_f,t_i] = \pi$). In each case, the divergence occurs exactly where the corresponding channel carries no population, e.g., a $\pi$-pulse transfers no population through the $g \rightarrow g$ or $e \rightarrow e$ channels. In the time evolution operators of Eq. \eqref{eq:time_evolution_operator_elements_in_r&b_frame}, the vanishing population appears as a prefactor that exactly cancels the divergence. For example, in Eq. \eqref{eq:Ugtog_1}, the cosine that blows up in $R_C$ is canceled by a cosine prefactor that vanishes at $A[t_f,t_i]=\pi$. The full operator $\hat{U}_{g\rightarrow g}[t_f,t_i]$ therefore remains finite, and the divergence is only an artifact of rewriting the dynamics in terms of effective Hamiltonians.
Since the blow-up always coincides with vanishing population in that channel, and phase shifts are read out via output port populations, these singularities do not lead to a singularities in the predicted interferometer phase shifts.

\subsubsection{Building the effective finite pulse Hamiltonian and finite-pulse modified semiclassical Lagrangian}\label{sec:building_Heff_and_finite_pulse_modified_Seff}

Expressing the time evolution operator in terms of effective Hamiltonians (Eq.\eqref{eq:time_evolution_operator_elements_in_r&b_frame}) allows us to leverage the traditional semiclassical formalism, where the finite pulse corrections appear as modifications to the classical Lagrangian.
We now transform these time evolution operators from the `rotating and boosted' frame back into the lab frame with

\begin{equation}\label{eq:r&b_frame_to_lab_frame_transformation}
\hat{U}_{\text{lab}}[t_f, t_i] = \hat{Q}_{\text{r+b}}^{\dagger}[t_f]\left(\hat{U}_{\text{r+b}}[t_f, t_i] \right)\hat{Q}_{\text{r+b}}[t_i]
\end{equation}

The reason for transforming back into the lab frame is to accommodate pulse sequences in which the phase or wavevector changes from pulse to pulse.  
The `r+b' frame is defined relative to a particular pulse, since the rotation and boost depend on that pulse's phase $\phi_L[t]$ and wavevector $\mathbf{k}$, respectively. Working in the `r+b' frame is fine for computing phase shifts in an interferometer whose pulses share a common phase and wavevector, but it is not a productive frame to remain in when successive pulses have different phases or wavevectors. For example, in an interferometer using single-photon atom optics, an LMT beamsplitter realized via sequential $\pi$-pulses requires $\mathbf{k}$ to flip sign between pulses, i.e., requires pulses arriving from alternating directions \footnote{the two lasers could also have different phase noise profiles, which motivates transforming back into the lab frame, which is independent of the phase $\phi_L[t]$ of the laser}. Converting from the `r+b' frame back to the lab frame allows us to transform into a new, pulse-specific `r+b' frame for each individual pulse.

As shown in Appendix \ref{sec:more_details_calculation_rules}, the solution to the time evolution operator in this frame can be expressed using

\vspace{0.4cm}

\begin{equation}
\begin{split}
\frac{\hat{P}_1[t_1]+\hat{P}_2[t_1]}{2} &= \frac{\hat{\mathbf{p}}^2}{2m}
+
V\left[\hat{\mathbf{r}}\right]
+
\frac{\left(\hbar \mathbf{k}\right)^2}{8m}
\\
\frac{\hat{P}_1[t_1]-\hat{P}_2[t_1]}{2} &= 
-\frac{\hbar}{2m}\mathbf{k}\cdot\hat{\mathbf{p}} + \frac{\hbar}{2}\dot{\phi}_L[t]
\end{split}
\end{equation}

\noindent
as \footnote{At higher order in $\epsilon$, the time ordering operator of Eq. \eqref{eq:continuous_space_time_evolution_operator_general_form} becomes relevant and the effective Hamiltonians would need to be constructed with this in mind (see Appendix \ref{sec:second_order_in_epsilon_computation}), but at first order in $\epsilon$, this subtlety does not arise}

\begin{widetext}

\begin{equation}
\hat{U}_{\text{lab}}[t_f, t_i] = \begin{pmatrix}
\cos\left[\frac{1}{2}A[t_f, t_i]\right]
\exp\left[-\epsilon\frac{i}{\hbar}\int_{t_i}^{t_f} \hat{H}_{g \rightarrow g}[t] dt\right]
& 
-i\sin\left[\frac{1}{2}A[t_f, t_i]\right]
\exp\left[-\epsilon\frac{i}{\hbar}\int_{t_i}^{t_f} \hat{H}_{e \rightarrow g}[t] dt\right]
\\
-i\sin\left[\frac{1}{2}A[t_f, t_i]\right]
\exp\left[-\epsilon\frac{i}{\hbar}\int_{t_i}^{t_f} \hat{H}_{g \rightarrow e}[t] dt\right]
&
\cos\left[\frac{1}{2}A[t_f, t_i]\right]
\exp\left[-\epsilon\frac{i}{\hbar}\int_{t_i}^{t_f} \hat{H}_{e \rightarrow e}[t] dt\right]
\end{pmatrix}
+ \mathcal{O}\left[\epsilon^2\right]
\end{equation}

\noindent
Each matrix element of the lab-frame time-evolution operator, corresponding to one of the four possible internal-state transitions, factorizes into two contributions. One is a scalar prefactor, given by the sine or cosine of $A[t_f,t_i]/2$, which encodes the familiar Rabi dynamics of a two-level system driven by a resonant laser. The second is a time evolution operator, dependent on position and momentum operators, corresponding to evolution under a modified Hamiltonian.
The four effective Hamiltonians, corresponding to each of the possible internal-state transfer channels, can be written explicitly as

\begin{equation}\label{eq:main_text_Hij_1}
\begin{split}
\hat{H}_{g \rightarrow g}[t] &= \!
\left(\frac{\hat{\mathbf{p}}^2}{2m} \!+\! V\!\left[\hat{\mathbf{r}}\right]\right)
\!+\!
\left(
\!-R_C[t, t_f, t_i] \frac{\hbar}{2m}\mathbf{k}\!
\right)\! \cdot \hat{\mathbf{p}}
\!-\!
\left(
\!-\frac{1}{2}\hbar\mathbf{k} \delta[t\!-\!t_f]
\!+\!\frac{1}{2}\hbar\mathbf{k} \delta[t\!-t\!_i]
\!
\right) \!\cdot \hat{\mathbf{r}}
\!+\!
\left(\!
\frac{\left(\hbar \mathbf{k}\right)^2}{8m}
\!-\!\frac{\hbar}{2}\dot{R}_C[t, t_f, t_i]\phi_L[t]
\!
\right)
\\
\hat{H}_{e \rightarrow g}[t] &= \!
\left(\frac{\hat{\mathbf{p}}^2}{2m} \!+\! V\!\left[\hat{\mathbf{r}}\right]\right)
\!+\!
\left(\!-R_S[t, t_f, t_i] \frac{\hbar}{2m}\mathbf{k}\!
\right) \!\cdot \hat{\mathbf{p}}
\!-\!
\left(
\!-\frac{1}{2}\hbar\mathbf{k} \delta[t\!-\!t_f]
\!-\!\frac{1}{2}\hbar\mathbf{k} \delta[t\!-\!t_i]
\!
\right)\!\cdot\hat{\mathbf{r}}
\!+\!
\left(\!
\frac{\left(\hbar \mathbf{k}\right)^2}{8m}
\!-\!\frac{\hbar}{2}\dot{R}_S[t, t_f, t_i]\phi_L[t]
\!
\right)
\\
\hat{H}_{g \rightarrow e}[t] &= \!
\left(\frac{\hat{\mathbf{p}}^2}{2m} \!+\! V\!\left[\hat{\mathbf{r}}\right]\right)
\!+\!
\left(\!R_S[t, t_f, t_i] \frac{\hbar}{2m}\mathbf{k}\!
\right) \!\cdot \hat{\mathbf{p}}
\!-\!
\left(
\!+\frac{1}{2}\hbar\mathbf{k} \delta[t\!-\!t_f]
\!+\!\frac{1}{2}\hbar\mathbf{k} \delta[t\!-\!t_i]
\!
\right)\!\cdot\hat{\mathbf{r}}
\!+\!
\left(\!
\frac{\left(\hbar \mathbf{k}\right)^2}{8m}
\!+\!\frac{\hbar}{2}\dot{R}_S[t, t_f, t_i]\phi_L[t]
\!
\right)
\\
\hat{H}_{e \rightarrow e}[t] &= \!
\underbrace{
\left(\frac{\hat{\mathbf{p}}^2}{2m} \!+\! V\!\left[\hat{\mathbf{r}}\right]\right)
}_{\substack{\text{laser-independent}\\\text{free propagation}}}
\!+\!
\underbrace{
\left(\!R_C[t, t_f, t_i] \frac{\hbar}{2m}\mathbf{k}\!
\right) \!\cdot \hat{\mathbf{p}}
}_{\substack{\text{modified}\\\text{free propagation}}}
\!-\!
\underbrace{
\left(
\!+\frac{1}{2}\hbar\mathbf{k} \delta[t\!-\!t_f]
\!-\!\frac{1}{2}\hbar\mathbf{k} \delta[t\!-\!t_i]
\!
\right)\!\cdot\hat{\mathbf{r}}
}_{{\substack{\text{half laser kicks at}\\\text{start and end of pulse}}}}
\!+\!
\underbrace{
\left(\!
\frac{\left(\hbar \mathbf{k}\right)^2}{8m}
\!+\!\frac{\hbar}{2}\dot{R}_C[t, t_f, t_i]\phi_L[t]
\!
\right)}_{\substack{\hat{\mathbf{r}}\text{- and } \hat{\mathbf{p}} \text{-independent}\\\text{laser phase imprint}}}
\end{split}
\end{equation}

\end{widetext}

Reading these Hamiltonians term by term, from left to right, the first contribution corresponds to free propagation under an external potential $V\left[\mathbf{r}\right]$. The second term is proportional to $\hat{\mathbf{p}}$ and represents a modification of the free-propagation dynamics. This arises from the shift of the momentum operator induced by the $e^{\pm i \mathbf{k} \cdot \hat{\mathbf{r}} /2}$ factors in $\hat{Q}_b$ (see Eq.~\eqref{eq:definition_of_Q_r&b}). The third term originates from the $\hat{Q}_b$ associated with transforming back into the lab frame after solving perturbatively in the `r+b' frame (see Eq.~\eqref{eq:r&b_frame_to_lab_frame_transformation}). Physically, it corresponds to instantaneous `half-kicks' at the pulse start and end times, with signs determined by the internal-state transition channel.
The fourth term contains two pieces: a $(\hbar\mathbf{k})^2/8m$ contribution arising from the momentum shift of the kinetic energy operator associated with the boost into the `r+b' frame, a laser-phase dependent term originating from both the solution of the time evolution operator in the `r+b' frame, and from  $\hat{Q}_r[t]$ in the transformation back to the lab frame.
The solution is expressed here in terms of $\phi_L[t]$ (rather than $\dot{\phi}_L[t]$), using integrating by parts.
$\dot{R}_C$ and $\dot{R}_S$ then emerge as sensitivity functions relating the laser phase $\phi_L[t]$ to the interferometer phase shift.

The Hamiltonians of Eq. \eqref{eq:main_text_Hij_1} can be written more compactly as

\begin{equation}\label{eq:lab_frame_H_elements}
\begin{split}
\hat{H}_{\mathcal{T}}[t] = &
\frac{\hat{\mathbf{p}}^2}{2m} + V\left[\hat{\mathbf{r}}\right]
+
\tilde{\mathbf{F}}\left[\mathbf{k}, \mathcal{T}, t_f, t_i, t\right]\cdot \hat{\mathbf{p}}
\\
&
-m \tilde{\mathbf{J}}\left[\mathbf{k}, \mathcal{T}, t_f, t_i, t\right]\cdot \hat{\mathbf{r}}
+ \tilde{C}[\mathbf{k}, \mathcal{T}, t_f, t_i, t]
\end{split}
\end{equation}

where the precise form of each of the functions $\tilde{\mathbf{F}}$, $\tilde{\mathbf{J}}$, and $\tilde{C}$ depends on the laser wavevector ($\mathbf{k}$) during each pulse, the internal-state transition ($\mathcal{T} \in \{g \rightarrow g, g \rightarrow e, e \rightarrow g, e \rightarrow e\}$), the pulse start and end times ($t_i$ and $t_f$), and the temporal profiles of the Rabi frequency ($\Omega[t]$) and laser phase ($\phi_L[t]$).
In the Hamiltonian, $\tilde{\mathbf{F}}$ appears as a coefficient multiplying $\hat{\mathbf{p}}$, encoding the modifications to free propagation induced by finite-pulse effects for all pulses acting on this arm, $\tilde{\mathbf{J}}$ appears as a coefficient multiplying $\hat{\mathbf{r}}$, describing the instantaneous half-recoil kicks associated with the frame transformation, and $\tilde{C}$ is independent of $\hat{\mathbf{r}}$ and $\hat{\mathbf{p}}$, capturing the imprinted phases that carry no position or momentum operator dependence.
Looking at Eq. \eqref{eq:main_text_Hij_1}, these functions have the form

\begin{subequations}\label{eq:FJCtilde_definitions}
\begin{align}
&
\tilde{\mathbf{F}}\left[\mathbf{k}, \mathcal{T}, t_f, t_i, t\right] \!=\!
\frac{\hbar \mathbf{k}}{2m}
\!
\left\{
\begin{matrix}
-R_C[t ; t_f, t_i]
&
\mathcal{T} = \text{g}\rightarrow\text{g}
\\
-R_S[t ; t_f, t_i]
&
\mathcal{T} = \text{e}\rightarrow\text{g}
\\
R_S[t ; t_f, t_i]
&
\mathcal{T} = \text{g}\rightarrow\text{e}
\\
R_C[t ; t_f, t_i]
&
\mathcal{T} = \text{e}\rightarrow\text{e}
\end{matrix}
\right.
\label{eq:F_tilde_equation_1}
\\
&
\tilde{\mathbf{J}}\left[\mathbf{k}, \mathcal{T}, t_f, t_i, t\right] \!=\!
\frac{\hbar \mathbf{k}}{2m}
\!
\left\{
\begin{matrix}
-\delta[t-t_f]
+\delta[t-t_i]
&
\mathcal{T} = \text{g}\rightarrow\text{g}
\\
-\delta[t-t_f]
-\delta[t-t_i]
&
\mathcal{T} = \text{e}\rightarrow\text{g}
\\
\delta[t-t_f]
+\delta[t-t_i]
&
\mathcal{T} = \text{g}\rightarrow\text{e}
\\
\delta[t-t_f]
-\delta[t-t_i]
&
\mathcal{T} = \text{e}\rightarrow\text{e}
\end{matrix}
\right.
\\
\begin{split}
&\tilde{\mathbf{C}}\left[\mathbf{k}, \mathcal{T}, t_f, t_i, t\right] =
\\
&
\;\;\;\;\;\;\;\;\;\;\;\;\;\;\;\;\;\;\;\;\;\;
\frac{\left(\hbar \mathbf{k} \right)^2}{8m}
\!+\!
\left\{
\begin{matrix}
-\dot{R}_C[t ; t_f, t_i]\frac{\hbar}{2}\phi_L[t]
&
\mathcal{T} = \text{g}\rightarrow\text{g}
\\
-\dot{R}_S[t ; t_f, t_i]\frac{\hbar}{2}\phi_L[t]
&
\mathcal{T} = \text{e}\rightarrow\text{g}
\\
\dot{R}_S[t ; t_f, t_i]\frac{\hbar}{2}\phi_L[t]
&
\mathcal{T} = \text{g}\rightarrow\text{e}
\\
\dot{R}_C[t ; t_f, t_i]\frac{\hbar}{2}\phi_L[t]
&
\mathcal{T} = \text{e}\rightarrow\text{e}
\end{matrix}
\right.
\end{split}
\end{align}
\end{subequations}

We now take a step toward the traditional semiclassical formalism, in which the phase shift between two interferometer arms is given, in part, by the difference in classical action along their trajectories. We start by expressing position and momentum operators in the effective Hamiltonians of Eq. \eqref{eq:main_text_Hij_1} to their classical counterparts, $\hat{\mathbf{r}} \rightarrow \mathbf{r}$ and $\hat{\mathbf{p}} \rightarrow \mathbf{p}$.
So far, each of these effective Hamiltonians describes the dynamics of a single pulse, corresponding to one segment of one arm's trajectory through the discrete state space. To compute phase shifts valid to all orders in the free-propagation time between pulses, but only to first order in the duration of each pulse, we generalize this to a single effective semiclassical Hamiltonian $H_j[\mathbf{r}, \mathbf{p}, t]$ describing the full trajectory of interferometer arm $j$ over the entire pulse sequence. When the laser is off, $H_j$ reduces to the ordinary field-free Hamiltonian, $H_j = \mathbf{p}^2/2m + V[\mathbf{r}]$, common to all interferometer arms. During each pulse, $H_j$ takes the form of whichever of $\hat{H}_{g\to g}, \hat{H}_{g\to e}, \hat{H}_{e\to g}, \hat{H}_{e \to e}$ matches the discrete-state transition arm $j$ undergoes in that particular pulse. $H_j$ therefore tracks both the free evolution of arm $j$ between pulses and its specific pulse-by-pulse trajectory through discrete state space over the full sequence. The Hamiltonian under which arm $j$ evolves over the full interferometer sequence can be written as

\begin{equation}\label{eq:H_i_definition}
H_j[\mathbf{r}, \mathbf{p}, t] = \frac{\mathbf{p}^2}{2m} + V[\mathbf{r}]
+ \tilde{\mathbf{F}}_j[t] \cdot \mathbf{p} - m \tilde{\mathbf{J}}_j[t]\cdot \mathbf{r} + \tilde{C}_j[t]
\end{equation}

In this effective Hamiltonian for interferometer arm $j$, 
the functions $\tilde{\mathbf{F}}_j[t]$, $\tilde{\mathbf{J}}_j[t]$, and $\tilde{C}_j[t]$ can be written as a sum of contributions from each individual pulse 

\begin{subequations}\label{eq:FiJiCitilde_definitions}
\begin{align}
\tilde{\mathbf{F}}_j[t] & \!=\! \sum_{n=1}^{N_j}
\!
\Pi
\!\!
\left[t ; t_{j, n}^{\text{end}}, t_{j, n}^{\text{start}}\right]
\tilde{\mathbf{F}}
\!
\left[\mathbf{k}_{j, n}, \mathcal{T}_{j, n}, t_{j, n}^{\text{end}}, t_{j, n}^{\text{start}}, t\right]
\\
\tilde{\mathbf{J}}_j[t] & \!=\! \sum_{n=1}^{N_j}
\Pi
\!\!
\left[t ; t_{j, n}^{\text{end}}, t_{j, n}^{\text{start}}\right]
\tilde{\mathbf{J}}
\!
\left[\mathbf{k}_{j, n}, \mathcal{T}_{j, n}, t_{j, n}^{\text{end}}, t_{j, n}^{\text{start}}, t\right]
\\
\tilde{C}_j[t] & \!=\!\! \sum_{n=1}^{N_j}
\Pi
\!\!
\left[t ; t_{j, n}^{\text{end}}, t_{j, n}^{\text{start}}\right]
\tilde{C}
\!
\left[\mathbf{k}_{j, n}, \mathcal{T}_{j, n}, t_{j, n}^{\text{end}}, t_{j, n}^{\text{start}} ,t\right]
\end{align}
\end{subequations}

\noindent
where $N_j$ is the total number of laser pulses interacting with trajectory $j$, $\mathbf{k}_{j,n}$ is the wavevector of the $n^{\text{th}}$ laser pulse on interferometer arm arm $j$, $\mathcal{T}_{j, n} \in \{g \rightarrow g, g \rightarrow e, e \rightarrow g, e \rightarrow e\}$ denotes the internal-state transition associated with pulse $n$ on arm $j$, and $t^{\text{start}}_{j,n}$ and $t^{\text{end}}_{j,n}$ are the corresponding pulse start and end times.
Additionally, $\Pi[t, t_f, t_i]$ is a rectangle function, equal to 1 when $t_i \leq t \leq t_f$ and equal to 0 otherwise, which allows the effective Hamiltonian of Eq. \eqref{eq:H_i_definition} to transition between times of `free propagation' when the laser is off ($\tilde{\mathbf{F}}_j[t] = \tilde{\mathbf{J}}_j[t] = \tilde{C}_j[t] = 0$), and times when the laser is on, where these functions can have nonzero value.
An interferometer sequence is defined via the arrays $\mathbf{k}_{j,n}$, $\mathcal{T}_{j,n}$, $t_{j,n}^{\text{start}}$, and $t_{j,n}^{\text{end}}$, from which $\mathbf{F}_j[t]$, $\mathbf{J}_j[t]$, and $C_j[t]$ can be built using Eqs. \eqref{eq:FJCtilde_definitions} and \eqref{eq:FiJiCitilde_definitions}, for use in a phase shift calculation.

The semiclassical phase shift between the arms is given by the difference in the classical actions of the two arms, plus a `separation phase' contribution accounting for the spatial separation of the arms at the end of the interferometer sequence. The phase shift $\Delta\phi$ between arm $j=1$ and arm $j=2$ can be expressed as

\begin{equation}\label{eq:general_semiclassical_phase_shift_expression}
\begin{split}
\Delta\phi =& \frac{1}{\hbar}\int_{t_I}^{t_F}
\!\!\!
\left(
L_1
\!
\left[
\dot{\mathbf{r}}_1[t], \mathbf{r}_1[t], t
\right]
- L_2 \! \left[
\dot{\mathbf{r}}_2[t], \mathbf{r}_2[t], t
\right]
\right)dt
\\
&
+ \Delta\phi_{\text{separation}}
\end{split}
\end{equation}

where $\mathbf{r}_j[t]$ is the semiclassical trajectory associated with arm $j$ of the interferometer, which evolves under the Lagrangian $L_j[\dot{\mathbf{r}}, \mathbf{r}, t]$,  
$t_I$ is some initial time prior to the first pulse of the interferometer sequence, and $t_F$ is some final time after the final pulse of the interferometer sequence (as oppose to $t_i$ and $t_f$ which we use earlier to define the start and end times of an individual pulse). 
The separation phase is given by

\begin{equation}\label{eq:expression_for_separation_phase_1}
\Delta\phi_{\text{separation}} = 
-\frac{1}{\hbar}\left(\mathbf{r}_{1}[t_F] - \mathbf{r}_{2}[t_F]\right)
\cdot
\frac{
\left(\mathbf{p}_{1}[t_F] + \mathbf{p}_{2}[t_F]\right)}
{2}
\end{equation}

where $\mathbf{p}_j[t_F]$ is the canonical momentum of the semiclassical trajectory $j$ at time $t_F$

\begin{equation}\label{eq:canonical_momentum_definition}
\mathbf{p}_{j}[t] = \left.\frac{\partial L_j\left[\dot{\mathbf{r}}, \mathbf{r}, t\right]}{\partial \dot{\mathbf{r}}} \right|_{
\dot{\mathbf{r}} = \dot{\mathbf{r}}_j[t], \; \mathbf{r} = \mathbf{r}_j[t]
}
\end{equation}

To compute phase shifts, 
the Lagrangian $L_j$ is used to compute the classical trajectories $\mathbf{r}_j$ for each interferometer arm via the Euler–Lagrange equations of motion. These trajectories are then substituted back into the Lagrangian and the Lagrangian is integrated in time to obtain $\Delta\phi$.

To connect our effective Hamiltonian under which interferometer arm $j$ evolves ($H_j$ of Eq. \eqref{eq:H_i_definition}) to the semiclassical description of the interferometer dynamics, we perform a Legendre transformation to obtain a Lagrangian $L_j$ for trajectory $j$. This Lagrangian can then be used to compute the classical action associated with the interferometer arm to first order in the finite pulse duration. The corresponding Lagrangian for the Hamiltonian of Eq. \eqref{eq:H_i_definition} is

\begin{equation}
L_j[\mathbf{r}, \dot{\mathbf{r}}, t] = \mathbf{p} \cdot \dot{\mathbf{r}} - H_j\left[\mathbf{r}, \mathbf{p}, t\right]
\end{equation}

where $\mathbf{p}$ is the canonical momentum.
As shown in Appendix \ref{sec:appendix_legendre_transformation_of_Heff_to_Leff}, after performing this Legendre transformation, we can also perform an integration by parts on the $\tilde{F}$-dependent term so that the overall effective Hamiltonian has the form

\begin{equation}\label{eq:Li_definition}
L_j\left[\mathbf{r}, \dot{\mathbf{r}}, t\right] = 
\underbrace{\frac{m}{2} \dot{\mathbf{r}}^2
- 
V[\mathbf{r}]
}_{\text{free propagation}}
+
\underbrace{m \boldsymbol{J}_j[t]\cdot \mathbf{r}}_{\text{laser kicks}}
+ 
\underbrace{C_j[t]}_{\substack{\text{clock}\\\text{phase}}}
\end{equation}

with

\begin{subequations}\label{eq:JiCi_definition_1}
\begin{align}
&
\mathbf{J}_j[t] = 
\sum_{n=1}^{N_j}
\Pi\left[t ; t_{j, n}^{\text{start}}, t_{j, n}^{\text{end}} \right]
\mathbf{J}[\mathbf{k}_{j, n}, \mathcal{T}_{j, n}, t_{j, n}^{\text{end}}, t_{j, n}^{\text{start}}, t]
\label{eq:Ji_1}
\\
&
C_j[t] = 
\sum_{n=1}^{N_j}
\Pi\left[t ; t_{j, n}^{\text{start}}, t_{j, n}^{\text{end}} \right]
C[\mathbf{k}_{j, n}, \mathcal{T}_{j, n}, t_{j, n}^{\text{end}}, t_{j, n}^{\text{start}}, t]
\label{eq:Ci_1}
\end{align}
\end{subequations}

and

\begin{subequations}\label{eq:JC_definition_1}
\begin{align}
&
\mathbf{J}\left[\mathbf{k}, \mathcal{T}, t_f, t_i, t\right] =
\left\{
\begin{matrix}
-\dot{R}_C[t ; t_f, t_i]\frac{\hbar}{2m}\mathbf{k}
&
\mathcal{T} = \text{g}\rightarrow\text{g}
\\
-\dot{R}_S[t ; t_f, t_i]\frac{\hbar}{2m}\mathbf{k}
&
\mathcal{T} = \text{e}\rightarrow\text{g}
\\
\dot{R}_S[t ; t_f, t_i]\frac{\hbar}{2m}\mathbf{k}
&
\mathcal{T} = \text{g}\rightarrow\text{e}
\\
\dot{R}_C[t ; t_f, t_i]\frac{\hbar}{2m}\mathbf{k}
&
\mathcal{T} = \text{e}\rightarrow\text{e}
\end{matrix}
\right.
\label{eq:J_definition}
\\
\begin{split}
&
C\left[\mathbf{k}, \mathcal{T}, t_f, t_i, t\right] =
-\frac{\left(\hbar \mathbf{k}\right)^2}{8m}
\\
&
+
\left\{
\begin{matrix}
\frac{\left(\hbar \mathbf{k}\right)^2}{8m}
\left(R_C[t ; t_f, t_i]\right)^2
\!+\!
\frac{\hbar}{2}\dot{R}_C[t ; t_f, t_i]\phi_L[t]
&
\mathcal{T} = \text{g}\rightarrow\text{g}
\\
\frac{\left(\hbar \mathbf{k}\right)^2}{8m}
\left(R_S[t ; t_f, t_i]\right)^2
\!+\!
\frac{\hbar}{2}\dot{R}_C[t ; t_f, t_i]\phi_L[t]
&
\mathcal{T} = \text{e}\rightarrow\text{g}
\\
\frac{\left(\hbar \mathbf{k}\right)^2}{8m}
\left(R_S[t ; t_f, t_i]\right)^2
\!-\!
\frac{\hbar}{2}\dot{R}_C[t ; t_f, t_i]\phi_L[t]
&
\mathcal{T} = \text{g}\rightarrow\text{e}
\\
\frac{\left(\hbar \mathbf{k}\right)^2}{8m}
\left(R_C[t ; t_f, t_i]\right)^2
\!-\!
\frac{\hbar}{2}\dot{R}_C[t ; t_f, t_i]\phi_L[t]
&
\mathcal{T} = \text{e}\rightarrow\text{e}
\end{matrix}
\right.
\end{split}
\label{eq:C_definition}
\end{align}
\end{subequations}

\begin{figure}
\includegraphics[width=3.41in]{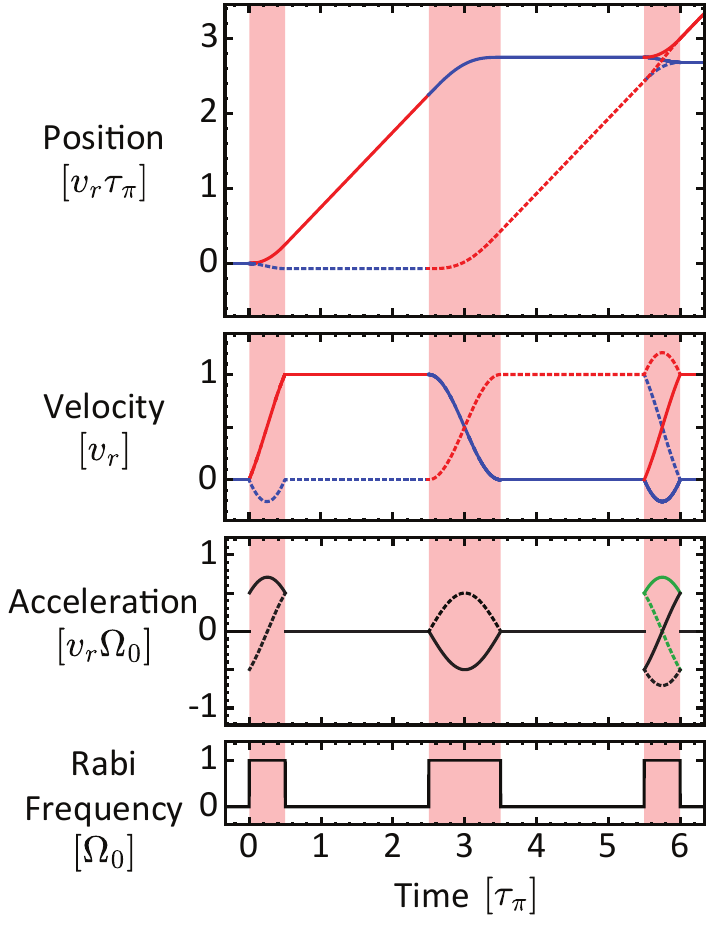}
\caption{\label{fig:finite_pulse_theory_intro_figure}
Semiclassical trajectories of the two arms of a Mach-Zehnder interferometer, accounting for finite pulse effects to first order in the pulse duration.
Arm $j$ evolves under the Lagrangian $L_j$ of Eq. \eqref{eq:Li_definition}, where here we assume square pulses.
For simplicity, we take $V[\mathbf{r}] = 0$, so that semiclassical accelerations follow from Eq. \eqref{eq:Ji_1}, and the velocities and positions are obtained by integrating the acceleration.
The trajectories are plotted in one spatial dimension, along the axis of the interferometer laser's $\mathbf{k}$ vector. The interrogation time is $T = 2\tau_{\pi}$, where $\tau_{\pi}$ is the $\pi$-pulse duration.
In the position and velocity plots, color denotes the internal state (blue for $|g\rangle$ and red for $|e\rangle$), and the line style denotes the interferometer arm (solid for one arm, dashed for the other).
In the acceleration plot, line style again denotes the arm, with the accelerations on the trajectories forming the ground-state output port in gray. The excited-state output port differs only in the final beamsplitter phase contribution, shown in green.
}
\end{figure}

The semiclassical trajectories of Fig. \ref{fig:finite_pulse_theory_intro_figure} are computed for a Mach-Zehnder interferometer sequence with square pulses evolving under the Lagrangian of Eq.~\eqref{eq:Li_definition}. The enclosed space-time area happens to equal the temporal scale factor governing $g$-sensitivity to second order in the pulse duration for square pulses, computed later in Sec.~\ref{sec:second_order_mgz_calculation} (Eq.\eqref{eq:example_phase_shift_second_order}), despite this expansion being only to first order in the pulse duration.
These semiclassical trajectories should not be interpreted as describing where the interferometer arms are physically located during a pulse. Rather, they should be interpreted as the trajectories required for the traditional semiclassical formalism to yield the correct phase shift to first order in the pulse duration. While the inter-pulse trajectories may  be equal to the position-space expectation value of the wavepacket associated with a single interferometer arm, the intra-pulse trajectories, in general, are not.
The evolution of the wavepacket’s position expectation value during a pulse \cite{jannin_phase_2015, antoine_rotating_2007, augst_effects_2026} we do not consider here.

In Appendix \ref{sec:more_details_calculation_rules}, we go through this calculation in greater detail, and include arbitrary frame rotation terms $\boldsymbol{\xi}_b$, $\xi_r$, a time dependent potential $V[\mathbf{r}, t]$, and rotation terms associated with Coriolis forces. The effective Lagrangian under these conditions comes out to be

\begin{equation}\label{eq:lagrangian_w_rotations_3_in_terms_of_Omega}
L_j\left[\mathbf{r}, \dot{\mathbf{r}}, t\right] = 
\frac{m}{2} \dot{\mathbf{r}}^2
- 
V[\mathbf{r},t]
+ m 
\dot{\mathbf{r}}\cdot\left(\boldsymbol{\Omega}\times \mathbf{r}\right)
+
m \boldsymbol{J}_j[t]\cdot \mathbf{r}
+ 
C_j[t]
\end{equation}

where $\boldsymbol{\Omega}$ is a rotation vector
and the functions $J_j[t]$ and $C_j[t]$ have exactly the same form as Eqs. \eqref{eq:JiCi_definition_1} and \eqref{eq:JC_definition_1}, and we have absorbed the centrifugal term in the definition of $V[\mathbf{r}, t]$.

\subsection{
Computing Interferometer Phase Shifts in the Semiclassical Limit
}\label{sec:outline_for_performing_phase_shift_calculations}

Any way of evaluating Eq.~\eqref{eq:general_semiclassical_phase_shift_expression} using the Lagrangian of Eq.~\eqref{eq:lagrangian_w_rotations_3_in_terms_of_Omega} will yield accurate first-order finite-pulse corrections to the interferometer phase shift. In this section, we outline one convenient approach to organizing this calculation, though it is not the only valid way to do so.
The approach consists of decomposing the Lagrangian into two part: one that influences the kinematics of the atomic trajectories, denoted $L_j^{\text{inertial}}$, and one that does not, denoted $L_j^{\text{clock}}$. The Lagrangian of Eq. \eqref{eq:lagrangian_w_rotations_3_in_terms_of_Omega} can be expressed as

\begin{equation}
L_j[\dot{\mathbf{r}}, \mathbf{r}, t] = L_j^{\text{inertial}}[\dot{\mathbf{r}}, \mathbf{r}, t] + L_j^{\text{clock}}[t]
\end{equation}

with

\begin{subequations}\label{eq:Linertial_and_Lclock}
\begin{align}
L_j^{\text{inertial}}[\dot{\mathbf{r}}, \! \mathbf{r}, \! t] &\!=\! \frac{m}{2} \dot{\mathbf{r}}^2
\!-\! 
V[\mathbf{r},\! t]
\!+\!
m \dot{\mathbf{r}}\!\cdot\!\left(\boldsymbol{\Omega}\!\times\! \mathbf{r}\right)
\!+\!
m \mathbf{J}_j[t] \!\cdot\! \mathbf{r}
\label{eq:Linertial_1}
\\
L_j^{\text{clock}}[t] &= C_j[t]
\label{eq:Lclock_1}
\end{align}
\end{subequations}

Splitting $L_j$ in this way is computationally convenient, but the labels `inertial' and `clock' should not be interpreted literally. As discussed in Sec. \ref{sec:Hinteraction_specicial_relativity_approximations}, the position-dependent term $\mathbf{k}\cdot\mathbf{r}$, which by our definition belongs to $L_j^{\text{inertial}}$, actually arises from the additional clock-phase accumulation associated with the finite light travel time to the atom. This term is therefore classified as `inertial' here only because it happens to depend on position, even though its physical origin is tied to clock-phase accumulation. 
The names are nonetheless well motivated: the position- and momentum-dependent terms in the Lagrangian $L_j^{\text{inertial}}$, contribute the phase shifts most closely associated with inertial sensing applications such as gravimetry, gradiometry, and gyroscopy, while the terms independent of position and momentum $L_i^{\text{clock}}$ contribute a phase shift analogous to that of a trapped-atom clock, for which the COM degrees of freedom play a minimal role.

We separate the Lagrangian into these two components for practical reasons. Evaluating the contribution to the interferometer phase from $L_j^{\text{inertial}}$ requires first solving for the atomic trajectory via the Euler-Lagrange equations, substituting it back into the Lagrangian, and then integrating over time, whereas the contribution from $L_j^{\text{clock}}$ can be obtained directly by time integration alone.
Since the interferometer phase shift depends linearly on the Lagrangian, decomposing the Lagrangian into `inertial' and `clock' terms naturally splits the total phase into an inertial phase shift $\Delta\phi_{\text{inertial}}$, and a clock phase shift $\Delta\phi_{\text{clock}}$.

\begin{equation}
\Delta\phi = \Delta\phi_{\text{inertial}} + \Delta\phi_{\text{clock}}
\end{equation}

\noindent
where

\begin{subequations}
\begin{align}
\begin{split}
&
\Delta\phi_{\text{inertial}} =
\\
&
\;\;\;\;\;\;
\frac{1}{\hbar}\int_{t_I}^{t_F}
\!\!\!
\left(
L_1^{\text{inertial}}
\!
\left[
\dot{\mathbf{r}}_1[t], \mathbf{r}_1[t], t
\right]
\!-\! L_2^{\text{inertial}} \! \left[
\dot{\mathbf{r}}_2[t], \mathbf{r}_2[t], t
\right]
\right)dt
\label{eq:inertial_phase_shift_1}
\\
&
\;\;\;\;\;\;
+ \Delta\phi_{\text{separation}}
\end{split}
\\
&
\Delta\phi_{\text{clock}} = \frac{1}{\hbar}\int_{t_I}^{t_F} \left(L_1^{\text{clock}}[t] - L_2^{\text{clock}}[t]\right)dt
\label{eq:clock_phase_shift_1}
\end{align}
\end{subequations}

We now turn to computing $\Delta\phi_{\text{inertial}}$. A standard approach involves solving for the semiclassical trajectories perturbatively in time, substituting these expansions into the Lagrangian, and integrating in time to arrive at $\Delta\phi_{\text{inertial}}$ (see, e.g., Ref.~\cite{hogan_light-pulse_2008}). Here we outline an alternative approach, in which $\Delta\phi_{\text{inertial}}$ is instead computed perturbatively in the external potential and the Coriolis rotation term, rather than in the free propagation times. Specifically, we introduce two perturbative parameters into the effective inertial Lagrangian of Eq.~\eqref{eq:Linertial_1}, $\epsilon_V$ in front of the external potential term $V[\mathbf{r}, t]$ and $\epsilon_{\boldsymbol{\Omega}}$ in front of the Coriolis term $m\dot{\mathbf{r}}\cdot(\boldsymbol{\Omega}\times\mathbf{r})$, assuming a single rotation vector $\boldsymbol{\Omega}$ describing the frame's rotation relative to an inertial frame.
We expand the phase shift $\Delta\phi_{\text{inertial}}$ as a power series in $\epsilon_V$ and $\epsilon_{\boldsymbol{\Omega}}$:

\begin{equation}
\Delta\phi_{\text{inertial}} = \sum_{k=0}^{\infty}\sum_{l=0}^{\infty}
\left(\epsilon_V\right)^k \left(\epsilon_{\Omega}\right)^l
\Delta\phi^{(k,l)}_{\text{inertial}}
\end{equation}

\noindent
and similarly expand the semiclassical trajectories:

\begin{equation}
\mathbf{r}_{j}[t] = \sum_{k=0}^{\infty}\sum_{l=0}^{\infty} \left(\epsilon_V\right)^{k}\left(\epsilon_{\Omega}\right)^{l} \mathbf{r}_j^{(k,l)}[t]
\end{equation}

As shown in Appendix \ref{sec:computing_the_inertial_phase_shift_to_first_order_in_epsilonV_and_epsilonAlpha}, the zeroth-order contribution to $\Delta\phi_{\text{inertial}}$ can be written as a general function of $\mathbf{J}_j[t]$ as

\begin{equation}\label{eq:DeltaphiA00_simplified_phase_shift}
\begin{split}
&
\Delta\phi^{(0,0)}_{\text{inertial}} \!= \!
\frac{m}{2\hbar}
\int_{t_I}^{t_F} \!\!\! dt 
\left(\mathbf{r}_1^{(0,0)}[t] \!+\! \mathbf{r}_2^{(0,0)}[t]\right)
\!\cdot\!
\left(
\mathbf{J}_1[t]
\!-\!
\mathbf{J}_2[t]
\right)
\end{split}
\end{equation}

which is the midpoint theorem \cite{antoine_quantum_2003}, but with a laser kick function $\mathbf{J}_j[t]$, and semiclassical trajectories $r_j^{(0,0)}[t]$ which are modified by finite pulse effects.
The unperturbed semiclassical trajectories can be written as

\begin{equation}\label{eq:unperturbed_classical_trajectory_solution}
\mathbf{r}_j^{(0,0)}[t] = \mathbf{r}_0 + \mathbf{v}_0 \left(t-t_I\right) +  \!
\int_{t_I}^t \!\!dt_2 \!\int_{t_I}^{t_2} \!\!dt_1
\mathbf{J}_j[t_1]
\end{equation}

\noindent
with initial position $\mathbf{r}_0$ and velocity $\mathbf{v}_0$ defined at time $t_I$. Eq. \eqref{eq:unperturbed_classical_trajectory_solution} just comes from solving the equation of motion, $\ddot{\mathbf{r}}_j^{(0,0)}[t] = 
\mathbf{J}_j[t]$ (which itself comes from applying the Euler Lagrange equations to the Lagrangian of Eq. \eqref{eq:Linertial_1} for the `unperturbed' case of $\epsilon_V = \epsilon_{\mathbf{\Omega}} = 0$),  with $\mathbf{r}[t_I] = \mathbf{r}_0$ and $\dot{\mathbf{r}}[t_I] = \mathbf{v}_0$.
As shown in Appendix \ref{sec:computing_the_inertial_phase_shift_to_first_order_in_epsilonV_and_epsilonAlpha}, the first-order correction from the external potential can be written as

\begin{equation}\label{eq:phiA10_expression_simple}
\begin{split}
\Delta\phi^{(1,0)}_{\text{inertial}} = 
&
-\!\frac{1}{\hbar}
\int_{t_I}^{t_F}\!\! dt 
\bigg(
V\left[\mathbf{r}^{(0,0)}_1[t], t\right] - V\left[\mathbf{r}^{(0,0)}_2[t], t\right]
\bigg)
\end{split}
\end{equation}

and the first order corrections from the rotation vector $\boldsymbol{\Omega}$ are 

\begin{equation}\label{eq:phiA01_first_order_in_Omega}
\begin{split}
&
\Delta\phi^{(0,1)}_{\text{inertial}} \!=\! 
-\frac{m}{\hbar}\!\!
\int_{t_I}^{t_F} \!\!\! dt 
\left(
\mathbf{r}_{1}^{(0,0)}[t] \!-\! \mathbf{r}_{2}^{(0,0)}[t]
\right)
\\
&
\;\;\;\;\;\;\;\;\;\;\;\;\;\;\;\;\;\;\;\;\;\;\;\;\;\;\;\;\;\;\;\;\;\;\;\;\;\;\;\;\;\;\;\;
\cdot
\left(
\boldsymbol{\Omega}
\!\times\!
\left(\dot{\mathbf{r}}_1^{(0,0)}[t] + \dot{\mathbf{r}}_2^{(0,0)}[t]\right)
\right)
\end{split}
\end{equation}

\noindent
where we have assumed that the unperturbed trajectories of the two arms contributing to a given output port coincide in position and velocity at the final time $t_F$ (i.e. $\mathbf{r}^{(0,0)}_1[t_F] = \mathbf{r}^{(0,0)}_2[t_F]$ and $\dot{\mathbf{r}}^{(0,0)}_1[t_F] = \dot{\mathbf{r}}^{(0,0)}_2[t_F]$). Corrections to this assumption are provided in Appendix \ref{sec:computing_the_inertial_phase_shift_to_first_order_in_epsilonV_and_epsilonAlpha}.
Eqs. \eqref{eq:phiA10_expression_simple} and \eqref{eq:phiA01_first_order_in_Omega} have the usual form of the first-order correction to the phase under a perturbation to the semiclassical Lagrangian (see, e.g., Eq. (51) of Ref. \cite{pippa_storey_feynman_1994}), but here finite pulse effects emerge through the distortion of the the semiclassical trajectories.

We stress that the expressions given here are valid only up to first order in the pulse duration. While higher order terms can appear in the evaluations of the integrals of in Eqs. \eqref{eq:DeltaphiA00_simplified_phase_shift}, \eqref{eq:phiA10_expression_simple}, and \eqref{eq:phiA01_first_order_in_Omega}, they do not in general correspond to correct higher order corrections in the pulse duration. For a calculation including second order effects in the pulse duration, see Sec. \ref{sec:second_order_mgz_calculation}.

We conclude this section by outlining an important simplification for computing these phase shifts in practice.
In general, each contribution to the interferometer phase shift can be computed directly from the functions $\mathbf{J}_j[t]$ and $C_j[t]$ defined in Eqs.~\eqref{eq:JiCi_definition_1} and \eqref{eq:JC_definition_1}.
Integrating over these functions, as part of evaluating the phase shift via Eq. \eqref{eq:general_semiclassical_phase_shift_expression}, for arbitrary pulse shapes can be challenging in practice, since the integrals defining $R_C$ and $R_S$ may not have closed-form solutions. This matters because the formalism described here is only accurate to first order in the pulse duration, so a direct (or numerical) evaluation of the integrals over these two functions generally introduces higher-order-in-pulse-duration terms that are not guaranteed to be correct, and without a closed-form expression, isolating just the first-order piece from such an evaluation can be difficult.

As shown in Appendix~\ref{sec:appendix_simplifying_first_order_Ci_and_Ji}, $\mathbf{J}_j[t]$ and $C_j[t]$ can be replaced with simpler forms which produce exactly the same phase shifts to first order in the pulse duration as those of Eqs.~\eqref{eq:JiCi_definition_1} and \eqref{eq:JC_definition_1}, but make isolating just the first order corrections straightforward. As part of computing the inertial phase, $\mathbf{J}_j[t]$ can be taken to have the form

\begin{equation}\label{eq:J_definition_2}
\begin{split}
&
\mathbf{J}\left[\mathbf{k}, \mathcal{T}, t_f, t_i, t\right] =
\\
&
\frac{\hbar}{m}\mathbf{k}
\left\{
\begin{matrix}
\;\;\;
\frac{\eta_C[t_f, t_i]-1}{2} \delta[t\!-\!t_f]
\!-\!\frac{\eta_C[t_f, t_i]-1}{2} \delta[t\!-\!t_i]
&
\mathcal{T} \!=\! \text{g}\rightarrow\text{g}
\\
-\frac{1-\eta_S[t_f, t_i]}{2}\delta[t\!-\!t_f]
\!-\!\frac{1+\eta_S[t_f, t_i]}{2} \delta[t\!-\!t_i]
&
\mathcal{T} \!=\! \text{e}\rightarrow\text{g}
\\
\;\;\;
\frac{1-\eta_S[t_f, t_i]}{2} \delta[t\!-\!t_f]
\!+\!\frac{1+\eta_S[t_f, t_i]}{2} \delta[t\!-\!t_i]
&
\mathcal{T} \!=\! \text{g}\rightarrow\text{e}
\\
-\frac{\eta_C[t_f, t_i]-1}{2} \delta[t\!-\!t_f]
\!+\!\frac{\eta_C[t_f, t_i]-1}{2} \delta[t\!-\!t_i]
&
\mathcal{T} \!=\! \text{e}\rightarrow\text{e}
\end{matrix}
\right.
\end{split}
\end{equation}

and in the calculation of the clock phase, $\Delta\phi_{\text{clock}}$, we can make use of the expression

\begin{equation}\label{eq:clock_phase_shift_helper_1}
\frac{1}{\hbar}\int_{t_I}^{t_F} L_j^{\text{clock}}[t]
=
\frac{1}{\hbar}
\sum_{n=1}^{N_j}
S^{\text{clock}}\left[\mathbf{k}_{j, n}, \mathcal{T}_{j, n}, t_{j, n}^{\text{end}}, t_{j, n}^{\text{start}}\right]
\end{equation}

where

\begin{widetext}

\begin{equation}\label{eq:Sclock_equation_1}
S^{\text{clock}}[\mathbf{k}, \mathcal{T}, t_f, t_i]
=
\left\{
\begin{matrix}
\frac{\left(\hbar \mathbf{k}\right)^2}{8m}
\left(\left(\eta_C[t_f, t_i]\right)^2 - 1\right)
\left(t_f-t_i\right)
+
\hbar
\left(
\dot{\phi}_L[t_i]
\frac{1-\eta_C[t_f, t_i]}{2}
(t_f-t_i)
\right)
&
\mathcal{T} = g \rightarrow g
\\
-\frac{\left(\hbar \mathbf{k}\right)^2}{8m}
\left(1 - \left(\eta_S[t_f, t_i]\right)^2\right)
\left(t_f-t_i\right)
+
\hbar
\left(
\phi_L[t_i]+
\dot{\phi}_L[t_i]
\frac{1-\eta_S[t_f, t_i]}{2}
(t_f-t_i)
\right)
&
\mathcal{T} = e \rightarrow g
\\
-\frac{\left(\hbar \mathbf{k}\right)^2}{8m}
\left(1 - \left(\eta_S[t_f, t_i]\right)^2\right)
\left(t_f-t_i\right)
-
\hbar
\left(
\phi_L[t_i]+
\dot{\phi}_L[t_i]
\frac{1-\eta_S[t_f, t_i]}{2}
(t_f-t_i)
\right)
&
\mathcal{T} = g \rightarrow e
\\
\frac{\left(\hbar \mathbf{k}\right)^2}{8m}
\left(\left(\eta_C[t_f, t_i]\right)^2 - 1\right)
\left(t_f-t_i\right)
-
\hbar
\left(
\dot{\phi}_L[t_i]
\frac{1-\eta_C[t_f, t_i]}{2}
(t_f-t_i)
\right)
&
\mathcal{T} = e \rightarrow e
\end{matrix}
\right.
\end{equation}

\end{widetext}

is the action associated with this clock phase, 
and 
where

\begin{subequations}\label{eq:etaC_etaS_definition}
\begin{align}
\eta_C[t_f, t_i] &= \frac{1}{t_f-t_i}\int_{t_i}^{t_f}R_C[t_1; t_f, t_i]dt_1
\label{eq:etaC_definition}
\\
\eta_S[t_f, t_i] &= \frac{1}{t_f-t_i}\int_{t_i}^{t_f}R_S[t_1; t_f, t_i]dt_1
\label{eq:etaS_definition}
\end{align}
\end{subequations}

are parameters that are dependent on the shape of the pulse from time $t_i$ to time $t_f$, but not on its duration.

We will use Eqs. \eqref{eq:J_definition_2}, \eqref{eq:clock_phase_shift_helper_1}, \eqref{eq:Sclock_equation_1}, and \eqref{eq:etaC_etaS_definition}, in place of Eqs. \eqref{eq:JiCi_definition_1} and \eqref{eq:JC_definition_1} to perform the phase shift calculations that follow in Sec. \ref{sec:applications}. This form of the equation are easier to work with for two reasons. First, $\mathbf{J}_j[t]$ is now composed entirely of Dirac delta functions in time, so when computing the classical trajectories that enter the inertial phase, the effect of each pulse reduces to an instantaneous kick at the pulse's start and end, rather than a finite-duration evolution that must be solved for explicitly. Second, evaluating the clock phase no longer requires any integration over the laser phase $\phi_L[t]$.

\subsection{Mapping the Finite-Pulse Formalism onto the Traditional Semiclassical Framework
}\label{sec:connection_to_instantaneous_pulse_semiclassical_formalism}

We now connect the finite-pulse formalism introduced in Secs. \ref{sec:building_the_effective_lagrangian} and \ref{sec:outline_for_performing_phase_shift_calculations} to the one of the traditional semiclassical approaches to phase shift calculations in atom interferometry \cite{hogan_light-pulse_2008}, in which the total interferometer phase is expressed as the sum of propagation, laser, and separation phase contributions.

In Sec.~\ref{sec:outline_for_performing_phase_shift_calculations}, we split the overall Lagrangian into an `inertial' and a `clock' component. The traditional semiclassical approach performs an analogous split of the Lagrangian, but into a `propagation' and a `laser' component instead. The Lagrangian $L_i$ of Eq. \eqref{eq:lagrangian_w_rotations_3_in_terms_of_Omega} can accordingly be written as

\begin{equation}
L_j\!\left[\dot{\mathbf{r}}, \mathbf{r}, t\right] = L^{\text{prop}}\!\left[\dot{\mathbf{r}}, \mathbf{r}, t\right] + 
L_j^{\text{laser}}\!\left[\dot{\mathbf{r}}, \mathbf{r}, t\right]
\end{equation}

\noindent
where

\begin{equation}\label{eq:Lprop_and_Llaser}
\begin{split}
L^{\text{prop}}\!\left[\dot{\mathbf{r}}, \mathbf{r}, t\right] &= 
\frac{m}{2} \dot{\mathbf{r}}^2
- 
V[\mathbf{r},t]
+ m 
\dot{\mathbf{r}}\cdot\left(\boldsymbol{\Omega}\times \mathbf{r}\right)
\\ 
L_j^{\text{laser}}\!\left[\mathbf{r}, t\right] &= 
m \mathbf{J}_j[t]\cdot \mathbf{r}
+C_j[t]
\end{split}
\end{equation}

\noindent
so that the propagation, laser, and separation phases contributions to the total interferometer phase shift can be expressed as 

\begin{equation}\label{eq:phase_shifts_in_semiclassical_formalism}
\begin{split}
&\Delta\phi_{\text{propagation}} = 
\\
&
\;\;\;\;\;\;\;\;\;\;\;\;
\frac{1}{\hbar}
\int_{t_I}^{t_F}dt
\left(
L^{\text{prop}}\left[\mathbf{r}_{1}[t], \dot{\mathbf{r}}_{1}[t]\right]
-
L^{\text{prop}}\left[\mathbf{r}_{2}[t], \dot{\mathbf{r}}_{2}[t]\right]
\right)
\\
&\Delta\phi_{\text{laser}} =
\\
&
\;\;\;\;\;\;\;\;
\frac{1}{\hbar}
\int_{t_I}^{t_F}dt
\left(
L_1^{\text{laser}}\left[\mathbf{r}_{1}[t], \dot{\mathbf{r}}_{1}[t],t\right]
-
L_2^{\text{laser}}\left[\mathbf{r}_{2}[t], \dot{\mathbf{r}}_{2}[t],t\right]
\right)
\\
&\Delta\phi_{\text{separation}} = 
\\
&
\;\;\;\;\;\;\;\;\;\;\;\;
-\frac{1}{\hbar}\left(\mathbf{r}_{1}[t_F] - \mathbf{r}_{2}[t_F]\right)
\cdot
\frac{
\left(\mathbf{p}_{1}[t_F] + \mathbf{p}_{2}[t_F]\right)}
{2}
\end{split}
\end{equation}

\noindent
where the separation phase has the usual form, and $\mathbf{p}_j[t]$ is the canonical momentum as defined in Eq. \eqref{eq:canonical_momentum_definition}.

The value of the total interferometer phase shift (Eq. \eqref{eq:general_semiclassical_phase_shift_expression}) is independent of how we categorize the terms in the overall Lagrangian (e.g. whether we assign terms to either $L_j^{\text{inertial}}$ or $L_j^{\text{clock}}$, or whether we assign terms to $L^{\text{prop}}$ or $L_j^{\text{laser}}$). Splitting the Lagrangian into categories like this, however, can be helpful both computationally and conceptually, simplifying calculations and clarifying the physical interpretation of the phase shifts.

One other difference between the traditional semiclassical formalism and the formalism of this paper is that here the phase associated with the internal energy of the atom ($E_g$ and $E_e$ in Eq. \eqref{eq:H_internal}), traditionally included as part of the propagation phase, is instead grouped into the laser phase, owing to the transformation of Eq. \eqref{eq:Q_transformation_for_Ege}.

Semiclassical treatments often also take the limit of instantaneous atom-optics operations. Here we show how our formalism recovers this limit as the pulse duration goes to zero.
In the instantaneous-pulse limit, where the pulse start and end times coincide, $t_i = t_f \equiv t_{\text{pulse}}$, $\mathbf{J}_j[t]$ and the clock phase reduce, via Eqs.~\eqref{eq:J_definition_2} and \eqref{eq:Sclock_equation_1}, to

\begin{equation}\label{eq:Ji_and_J_instantaneous}
\begin{split}
&
\;\;\;\;\;\;\;\;\;\;\;\;\;\;\;\;
\mathbf{J}_j[t] = \sum_{n=1}^{N_j}\mathbf{J}\left[\mathbf{k}_{j, n}, \mathcal{T}_{j, n}, t_{j,n}^{\text{pulse}}, t\right]
\\
&
\mathbf{J}\left[\mathbf{k}, \mathcal{T}, t_{\text{pulse}}, t\right] =
\frac{\hbar}{m}\mathbf{k}
\left\{
\begin{matrix}
0 & \mathcal{T} = \text{g}\rightarrow\text{g}
\\
- \delta[t-t_{\text{pulse}}] & \mathcal{T} = \text{e}\rightarrow\text{g}
\\
\delta[t-t_{\text{pulse}}] & \mathcal{T} = \text{g}\rightarrow\text{e}
\\
0& \mathcal{T} = \text{e}\rightarrow\text{e}
\end{matrix}
\right.
\end{split}
\end{equation}

\begin{equation}\label{eq:clock_action_instantaneous}
\begin{split}
&
\frac{1}{\hbar}\int_{t_I}^{t_F} L_j^{\text{clock}}[t]
=
\frac{1}{\hbar}
\sum_{n=1}^{N_j}
S^{\text{clock}}\left[\mathbf{k}_{j, n}, \mathcal{T}_{j, n}, t_{j, n}^{\text{pulse}}\right]
\\
&
S^{\text{clock}}[\mathbf{k}, \mathcal{T}, t_{\text{pulse}}]
=
\left\{
\begin{matrix}
0
&
\mathcal{T} = g \rightarrow g
\\
\hbar
\phi_L[t_{\text{pulse}}]
&
\mathcal{T} = e \rightarrow g
\\
-\hbar
\phi_L[t_{\text{pulse}}]
&
\mathcal{T} = g \rightarrow e
\\
0
&
\mathcal{T} = e \rightarrow e
\end{matrix}
\right.
\end{split}
\end{equation}

In this limit, $\mathbf{J}_j[t]$ consists of a delta-function recoil kick to the semiclassical trajectory at the moment of the pulse, and the clock phase simply imprints the laser phase onto the atom at that same instant. Eqs. \eqref{eq:Lprop_and_Llaser}, \eqref{eq:phase_shifts_in_semiclassical_formalism}, \eqref{eq:Ji_and_J_instantaneous}, and \eqref{eq:clock_action_instantaneous}, recover the structure of the traditional semiclassical formalism ~\cite{hogan_light-pulse_2008}.

\section{Applications}\label{sec:applications}

In this section, we apply the formalism of Sec.~\ref{sec:finite_pulse_formalism} to three examples: (1) first-order finite-pulse corrections to the phase shift of a Mach-Zehnder interferometer operating on time-symmetric pulse shapes (Sec.~\ref{sec:Mach_Zehnder_interferometer_calculation}), (2) second-order corrections in the pulse duration for a Mach-Zehnder sequence with square pulses (Sec.~\ref{sec:second_order_mgz_calculation}), and (3) the impact of finite-pulse effects on the initial-velocity dependence of the phase shift for a two-loop interferometer (Sec.~\ref{sec:two_loop_section}).
Here we focus on comparing with previous literature and, largely for ease of numerical computation, do not perform a calculation for LMT atom optics, despite this being a key feature of our approach. Explicit example calculations including LTM atom optics are left for an upcoming paper.

\subsection{
Finite-Pulse Corrections in a Mach–Zehnder Interferometer
}\label{sec:Mach_Zehnder_interferometer_calculation}

We now apply the finite-pulse formalism introduced in Sec.~\ref{sec:finite_pulse_formalism} to compute the phase shift of a Mach–Zehnder interferometer. The sequence consists of an initial beamsplitter ($\pi/2$) pulse, mirror ($\pi$) pulse, and a final beamsplitter ($\pi/2$) pulse, separated by equal free-evolution times $T$.
We consider a system with the following features:
\begin{enumerate}
    \item \textbf{A constant gravitational acceleration and a gravity gradient.} The matter wave experiences a uniform acceleration in the $-z$ direction together with a gravity gradient along $z$, which we capture with the following external potential,
    \begin{equation}\label{eq:V_r_for_example_calculations}
    V\left[\mathbf{r}\right] = m g \left(\mathbf{r} \cdot \mathbf{e}_z\right)+ \frac{1}{2}m T_{zz}\left(\mathbf{r} \cdot \mathbf{e}_z\right)^2,
    \end{equation}
    where $m$ is the mass of the particle (e.g. atom), $g$ is the magnitude of the acceleration, and $T_{zz}$ is the gravity-gradient (curvature) tensor component along $z$.
    \item \textbf{Rotation.} The interferometer is in a frame rotating relative to an inertial reference frame (e.g., the Earth rotating in an inertial `space' frame), described by rotation vector $\boldsymbol{\Omega}$, defined in the lab frame, giving rise to a Coriolis force.
    \item \textbf{Laser chirp.} The interferometer laser's pointing remains constant during the sequence, and its frequency is chirped to compensate for the phase shift induced by the acceleration of the matter wave under $g$. This chirp can be thought of as shifting the frequency so that the accelerating atoms perceive a Doppler shifting laser of constant frequency.
\end{enumerate}

\begin{figure}
\includegraphics[width=3.25in]{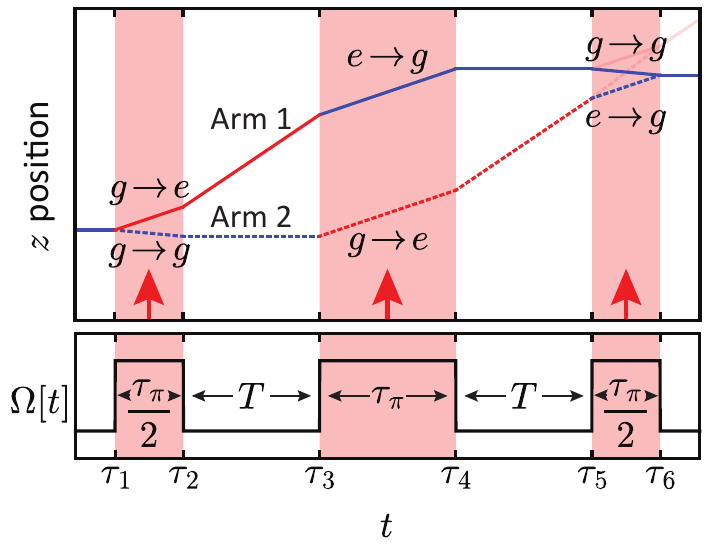}
\caption{\label{fig:finite_pulse_theory_MZ_sequence_calculation_figure}
Semiclassical trajectories under a simplified approach to computing only the first-order corrections to the phase shift in $\tau_\pi$. In place of the smooth velocities of Fig.~\ref{fig:finite_pulse_theory_intro_figure}, which are generated by the $\mathbf{J}[t]$ functions of Eq. \eqref{eq:J_definition}, these trajectories are generated by the simpler $\mathbf{J}[t]$ functions of Eq. \eqref{eq:J_definition_2}. These give discontinuous velocities but make the calculation easier, and yield the same phase shift to first order in the pulse duration.
The excited-state output port trajectories are shown semi-transparent, while the ground-state port trajectories, which are used in the phase shift calculations of Sec.~\ref{sec:applications}, are opaque.
The sequence is divided into five temporal segments of duration $\Delta\tau_k$, with boundary times $\tau_k$ ($k=1,\dots,6$), as defined in Eq.\eqref{eq:tensors_and_equations_for_MZ_sequence_w_chirp}. The two beamsplitter pulses have duration $\tau_\pi/2$ and the mirror pulse has duration $\tau_\pi$, separated by free-evolution intervals of duration $T$. pulse start and end times are indicated by the semi-transparent red density plot. Arm 1 ($j=1$) and arm 2 ($j=2$) are labeled, along with the internal-state transition (e.g., $g\rightarrow e$) associated with each pulse on each arm. Red arrows indicate the orientation of the wavevector $\mathbf{k}$ associated with each pulse. 
}
\end{figure}

We begin by performing the phase shift calculation to first order in the pulse duration. We then use numerical simulations to validate the phase shifts we compute for two different pulse shapes in the case of evolution under a constant acceleration $g$. For the interferometer’s response to rotations and gravity gradients, we benchmark against previously published results for square pulses, noting that in some cases our findings disagree with the existing literature.
We can define the Mach-Zehnder interferometer sequence via the following arrays and functions which specify the pulse timings, internal-state transitions, and the evolution of the laser phase:

\begin{equation}\label{eq:tensors_and_equations_for_MZ_sequence_w_chirp}
\begin{split}
\Delta \tau_k = \Big(
\frac{\tau_\pi}{2}, T, \tau_\pi, & T, \frac{\tau_\pi}{2}
\Big)_k
,
\;\;\;\;
\tau_k = \sum_{l=1}^{k-1}\Delta \tau_l
\\
t^{\text{start}}_{1,n} = t^{\text{start}}_{2,n} &= \left(\tau_1, \tau_3, \tau_5\right)_n
\\
t^{\text{end}}_{1,n} = t^{\text{end}}_{2,n} &= \left(\tau_2, \tau_4, \tau_6\right)_n
\\
\mathcal{T}_{1,n} &= \left(
g \rightarrow e, e \rightarrow g, g \rightarrow g
\right)_n
\\
\mathcal{T}_{2,n} &= \left(
g \rightarrow g, g \rightarrow e, e \rightarrow g
\right)_n
\\
\mathbf{k}_{1,n} = \mathbf{k}_{2,n} &= \left(
\mathbf{k}, \mathbf{k}, \mathbf{k} 
\right)_n
\\
\phi_L[t] &= -\frac{1}{2}\alpha t^2 + \delta_0 t + \phi_0
\end{split}
\end{equation}

Many of these variables are indicated in Fig. \ref{fig:finite_pulse_theory_MZ_sequence_calculation_figure}. The relevant times associated with the interferometer sequences are the start and end times of the pulses, which we can organize by dividing the sequence into five temporal segments. The duration of the $k^{\text{th}}$ segment (pulse or free-evolution interval) is denoted by $\Delta\tau_k$, with indices $k=1,2,\dots,5$. The cumulative time $\tau_k$ gives the absolute time of the $k^{\text{th}}$ boundary in the sequence, with indices $k=1,2,\dots,6$, starting at the beginning of the first beamsplitter pulse at time $\tau_1=0$.
For simplicity, we will consider pulse shapes for which the mirror pulse has duration $\tau_{\pi}$, and the beamsplitter pulse has duration $\tau_{\pi}/2$, but the finite pulse formalism does not require the beamsplitter duration to be exactly half that of the mirror. The quantities $t^{\text{start}}_{j,n}$ and $t^{\text{end}}_{j,n}$ denote the start and end times of the three pulses, with the index $n$ labeling the pulse within the sequence ($n=1,2,3$, for the three pulses) and the index $j$ labeling the interferometer arm, where referencing Fig. \ref{fig:finite_pulse_theory_MZ_sequence_calculation_figure}, $j=1$ corresponds to arm 1 and $j=2$ to arm 2.
$\mathcal{T}_{j,n}$ specifies the internal-state transition associated with pulse $n$ on arm $j$. For example, during the first beamsplitter pulse ($n=1$), arm 1 ($j=1$) undergoes a transition from the ground state $g$ to the excited state $e$, so $\mathcal{T}_{1,1}=g\rightarrow e$. In contrast, arm 2 ($j=2$) remains in the ground state, giving $\mathcal{T}_{2,1}=g\rightarrow g$. In this calculation, we will determine the interferometer phase from the difference between the two trajectories that end the sequence in the ground state output port, though the same phase shift could be computed comparing trajectories ending in the excited state output port, also.
The arrays $\mathbf{k}_{j,n}$ specify the orientation of the wavevector associated with pulse $n$ acting on arm $j$ of the interferometer. In this calculation, we assume that the wavevector remains constant throughout the sequence.
In this calculation, we chirp the laser phase $\phi_L[t]$ at a rate $\alpha$ (in units of rad/s$^2$) to compensate for the acceleration $g$. We also introduce a constant detuning from the atomic resonance, $\delta_0 = \mathbf{k}\cdot\mathbf{v}_0$, to emulate what could be required to account for Doppler shifts arising from a nonzero initial velocity $\mathbf{v}_0$ of the matter wave. 
As stated earlier, for simplicity we will assume that the duration of the two beamsplitter pulses $\tau_{\pi/2}$ are equal to each other and are half the duration of the mirror pulses $\tau_{\pi/2} = \tau_{\pi}/2$, and that the pulse shapes are symmetric about their center time (e.g. for a pulse centered at time $t_c$, $\Omega[t_c - t] = \Omega[t_c + t]$).
For any symmetric pulse shapes $\eta_S[t_f, t_i] = 0$\footnote{this is because $\eta_S[t_f, t_i]$ is an integral over a sin function (odd), whose argument is symmetric in time (even), so that the integrand of Eq. \eqref{eq:etaS_definition} is odd about the center time, and the integral is therefore zero}.
Since the first and final beamsplitter pulses have the same shape, $\eta_{C}[\tau_2, \tau_1] = \eta_{C}[\tau_6, \tau_5] = X$, where $X$ denotes this common value. We will express the resulting phase shifts as a function of $X$.

We begin the phase shift calculation by computing $\Delta\phi_{\text{inertial}}$.
One can compute the phase shift to first order in $V[\mathbf{r}]$ via Eq. \eqref{eq:phiA10_expression_simple}, which provides a result that is first order in $g$ and first order in $T_{zz}$ individually, but not first order in their product $g T_{zz}$.
Owing to the form of $L_j$ (Eq.~\eqref{eq:lagrangian_w_rotations_3_in_terms_of_Omega}), for first-order corrections in $\tau_\pi$, we can compute the phase shift to all orders in $g$ and first order in $T_{zz}$ without evaluating any second-order dependence on $V[\mathbf{r}]$.
The $m g \left(\mathbf{r} \cdot \mathbf{e}_z\right)$ term of $V[\mathbf{r}]$, given in Eq.~\eqref{eq:V_r_for_example_calculations}, is linear in $\mathbf{r}$ and can therefore be absorbed directly into $\mathbf{J}_j[t]$, without changing the functional form of $L_j$.  
Because the general expressions for the phase shift, such as Eq. \eqref{eq:DeltaphiA00_simplified_phase_shift} and Eq. \eqref{eq:phiA10_expression_simple}, were derived directly from this functional form of $L_j$, moving this term from the definition of $V[\mathbf{r}]$ to the definition of $\mathbf{J}[t]$ will not change the validity of the calculation, but will allow us to capture the full dependence of the phase shift on $g$ in $\Delta\phi^{(0,0)}_{\text{inertial}}$, and the coupling between $g$ and $T_{zz}$, to first order in $T_{zz}$, in $\Delta\phi^{(1,0)}_{\text{inertial}}$ \footnote{This simplification is special to first order in $\tau_\pi$. When computing second-order corrections in $\tau_\pi$, extra care needs to be taken, which we discuss in Sec.~\ref{sec:second_order_mgz_calculation}).}. After absorbing the $g$ dependence into $\mathbf{J}_j[t]$, for the purpose of the calculation in this section, we will take the external potential to have the form

\begin{equation}\label{eq:V_r_for_example_calculations_without_J}
V\left[\mathbf{r}\right] = \frac{1}{2}m T_{zz}\left(\mathbf{r} \cdot \mathbf{e}_z\right)^2,
\end{equation}

\noindent
and using Eqs.~\eqref{eq:Ji_1} and \eqref{eq:J_definition_2}, and the arrays introduced in Eq. \eqref{eq:tensors_and_equations_for_MZ_sequence_w_chirp}, we construct

\begin{equation}
\begin{split}
\mathbf{J}_1[t] =& \frac{\hbar}{m} \mathbf{k} \bigg(
\frac{1}{2}\delta[t\!-\!\tau_1]+\frac{1}{2}\delta[t\!-\!\tau_2]
\\
&
\;\;\;\;\;\;\;\;\;
-\frac{1}{2}\delta[t-\tau_3]-\frac{1}{2}\delta[t-\tau_4]
\\
&
\;
\!\!-\!\!\left(\!\frac{X\!-\!1}{2}\!\right)
\delta[t\!-\!\tau_5]+\left(\!\frac{X\!-\!1}{2}\!\right)\delta[t\!-\!\tau_6]
\bigg)
 -g \; \mathbf{e}_z 
\\
\mathbf{J}_2[t] =& \frac{\hbar}{m} \mathbf{k} \bigg(
\!\!-\!\!\left(\!\frac{X\!-\!1}{2}\!\right)
\delta[t\!-\!\tau_1]+\left(\!\frac{X\!-\!1}{2}\!\right)\delta[t\!-\!\tau_2]
\\
&
\;\;\;\;\;\;\;\;\;
+\frac{1}{2}\delta[t-\tau_3]+\frac{1}{2}\delta[t-\tau_4]
\\
&
\;\;\;\;\;\;\;\;\;
-\frac{1}{2}\delta[t-\tau_5]-\frac{1}{2}\delta[t-\tau_6]
\bigg)
 -g \; \mathbf{e}_z 
\end{split}
\end{equation}

Where we have included the $m g \left(\mathbf{r} \cdot \mathbf{e}_z\right)$ term in the definition of $\mathbf{J}_j[t]$. We then solve for the unperturbed classical trajectories $\mathbf{r}_j^{(0,0)}[t]$ via Eq. \eqref{eq:unperturbed_classical_trajectory_solution}. We can compute the first order dependence of the phase shift on $g$ by Substituting $\mathbf{J}_j[t]$ and $\mathbf{r}_j^{(0,0)}[t]$ into Eq. \eqref{eq:DeltaphiA00_simplified_phase_shift}, which yields

\begin{equation}
\Delta\phi^{(0,0)}_{\text{inertial}} = -\left(\mathbf{k}\cdot\mathbf{e}_z\right) g \left(T^2 +\left(1 + \frac{X}{2}\right)T \tau_{\pi}\right)
+ \mathcal{O}\left[\tau_{\pi}^2\right]
\end{equation}

Similarly, we can solve for the first-order correction in $T_{zz}$ by substituting the expressions for $\mathbf{J}_j[t]$,and $\mathbf{r}_j^{(0,0)}[t]$, along with the $V\left[\mathbf{r}\right]$ defined in Eq.~\eqref{eq:V_r_for_example_calculations_without_J}, into Eq.~\eqref{eq:phiA10_expression_simple} to compute $\Delta\phi^{(1,0)}_{\text{inertial}}$. The resulting expression is lengthy, so for compactness we defer writing it out until Eq. \eqref{eq:example_problem_phase_shift}, where we present the full first-order interferometer phase shift.
Using Eq. \eqref{eq:phiA01_first_order_in_Omega} with the same functions, we compute the first-order correction to the phase due to rotations:

\begin{equation}
\begin{split}
\Delta\phi^{(0,1)}_{\text{inertial}} = &
\mathbf{k}\cdot\left(\mathbf{v}_0 \times \boldsymbol{\Omega}\right)
\left(2 T ^2 + \left(2 + X\right)T \tau_\pi \right)
\\
&
-\mathbf{k}\cdot\left(\mathbf{e}_z \times \boldsymbol{\Omega}\right)
g\left(2 T^3 + (4+X)T^2 \tau_{\pi}\right)
\\
&
+\mathcal{O}\left[\tau_\pi^2\right]
\end{split}
\end{equation}

\noindent
where $\mathbf{v}_0$ is the initial velocity of the atom at the time of the start of the first beamsplitter pulse.

We now turn to the computation of $\Delta\phi_{\text{clock}}$. Substituting the arrays defined in Eq. \eqref{eq:tensors_and_equations_for_MZ_sequence_w_chirp}
into Eqs. \eqref{eq:clock_phase_shift_1}, using Eqs. \eqref{eq:clock_phase_shift_helper_1} and \eqref{eq:Sclock_equation_1}, we obtain

\begin{equation}
\Delta\phi_{\text{clock}} = \alpha \left(T^2 +\left(1 + \frac{X}{2}\right)T \tau_{\pi}\right)
+ \mathcal{O}\left[\tau_{\pi}^2\right]
\end{equation}

Summing these individual contributions ($\Delta\phi = \Delta\phi^{(0,0)}_{\text{inertial}} + \Delta\phi^{(1, 0)}_{\text{inertial}}+ \Delta\phi^{ (0,1)}_{\text{inertial}} + \Delta\phi_{\text{clock}}$), the overall interferometer phase shift can be written as

\begin{subequations}\label{eq:example_problem_phase_shift}
\begin{align}
&
\Delta\phi =  -\left(
\left(\mathbf{k}\cdot\mathbf{e}_z\right)
g - \alpha \right)\left(T^2 +\left(1 + \frac{X}{2}\right)T \tau_{\pi}\right)
\label{eq:example_phase_shift_g_term}
\\
&
\;\;\;\;\;\;
\begin{aligned}
&
+2 \mathbf{k}\cdot\left(\mathbf{v}_0 \times \boldsymbol{\Omega}\right) \left(T ^2 + \left(1 + \frac{X}{2}\right)T \tau_\pi \right)
\\
&
-2\mathbf{k}\cdot\left(\mathbf{e}_z \times \boldsymbol{\Omega}\right)
g\left(T^3 + \left(2+\frac{X}{2}\right)T^2 \tau_{\pi}\right)
\end{aligned}
\label{eq:example_phase_shift_rotation_term}
\\
&
\;\;\;\;\;\;
\begin{aligned}
&
+ \left(\mathbf{k} \cdot \mathbf{e}_z \right) T_{zz} \bigg(
g\left(\frac{7}{12}T^4 + \left(\frac{5}{3} + \frac{X}{3}\right)T^3 \tau_{\pi} \right)
\\
&
\;\;\;\;\;\;\;\;\;\;\;\;\;\;\;\;\;\;\;\;\;
-v_z \left(T^3 + \left(2 + \frac{X}{2}\right)T^2 \tau_{\pi} \right)
\\
&
\;\;\;\;\;\;\;\;\;\;\;\;\;\;\;\;\;\;\;\;\;
-z_0 \left(T^2 + \left(1 + \frac{X}{2}\right)T \tau_{\pi} \right)
\bigg)
\\
&
\;\;\;\;\;\;\;\;\;\;\;\;\;\;\;\;\;\;\;\;\;
-v_r
\left(\frac{1}{2}T^3 + \left(1 + \frac{X}{8}\right)T^2 \tau_{\pi} \right)
\\
&
+ \mathcal{O}\left[\tau_{\pi}^2, T_{zz}^2, \boldsymbol{\Omega}^2\right]
\end{aligned}
\label{eq:example_phase_shift_Tzz_term}
\end{align}
\end{subequations}

\noindent
Where the recoil velocity $\mathbf{v}_r = \hbar k_z/m$.  
Each term in $\Delta\phi$ is organized by the interferometer's dependence on a distinct physical quantity: the acceleration $g$ and chirp rate $\alpha$ (Eq.~\eqref{eq:example_phase_shift_g_term}), the rotation rate $\boldsymbol{\Omega}$ (Eq.~\eqref{eq:example_phase_shift_rotation_term}), and the gravity gradient $T_{zz}$ (Eq.~\eqref{eq:example_phase_shift_Tzz_term}). 
Finite-pulse corrections modify the temporal scale factor that relates each of these quantities ($\mathbf{k}$, $g$, $\boldsymbol{\Omega}$, $T_{zz}$, $\mathbf{v}_0$, $\mathbf{r}_0$) to the phase shift ($\Delta\phi$), where the scale factors are the $T$-, $\tau_{\pi}$-, and $X$-dependent terms in Eq. \eqref{eq:example_problem_phase_shift}, and where the numerical value of $X$ depends on the pulse shape.

\textbf{Comparison to Numerical Simulation.} We validate the component of the phase shift that depends on the linear gravitational acceleration $g$ (Eq.~\eqref{eq:example_phase_shift_g_term}) using numerical simulations (see Appendix~\ref{sec:wavepacket_calculator_details} for simulation details).
Extending the numerical simulations to include rotation effects (to compare with Eq.~\eqref{eq:example_phase_shift_rotation_term}) and gravity gradients (to compare with Eq.~\eqref{eq:example_phase_shift_Tzz_term}) is computationally intensive, and we leave this to future work.

We numerically simulate with two different shapes: a square pulse shape (where the Rabi frequency is piecewise constant in time) and pulses with a $\sin^2$ temporal profile (referred to as $\sin^2$ pulses). Unlike square pulses, which rise and fall instantaneously, these $\sin^2$ pulses rise smoothly from zero, reach a maximum, and then return to zero following the square of a sine function.
The $\sin^2$ pulse shapes are constructed such that the beamsplitter and mirror pulses have the same durations as their square-pulse counterparts, ensuring that any difference in the interferometer phase between the two cases arises solely from differences in the pulse shape rather than from differences in the pulse duration. 
The $\sin^2$ pulse shape is meant to both illustrate how non-square pulse shapes can be accommodated within the formalism, and to quantify the extent to which pulse-shape differences can impact resulting phase shifts.

\begin{figure}
\includegraphics[width=3.25in]{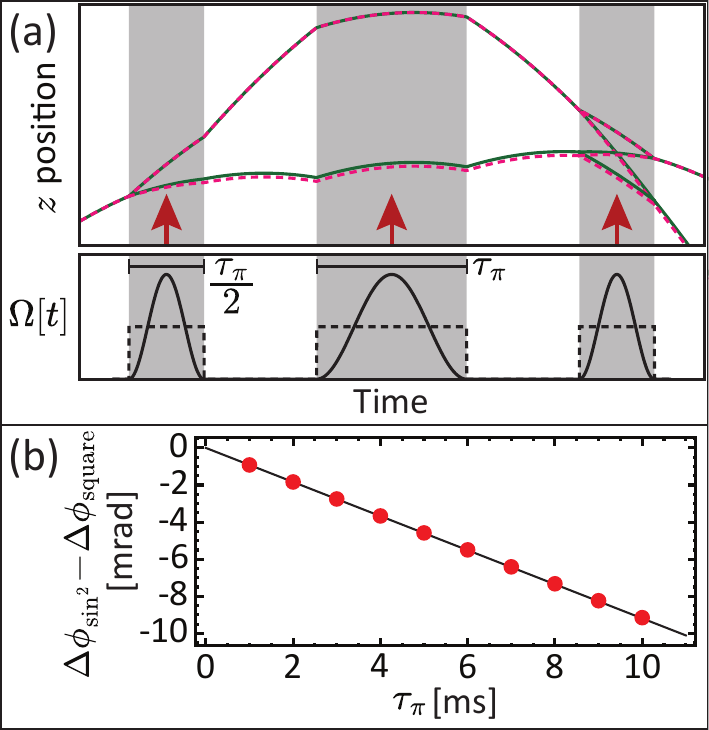}
\caption{\label{fig:mgz_Omega[t]_figure}
Impact of pulse shape on finite pulse corrections to interferometer phase shifts. We compare square (dashed) and $\sin^2$ (solid) pulse shapes of equal duration in a Mach-Zehnder interferometer sequence. The trajectories are subject to a constant acceleration $g$, but we neglect rotations ($\mathbf{\Omega} = 0$), gravity gradients ($T_{zz}=0$), and laser chirp ($\alpha=0$) associated with the analysis of Sec. \ref{sec:Mach_Zehnder_interferometer_calculation}
(a) Semiclassical trajectories, modified by finite-pulse effects, in a space-time picture for a Mach-Zehnder interferometer sequence operating with a square pulse shape (dashed pink lines) and a $\sin^2$ pulse shape (solid green lines). The difference between the two pulse shapes leads to a slight difference in the position of the semiclassical trajectories. The red arrows denote the direction of the k-vector of the light for each laser pulse ($\mathbf{k}=k_z\mathbf{e}_z$)
(b) Difference in the computed interferometer phase shift between the interferometer operating with square pulses ($\Delta\phi_{\text{square}}$) and with $\sin^2$ pulses ($\Delta\phi_{\text{sin}^2}$), computed via the analytic expression of Eq. \eqref{eq:example_phase_shift_g_term} (solid black line) and via numerical simulations of the wavepacket dynamics (red dots). The simulation parameters are, in SI units: $\hbar=1$, $g=1.1$, $k_z=0.8$, $v_r=0.6$, $w_0=1.2$ (the wavepacket waist), $T=20$, $k_{\text{max}}=10$ (the $k$-space grid runs from $-k_{\text{max}}$ to $k_{\text{max}}$), and $100$ $k$-points. These parameters are not meant to emulate a realistic physical regime, but to validate the analytic expressions against a numerical wavepacket simulation. More details of the numerical simulation are given in Appendix \ref{sec:wavepacket_calculator_details}.
}
\end{figure}

We now define the functional form of the Rabi frequency for both square and $\sin^2$ pulses. Each pulse begins at time $t_i$, and we distinguish between beamsplitter ($\pi/2$) and mirror ($\pi$) pulses. For square pulses, the Rabi frequency for a single pulse is
\begin{equation}\label{eq:square_pulse_shape}
\begin{split}
\Omega_{\pi/2}^{\text{square}}[t_i, t] &= \begin{cases}
0 & t < t_i \\
\pi/\tau_{\pi} & t_i < t < t_i + \frac{\tau_{\pi}}{2} \\
0 & t_i + \frac{\tau_{\pi}}{2} < t
\end{cases}
\\
\Omega_{\pi}^{\text{square}}[t_i, t] &= \begin{cases}
0 & t < t_i \\
\pi/\tau_{\pi} & t_i < t < t_i + \tau_{\pi} \\
0 & t_i + \tau_{\pi} < t
\end{cases}
\end{split}
\end{equation}
\noindent
and for $\sin^2$ pulses, the Rabi frequency for a single pulse is
\begin{equation}\label{eq:sin2_pulse_shape}
\begin{split}
\Omega_{\pi/2}^{\text{sin}^2}[t_i, t] &= \begin{cases}
0 & t < t_i \\
\dfrac{2\pi}{\tau_{\pi}} \sin^2\!\left[\pi \dfrac{t-t_i}{\tau_{\pi}/2} \right] & t_i < t < t_i + \frac{\tau_{\pi}}{2} \\
0 & t_i + \frac{\tau_{\pi}}{2} < t
\end{cases}
\\
\Omega_{\pi}^{\text{sin}^2}[t_i, t] &= \begin{cases}
0 & t < t_i \\
\dfrac{2\pi}{\tau_{\pi}} \sin^2\!\left[\pi \dfrac{t-t_i}{\tau_{\pi}} \right] & t_i < t < t_i + \tau_{\pi} \\
0 & t_i + \tau_{\pi} < t
\end{cases}
\end{split}
\end{equation}
Note that the peak Rabi frequency of the $\sin^2$ pulses, $2\pi/\tau_\pi$, is twice the constant Rabi frequency of the corresponding square pulse, which is required so that the $\sin^2$ pulses can be of the same duration as the square pulses.
The Rabi frequency for the whole interferometer sequence is constructed by summing the individual pulse shapes of Eq. \eqref{eq:square_pulse_shape} and \eqref{eq:sin2_pulse_shape}. For square pulses, for example, the Rabi frequency for the full interferometer sequence is $\Omega[t] = \Omega_{\pi/2}^{\text{square}}[\tau_1, t] + \Omega_{\pi}^{\text{square}}[\tau_3, t] + \Omega_{\pi/2}^{\text{square}}[\tau_5, t]$.
The interferometer sequences for both pulse shapes are plotted in Fig.~\ref{fig:mgz_Omega[t]_figure}(a), with the square pulses shown as a dashed line and the $\sin^2$ pulses as a solid line.
Plugging these two pulse shapes into Eq. \eqref{eq:etaC_definition}, we obtain the numerical factor $X$:

\begin{equation}\label{eq:equation_for_X}
X =
\begin{cases}
4/\pi = 1.2732... & \text{(square pulses)}
\\
1.1688... & \text{(}\sin^2\text{ pulses)}
\end{cases}
\end{equation}

where the integral associated with the $\sin^2$ pulse shapes had to be evaluated numerically, but can be done so to arbitrary precision.

In Fig.~\ref{fig:mgz_Omega[t]_figure}(b), we plot the difference in the interferometer phase shift between the square-pulse and $\sin^2$-pulse cases as a function of the pulse duration $\tau_{\pi}$, and find good agreement between the numerical results (red dots) and the analytical prediction for this difference, obtained by evaluating Eq.~\eqref{eq:example_phase_shift_g_term} at the two corresponding values of $X$ (solid black line).
Two sets of semiclassical trajectories are shown in Fig.~\ref{fig:mgz_Omega[t]_figure}(a), one for square pulses (dashed lines) and one for $\sin^2$ pulses (solid lines). The slightly different sensitivity to $g$ between these two pulses shapes is encoded in the slightly different enclosed space-time area between these two sets of semiclassical trajectories.

\textbf{Comparison to Existing Literature}. We now compare our expression for the interferometer phase shift (Eq.~\eqref{eq:example_problem_phase_shift}) to previous results in the literature. We restrict our comparisons to the case of square pulses ($X=4/\pi$). To our knowledge, this calculation has not previously been performed for arbitrary pulse shapes together with a general potential $V[\mathbf{r}]$. It has, however, been performed across many separate papers for the case of square pulses, with each paper typically addressing only a subset of these terms (e.g., the response to $g$, to rotations, or to gravity gradients individually).
Finite-pulse corrections for arbitrary pulse shapes have been evaluated via transfer-function formalisms, but these approaches have been restricted to $V[\mathbf{r}] = mgz$ and to an effective two-level system (i.e. excluding an LMT sequence composed of many individual pulses with different wavevectors) \cite{saywell_temporal_2025, barrett_mobile_2014, cheinet_measurement_2008}. We do not make a direct comparison to these transfer function formalisms here
\footnote{For $V[\mathbf{r}]=mgz$, the Hamiltonian can be transformed into a frame in which there is no dependence on the position operator, so that when the Hamiltonian is expressed in the momentum basis, there are no position or momentum operators to contend with and solving for the time evolution operator for arbitrary pulse shapes is pretty straightforward to all orders in the pulse duration. We rely on this in our numerical analysis described in Appendix \ref{sec:wavepacket_calculator_details}). No analogous transformation exists for a general potential $V[\mathbf{r}]$, such as one including a gravity-gradient term, since the position operator dependence cannot be transformed out of the Hamiltonian, so these same approaches can't be use to compute finite pulse corrections to e.g. gravity gradient dependence phase shifts.}

For the first-order correction to the scale factor multiplying the acceleration $g$ and counter-acceleration (chirp) $\alpha$ terms (Eq.~\eqref{eq:example_phase_shift_g_term}), we find agreement, to first order in $\tau_\pi$, with Refs.~\cite{antoine_matter_2006, stoner_analytical_2011, peters_high_1998, bertoldi_phase_2019, li_raman_2015} for square pulses. Second-order corrections to this term are addressed separately in Sec.~\ref{sec:second_order_mgz_calculation}. Refs.~\cite{stoner_analytical_2011, antoine_matter_2006, peters_high_1998} do not explicitly separate the chirp term from the $g$-dependent term, but the first-order corrections in $\tau_\pi$ to the overall scale factor $S_g$ agree with ours, where $\Delta\phi \supset -(k_z g - \alpha) S_g$ (where a $\supset$ symbol denotes that the right-hand side is one term contained within the larger expression for $\Delta\phi$). While the explicit expression given in Ref.~\cite{peters_high_1998} does not immediately match ours, it is rederived in Ref.~\cite{stoner_analytical_2011} in a form that agrees with ours to first order in $\tau_\pi$. A subtlety of comparing Eq. \eqref{eq:example_phase_shift_g_term} to existing expression in literature is the definition of the interrogation time $T$, which varies across the literature and in some cases is defined relative to the start, center, or end of a pulse. Once translated into the $T$, $\tau_\pi$ conventions adopted here, the first-order results of these works are consistent with ours.

For the $\boldsymbol{\Omega}$-dependent contribution to the phase shift (Eq.~\eqref{eq:example_phase_shift_rotation_term}), we can define a scale factor $S_{\boldsymbol{\Omega}}$ such that $\Delta\phi \supset \mathbf{k}\cdot\left(\mathbf{v}_0\times \boldsymbol{\Omega}\right) S_{\boldsymbol{\Omega}}$. Both the zeroth- and first-order corrections to $S_{\boldsymbol{\Omega}}$ in $\tau_\pi$ reported in Ref.~\cite{antoine_rotating_2007} differ from the results reported here by a factor of four, though it is possible we have misunderstood a notational scaling convention in that paper. As a cross-check, we note that our zeroth-order term, corresponding to the $\tau_\pi \to 0$ (instantaneous-pulse) limit, agrees with several other prior studies~\cite{hogan_light-pulse_2008, dubetsky_atom_2006}, as well as with the zeroth-order term reported in Ref.~\cite{stoner_analytical_2011}. The first-order-in-$\tau_\pi$ correction to $S_{\boldsymbol{\Omega}}$ (the leading finite-pulse correction that is the focus of this paper), however, differs from the result reported in Ref.~\cite{stoner_analytical_2011}.

For the $T_{zz}$ corrections (Eq.~\eqref{eq:example_phase_shift_Tzz_term}), to first order in $\tau_{\pi}$, we find disagreement with the results of Ref.~\cite{li_raman_2015}, and a minor disagreement with the results of Ref.~\cite{bertoldi_phase_2019}. The analysis in Ref.~\cite{li_raman_2015} neglects contributions proportional to the initial position of the matter wave ($z_0$) as well as recoil-dependent corrections ($v_r$), but agrees with both our results and Ref.~\cite{bertoldi_phase_2019} regarding the scaling of the $g$- and $v_z$-dependent terms in Eq. \eqref{eq:example_phase_shift_Tzz_term}. In contrast, Ref.~\cite{bertoldi_phase_2019} includes the $z_0$ term, consistent with our calculation, but there is a small disagreement in the $\tau_{\pi}$ correction to the $v_r$-dependent term, so that the overall difference with Ref.~\cite{bertoldi_phase_2019} is $\propto k_z T_{zz} v_r T^2 \tau_{\pi}$. To our knowledge, finite-pulse corrections to the $T_{zz}$-dependent phase shift have likewise not previously been computed for arbitrary pulse shapes. In future work, it would be valuable to resolve the disagreements identified in this and the preceding paragraph against precision numerical simulations of the rotation- and gravity-gradient-dependent phase shifts.

\textbf{Enclosed Space-time Area and Scale Factors Under Finite-Pulse Corrections.} One result of the traditional semiclassical approximation, which assumes instantaneous pulses, is that the scale factors $S_g$ and $S_{\boldsymbol{\Omega}}$ are proportional to the enclosed space-time area $\mathcal{A}$ of the two interferometer arms. We find that, for the temporally mirror symmetric pulses considered here, this proportionality persists to first order in $\tau_\pi$: the first-order corrections to $S_g$ and $S_{\boldsymbol{\Omega}}$ are exactly proportional to the first-order corrections to $\mathcal{A}$. Explicitly, the enclosed space-time area is
\begin{equation}
\mathcal{A} \propto \left( T^2 + \left(1 + \frac{X}{2}\right)T \tau_{\pi}\right) + \mathcal{O}\left[\tau_{\pi}^2\right],
\end{equation}
\noindent
directly proportional to the scale factors appearing in the $g$- and $\boldsymbol{\Omega}$-dependent terms of the overall phase shift (Eq. \eqref{eq:example_phase_shift_g_term} and \eqref{eq:example_phase_shift_rotation_term}). This extends a feature previously identified for square pulses in Ref. \cite{antoine_rotating_2007}.

\subsection{Second-Order Finite-Pulse Corrections for Square Pulses}\label{sec:second_order_mgz_calculation}

To demonstrate that the general procedure outlined in Secs. \ref{sec:solving_for_U_lab}, \ref{sec:building_Heff_and_finite_pulse_modified_Seff}, and \ref{sec:outline_for_performing_phase_shift_calculations} for computing finite-pulse corrections extends to higher order in the pulse duration, we present one approach to capturing second-order-in-$\tau_\pi$ corrections to the interferometer phase shift.
We restrict our analysis to the case of square pulses, no Coriolis forces, and a laser phase with a constant detuning $\phi_L[t] = \delta \; t$. Details of the calculation presented in Appendix \ref{sec:second_order_in_epsilon_computation}.
At second order in the pulse duration, imperfect pulse-transfer efficiency can arise if the laser frequency is not exactly on resonance with the transition.
Beyond degrading interferometer visibility, off-resonant laser pulses can affect the interferometer phase through the interference of parasitic interferometer paths spawned by imperfect momentum transfer \cite{wang_robust_2024, jiang_cumulative_2025}. Here, we assume perfect pulse transfer, neglecting both the phase shift arising from parasitic-path interference and the visibility loss due to an off-resonant laser pulse.
We leave a full treatment of parasitic-path contributions to future work. As shown in Appendix \ref{sec:second_order_in_epsilon_computation}, the effective Lagrangian for arm $j$ of the interferometer, extending Eq.~\eqref{eq:Li_definition} to second order in the pulse duration, can be written as

\begin{equation}\label{eq:effective_Li_for_second_order_corrections}
\begin{split}
& L_j[\dot{\mathbf{r}}, \mathbf{r}, t] = 
\\
&
\underbrace{
\frac{m}{2}\dot{\mathbf{r}}^2 -  V[\mathbf{r}]
}_{\substack{\text{kinetic and}\\\text{potential energy}}}
+
\underbrace{
m \mathbf{J}_j[t]\cdot \mathbf{r}
+ \mathbf{G}_j[t]\cdot \nabla V[\mathbf{r}]
}_{
\substack{\text{laser kicks and finite}\\\text{pulse corrections}}
}
+
\underbrace{
C_j[t]
}_{
\substack{\text{clock}\\\text{phase}}
}
\end{split}
\end{equation}

\noindent
where $\mathbf{G}_j[t]$ is given by

\begin{equation}\label{eq:Gi_and_G_definition}
\begin{split}
&
\mathbf{G}_j[t] = \sum_{n=1}^{N_j}
\Pi[t ; t_{j,n}^{\text{end}}, t_{j,n}^{\text{start}}]
\mathbf{G}\left[\mathbf{k}_{j, n}, \mathcal{T}_{j, n}, t_{j,n}^{\text{end}}, t_{j,n}^{\text{start}}, t\right]
\end{split}
\end{equation}

\noindent
and if we consider that the pule sequence consists of beamsplitter pulses of duration $\tau_{\pi}/2$ and mirror pulses of duration $\tau_{\pi}$, then

\begin{equation}\label{eq:G_definition_for_mirror_and_beamsplitter_pulses}
\begin{split}
&
\mathbf{G}[\mathbf{k}, \mathcal{T}, t_f, t_i, t] =
\\
&
\frac{\hbar}{m}\mathbf{k}
\left\{
\begin{matrix}
0 & \mathcal{T} = \text{g}\rightarrow\text{g}, \left(t_f-t_i\right) = \tau_{\pi}/2
\\
\frac{4-\pi}{\pi^2} \frac{\tau_{\pi}}{2} & \mathcal{T} = \text{g}\rightarrow\text{e} , \left(t_f-t_i\right) = \tau_{\pi}/2
\\
\frac{1}{\pi^2} \tau_{\pi} & \mathcal{T} = \text{g}\rightarrow\text{e}, \left(t_f-t_i\right) = \tau_{\pi}
\\
-\frac{4-\pi}{\pi^2} \frac{\tau_{\pi}}{2} & \mathcal{T} = \text{e}\rightarrow\text{g}, \left(t_f-t_i\right) = \tau_{\pi}/2
\\
-\frac{1}{\pi^2}  \tau_{\pi} & \mathcal{T} = \text{e}\rightarrow\text{g}, \left(t_f-t_i\right) = \tau_{\pi}
\\
0 & \mathcal{T} = \text{e}\rightarrow\text{e}, \left(t_f-t_i\right) = \tau_{\pi}/2
\end{matrix}
\right.
\end{split}
\end{equation}

\begin{figure}
\includegraphics[width=3.25in]{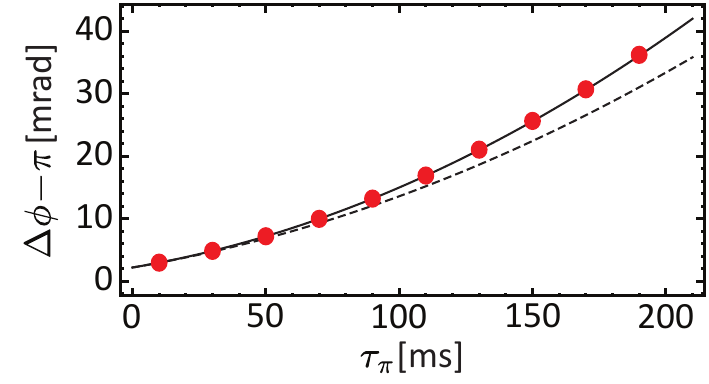}
\caption{\label{fig:mgz_second_order_figure}
Second-order-in-$\tau_\pi$ finite-pulse corrections to the matter wave interferometer, for square pulses in the presence of gravitational acceleration $g$ alone ($T_{zz}=\boldsymbol{\Omega}=0$).
The interferometer phase shift is plotted as a function of pulse duration $\tau_\pi$, comparing numerical results (red dots), the prediction of this work (solid black line), and the prediction of Ref.~\cite{stoner_analytical_2011} (dashed black line). Both curves are parabolic in $\tau_\pi$, reflecting the second-order dependence on pulse duration. Simulation parameters, in SI units: $\hbar=1$, $v_r=0.6$, $g=1.1$, $k_z=0.8$, $T=0.05$, $k_{\text{max}}=10$ (the $k$-space grid runs from $-k_{\text{max}}$ to $k_{\text{max}}$), and $100$ $k$-points. As in Fig.~\ref{fig:mgz_Omega[t]_figure}, these parameters are not meant to emulate a realistic physical parameter regime, but rather to validate the analytic expressions against a numerical wavepacket simulation. More details of the numerical simulation are given in Appendix~\ref{sec:wavepacket_calculator_details}.
}
\end{figure}

We now compute the phase shift following the same procedure as in Sec. \ref{sec:outline_for_performing_phase_shift_calculations}, but using the second-order-in-$\tau_\pi$ Lagrangian of Eq. \eqref{eq:effective_Li_for_second_order_corrections} in place of the first-order Lagrangian of Eq. \eqref{eq:Li_definition}. The result we obtain below is valid to second order in $\tau_\pi$ for an arbitrary potential $V[\mathbf{r}]$, assuming square pulse shapes. We carry out the calculation including a gravity-gradient term, but restrict the numerical validation that follows to the case $T_{zz}=0$.

As shown in Appendix \ref{sec:second_order_in_epsilon_computation}, for this special case of square pulses, the clock-phase component $\Delta\phi_{\text{clock}}$ is unchanged from it's definitions in Eqs.~\eqref{eq:clock_phase_shift_1}, \eqref{eq:clock_phase_shift_helper_1}, and \eqref{eq:Sclock_equation_1}. The form of the function $J_j[t]$ is also unchanged from its definition in Eqs. \eqref{eq:Ji_1} and \eqref{eq:J_definition_2}). Because $\Delta\phi^{(0,0)}_{\text{inertial}}$ is defined as the component of the phase shift independent of $V[\mathbf{r}]$, and the new term $(\mathbf{G}_j[t]\cdot\nabla)V[\mathbf{r}_j[t]]$ depends explicitly on $V[\mathbf{r}]$, Eq.~\eqref{eq:DeltaphiA00_simplified_phase_shift} is also unchanged at second order in $\tau_\pi$.
The inertial component of the phase shift at first order in $V[\mathbf{r}]$, $\Delta\phi^{(1,0)}_{\text{inertial}}$ (Eq.~\eqref{eq:phiA10_expression_simple}) does pick up a correction on account of this new gradient term, so that we have

\begin{equation}\label{eq:Delta_phi_A_1_0_second_order_in_tau}
\begin{split}
&
\Delta\phi^{(1,0)}_{\text{inertial}} = 
\\
&
\;\;\;\;
-\frac{1}{\hbar}
\!
\int_{t_I}^{t_F}\!\!\! dt 
\bigg(
V\left[\mathbf{r}^{(0,0)}_1[t]\right] - V\left[\mathbf{r}^{(0,0)}_2[t]\right]
\bigg)
\\
&
\;\;\;\;
+\frac{1}{\hbar}
\!
\int_{t_I}^{t_F}\!\!\! dt \!
\left(
\mathbf{G}_1[t]
\!\cdot\!
\nabla V\!\left[\mathbf{r}^{(0,0)}_1[t]\right]
\!-\!
\mathbf{G}_2[t]
\!\cdot\!
\nabla V\!\left[\mathbf{r}^{(0,0)}_2[t]\right]
\right)
\end{split}
\end{equation}

where we have made the same assumption used in Eq.~\eqref{eq:phiA10_expression_simple} that the unperturbed trajectories overlap exactly in position and momentum at the final time, $\mathbf{r}^{(0,0)}_1[t_F] = \mathbf{r}^{(0,0)}_2[t_F]$ and $\dot{\mathbf{r}}^{(0,0)}_1[t_F] = \dot{\mathbf{r}}^{(0,0)}_2[t_F]$.

We note a subtlety in how this new gradient term is categorized. Recall that we classify terms in $L_i$ as `inertial' or `clock' according to whether they depend explicitly on $\mathbf{r}$ and $\dot{\mathbf{r}}$ (see Sec.~\ref{sec:outline_for_performing_phase_shift_calculations}). For the special case $V[\mathbf{r}]=mgz$, the gradient $\nabla V[\mathbf{r}] = mg\,\mathbf{e}_z$ is independent of $\mathbf{r}$ and $\dot{\mathbf{r}}$, and by our stated criterion, this term would therefore be classified as a clock contribution. Nonetheless, we choose to classify this term as part of the inertial contribution in the phase shift calculation since this spatial case is unique to linear potentials in $V[\mathbf{r}]$. In the case of $V[\mathbf{r}]=mgz$, this second order term does not affect the semiclassical trajectories. Therefore, for $T_{zz}=0$, the semiclassical trajectories retain the same form at second order in $\tau_{\pi}$ as the first-order solution of Sec.~\ref{sec:Mach_Zehnder_interferometer_calculation}.

We again consider the external potential of Eq.~\eqref{eq:V_r_for_example_calculations}. Unlike in Sec.~\ref{sec:Mach_Zehnder_interferometer_calculation}, we do not absorb $g$ into $\mathbf{J}_j[t]$ here, and this calculation therefore does not produce a $gT_{zz}$ cross term. The arrays defining the interferometer sequence remain unchanged from Eq.~\eqref{eq:tensors_and_equations_for_MZ_sequence_w_chirp}, so that we have

\begin{equation}
\begin{split}
\mathbf{J}_1[t] =& \frac{\hbar}{m} \mathbf{k} \bigg(
\frac{1}{2}\delta[t\!-\!\tau_1]+\frac{1}{2}\delta[t\!-\!\tau_2]
\\
&
\;\;\;\;\;\;\;\;\;
-\frac{1}{2}\delta[t-\tau_3]-\frac{1}{2}\delta[t-\tau_4]
\\
&
\;\;\;\;\;\;\;\;\;\;
\!\!-\!\!\left(\!\frac{2}{\pi}\!-\!\frac{1}{2}\!\right)
\delta[t\!-\!\tau_5]+\left(\!\frac{2}{\pi}\!-\!\frac{1}{2}\!\right)\delta[t\!-\!\tau_6]
\bigg)
\\
\mathbf{J}_2[t] =& \frac{\hbar}{m} \mathbf{k} \bigg(
\!\!-\!\!\left(\!\frac{2}{\pi}\!-\!\frac{1}{2}\!\right)
\delta[t\!-\!\tau_1]+\left(\!\frac{2}{\pi}\!-\!\frac{1}{2}\!\right)\delta[t\!-\!\tau_2]
\\
&
\;\;\;\;\;\;\;\;\;
+\frac{1}{2}\delta[t-\tau_3]+\frac{1}{2}\delta[t-\tau_4]
\\
&
\;\;\;\;\;\;\;\;\;
-\frac{1}{2}\delta[t-\tau_5]-\frac{1}{2}\delta[t-\tau_6]
\bigg)
\\
\mathbf{G}_1[t] = & 
\frac{\hbar}{m}\mathbf{k}\left(
\Pi\left[t, \tau_{2}, \tau_{1}\right] \frac{4-\pi}{\pi^2}\frac{\tau_{\pi}}{2}
-\Pi\left[t, \tau_{4}, \tau_{3}\right] \frac{1}{\pi^2} \tau_{\pi}
\right)
\\
\mathbf{G}_2[t] = & 
\frac{\hbar}{m}\mathbf{k}\left(
\Pi\left[t, \tau_{4}, \tau_{3}\right] \frac{1}{\pi^2}\tau_{\pi}
-\Pi\left[t, \tau_{6}, \tau_{5}\right] \frac{4-\pi}{\pi^2} \frac{\tau_{\pi}}{2}
\right)
\end{split}
\end{equation}

Using these expressions, we find

\begin{equation}
\begin{split}
\Delta\phi_{\text{clock}} &= 0
\\
\Delta\phi^{(0,0)}_{\text{inertial}} &= 0
\end{split}
\end{equation}

\noindent
with all dependence to first order in $g$ and first order in $T_{zz}$ (i.e., first order in $V[\mathbf{r}]$) encoded in $\Delta\phi^{(1,0)}_{\text{inertial}}$. The clock phase is zero on account of our not chriping the phase of the laser, and at second order in the pulse duration, this detuning does not affect the phase shift, since we're ignoring the impact of parasitic paths. We compute $\Delta\phi^{(1,0)}_{\text{inertial}}$ using Eq. \eqref{eq:Delta_phi_A_1_0_second_order_in_tau}. Summing these terms, the total phase shift is

\begin{equation}\label{eq:example_phase_shift_second_order}
\begin{split}
&\Delta\phi = \Delta\phi^{(0,0)}_{\text{inertial}} + \Delta\phi^{(1,0)}_{\text{inertial}} + \Delta\phi_{\text{clock}} = 
\\
& \!-\! k_z g\left(\!T^2 \!+\!\left(\! 1 \!+\! \frac{2}{\pi}\!\right)T \tau_{\pi} \!+\! \frac{2}{\pi}\tau_{\pi}^2\!\right)
\\
&
\! - \! k_z T_{zz} \bigg(
\!
v_r
\!
\left(\!\frac{1}{2}T^3 \!+\! \left(\!1 \!+\! \frac{1}{2\pi}\!\right)T^2 \tau_{\pi} \!+\! \left(\!\frac{1}{2} \!+\! \frac{3}{2\pi}\!-\!\frac{1}{\pi^2}\!\right)T \tau_{\pi}^2\!\right)
\\
&
\;\;\;\;\;\;\;\;\;\;\;\;\;
\!+\! v_z \left(\!T^3 \!+\! \left(\! 2 \!+\! \frac{2}{\pi}\!\right)T^2 \tau_{\pi} \!+\! \left(\!1+\frac{4}{\pi}\!\right)T\tau_{\pi}^2\!\right)
\\
&
\;\;\;\;\;\;\;\;\;\;\;\;\;
\!+\!z_0 \left(\!T^2 \!+\! \left(\!1 \!+\! \frac{2}{\pi}\!\right)T \tau_{\pi} \!+\! \frac{2}{\pi}\tau_{\pi}^2\!\right)
\bigg)
\\
&
+ \mathcal{O}\left[
\tau_{\pi}^3,
T_{zz}^2,
g T_{zz},
\boldsymbol{\Omega}
\right]
\end{split}
\end{equation}

\textbf{Comparison to Numerical Simulation}
In Fig. \ref{fig:mgz_second_order_figure}, we plot the results of a numerical simulation probing the second-order-in-$\tau_\pi$ correction to the phase shift's dependence on $g$, setting $T_{zz}=0$. As discussed in Sec. \ref{sec:Mach_Zehnder_interferometer_calculation}, the case $V[\mathbf{r}]=mgz$ admits a simplified numerical treatment, further details of the numerical calculator are given in Appendix \ref{sec:wavepacket_calculator_details}). In Fig. \ref{fig:mgz_second_order_figure}(a), we plot the semiclassical trajectories, modified by finite-pulse effects, together with the square-pulse envelopes.
Figure \ref{fig:mgz_second_order_figure}(b) shows the corresponding numerically evaluated phase shift (red dots), together with the prediction of this work (solid line) and the prediction of Ref. \cite{stoner_analytical_2011} (dashed line). Both curves are parabolic in $\tau_\pi$, reflecting the second-order dependence on pulse duration that is the focus of this section.

\textbf{Comparison to Existing Literature}. 
The numerical results agree with our analytic prediction, which is itself in agreement with the result of Ref. \cite{antoine_matter_2006}, and disagree with the prediction of Ref. \cite{stoner_analytical_2011}. We find that the result of Ref. \cite{stoner_analytical_2011} is recovered within our formalism if the term $(\mathbf{G}_j[t]\cdot\nabla)V[\mathbf{r}_j[t]]$ is omitted from the effective Lagrangian of Eq. \eqref{eq:effective_Li_for_second_order_corrections}, though this could be a coincidence.
To our knowledge, no previously published result exists for the second-order-in-$\tau_\pi$, $T_{zz}$-dependent term, so no comparison to the literature is possible for this part of the phase shift.
As an internal consistency check, the first-order-in-$\tau_\pi$ terms of this result agree with Eq. \eqref{eq:example_problem_phase_shift}, evaluated for square pulses ($X=4/\pi$) and in the absence of rotations.

\subsection{Finite-Pulse Corrections in a Two-Loop Interferometer}\label{sec:two_loop_section}

Here we consider first-order finite-pulse corrections to the semiclassical trajectories of a two-loop matter-wave interferometer~\cite{dubetsky_atom_2006} for arbitrary pulse shapes. This kind of a multi-loop sequence (i.e. sequence where the arms of the interferometer form more than one loop) is useful for sensing oscillating signals, including signals from gravitational waves \cite{graham_resonant_2016, torres-orjuela_detecting_2023, el-neaj_aedge_2020, baum_gravitational_2024, schubert_scalable_2024, abend_terrestrial_2024, abdalla_terrestrial_2025, abe_matter-wave_2021, badurina_aion_2020, hartwig_testing_2015, canuel_exploring_2018, zhan_zaiga_2020}, wavelike dark matter \cite{abe_matter-wave_2021, arvanitaki_search_2018, graham_dark_2016, graham_spin_2018, el-neaj_aedge_2020, abend_terrestrial_2024, abdalla_terrestrial_2025, di_pumpo_optimal_2024}, or time-varying accelerations \cite{coslovsky_ac_2017, canuel_exploring_2018}, and can serve as selective sensors of rotations or accelerations for navigation \cite{dubetsky_atom_2006, sidorenkov_tailoring_2020}.
As in Sec. \ref{sec:Mach_Zehnder_interferometer_calculation}, we consider the time-symmetric pulse shapes for simplicity.

For a free potential, without any Coriolis contributions ($V\left[\mathbf{r},t\right]=\boldsymbol{\Omega}=0$), the interferometer phase shift's sensitivity to the initial velocity of the matter-wave is set by the separation between the semiclassical trajectories forming a given output port. If the semiclassical trajectories overlap perfectly, the phase shift will not be sensitive to the initial velocity of the matter-wave. Finite-pulse effects can perturb these trajectories, giving rise to a contribution to the phase shift that scales like the product of the pulse duration and the initial velocity of the matter-wave.
As an example of how finite-pulse effects perturb semiclassical trajectories, consider the beamsplitter pulses of the Mach--Zehnder sequence shown in Fig.~\ref{fig:finite_pulse_theory_MZ_sequence_calculation_figure}. During the first beamsplitter pulse, the finite-pulse corrections to $\mathbf{J}_2[t]$ shift the position of the arm 2 trajectory.
This position shift arises from any beamsplitter pulse that does not drive an internal-state transition, and its direction depends on both the internal state and the direction of the light's wavevector $\mathbf{k}$. Population remaining in the ground state is displaced antiparallel to $\mathbf{k}$, while population remaining in the excited state is displaced parallel to $\mathbf{k}$.
In the Mach-Zehnder sequence, this position shift does not affect the overlap of the two semiclassical trajectories at the ground-state output port. For the ground state output port of Fig. \ref{fig:finite_pulse_theory_MZ_sequence_calculation_figure}, arm 2 is shifted by the first beamsplitter pulse, and arm 1 is shifted the same amount by the final beamsplitter pulse.

\begin{figure}
\includegraphics[width=3.25in]{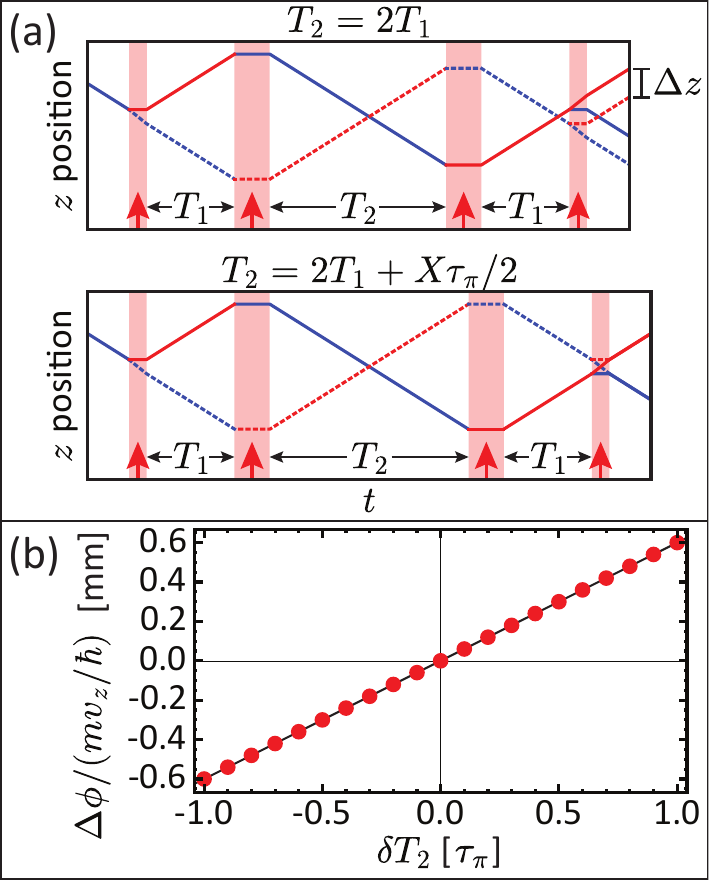}
\caption{\label{fig:two_loop_interferometer}
Finite-pulse corrections to the semiclassical trajectory overlap in a two-loop interferometer for square pulse shapes ($X=4/\pi$).
(a) Semiclassical trajectories for two choices of $T_2$: $T_2 = 2T_1$ (the uncorrected spacing, which neglects finite pulse effects) and $T_2 = 2T_1 + X\tau_\pi/2$ (the pulse-duration corrected spacing of Eq.~\eqref{eq:T2_solution}). Solid lines show arm 1 and dashed lines show arm 2.
(b) Numerically evaluated interferometer phase shift as a function of $\delta T_2$, the deviation of $T_2$ from the solution of Eq.~\eqref{eq:T2_solution}. The imperfect overlap of the semiclassical trajectories gives rise to a phase shift that depends on the initial velocity $v_z$.  The numerically generated phase is divided by the factors relating the phase shift to the distance between the semiclassical trajectories that form a single output port, so the vertical axis has units of length. The solid black line is the analytically computed separation $\Delta z = v_r ~ \delta T_2$ (Eq. \eqref{eq:Delta_r_output_port_separation}). The simulation parameters, in SI units: $v_r=0.6$, $g=0.0$, $k_z=0.8$, $v_z=0.1$, $T_1=10$, $\tau_\pi=0.001$, $k_{\text{max}}=10$ (the $k$-space grid runs from $-k_{\text{max}}$ to $k_{\text{max}}$), and $100$ $k$-points. As in previous figures, these parameters are not meant to emulate a realistic physical parameter regime, but rather to validate the analytic expressions against a numerical wavepacket simulation. More details of the numerical simulation are given in Appendix~\ref{sec:wavepacket_calculator_details}.
}
\end{figure}

This cancellation is broken in a two-loop interferometer, and more generally in any multi-loop interferometer with an even number of loops. At the ground-state output port of Fig.~\ref{fig:two_loop_interferometer} (a), arm 2 undergoes this position shift twice in the same direction, once during the first beamsplitter pulse and once during the final beamsplitter pulse, while arm 1 undergoes no such shift. As a result, the trajectory-overlap condition, and therefore the sensitivity of the interferometer phase shift to the atom's initial velocity, becomes sensitive to this shift, which itself depends on the duration of the beamsplitter pulses. Take the time between the beamsplitter pulse and the mirror pules to be $T_1$, and the time between mirror pulses to be $T_2$. We now compute, for a given $T_1$, the correction to $T_2$ required to suppress the dependence of the phase shift on the product of atom's initial velocity and the finite duration of the beamsplitter pulses.
For notational convenience, we choose the coordinate system such that the wave vector of the light points along the positive $z$ axis, $\mathbf{k} = k_z \mathbf{e}_z$.
We define the two-loop sequence via the arrays

\begin{equation}\label{eq:tensors_and_equations_for_two_loop_sequence}
\begin{split}
\Delta \tau_k = \Big(
\frac{\tau_\pi}{2}, T_1, & \tau_\pi, T_2,\tau_{\pi}, T_1, \frac{\tau_\pi}{2}
\Big)_k
,
\;\;\;\;
\tau_k = \sum_{l=1}^{k-1}\Delta \tau_l
\\
t^{\text{start}}_{1,n} = t^{\text{start}}_{2,n} &= \left(\tau_1, \tau_3, \tau_5, \tau_7\right)_n
\\
t^{\text{end}}_{1,n} = t^{\text{end}}_{2,n} &= \left(\tau_2, \tau_4, \tau_6, \tau_8\right)_n
\\
\mathcal{T}_{1,n} &= \left(
g \rightarrow e, e \rightarrow g, g \rightarrow e, e \rightarrow g
\right)_n
\\
\mathcal{T}_{2,n} &= \left(
g \rightarrow g, g \rightarrow e, e \rightarrow g, g \rightarrow g
\right)_n
\\
\mathbf{k}_{1,n} = \mathbf{k}_{2,n} &= \left(
k_z \mathbf{e}_z, k_z \mathbf{e}_z, k_z \mathbf{e}_z, k_z \mathbf{e}_z
\right)_n
\end{split}
\end{equation}

Following the same procedure as in Sec.~\ref{sec:Mach_Zehnder_interferometer_calculation}, we use these arrays, together with Eqs. \eqref{eq:Ji_1} and \eqref{eq:J_definition_2} to construct $\mathbf{J}_j[t]$ for this sequence:

\begin{equation}\label{eq:two_loop_Ji}
\begin{split}
\mathbf{J}_1[t] = & v_r\mathbf{e}_z\Big(
\frac{1}{2}\delta[t\!-\!\tau_1] \!+\! \frac{1}{2}\delta[t\!-\!\tau_2] \!-\! \frac{1}{2}\delta[t\!-\!\tau_3] \!-\! \frac{1}{2}\delta[t\!-\!\tau_4]
\\
& \;\;\;\;\;
+ \! \frac{1}{2}\delta[t\!-\!\tau_5] \!+\! \frac{1}{2}\delta[t\!-\!\tau_6] \!-\! \frac{1}{2}\delta[t\!-\!\tau_7] \!-\! \frac{1}{2}\delta[t\!-\!\tau_8]
\Big)
\\
\mathbf{J}_2[t] = & v_r\mathbf{e}_z\Big(
\!\! -\! \left(\!\frac{X\!-\!1}{2}\!\right)
\delta[t\!-\!\tau_1] \!+\! \left(\!\frac{X\!-\!1}{2}\!\right) \delta[t\!-\!\tau_2] 
\\
&
\;\;\;\;\;\;\;
+ \!\frac{1}{2} \delta[t\!-\!\tau_3] \!+\! \frac{1}{2}\delta[t\!-\!\tau_4] \!-\! \frac{1}{2} \delta[t\!-\!\tau_5] \!-\! \frac{1}{2}\delta[t\!-\!\tau_6]
\\
&
\;\;\;\;\;\;\;\;\;
-\! \left(\!\frac{X\!-\!1}{2}\!\right)\delta[t\!-\!\tau_7] \!+\! \left(\!\frac{X\!-\!1}{2}\!\right) \delta[t\!-\!\tau_8]
\Big)
\end{split}
\end{equation}

\noindent
with recoil velocity $v_r = \hbar k_z /m$.

Solving for the unperturbed semiclassical trajectories for both interferometer arms, $\mathbf{r}_j^{(0,0)}[t]$ (where $j=1,2$), via Eq.~\eqref{eq:unperturbed_classical_trajectory_solution}, we obtain the analytic form for the semiclassical trajectories plotted in Fig.~\ref{fig:two_loop_interferometer}(a). The displacement between the semiclassical trajectories forming a single output port at a time $t_F > \tau_8$ after the pulse sequence has ended is $\Delta z$

\begin{equation}\label{eq:Delta_r_output_port_separation}
\begin{split}
\Delta z &= \left|\mathbf{r}_2^{(0,0)}[t_F] - \mathbf{r}_1^{(0,0)}[t_F] \right|
\\
&= v_r\left(T_2 - 2T_1 - X\frac{\tau_{\pi}}{2}\right)
\end{split}
\end{equation}

The value of $T_2$ which satisfies the trajectory overlap condition is

\begin{equation}\label{eq:T2_solution}
T_2 = 2T_1 + X\frac{\tau_\pi}{2}
\end{equation}

In Fig.~\ref{fig:two_loop_interferometer}(b), we plot the numerically evaluated phase shift, for a nonzero initial wavepacket velocity $\mathbf{v}_0$, as a function of $\delta T_2$, the deviation of $T_2$ from the solution of Eq.~\eqref{eq:T2_solution}, assuming square pulse shapes ($X=4/\pi$). The phase shift vanishes only at $\delta T_2 = 0$, confirming that Eq.~\eqref{eq:T2_solution} is the timing condition required to eliminate the phase shift's sensitivity to the atom's initial velocity.

\section{Outlook}\label{sec:outlook}

Although we have focused on finite-pulse corrections for a one-loop Mach-Zehnder sequence and a two-loop sequence, the general procedure developed here, (1) specifying the arrays and functions that define an interferometer sequence, (2) building $\mathbf{J}_j[t]$ and solving for $\mathbf{r}_j^{(0,0)}[t]$, and (3) computing $\Delta\phi = \Delta\phi_{\text{inertial}} + \Delta\phi_{\text{clock}}$, applies to any pulse sequence.
In this paper we have restricted our attention to cases that are straightforward to validate numerically or compare with previous literature.
The formalism itself, however, is considerably more general. It enables phase-shift predictions for LMT interferometers formed by sequential $\pi$-pulses, for external potentials with more general spatial dependence, and for pulse shapes beyond the square pulses considered here.
In an upcoming paper, we apply this formalism to experimentally measured results, including a calculation of finite-pulse corrections to photon-recoil-dependent phase shifts in an interferometer operating on single-photon transitions.

Several further extensions remain for future work. Within the second-order-in-pulse-duration expansion presented here, these include generalizing to arbitrary pulse shapes, incorporating rotation effects, and accounting for the impact of imperfect population transfer. More broadly, this formalism could be extended to accommodate corrections to phase shifts from Floquet atom optics~\cite{wilkason_atom_2022}, to compute phase shifts in systems with more than one relevant internal state, rather than the two-state systems considered here, to compute phase shifts when the $k$-vector is time-varying, and to incorporate the impact of parasitic paths~\cite{wang_robust_2024, jiang_cumulative_2025}.
This formalism could also be combined with the diagrammatic formalism of Ref.~\cite{glick_feynman_2026} to compute corrections to yield phase-shift corrections from cross terms between wavepacket and finite-pulse effects.

\textit{Acknowledgments.} We thank Jason Hogan for valuable discussions.
This work was produced by Fermi Forward Discovery Group, LLC under Contract No. 89243024CSC000002 with the U.S. Department of Energy, Office of Science, Office of High Energy Physics. The United States Government retains and the publisher, by accepting the work for publication, acknowledges that the United States Government retains a non-exclusive, paid-up, irrevocable, world-wide license to publish or reproduce the published form of this work, or allow others to do so, for United States Government purposes. The Department of Energy will provide public access to these results of federally sponsored research in accordance with the DOE Public Access Plan (http://energy.gov/downloads/doe-public-access-plan).
This work is funded in part by the National Science Foundation (Award Number 2409710), the Office of Naval Research (Contract Number N000142612236), the Gordon and Betty Moore Foundation (Grant ID GBMF7945.01), and the David and Lucile Packard Foundation (Fellowship for Science and Engineering).
Generative AI tools (Claude Sonnet 5.0 and 5.5) were used to assist with drafting and editing text. The tools were directed by the authors using author-supplied draft text, outlines, and specific prompts. All AI-generated text and suggested revisions were reviewed and verified by the authors before inclusion, and every reference suggested by these tools was independently located and verified before citation.  The authors take full responsibility for the content of the manuscript.

\textit{Author Contributions.} J.G.: Conceptualization (lead), Methodology (lead), Investigation (lead), Validation (lead), Formal Analysis (lead),  Writing -- original draft (lead). Writing -- review \& editing (equal). T.K.: Supervision (lead), Validation (supporting), Writing -- review \& editing (equal).

\bibliography{bibliography}

\appendix

\begin{widetext}

\section{Discussion of Approximation Associated with Writing $\hat{H}_{\text{interaction}}$ in the form of Eq. \eqref{eq:H_interaction}. }\label{sec:Hinteraction_specicial_relativity_approximations}

In this section, we construct the interaction Hamiltonian, including effects associated with the finite travel time of the laser pulses that drive the atomic transitions. We then list the approximations needed to write it in the form of Eq. \eqref{eq:H_interaction}.

Consider an electric field of the form $\mathbf{E}[\mathbf{r},t] = \boldsymbol{\varepsilon}\, f[\tau]$, where $\boldsymbol{\varepsilon}$ is a polarization vector and 

\begin{equation}\label{eq:tau_definition}
\tau = t - \frac{\mathbf{e}_k\cdot(\mathbf{r}-\mathbf{r}_\text{source})}{c}
\end{equation}

\noindent
is the retarded time, defined such that a signal emitted from a source at $\mathbf{r}_\text{source}$ at time $\tau$, propagating along a fixed direction $\mathbf{e}_k$ (where $\mathbf{e}_k$ is a unit vector pointing along the direction of the wavevector of the light), arrives at position $\mathbf{r}$ at time t. Here, $t$ is also an absolute, coordinate time. For any function $f$, the field $\mathbf{E}[\mathbf{r},t]$ satisfies the free-space wave equation $\nabla^2 \mathbf{E} - c^{-2}\partial_t^2 \mathbf{E} = 0$ exactly \cite{jackson_classical_1999}. Consider an electric field that oscillates at $\mathbf{r} = \mathbf{r}_{\text{source}}$ like $E_0[t] \cos[\omega_{ge}t + \phi_L[t]]$. At every other position $\mathbf{r}$, this field will have the form

\begin{equation}
f[\tau] = E_0[\tau]\cos\left[\omega_{ge}\tau + \phi_L[\tau]\right],
\end{equation}

\noindent
which is an exact solution of the wave equation for any pulse amplitude $E_0[\tau]$ and phase $\phi_L[\tau]$, including piecewise-constant phases or square pulse amplitudes.
$E_0[t]$ is the time-dependent field amplitude,  $\phi_L[t]$ is a time-dependent field phase, and $\omega_{ge} = (E_e-E_g)/\hbar$ is the transition frequency between the two discrete states. We model the field as a single plane wave with a fixed propagation direction, and neglect any spatial dependence of the amplitude or phase transverse to the wavevector $\mathbf{e}_k$ of the light, i.e., intensity and wavefront inhomogeneities across the matter wavepacket. The phase $\phi_L[t]$ represents any evolution of the laser phase beyond the $\omega_{ge} t$ term.

Just as in Sec. \ref{sec:building_the_lab_frame_H}, we take electric field $\mathbf{E}[\mathbf{r},t]$ to couple the $|g\rangle$ state to the $|e\rangle$ state via a dipole-coupling interaction, with the coupling strength given by a time-dependent Rabi frequency $\Omega[t] = E_0[t]\left|\boldsymbol{\varepsilon}\cdot\mathbf{d}_{ge}\right|/\hbar$, where $\mathbf{d}_{ge} = \langle e|(-e\hat{\mathbf{r}}_e)|g\rangle$ is the dipole matrix element of the transition, and $\hat{\mathbf{r}}_e$ is the position operator for the internal electron coordinate, distinct from the atomic center-of-mass position operator $\hat{\mathbf{r}}$ used elsewhere in this paper.
We neglect overall phase factors associated with $\mathbf{d}_{ge}$ being complex valued.
The part of the Hamiltonian describing the interaction between this field and the two-level system is

\begin{equation}\label{eq:initial_H_interaction}
\hat{H}_{\text{interaction}}  = \hbar \hat{\Omega}[\hat{\tau}] \cos\left[\omega_{ge}\hat{\tau} + \hat{\phi}_L[\hat{\tau}]\right] \hat\sigma_x,
\end{equation}

\noindent
where the retarded time $\tau$ is now an operator, $\hat{\tau}$, owing to its dependence on the position coordinate $\mathbf{r}$ (Eq. \eqref{eq:tau_definition}), which has now been promoted to a position operator $\hat{\mathbf{r}}$.

\begin{equation}\label{eq:tau_hat}
\hat{\tau} = t - \frac{\mathbf{e}_k\cdot(\hat{\mathbf{r}}-\mathbf{r}_\text{source})}{c}
\end{equation}.

\noindent
and
$\Omega[t]$ and $\phi_L[t]$ have inherited position operator dependence from $\hat{\tau}$. $\hat{\sigma}_x$ is the Pauli $x$ matrix. We will be taking the following three approximations to $\hat{H}_{\text{interaction}}$:

\begin{enumerate}
    \item $\hat{\Omega}[\hat{\tau}] \approx \Omega\left[\langle \hat{\tau}\rangle\right]$ and $\hat{\phi}_L[\hat{\tau}] \approx \phi_L\left[\langle \hat{\tau}\rangle\right]$, where
    \begin{equation}\label{eq:mean_tau_definition}
    \langle \hat\tau \rangle = t - \frac{\mathbf{e}_k \cdot \left(\langle{\hat{\mathbf{r}}}\rangle[t] - \mathbf{r}_{\text{source}}\right)}{c},
    \end{equation}
    and $\langle \hat{\mathbf{r}} \rangle [t]$ is the position expectation value of the wavepacket describing a particular interferometer arm, i.e., the semiclassical trajectory associated with that arm.
    \item $\langle \hat{\mathbf{r}} \rangle[t]$ is constant in time, for the purposes of computing the finite light-travel time in Eq.~\eqref{eq:mean_tau_definition}.
    \item $\mathbf{r}_{\text{source}}$ can be neglected in both Eq.~\eqref{eq:tau_hat} and Eq.~\eqref{eq:mean_tau_definition}.
\end{enumerate}

Applying all three approximations reduces the Rabi frequency and phase terms in Eq. \eqref{eq:initial_H_interaction} to simpler form: $\hat{\Omega}[\hat\tau] \approx \Omega[t]$ and $\hat{\phi}_L[\hat\tau]\approx \phi_L[t]$.
Approximation 1 is fundamental to the finite-pulse formalism developed here. Corrections to Approximations 2 and 3 could be computed within this formalism, but we make these approximations for simplicity.
We now justify and discuss each of these approximations:

\textbf{Approximation 1}.
Here, we neglect effects associated with the finite light travel time across an individual interferometer arm's wavepacket.
The pulse envelope $\Omega[t]$ and laser phase $\phi_L[t]$ are taken to be applied uniformly across the entire wavepacket describing an interferometer arm, (i.e. $\Omega[t]$ and $\phi_L[t]$ are only dependent on time, without any explicit dependence on a position coordinate).
The delay in this temporal argument $t$ between $\Omega[t]$ and $\phi_L[t]$ defined at $\mathbf{r}_{\text{source}}$ and the $\Omega[t]$ and $\phi_L[t]$ at the position of the interferometer arm is then expressed in terms of the finite speed of light, and the semiclassical position of this interferometer arm.
To write this out explicitly, the time that information about the field (e.g. the rising edge of a pulse) arrives at the interferometer arm, $t_{\text{arrive}}$, is taken to be related to the time the field is emitted, $t_{\text{emit}}$, and to the expected position of the arm's wavepacket, $\langle\hat{\mathbf{r}}\rangle[t]$, (i.e. the position of the semiclassical trajectory associated with this interferometer arm), as

\begin{equation}\label{eq:t_arrive_and_t_emit}
t_\text{arrive} = t_\text{emit} + \frac{\mathbf{e}_k\cdot(\langle\hat{\mathbf{r}}\rangle[t_{\text{arrive}}] - \mathbf{r}_\text{source})}{c},
\end{equation}

\noindent
with the resulting field amplitude $\Omega$ and phase $\phi_L$ applied uniformly in space across the full wavepacket. 
This approximation is appropriate for typical light-pulse atom interferometers: for a typical wavepacket size of $1\,\text{mm}$, the light-travel time across the wavepacket is $1\,\text{mm}/c\approx3\,\text{ps}$, while typical pulse rise times are far slower ($\gtrsim$ns scale). Therefore, at any given instant in time, $\Omega[\tau]$ and $\phi_L[\tau]$ are nominally spatially homogeneous across the full atom wavepacket
\footnote{Later in this paper (Sec.~\ref{sec:applications}), we compute phase shifts for `true' square pulses, i.e., pulses with zero rise time, while still assuming Approximation 1 remains valid, despite the fact that this approximation relies on the fact that the rise time is typically slow compared to the time it takes for the wavefront to propagate across the atom wavefunction. We argue that this is still a useful approximation in the case that the pulse duration is long compared to the finite rise time. The case of the `true' square pulse is approximating a realistic pulse with a short but finite rise time. If the pulse duration is long compared to the rise time, then the rise-time-independent contributions to finite pulse corrections are going to dominate.}.
We do not apply this approximation to the $\omega_{ge}\hat\tau$ term, since $\omega_{ge}\mathbf{e}_k\cdot\hat{\mathbf{r}}$ is generally not homogeneous across the full atom wavefunction, owing to the typically $\sim 100 \text{ THz}$ scale of $\omega_{ge}$. Therefore, we retain the full operator dependence of $\hat\tau$ in this term, and apply this approximation only to $\hat\Omega[\hat\tau]$ and $\hat\phi_L[\hat\tau]$.  
Unlike Approximations 2 and 3, Approximation 1 is a critical to enable the finite pulse formalism described in this paper: retaining the full position operator dependence of $\hat\Omega$ and $\hat\phi_L$ would invalidate the calculations that follow, but approximating these functions as scalar enables calculations of finite pulse effects. A fully quantum mechanical and relativistic approach to computing phase shifts would be required to compute corrections to this approximation.

We will see later that it is the operator dependence of $\hat{\mathbf{r}}$ in the $\omega_{ge}\mathbf{e}_k\cdot\hat{\mathbf{r}}$ term that gives rise to recoil kicks on the atom wavefunction. Replacing $\omega_{ge}\mathbf{e}_k\cdot\hat{\mathbf{r}} \rightarrow \omega_{ge}\mathbf{e}_k\cdot\langle\hat{\mathbf{r}}\rangle[t]$ removes these recoil kicks, leaving only an atom-laser phase difference that depends on the atom's position and on finite-light-travel-time effects.
Since this approximation neglects photon recoil, the approximation will not capture phase shifts that depend on it (i.e. terms in the phase shift that scale as $k^2$). Acceleration-dependent phase shifts in a Mach-Zehnder interferometer, such as $\Delta\phi = (\omega_{ge}/c)gT^2$, contain no such recoil-dependent terms and so agree whether or not the approximation is made, but this is not true in general. For example, 
the sensitivity of an atom interferometer to gravity gradients is modified by photon recoil effects (see, e.g., Eq.\eqref{eq:example_problem_phase_shift}), and atom interferometers can even use the sensitivity of the phase shift to the photon recoil to perform precision measurements of the fine structure constant \cite{parker_measurement_2018, morel_determination_2020}.
In long-baseline gravity gradiometers of the kind considered in Ref.~\cite{graham_new_2013}, recoil-dependent terms might largely cancel as a common signal between the two interferometers which compose the gradiometer, making the approximation useful in that specific context. This cancellation does not hold in general, however, and recoil kicks can significantly affect interferometer phase shifts more broadly. We therefore retain the full operator dependence of $\hat{\mathbf{r}}$ in Eq.~\eqref{eq:initial_H_interaction}.

A similar semiclassical approximation can be used to capture laser intensity and phase-front inhomogeneity. Phase-front aberrations would make the wavevector and $\phi_L$ phase position-dependent, $\hat{\mathbf{k}}[\hat{\mathbf{r}}]$ and $\hat{\phi}_L[\hat{\mathbf{r}},t]$. Intensity errors would make the pulse envelope position-dependent, $\hat{\Omega}[\hat{\mathbf{r}},t]$. Capturing these inhomogeneities within the phase shift calculation formalism described in this paper requires the same expectation-value approximation on $\hat{\mathbf{r}}$: $\hat{\mathbf{k}}[\hat{\mathbf{r}}] \rightarrow \mathbf{k}[\langle\hat{\mathbf{r}}\rangle]$, $\hat{\phi}_L[\hat{\mathbf{r}},t] \rightarrow \phi_L[\langle\hat{\mathbf{r}}\rangle,t]$, and $\hat{\Omega}[\hat{\mathbf{r}},t] \rightarrow \Omega[\langle\hat{\mathbf{r}}\rangle,t]$\footnote{This approximation is critical: without it, the $\hat{Q}_{\text{r+b}}$ transformation of Eq.~\eqref{eq:definition_of_Q_r&b} cannot be straightforwardly applied to bring the Hamiltonian into the required form.}. For simplicity, we assume throughout the rest of this paper that the driving field is a plane wave, with no amplitude or phase inhomogeneity.

\textbf{Approximation 2.} Here, we neglect the fact that the light-travel time between emission at $\mathbf{r}_{\text{source}}$ and arrival at $\langle\hat{\mathbf{r}}\rangle[t]$ can itself change over the course of the interferometer sequence, owing to a changing $\langle\hat{\mathbf{r}}\rangle[t]$ (Eq.~\eqref{eq:mean_tau_definition}).
This approximation affects only the form of $\Omega[\langle\hat{\tau}\rangle]$ and $\phi_L[\langle \hat{\tau}\rangle]$ in Eq. \eqref{eq:initial_H_interaction} (after Approximation 1 has been applied), not the term in the phase associated with $\omega_{ge}$.
Unlike Approximation 1, this approximation is not essential to the finite-pulse formalism developed here, and is adopted only for simplicity.
Phase-shift calculations have been performed to capture contributions to the interferometer phase shift that arise from a time-varying light-travel time. For a Mach-Zehnder interferometer, for example, the two dead times (between the first beamsplitter and mirror pulse, and between the mirror pulse and final beamsplitter) are chosen to be evenly spaced. If pulses are emitted from $\mathbf{r}_\text{source}$ at this even cadence, they technically arrive at the falling atoms at uneven times, since the atoms are falling (i.e., $\langle\hat{\mathbf{r}}\rangle[t]$ is changing), so that the travel time to the atoms is itself changing. This can lead to $1/c$ corrections to the interferometer phase shift owing to the resulting asymmetry in the pulse arrival times.\cite{cheng_influence_2015, tan_finite-speed--light_2016, dimopoulos_general_2008}.
We neglect these corrections in the finite-pulse formalism described in this paper, and instead assume the semiclassical trajectories associated with both interferometer arms do not move appreciably enough over the course of the interferometer sequence for the changing light-travel time to have an impact on the phase shift. 
These corrections changing light travel time corrections can be accommodated perturbatively in $1/c$ within the formalism, so long as we neglect the fact that light travel time can change \textit{during} a pulse owing to the intra-pulse time dependence of $\langle\hat{\mathbf{r}}\rangle[t]$, but we leave this out for simplicity.
\footnote{
The formalism we describe will entail plugging in the light arrival times manually (see Sec.~\ref{sec:applications}). Converting from a `pulse emission' time (what the experimentalist programs into the pulse sequence) to an `arrival' time (what the atom sees, and what we need to compute phase shifts) requires solving Eq.~\eqref{eq:mean_tau_definition} for $t_\text{arrive}$ for each pulse, which is highly nontrivial for an arbitrary $\langle\mathbf{r}\rangle[t]$. To leading order in $1/c$, however, the solution is
\begin{equation}
\begin{split}
&
t_{\text{arrive}} = 
\\
&
\;\;\;\;\;\;
t_{\text{emit}} + \frac{\mathbf{e}_k\cdot\left(\langle{\mathbf{r}}\rangle[t_{\text{emit}}]-\mathbf{r}_{\text{source}}\right)}{c}
+\mathcal{O}\left[\left(\frac{1}{c}\right)^2\right],
\end{split}
\end{equation}
with higher-order corrections in $1/c$ obtainable from successive derivatives of $\langle\mathbf{r}\rangle[t]$ evaluated at $t=t_\text{emit}$. In this way, light arrival times can be computed from semiclassical trajectories evaluated at time $t_\text{emit}$, prior to the arrival of the pulse.
Even this extension, however, does not fully capture phase-shift contributions arising from the coupling between finite-pulse and finite-light-travel-time effects: it still assigns each pulse a single, well-defined arrival time, and so does not capture the fact that the semiclassical trajectory continues to move over the finite duration of a single pulse, which would in turn cause the light's arrival time to vary within that pulse.
}

\textbf{Approximation 3.} Applying Approximations 1 and 2 to $\hat H_\text{interaction}$ in Eq.~\eqref{eq:initial_H_interaction} yields

\begin{equation}\label{eq:H_interaction_after_approx1_and_approx2}
\begin{split}
&
\hat{H}_{\text{interaction}}  = \hbar\Omega\left[t \!-\! \frac{\mathbf{e}_k\!\cdot\!\mathbf{r}_\Delta}{c}\right] 
\\
&
\;\;\;
\times
\cos\left[\omega_{ge}\!\left(t \!-\! \frac{\mathbf{e}_k\!\cdot\!(\hat{\mathbf{r}}\!-\!\mathbf{r}_\text{source})}{c}\right) \!+\! \phi_L\left[t \!-\! \frac{\mathbf{e}_k \!\cdot\! \mathbf{r}_\Delta}{c}\right]\right] \hat\sigma_x,
\end{split}
\end{equation}

\noindent
where $\mathbf{r}_\Delta = \langle\hat{\mathbf{r}}\rangle - \mathbf{r}_\text{source}$ is constant in time, owing to a constant $\langle\hat{\mathbf{r}}\rangle$ (Approximation 2). Two position-dependent quantities remain in Eq.~\eqref{eq:H_interaction_after_approx1_and_approx2}: an $\mathbf{r}_{\text{source}}$ dependent phase, $\mathbf{e}_k\cdot\mathbf{r}_\text{source}/c$, and a constant delay $\mathbf{e}_k\cdot\mathbf{r}_{\Delta}/c$, appearing in the arguments of $\Omega$ and $\phi_L$. Approximation 3 consists of neglecting both of these quantities.
Including these quantities is straightforward within the formalism developed in this paper, but we neglect them for simplicity. This formalism is a set of steps which take the `arrival' times as an input, and phase shifts are an output. The arrival times can be shifted by the $\mathbf{r}_{\Delta}$ term in a straightforward manner, while the $r_{\text{source}}$ term can be absorbed into the definition of $\phi_L[t]$. For many common interferometer sequences, neither quantity has a significant impact on the interferometer phase.
\footnote{
\textbf{
The $\mathbf{k}\cdot \mathbf{r}_{\text{source}}/c$ phase term}: 
Since the laser's phase is imprinted onto the atom's phase, every pulse from a laser with wavevector $\mathbf{k}$ imprints a phase $\mathbf{k}\cdot\mathbf{r}_\text{source}$ onto the atom. Suppose an interferometer sequence operates on pulses from two lasers, one with wavevector $\mathbf{k}_1$ from source position $\mathbf{r}_{\text{source},1}$, and the other with wavevector $\mathbf{k}_2$ from source position $\mathbf{r}_{\text{source},2}$. If $\mathbf{k}_1=-\mathbf{k}_2$, then requiring the two interfering arms to end in the same momentum class forces the imprinted phases $\mathbf{k}_1\cdot\mathbf{r}_{\text{source},1}$ and $\mathbf{k}_2\cdot\mathbf{r}_{\text{source},2}$ to be common to both arms, and they do not appear in the interferometer phase. If instead $\mathbf{k}_1=\mathbf{k}_2$, this cancellation no longer holds, and the interferometer phase shift can depend on $\mathbf{e}_k\cdot(\mathbf{r}_{\text{source},1}-\mathbf{r}_{\text{source},2})$.
\textbf{The $\mathbf{e}_k\cdot\mathbf{r}_0/c$ delay term}:
This term shifts the arrival time of every pulse by the same fixed amount, and is likewise not guaranteed to cancel between the two interferometer arms. For example, the interferometer phase shift can depend on the coupling between the atom's initial kinematics and a gravity gradient. If a pulse's arrival is delayed, the atom's kinematics may have changed between the time the pulse is emitted from $\mathbf{r}_\text{source}$ and the time it arrives at the atom's position $\langle\hat{\mathbf{r}}\rangle$, so that the resulting phase shift depends on this delay.
}

After making each of these three approximations, we can write our interaction Hamiltonian has

\begin{subequations}
\begin{align}
\hat{H}_{\text{interaction}} &\!\approx\!  \hbar \Omega[t] \cos\!\left[\omega_{ge}\!\left(\!t \!-\! \frac{\mathbf{e}_k\cdot\hat{\mathbf{r}}}{c}\!\right) + \phi_L[t]\right]\! \hat\sigma_x
\\
&\!= \hbar \Omega[t] \cos \left[\omega_{ge} t - \mathbf{k} \cdot \hat{\mathbf{r}} + \phi_L[t]\right] \hat\sigma_x
\label{eq:appendix_H_interaction}
\end{align}
\end{subequations}

\noindent
where $\mathbf{k} = (\omega_{ge}/c)\mathbf{e}_k$ is the wavevector of the light.
Eq. \eqref{eq:appendix_H_interaction} is Eq. \eqref{eq:initial_H_interaction}, but with $\hat{\tau}$ written out as in Eq. \eqref{eq:tau_hat}, and the three approximations above applied, such that $\hat{\Omega}[\hat{\tau}] \approx \Omega[t]$, $\hat{\phi}_L[\hat{\tau}] \approx \phi_L[t]$, and $\mathbf{r}_{\text{source}} = 0$. Eq. \eqref{eq:appendix_H_interaction} is the form of the interaction Hamiltonain that we use in the main text (Eq. \eqref{eq:H_interaction}).

\section{Deriving the Semiclassical Lagrangian $L_j[\mathbf{r}, \dot{\mathbf{r}}, t]$ in Greater Detail and in a More General Case }\label{sec:more_details_calculation_rules}

This appendix is organized as follows. In Appendix~\ref{sec:more_details_calculation_rules}, we repeat the derivation of Sec.~\ref{sec:building_the_effective_lagrangian} in greater detail and under more general conditions, culminating in Eq.~\eqref{eq:lagrangian_w_rotations_3_in_terms_of_Omega} of the  main text. In addition to the terms included in the main text, here we (1) allow for an external potential $V[\mathbf{r},t]$ with arbitrary time dependence, (2) include Coriolis and centrifugal effects arising from a momentum-dependent term added to $\hat{H}_{\text{external}}$, and (3) allow for arbitrary frame-transformation parameters which relate the lab frame to the r+b frame. In Appendix~\ref{sec:appendix_building_Hlab}, we transform the Hamiltonian from the lab frame into the rotating-and-boosted frame, solve for the time-evolution operator, and obtain the effective Hamiltonian governing each interferometer arm to first order in the pulse duration. In Appendix~\ref{sec:appendix_legendre_transformation_of_Heff_to_Leff}, we Legendre-transform this Hamiltonian into an effective Lagrangian.

In Appendix~\ref{sec:appendix_one_approach_to_computing_phase_shifts}, we outline one approach to computing the resulting phase shifts. In Appendix~\ref{sec:appendix_separating_into_inertial_and_clock_components}, we separate the inertial contribution $\Delta\phi_{\text{inertial}}$ from the clock contribution $\Delta\phi_{\text{clock}}$. In Appendix~\ref{sec:computing_the_inertial_phase_shift_to_first_order_in_epsilonV_and_epsilonAlpha}, we derive an integral expression for $\Delta\phi_{\text{inertial}}$ perturbatively in the potential and rotation terms, and in Appendix~\ref{sec:appendix_simplifying_first_order_Ci_and_Ji}, we present a simpler approach to the phase shift calculation which yields the same phase-shift corrections at first order in the pulse duration.

In Appendix~\ref{sec:second_order_in_epsilon_computation}, we demonstrate that the general approach developed here extends beyond first order in the pulse duration. We extend this approach to second order in the pulse duration for the simplified case of square pulses, a laser phase of a specific fixed form, no rotation effects, no time-dependent external potential, and fixed frame-transformation parameter. In Appendix~\ref{sec:wavepacket_calculator_details}, we describe the numerical calculation used to validate several of the expressions derived in this formalism. Finally, in Appendix~\ref{sec:relating_multiphoton_H_to_two_level_H}, we relate the single-photon atom-optics Hamiltonian considered in this paper to the effective two-level Hamiltonian describing two-photon Raman or Bragg transitions.

\subsection{Building $H_{lab}$, including rotations and explicit time dependence of the external potential}\label{sec:appendix_building_Hlab}

The Hamilontian of this system can be written as $\hat{H} = \hat{H}_{\text{internal}} + \hat{H}_{\text{external}} + \hat{H}_{\text{interaction}}$, where

\begin{equation}
\begin{split}
\hat{H}_\text{internal} &= 
\begin{pmatrix}
E_g & 0 \\
0 & E_e
\end{pmatrix}
\\
\hat{H}_\text{external} &= \left(\frac{\hat{\mathbf{p}}^2}{2m} + V[\hat{\mathbf{r}}, \hat{\mathbf{p}}, t]\right)\hat{I}
\\
\hat{H}_{\text{interaction}} &= \hbar \Omega[t] \cos \left[\omega_{ge} t - \mathbf{k} \cdot \hat{\mathbf{r}} + \phi_L[t]\right] \hat\sigma_x
\end{split}
\end{equation}

so that

\begin{equation}\label{eq:appendix_initial_H}
\begin{split}
\hat{H} &= 
\begin{pmatrix}
E_g + \frac{\hat{\mathbf{p}}^2}{2m} + V[\hat{\mathbf{r}}, \hat{\mathbf{p}}, t] & \hbar \Omega[t] \!\cos \!\left[\omega_{ge} t \!-\! \mathbf{k} \!\cdot\! \hat{\mathbf{r}} \!+\! \phi_L[t]\right] \\
\hbar \Omega[t] \!\cos\! \left[\omega_{ge} t \!-\! \mathbf{k} \!\cdot\! \hat{\mathbf{r}} \!+\! \phi_L[t]\right] & E_e + \frac{\hat{\mathbf{p}}^2}{2m} + V[\hat{\mathbf{r}}, \hat{\mathbf{p}}, t]
\end{pmatrix}
\end{split}
\end{equation}

Unlike the $\hat{H}_{\text{external}}$ of the main text (Eq.~\eqref{eq:H_external}), here the external potential $V$ has arbitrary dependence on time $t$ and momentum $\hat{\mathbf{p}}$. We will not solve for arbitrary momentum dependence in general. We retain it for now only for notational convenience, and later specialize this term to the specific momentum dependence that generates the Coriolis and centrifugal contributions to the Lagrangian.

The wavefunction for this system can be written as 

\begin{equation}
| \Psi [t]\rangle = \begin{pmatrix}
| \psi_g[t] \rangle \\
| \psi_e[t] \rangle
\end{pmatrix}
\end{equation}

\noindent
where $|\psi_g[t]\rangle$ and $|\psi_e[t]\rangle$ are the components of the wavefunction associated with the continuous, external degrees of freedom, for population in the ground and excited internal states, respectively. The position and momentum operators act only on these states.

We now turn to the frame-transformation math. Consider a frame transformation defined by an operator $\hat{Q}[t]$, which maps the system from its original frame into a new one.

\begin{equation}
|\Psi'[t]\rangle = \hat{Q}[t]|\Psi[t]\rangle
\end{equation}

where the prime in $|\Psi'[t]\rangle$ denotes the new frame. The Hamiltonian of this new frame is

\begin{equation}\label{eq:appendix_hamiltonian_transformation_1}
\hat{H}'[t]\ = \hat{Q}[t]
\hat{H}[t]
\left(\hat{Q}[t]\right)^{\dagger} 
+ i \hbar \left(\partial_t \hat{Q}[t]\right)\left(\hat{Q}[t] \right)^{\dagger}
\end{equation}

For a Hamiltonian of the form

\begin{equation}
\hat{H} = 
\begin{pmatrix}
\hat{H}_{11} & \hat{H}_{12} \\
\hat{H}_{21} & \hat{H}_{22}
\end{pmatrix}
\end{equation}

and a $Q$-matrix transformation of the form

\begin{equation}
\hat{Q}[t] = 
\begin{pmatrix}
e^{i \hat{Q}_{11}[\hat{\mathbf{r}}, \hat{\mathbf{p}}, t]} & 0 \\
0 & e^{i \hat{Q}_{22}[\hat{\mathbf{r}}, \hat{\mathbf{p}}, t]}
\end{pmatrix}
\end{equation}

\noindent
then referencing Eq.~\eqref{eq:appendix_hamiltonian_transformation_1}, the Hamiltonian in the new frame can be expressed as

\begin{equation}\label{eq:appendix_frame_trasnformation_math}
\hat{H'} = 
\begin{pmatrix}
e^{i \hat{Q}_{11}} \hat{H}_{11} e^{-i \hat{Q}_{11}} - \hbar (\partial_t \hat{Q}_{11}) & e^{i \hat{Q}_{11}}\hat{H}_{12}e^{-i\hat{Q}_{22}} \\
e^{i \hat{Q}_{22}}\hat{H}_{21}e^{-i \hat{Q}_{11}} & e^{i\hat{Q}_{22}}\hat{H}_{22}e^{-i\hat{Q}_{22}} - \hbar (\partial_t \hat{Q}_{22})
\end{pmatrix}
\end{equation}

where $\hat{Q}_{11}$ and $\hat{Q}_{22}$ have arbitrary dependence on time and on position and momentum operators, and act only in the space associated with the external degrees of freedom, and not on the internal degrees of freedom.
A time evolution operator which evolves the system from a time $t_i$ to a time $t_f$ in the unprimed frame, can be related to that of the primed frame via

\begin{equation}\label{eq:appendix_general_U_transformation}
\hat{U}'[t_f, t_i] = \hat{Q}[t_f]\hat{U}[t_f, t_i]\left(\hat{Q}[t_i]\right)^{\dagger}
\end{equation}

Now we use these transformation relations to transform the Hamiltonian of Eq. \eqref{eq:appendix_initial_H}. Performing the transformation

\begin{equation}
\hat{Q}[t] = 
\begin{pmatrix}
e^{\frac{i}{\hbar}E_g t} & 0 \\
0 & e^{\frac{i}{\hbar}E_e t}
\end{pmatrix}
\end{equation}

Using Eq. \eqref{eq:appendix_frame_trasnformation_math}, and performing the rotating wave approximation, we arrive at what we call the `lab' frame Hamiltonian:

\begin{equation}\label{eq:lab_frame_hamiltonian_1}
\hat{H}_{\text{lab}} = \begin{pmatrix}
\frac{\hat{\mathbf{p}}^2}{2m} + V[\hat{\mathbf{r}}, \hat{\mathbf{p}}, t]
&
\frac{\hbar}{2} \Omega[t] e^{-i \mathbf{k}\cdot\hat{\mathbf{r}}} e^{i\phi_L[t]}
\\
\frac{\hbar}{2} \Omega[t] e^{i \mathbf{k}\cdot \hat{\mathbf{r}}} e^{-i\phi_L[t]}
&
\frac{\hat{\mathbf{p}}^2}{2m} + V[\hat{\mathbf{r}}, \hat{\mathbf{p}}, t]
\end{pmatrix}
\end{equation}

which is Eq.~\eqref{eq:lab_frame_hamiltonian_2}, but with an external potential having arbitrary dependence on $\hat{\mathbf{p}}$ and $t$. As in the main text, we absorb any laser detuning into the time-varying laser phase (e.g., $\phi_L[t] = \delta t$), but leave the Hamiltonian in the more general form $\phi_L[t]$. Here $\phi_L[t]$ denotes the phase of the laser itself, and does not include the contribution $\omega_{ge} t$ associated with the atomic transition frequency.
Keeping $\phi_L[t]$ general in this way makes it easier to later compute phase shifts that depend on the pulse switching time, on laser phase noise via transfer-function calculations, and on frequency sweeps associated with constant accelerations.

To solve for the time-evolution operator associated with the lab-frame Hamiltonian of Eq.~\eqref{eq:lab_frame_hamiltonian_1}, we transform into a frame in which the $\hat{\mathbf{r}}$- and time-dependent terms appear only the diagonal rather than the off-diagonal. There are, in general, infinitely many transformations that achieve this. In the main text, we made one particular choice, but here we instead consider the full family of such transformations, parameterized by the vector $\boldsymbol{\xi}_b = \xi_{b,x}\mathbf{e}_x + \xi_{b,y}\mathbf{e}_y + \xi_{b,z}\mathbf{e}_z$ and the scalar $\xi_r$.

We define a transformation into a `rotating and boosted' (r+b) frame, slightly different from the one defined in Sec.~\ref{sec:solving_for_U_lab}, with transformation operators

\begin{equation}\label{eq:appendix_Q_r+b}
\hat{Q}_{\text{r+b}}[t]= 
\hat{Q}_r[t]
\hat{Q}_b
\end{equation}

\noindent
where

\begin{equation}\label{eq:appendix_Qi_definitions}
\begin{split}
\hat{Q}_{b} &= \begin{pmatrix}
e^{i \left(\frac{1}{2} \mathbf{k} + \boldsymbol{\xi}_b \odot\mathbf{k}\right) \cdot \hat{\mathbf{r}}}
&
0
\\
0
&
e^{-i \left(\frac{1}{2} \mathbf{k} - \boldsymbol{\xi}_b \odot\mathbf{k}\right) \cdot \hat{\mathbf{r}}}
\end{pmatrix}
\\
\hat{Q}_{r}[t] &= \begin{pmatrix}
e^{-i \left(\frac{1}{2} + \xi_r\right) \phi_L[t]}
&
0
\\
0
&
e^{i \left(\frac{1}{2} - \xi_r\right) \phi_L[t]}
\end{pmatrix}
\end{split}
\end{equation}

where $\odot$ symbol denotes a Hadamard product, $\boldsymbol{\xi}_b \odot \mathbf{k} = \xi_{b,x}k_x\mathbf{e}_x + \xi_{b,y}k_y\mathbf{e}_y + \xi_{b,z}k_z\mathbf{e}_z$. The transformation considered in the main text takes $\boldsymbol{\xi}_b = \xi_r = 0$, but here we retain the dependence on these frame-transformation parameters, so that we can show explicitly that the effective Lagrangian we ultimately construct is independent of them.

Performing the frame transformation into the `r+b' frame, using Eq.~\eqref{eq:appendix_frame_trasnformation_math} (where the lab frame takes the place of the unprimed frame, and the `r+b' frame takes the place of the primed frame), the Hamiltonian in the `r+b' frame can be written as

\begin{equation}\label{eq:H_r+b_Appendix}
\hat{H}_{\text{r+b}} = \begin{pmatrix}
\hat{P}_1[t]
&
\frac{\hbar}{2} \Omega[t]
\\
\frac{\hbar}{2} \Omega[t]
&
\hat{P}_2[t]
\end{pmatrix}
\end{equation}

\noindent
where

\begin{equation}\label{eq:appendix_P1_P2_expression_1}
\begin{split}
\hat{P}_1[t] &= \frac{1}{2m}\left(\hat{\mathbf{p}} - \hbar \left(\frac{1}{2}\mathbf{k} + \boldsymbol{\xi}_b\odot\mathbf{k}\right)\right)^2
+ V\left[\hat{\mathbf{r}}, \hat{\mathbf{p}} - \hbar \left(\frac{1}{2}\mathbf{k} + \boldsymbol{\xi}_b\odot\mathbf{k}\right), t\right]
+ \hbar \left(\frac{1}{2}+\xi_r\right)\dot{\phi}_L[t]
\\
\hat{P}_2[t] &= \frac{1}{2m}\left(\hat{\mathbf{p}} + \hbar\left(\frac{1}{2}\mathbf{k} - \boldsymbol{\xi}_b\odot\mathbf{k}\right)\right)^2
+ V\left[\hat{\mathbf{r}},\hat{\mathbf{p}} + \hbar\left(\frac{1}{2}\mathbf{k} - \boldsymbol{\xi}_b\odot\mathbf{k}\right), t\right]
- \hbar \left(\frac{1}{2} - \xi_r\right)\dot{\phi}_L[t]
\end{split}
\end{equation}

\noindent
act only on the COM degrees of freedom, and where we have made use of the commutation relations

\begin{equation}
e^{\pm i \mathbf{b}\cdot \hat{\mathbf{r}}}
\hat{\mathbf{p}}^n
e^{\mp i \mathbf{b}\cdot \hat{\mathbf{r}}}
= 
\left(
\hat{\mathbf{p}} \mp \hbar \mathbf{b}
\right)^n
\end{equation}

\noindent
for any real vector $\mathbf{b}$, and by extension

\begin{equation}
e^{\pm i \mathbf{b}\cdot \hat{\mathbf{r}}}
V\left[\hat{\mathbf{r}}, \hat{\mathbf{p}}, t\right]
e^{\mp i \mathbf{b}\cdot \hat{\mathbf{r}}}
= 
V\left[\hat{\mathbf{r}}, \hat{\mathbf{p}}\mp \hbar \mathbf{b}, t\right]
\end{equation}

Eq.~\eqref{eq:appendix_P1_P2_expression_1} is Eq.~\eqref{eq:P1_P2_expression_2} of the main text, with the addition of momentum and time dependence in $V$, along with the arbitrary frame-transformation parameters $\boldsymbol{\xi}_b$ and $\xi_r$.

We now cover the calculation of the time-evolution operator in greater detail than in Sec.~\ref{sec:solving_for_U_lab}. We add a perturbative parameter $\epsilon$ to the diagonal matrix elements, and solve for the time-evolution operator perturbatively in $\epsilon$.

\begin{equation}\label{eq:appendix_Hrandb_in_terms_of_HOD_and_HD}
\hat{H}_{\text{r+b}} = \hat{H}_{OD} + \epsilon \hat{H}_{D}
\end{equation}

where $\hat{H}_D$ is the part of the Hamiltonian with only diagonal (D) elements nonzero, and $\hat{H}_{OD}$ is the part of the Hamiltonian with only off-diagonal (OD) elements nonzero.

\begin{equation}
\hat{H}_{OD} = \begin{pmatrix}
0
&
\frac{\hbar}{2}\Omega[t]
\\
\frac{\hbar}{2}\Omega[t]
 & 0
\end{pmatrix}
\end{equation}

\begin{equation}\label{eq:appendix_HD}
\hat{H}_{\text{D}} = \begin{pmatrix}
\hat{P}_1[t] & 0
\\
0 & \hat{P}_2[t]
\end{pmatrix}
\end{equation}

In the `r+b' frame, a perturbative expansion in $\epsilon$ is equivalent to a perturbative expansion in the pulse duration.

We now solve for the time-evolution operator $\hat{U}[t_f, t_i]$ from an initial time $t_i$ to a final time $t_f$, accounting for finite-pulse effects in this frame, before subsequently expressing the time-evolution operator in the lab frame. We express the wavefunction as a Taylor series in $\epsilon$,

\begin{equation}
| \Psi\rangle = \sum_{n=0}^{\infty}\epsilon^n | \Psi^{(n)}\rangle = | \Psi^{(0)} \rangle + \epsilon | \Psi^{(1)} \rangle + \epsilon^2 | \Psi^{(2)} \rangle + \mathcal{O}[\epsilon^3]
\end{equation}

\noindent
so that the Schr\"odinger equation becomes

\begin{equation}\label{eq:schrodinger_equation_w_epsilon}
i \hbar \partial_t \left(
\sum_{n=0}^{\infty}\epsilon^n | \Psi^{(n)}[t]\rangle
\right)=
\left(
\hat{H}_{OD}[t] + \epsilon \hat{H}_{D}[t]
\right)
\left(
\sum_{n=0}^{\infty}\epsilon^n | \Psi^{(n)}[t]\rangle
\right)
\end{equation}

This equation must be satisfied for all values of $\epsilon$, which means that comparing orders of $\epsilon$ in Eq. \eqref{eq:schrodinger_equation_w_epsilon} gives us an infinite system of equations for each order in $\epsilon$:

\begin{equation}\label{eq:psi0_diff_eq}
i \hbar \partial_t | \Psi^{(0)}[t] \rangle = \hat{H}_{\text{OD}}[t] |\Psi^{(0)}[t]\rangle
\end{equation}
\begin{equation}\label{eq:psin_diff_eq}
i \hbar \partial_t | \Psi^{(n)}[t] \rangle = \hat{H}_{\text{OD}}[t] |\Psi^{(n)}[t]\rangle + \hat{H}_{\text{D}}[t] |\Psi^{(n-1)}[t]\rangle, \;\;\; \forall n\geq 1
\end{equation}

with initial conditions constrained by the requirement that they be independent of $\epsilon$. This means the initial conditions must be entirely captured by the unperturbed solution $|\Psi^{(0)}\rangle$, since otherwise, changing $\epsilon$ would change the initial condition of the full solution $|\Psi\rangle$.

\begin{equation}\label{eq:psi0_initial_condition}
|\Psi^{(0)}[t_i]\rangle = |\Psi[t_i]\rangle
\end{equation}
\begin{equation}\label{eq:psin_initial_condition}
|\Psi^{(n)}[t_i]\rangle = 0,  \;\;\; \forall n\geq 1
\end{equation}

What we have now is a system of differential equations and initial conditions to solve. The zeroth order solution (the solution to Eq. \eqref{eq:psi0_diff_eq} with initial conditions given by Eq. \eqref{eq:psi0_initial_condition}) can be written as 

\begin{equation}
| \Psi^{(0)}[t_f] \rangle = \hat{U}^{(0)}[t_f, t_i] |\Psi^{(0)}[t_i]\rangle
\end{equation}

\noindent
with the time evolution operator given by 

\begin{equation}\label{eq:appendix_U0_expression}
\hat{U}^{(0)}[t_f, t_i] = \begin{pmatrix}
\cos\left[\frac{1}{2}A[t_f, t_i] \right]
&
-i \sin\left[\frac{1}{2}A[t_f, t_i]\right]
\\
-i \sin\left[\frac{1}{2}A[t_f, t_i]\right]
&
\cos\left[\frac{1}{2}A[t_f, t_i]\right]
\end{pmatrix}
\end{equation}

\noindent
where 

\begin{equation}\label{eq:appendix_A_pulse_area}
A[t_2, t_1] = \int_{t_1}^{t_2}\Omega[t]dt
\end{equation}

is the pulse area from times $t_1$ to $t_2$ (Eq.~\eqref{eq:pulse_area_definition} in the main text). For a perfect mirror ($\pi$) pulse, $A[t_f, t_i] = \pi$, and for a perfect beamsplitter ($\pi/2$) pulse, $A[t_f, t_i] = \pi/2$, where $t_i$ is the time at which the Rabi frequency first becomes nonzero (the start of the pulse), and $t_f$ is the time at which the Rabi frequency last becomes nonzero (the end of the pulse).

Eq.~\eqref{eq:psin_diff_eq} is an inhomogeneous differential equation, which can be solved, given the initial conditions of Eq.~\eqref{eq:psin_initial_condition}, using standard differential-equation techniques.
Consider the following general inhomogeneous differential equation:

\begin{equation}\label{eq:general_inhomogenious_differential_equation}
i \hbar \partial_t | \Psi^{(n)}[t] \rangle = \hat{H}_{\text{OD}}[t] |\Psi^{(n)}[t]\rangle + |Y[t]\rangle
\end{equation}

with general time-dependent inhomogeneity $|Y[t]\rangle$, and initial condition $|\Psi^{(n)}[t_i]\rangle = 0$. The solution to this differential equation is

\begin{equation}\label{eq:solution_to_inhomogenious_diff_eq}
| \Psi^{(n)}[t_f] \rangle = 
-\frac{i}{\hbar}\int_{t_i}^{t_f} dt_1 \hat{U}^{(0)}[t_f, t_1]|Y[t_1]\rangle
\end{equation}

where this solution was generated with Mathematica's DSolve function, and $U^{(0)}$ is given by Eq. \eqref{eq:U0_expression}. The solution can be validated by plugging Eq. \eqref{eq:solution_to_inhomogenious_diff_eq} into Eq. \eqref{eq:general_inhomogenious_differential_equation}. The left hand side reads

\begin{equation}
i\hbar \partial_t \left(
-\frac{i}{\hbar}\int_{t_i}^{t}dt_1 \hat{U}^{(0)}[t, t_1]
|Y[t_1]\rangle
\right)
=
\left(
\int_{t_i}^{t}dt_1 \left(\partial_t \hat{U}^{(0)}[t, t_1]\right)
|Y[t_1]\rangle
\right)
+
\hat{U}^{(0)}[t, t]|Y[t]\rangle
\end{equation}

We note that $\hat{U}^{(0)}[t,t] = \boldsymbol{I}$, and we can use 

\begin{equation}
\partial_t \hat{U}^{(0)}[t, t_1] = -\frac{i}{\hbar}\hat{H}_{\text{OD}}[t]\hat{U}^{(0)}[t, t_1]
\end{equation}

to show that with the solution of Eq. \eqref{eq:solution_to_inhomogenious_diff_eq}, the equality of Eq. \eqref{eq:general_inhomogenious_differential_equation} holds. We note also that when $t_f = t_i$, $| \Psi^{(n)}[t_f] = 0$, so that the initial conditions are satisfied.

Plugging in $|Y[t]\rangle =\hat{H}_D[t]|\Psi^{(n-1)}[t]\rangle$, the solution to $|\Psi^{(n)}\rangle$ in Eq. \eqref{eq:psin_diff_eq} can be expressed given Eq. \eqref{eq:solution_to_inhomogenious_diff_eq}, as

\begin{equation}\label{eq:solution_to_inhomogenious_equation}
| \Psi^{(n)}[t_f] \rangle = -\frac{i}{\hbar}\int_{t_i}^{t_f}dt_1 \hat{U}^{(0)}[t_f, t_1] \hat{H}_{\text{D}}[t_1] |\Psi^{(n-1)}[t_1]\rangle, \;\;\; \forall n \geq 1
\end{equation}

Writing the solution to $|\Psi^{(n)}[t_f]\rangle$ in terms of the initial condition of the full wavefunction $|\Psi[t_i]\rangle$, then, can be done by recursively calling Eq. \eqref{eq:solution_to_inhomogenious_equation} on itself $n-1$ times to arrive at

\begin{equation}\label{eq:recursive_psin}
| \Psi^{(n)}[t_f] \rangle \!=\!
\left(\!\!-\frac{i}{\hbar}\!\right)^{n}\!\!\!
\underbrace{\int_{t_i}^{t_f}\!\!dt_n \!\!\int_{t_i}^{t_n}\!\!dt_{n-1} ... \!\!\int_{t_i}^{t_2}\!\!dt_{1}}_{n}
\!
\hat{U}^{(0)}[t_f, t_n] \hat{H}_{\text{D}}[t_{n}]
\hat{U}^{(0)}[t_n, t_{n-1}] \hat{H}_{\text{D}}[t_{n-1}]
...
\hat{U}^{(0)}[t_2, t_1] \hat{H}_{\text{D}}[t_1]\hat{U}^{(0)}[t_1, t_i]
|\Psi^{}[t_i]\rangle
\end{equation}

We write the time evolution operator as a Taylor series in $\epsilon$:

\begin{equation}\label{eq:appendix_U_expansion_1}
\hat{U}[t_f, t_i] = \sum_{n=0}^{\infty} \epsilon^n \hat{U}^{(n)}[t_f, t_i]
\end{equation}

and we use Eq. \eqref{eq:recursive_psin} to write the nth order correction to the time evolution operator as

\begin{equation}\label{eq:appendix_Un_integral}
\hat{U}^{(n)}[t_f, t_i] \!=\! 
\left(\!-\frac{i}{\hbar}\!\right)^n 
\!\!
\underbrace{\int_{t_i}^{t_f}\!\!dt_n\!\! \int_{t_i}^{t_n}\!\!dt_{n-1} ... \!\!\int_{t_i}^{t_2}\!\!dt_{1}}_{n}
\hat{U}^{(0)}[t_f, t_n] \hat{H}_{\text{D}}[t_{n}]
\hat{U}^{(0)}[t_n, t_{n-1}] \hat{H}_{\text{D}}[t_{n-1}]
...
\hat{U}^{(0)}[t_2, t_1] \hat{H}_{\text{D}}[t_1]
\hat{U}^{(0)}[t_1, t_i]
\end{equation}

This is basically a form of a Dyson series expansion. Now let us return to our Hamiltonian in the `r+b' frame (Eq. \eqref{eq:appendix_Hrandb_in_terms_of_HOD_and_HD}).
In the analysis that follows, we will only consider the first order correction in $\epsilon$, but a second order calculation ignoring rotational effects and assuming square pulse shapes is computed in Sec. \ref{sec:second_order_in_epsilon_computation}. The first order (in the pulse duration) correction to the time evolution operator can be written, just as in Eq.\eqref{eq:U1_integral_expression}, as 

\begin{equation}\label{eq:appendix_U1_in_terms_of_U0}
\hat{U}^{(1)}[t_f, t_i] = -\frac{i}{\hbar}\int_{t_i}^{t_f} dt_1 \; \hat{U}^{(0)}[t_f, t_1] \hat{H}_{\text{D}}[t_1] \hat{U}^{(0)}[t_1, t_i]
\end{equation}

\noindent
then we can use Eq. \eqref{eq:appendix_U1_in_terms_of_U0} and \eqref{eq:appendix_U_expansion_1} to write the time evolution operator, to first order in the duration of the pulse as 

\begin{equation}\label{U_r+b_to_first_order_in_epsilon_for_arbitrary_P1_and_P2}
\hat{U}[t_f, t_i] =
\hat{U}^{(0)}[t_f, t_i] -\frac{i}{\hbar}\epsilon
 \int_{t_i}^{t_f} dt_1 \; \hat{U}^{(0)}[t_f, t_1] \hat{H}_{\text{D}}[t_1] \hat{U}^{(0)}[t_1, t_i]
+
\mathcal{O}\left[\epsilon^2 \right]
\end{equation}

Using Eqs.~\eqref{eq:appendix_U0_expression} and \eqref{eq:appendix_HD}, together with standard trigonometric identities and the fact that $A[t_f, t_1] + A[t_1, t_i] = A[t_f, t_i]$, we can write the time-evolution operator in the `r+b' frame, to first order in $\epsilon$, as

\begin{equation}
\hat{U}_{\text{r+b}}[t_f, t_i] = \begin{pmatrix}
\left(\hat{U}_{g \rightarrow g}\right)_{\text{r+b}}[t_f, t_i] & \left(\hat{U}_{e \rightarrow g}\right)_{\text{r+b}}[t_f, t_i]
\\
\left(\hat{U}_{g \rightarrow e}\right)_{\text{r+b}}[t_f, t_i] & \left(\hat{U}_{e \rightarrow e}\right)_{\text{r+b}}[t_f, t_i]
\end{pmatrix}
\end{equation}

where

\begin{equation}\label{eq:appendix_U_elements_1}
\begin{split}
\left(\hat{U}_{g \rightarrow g}\right)_{\text{r+b}}[t_f, t_i] &= \cos\left[
\frac{1}{2}A[t_f, t_i]
\right]
\left(
1 - \epsilon \frac{i}{\hbar}\int_{t_i}^{t_f}\left(
\frac{\hat{P}_1[t_1]+\hat{P}_2[t_1]}{2}
+
R_C[t_1; t_f, t_i]
\frac{\hat{P}_1[t_1]-\hat{P}_2[t_1]}{2}
\right)dt_1
\right) + \mathcal{O}\left[\epsilon^2\right]
\\
\left(\hat{U}_{e \rightarrow g}\right)_{\text{r+b}}[t_f, t_i] &= -i \sin\left[
\frac{1}{2}A[t_f, t_i]
\right]
\left(
1 - \epsilon\frac{i}{\hbar}\int_{t_i}^{t_f}\left(
\frac{\hat{P}_1[t_1]+\hat{P}_2[t_1]}{2}
+
R_S[t_1; t_f, t_i]
\frac{\hat{P}_1[t_1]-\hat{P}_2[t_1]}{2}
\right)dt_1
\right) + \mathcal{O}\left[\epsilon^2\right]
\\
\left(\hat{U}_{g \rightarrow e}\right)_{\text{r+b}}[t_f, t_i] &= -i \sin\left[
\frac{1}{2}A[t_f, t_i]
\right]
\left(
1 - \epsilon\frac{i}{\hbar}\int_{t_i}^{t_f}\left(
\frac{\hat{P}_1[t_1]+\hat{P}_2[t_1]}{2}
-
R_S[t_1; t_f, t_i]
\frac{\hat{P}_1[t_1]-\hat{P}_2[t_1]}{2}
\right)dt_1
\right) + \mathcal{O}\left[\epsilon^2\right]
\\
\left(\hat{U}_{e \rightarrow e}\right)_{\text{r+b}}[t_f, t_i]&=\cos\left[
\frac{1}{2}A[t_f, t_i]
\right]
\left(
1 - \epsilon\frac{i}{\hbar}\int_{t_i}^{t_f}\left(
\frac{\hat{P}_1[t_1]+\hat{P}_2[t_1]}{2}
-
R_C[t_1; t_f, t_i]
\frac{\hat{P}_1[t_1]-\hat{P}_2[t_1]}{2}
\right)dt_1
\right) + \mathcal{O}\left[\epsilon^2\right]
\end{split}
\end{equation}

\noindent
and

\begin{equation}\label{eq:appendix_QS_and_QC}
\begin{split}
R_S[t_1; t_f, t_i] &= -\frac{\sin\left[
\frac{1}{2}
A[t_f, t_1]
-
\frac{1}{2}
A[t_1, t_i]
\right]}
{\sin\left[\frac{1}{2}A[t_f, t_i]\right]}
\\
R_C[t_1; t_f, t_i] &= \frac{\cos\left[
\frac{1}{2}
A[t_f, t_1]
-
\frac{1}{2}
A[t_1, t_i]
\right]}
{\cos\left[\frac{1}{2}A[t_f, t_i]\right]}
\end{split}
\end{equation}

Then, just as in the main text, we express the factors in Eq.~\eqref{eq:appendix_U_elements_1}, which multiply the trigonometric functions, as exponentials. Doing so, the time-evolution operator takes the form of evolution under effective Hamiltonians that act only on the COM degrees of freedom, and are equivalent to Eq.\eqref{eq:appendix_U_elements_1} to first order in $\epsilon$:

\begin{equation}\label{eq:appendix_U_elements_1}
\begin{split}
\left(\hat{U}_{g\rightarrow g}\right)_{\text{r+b}}[t_f, t_i] &= \cos\left[
\frac{1}{2}A[t_f, t_i]
\right]
\exp\left[-\epsilon\frac{i}{\hbar}\int_{t_i}^{t_f}\left(\hat{H}_{g \rightarrow g}[t_1]\right)_{\text{r+b}} dt_1\right]
+ \mathcal{O}\left[\epsilon^2\right]
\\
\left(\hat{U}_{e \rightarrow g}\right)_{\text{r+b}}[t_f, t_i] &= -i \sin\left[
\frac{1}{2}A[t_f, t_i]
\right]
\exp\left[-\epsilon\frac{i}{\hbar}\int_{t_i}^{t_f}\left(\hat{H}_{e \rightarrow g}[t_1]\right)_{\text{r+b}} dt_1\right]
+ \mathcal{O}\left[\epsilon^2\right]
\\
\left(\hat{U}_{g \rightarrow e}\right)_{\text{r+b}}[t_f, t_i] &= -i \sin\left[
\frac{1}{2}A[t_f, t_i]
\right]
\exp\left[-\epsilon\frac{i}{\hbar}\int_{t_i}^{t_f}\left(\hat{H}_{g \rightarrow e}[t_1]\right)_{\text{r+b}} dt_1\right]
+ \mathcal{O}\left[\epsilon^2\right]
\\
\left(\hat{U}_{e \rightarrow e}\right)_{\text{r+b}}[t_f, t_i] &=\cos\left[
\frac{1}{2}A[t_f, t_i]
\right]
\exp\left[-\epsilon\frac{i}{\hbar}\int_{t_i}^{t_f}\left(\hat{H}_{e \rightarrow e}[t_1]\right)_{\text{r+b}} dt_1\right]
+ \mathcal{O}\left[\epsilon^2\right]
\end{split}
\end{equation}

with

\begin{equation}\label{eq:appendix_effective_H_values_1}
\begin{split}
\left(\hat{H}_{g \rightarrow g}\right)_{\text{r+b}}[t] &= 
\frac{\hat{P}_1[t_1]+\hat{P}_2[t_1]}{2}
+
R_C[t_1; t_f, t_i]
\frac{\hat{P}_1[t_1]-\hat{P}_2[t_1]}{2}
\\
\left(\hat{H}_{e \rightarrow g}\right)_{\text{r+b}}[t]  &= 
\frac{\hat{P}_1[t_1]+\hat{P}_2[t_1]}{2}
+
R_S[t_1; t_f, t_i]
\frac{\hat{P}_1[t_1]-\hat{P}_2[t_1]}{2}
\\
\left(\hat{H}_{g \rightarrow e}\right)_{\text{r+b}}[t]  &= 
\frac{\hat{P}_1[t_1]+\hat{P}_2[t_1]}{2}
-
R_S[t_1; t_f, t_i]
\frac{\hat{P}_1[t_1]-\hat{P}_2[t_1]}{2}
\\
\left(\hat{H}_{e \rightarrow e}\right)_{\text{r+b}}[t] &=
\frac{\hat{P}_1[t_1]+\hat{P}_2[t_1]}{2}
-
R_C[t_1; t_f, t_i]
\frac{\hat{P}_1[t_1]-\hat{P}_2[t_1]}{2}
\end{split}
\end{equation}

where, referencing Eq. \eqref{eq:appendix_P1_P2_expression_1}, we have

\begin{equation}\label{eq:appendix_P1+P2_and_P1-P2_equation}
\begin{split}
\frac{\hat{P}_1[t] + \hat{P}_2[t]}{2} &= 
\frac{\left(\hat{\mathbf{p}} \!-\! \hbar \boldsymbol{\xi}_b\odot\mathbf{k}\right)^2}{2m}
\!+\!\frac{(\hbar \mathbf{k})^2}{8m}
\!+\!\frac{1}{2}\left(
V\left[\hat{\mathbf{r}}, \hat{\mathbf{p}} \!-\! \hbar\left(\frac{1}{2}\mathbf{k} \!+\! \boldsymbol{\xi}_b\odot\mathbf{k}\right), t\right]
\!+\!
V\left[\hat{\mathbf{r}}, \hat{\mathbf{p}} \!+\! \hbar\left(\frac{1}{2}\mathbf{k} \!-\! \boldsymbol{\xi}_b\odot\mathbf{k}\right), t\right]
\right)
\!+\!
\xi_r \hbar \phi_L[t]
\\
\frac{\hat{P}_1[t] - \hat{P}_2[t]}{2} &= 
-\frac{\hbar}{2m}\mathbf{k}\cdot\left(\hat{\mathbf{p}} \!-\! \hbar \boldsymbol{\xi}_b \odot \mathbf{k}\right)
\!+\!\frac{1}{2}\left(
V\left[\hat{\mathbf{r}}, \hat{\mathbf{p}} \!-\! \hbar\left(\frac{1}{2}\mathbf{k} \!+\! \boldsymbol{\xi}_b \odot\mathbf{k}\right), t\right]
\!-\!
V\left[\hat{\mathbf{r}}, \hat{\mathbf{p}} \!+\! \hbar\left(\frac{1}{2}\mathbf{k} \!-\! \boldsymbol{\xi}_b \odot\mathbf{k}\right), t\right]
\right)
\!+\!
\frac{1}{2} \hbar \phi_L[t]
\end{split}
\end{equation}

We now specify the explicit dependence of $V[\mathbf{r},\mathbf{p}, t]$ on $\mathbf{p}$ for the case of a rotating reference frame:

\begin{equation}
V[\hat{\mathbf{r}}, \hat{\mathbf{p}}, t] =  V[\hat{\mathbf{r}}, t] - \hat{\mathbf{r}}\cdot\boldsymbol{\alpha}\cdot\hat{\mathbf{p}}
\end{equation}

where we have adopted the notational convention of Ref. \cite{antoine_rotating_2007}, where

\begin{equation}
\boldsymbol{\alpha} = \sum_{i, j \in \{x,y,z\}} \alpha_{i, j} \; \mathbf{e}_i \otimes \mathbf{e}_j
\end{equation}

and these dots products can be expressed in terms of matrix multiplication as

\begin{equation}
\hat{\mathbf{r}}\cdot\boldsymbol{\alpha}\cdot\hat{\mathbf{p}} = 
\begin{pmatrix}
\hat{x} & \hat{y} & \hat{z}
\end{pmatrix}
\begin{pmatrix}
\alpha_{11} & \alpha_{12} & \alpha_{13}
\\
\alpha_{21} & \alpha_{22} & \alpha_{23}
\\
\alpha_{31} & \alpha_{32} & \alpha_{33}
\end{pmatrix}
\begin{pmatrix}
\hat{p}_x
\\
\hat{p}_y
\\
\hat{p}_z
\end{pmatrix}
\end{equation}

It will be productive to also define the transpose of this rotation matrix

\begin{equation}
\boldsymbol{\alpha}^{T} = \sum_{i, j \in \{x,y,z\}} \alpha_{j,i} \; \mathbf{e}_i \otimes \mathbf{e}_j
\end{equation}

where we will later make use of the identity

\begin{equation}\label{eq:identity_for_alpha_rotation}
\hat{\mathbf{r}} \cdot \boldsymbol{\alpha} \cdot \mathbf{b} = \mathbf{b} \cdot \boldsymbol{\alpha}^{T} \cdot \hat{\mathbf{r}}
\end{equation}  

for any arbitrary vector $\mathbf{b}$.
Note that the term $\hat{\mathbf{r}}\cdot\boldsymbol{\alpha}\cdot\hat{\mathbf{p}}$ gives rise to both the Coriolis and centrifugal contributions. The Coriolis and centrifugal contributions only emerge as separate terms in Lagrangian once we perform the Legendre transform from $H$ to $L$.

Having defined the explicit dependence of the external potential $V[\hat{\mathbf{r}},\hat{\mathbf{p}}, t]$ on the rotation terms, we can simplify Eq.~\eqref{eq:appendix_P1+P2_and_P1-P2_equation} as

\begin{equation}\label{eq:appendix_simplified_P1P2_values}
\begin{split}
\frac{\hat{P}_1[t] + \hat{P}_2[t]}{2} &= 
\frac{\left(\hat{\mathbf{p}} - \hbar \boldsymbol{\xi}_b\odot\mathbf{k}\right)^2}{2m}
+\frac{(\hbar \mathbf{k})^2}{8m}
+
V\left[\hat{\mathbf{r}}, t\right] - \hat{\mathbf{r}} \cdot \boldsymbol{\alpha} \cdot \hat{\mathbf{p}} + \hbar \hat{\mathbf{r}} \cdot \boldsymbol{\alpha} \cdot \left(\boldsymbol{\xi}_b\odot \mathbf{k}\right)
+
\xi_r \hbar \dot{\phi}_L[t]
\\
\frac{\hat{P}_1[t] - \hat{P}_2[t]}{2} &= 
-\frac{\hbar}{2m}\mathbf{k}\cdot\left(\hat{\mathbf{p}} - \hbar \boldsymbol{\xi}_b \odot \mathbf{k}\right)
+\frac{\hbar}{2}\hat{\mathbf{r}}\cdot \boldsymbol{\alpha} \cdot \mathbf{k}
+
\frac{1}{2} \hbar \dot{\phi}_L[t]
\end{split}
\end{equation}

Now the goal is to transform the time-evolution operator back into the lab frame, using the inverse of Eq.~\eqref{eq:appendix_general_U_transformation}, where the `r+b' frame is the primed frame and the `lab' frame is the unprimed frame:

\begin{equation}\label{eq:appendix_transformation_back_into_lab_frame}
\hat{U}_{\text{lab}}[t_f, t_i] = 
\left(\hat{Q}_{\text{r+b}}[t_f]\right)^{\dagger}
\hat{U}_{\text{r+b}}[t_f, t_i]
\hat{Q}_{\text{r+b}}[t_i]
\end{equation}

with $\hat{Q}_{\text{r+b}}$ given in Eq. \eqref{eq:appendix_Q_r+b}.
We will make use of the identity:

\begin{equation}\label{eq:appendix_hamiltonian_delta_trick}
\exp\left[i \mathbf{a} \cdot \hat{\mathbf{r}}\right]
\exp\left[-\frac{i}{\hbar}\int_{t_i}^{t_f}\hat{H}[t_1] dt_1\right]
\exp\left[i \mathbf{b} \cdot \hat{\mathbf{r}}\right]
=
\exp\left[-\frac{i}{\hbar}\int_{t_i}^{t_f}\left(
-\hbar \mathbf{a} \!\cdot\! \hat{\mathbf{r}} \delta[t_1\!-\!t_f]
\!+\!\hat{H}[t_1]
\!-\! \hbar \mathbf{b} \!\cdot\! \hat{\mathbf{r}} \delta[t_1\!-\!t_i]
\right)dt_1\right]
\end{equation}

for arbitrary real vectors $\mathbf{a}$ and $\mathbf{b}$.
In other words, the operators on the diagonal of $\hat{Q}_b$ (Eq.~\eqref{eq:appendix_Qi_definitions}) can be absorbed into the definition of the effective Hamiltonian for the time-evolution operator in the lab frame. These operators in $\hat{Q}_b$ are now associated with delta function kicks in the lab-frame effective Hamiltonian.

We will also make use of the identity:

\begin{equation}\label{eq:appendix_QK_integration_by_parts}
\int_{t_i}^{t_f}dt_1 ~ R_{K}[t_1 ; t_f, t_i] \dot{\phi}_L[t_1] = 
R_{K}[t_f ; t_f, t_i] \phi_L[t_f] - R_{K}[t_i ; t_f, t_i]\phi_L[t_i] - \int_{t_i}^{t_f}\dot{R}_{K}[t_1 ; t_f, t_i] \phi_L[t_1]
\end{equation}

where $K \in \{C, S\}$, which is just an integration by parts. Using the definitions of $R_S$ and $R_C$ in Eq. \eqref{eq:appendix_QS_and_QC} and noting that the pulse areas $A[t_i, t_i] = A[t_f, t_f] = 0$ (Eq. \eqref{eq:appendix_A_pulse_area}), we have

\begin{equation}\label{eq:edge_values_for_QK}
\begin{split}
R_C[t_f ; t_f, t_i] &= 1
\\
R_C[t_i ; t_f, t_i] &= 1
\\
R_S[t_f ; t_f, t_i] &= 1
\\
R_S[t_i ; t_f, t_i] &= -1
\end{split}
\end{equation}

so that

\begin{equation}\label{eq:appendix_QK_integration_by_parts_2}
\int_{t_i}^{t_f}dt_1 ~ R_{K}[t_1 ; t_f, t_i] \dot{\phi}_L[t_1] = 
\left\{
\begin{matrix}
\phi_L[t_f] - \phi_L[t_i] - \int_{t_i}^{t_f}\dot{R}_{C}[t_1 ; t_f, t_i] \phi_L[t_1]
& K = C
\\
\phi_L[t_f] + \phi_L[t_i] - \int_{t_i}^{t_f}\dot{R}_{S}[t_1 ; t_f, t_i] \phi_L[t_1]
& K = S
\end{matrix}
\right.
\end{equation}

It happens that after transforming back into the lab frame, and performing this integration by parts, the $\xi_r$-dependent part of the transformation matrix $\hat{Q}_r[t]$ cancels with the $\xi_r$ dependence in $\hat{U}_{\text{r+b}}[t_f, t_i]$.

Using these two identities (Eq. \eqref{eq:appendix_hamiltonian_delta_trick} and \eqref{eq:appendix_QK_integration_by_parts_2}), we can write out the time evolution operator in the lab frame to first order in $\epsilon$ as

\begin{equation}
\hat{U}_{\text{lab}}[t_f, t_i] = \begin{pmatrix}
\left(\hat{U}_{g \rightarrow g}\right)_{\text{lab}}[t_f, t_i] & \left(\hat{U}_{e \rightarrow g}\right)_{\text{lab}}[t_f, t_i]
\\
\left(\hat{U}_{g \rightarrow e}\right)_{\text{lab}}[t_f, t_i] & \left(\hat{U}_{e \rightarrow e}\right)_{\text{lab}}[t_f, t_i]
\end{pmatrix}
\end{equation}

\noindent
with

\begin{equation}\label{eq:appendix_lab_frame_time_evolution_elements}
\begin{split}
\left(\hat{U}_{g\rightarrow g}\right)_{\text{lab}}[t_f, t_i] &= \cos\left[
\frac{1}{2}A[t_f, t_i]
\right]
\exp\left[-\epsilon\frac{i}{\hbar}\int_{t_i}^{t_f}\left(\hat{H}_{g \rightarrow g}[t_1]\right)_{\text{lab}} dt_1\right]
+ \mathcal{O}\left[\epsilon^2\right]
\\
\left(\hat{U}_{e \rightarrow g}\right)_{\text{lab}}[t_f, t_i] &= -i \sin\left[
\frac{1}{2}A[t_f, t_i]
\right]
\exp\left[-\epsilon\frac{i}{\hbar}\int_{t_i}^{t_f}\left(\hat{H}_{e \rightarrow g}[t_1]\right)_{\text{lab}} dt_1\right]
+ \mathcal{O}\left[\epsilon^2\right]
\\
\left(\hat{U}_{g \rightarrow e}\right)_{\text{lab}}[t_f, t_i] &= -i \sin\left[
\frac{1}{2}A[t_f, t_i]
\right]
\exp\left[-\epsilon\frac{i}{\hbar}\int_{t_i}^{t_f}\left(\hat{H}_{g \rightarrow e}[t_1]\right)_{\text{lab}} dt_1\right]
+ \mathcal{O}\left[\epsilon^2\right]
\\
\left(\hat{U}_{e \rightarrow e}\right)_{\text{lab}}[t_f, t_i] &=\cos\left[
\frac{1}{2}A[t_f, t_i]
\right]
\exp\left[-\epsilon\frac{i}{\hbar}\int_{t_i}^{t_f}\left(\hat{H}_{e \rightarrow e}[t_1]\right)_{\text{lab}} dt_1\right]
+ \mathcal{O}\left[\epsilon^2\right]
\end{split}
\end{equation}

\noindent
and

\begin{equation}\label{eq:appendix_lab_frame_H_elements}
\left(\hat{H}_{\mathcal{T}}[t]\right)_{\text{lab}} = 
\underbrace{\frac{\hat{\mathbf{p}}^2}{2m} + V\left[\hat{\mathbf{r}}, t\right] - \hat{\mathbf{r}} \cdot \boldsymbol{\alpha} \cdot \hat{\mathbf{p}}}_{\text{free prop}}
+
\underbrace{\tilde{\mathbf{F}}\left[\mathbf{k}, \mathcal{T}, t_f, t_i, t\right]\cdot \hat{\mathbf{p}}
-m \tilde{\mathbf{J}}\left[\mathbf{k}, \mathcal{T}, t_f, t_i, t\right]\cdot \hat{\mathbf{r}}}_{\text{laser kicks}}
+ \underbrace{\tilde{C}[\mathbf{k}, \mathcal{T}, t_f, t_i, t]}_{\text{clock phase}}
\end{equation}

where $\mathcal{T}$ denotes the direction of discrete-state population transfer and takes values $g\rightarrow g$, $g\rightarrow e$, $e\rightarrow g$, or $e\rightarrow e$. $\tilde{\mathbf{F}}$ is a function multiplying the momentum operator, $\tilde{\mathbf{J}}$ is a function multiplying the position operator, and $\tilde{C}$ is a `clock' contribution, so called because its contribution to the Hamiltonian is independent of the position and momentum operators. While $\tilde{\mathbf{J}}$ and the time derivative of $\tilde{\mathbf{F}}$ both source a force, $\tilde{C}$ does not. 
These functions can be written as

\begin{equation}\label{eq:appendix_F_tilde_equation_1}
\tilde{\mathbf{F}}\left[\mathbf{k}, \mathcal{T}, t_f, t_i, t\right] =
-\left(\boldsymbol{\xi}_b\odot\frac{\hbar}{m}\mathbf{k}\right) 
+
\left\{
\begin{matrix}
-R_C[t ; t_f, t_i]\frac{\hbar}{2m}\mathbf{k}
&
\mathcal{T} = \text{g}\rightarrow\text{g}
\\
-R_S[t ; t_f, t_i]\frac{\hbar}{2m}\mathbf{k}
&
\mathcal{T} = \text{e}\rightarrow\text{g}
\\
R_S[t ; t_f, t_i]\frac{\hbar}{2m}\mathbf{k}
&
\mathcal{T} = \text{g}\rightarrow\text{e}
\\
R_C[t ; t_f, t_i]\frac{\hbar}{2m}\mathbf{k}
&
\mathcal{T} = \text{e}\rightarrow\text{e}
\end{matrix}
\right.
\end{equation}

\begin{equation}\label{eq:appendix_J_tilde_equation_1}
\begin{split}
\tilde{\mathbf{J}}\left[\mathbf{k}, \mathcal{T}, t_f, t_i, t\right] =&
-\frac{\hbar}{m}\left(\boldsymbol{\xi}_b\odot\mathbf{k}\right)\cdot \boldsymbol{\alpha}^{T}
+
\frac{\hbar}{m}\left(\boldsymbol{\xi}_b\odot \mathbf{k}\right)
\left(-\delta[t-t_f] + \delta[t - t_i]\right)
\\
&
\;\;\;\;\;\;\;\;\;\;\;\;\;\;\;\;
+
\left\{
\begin{matrix}
-\frac{\hbar}{2m}\mathbf{k}\delta[t-t_f]
+\frac{\hbar}{2m}\mathbf{k}\delta[t-t_i]
-R_C[t ; t_f, t_i]\frac{\hbar}{2m}\mathbf{k}\cdot \boldsymbol{\alpha}^{T}
&
\mathcal{T} = \text{g}\rightarrow\text{g}
\\
-\frac{\hbar}{2m}\mathbf{k}\delta[t-t_f]
-\frac{\hbar}{2m}\mathbf{k}\delta[t-t_i]
-R_S[t ; t_f, t_i]\frac{\hbar}{2m}\mathbf{k}\cdot \boldsymbol{\alpha}^{T}
&
\mathcal{T} = \text{e}\rightarrow\text{g}
\\
\frac{\hbar}{2m}\mathbf{k}\delta[t-t_f]
+\frac{\hbar}{2m}\mathbf{k}\delta[t-t_i]
+R_S[t ; t_f, t_i]\frac{\hbar}{2m}\mathbf{k}\cdot \boldsymbol{\alpha}^{T}
&
\mathcal{T} = \text{g}\rightarrow\text{e}
\\
\frac{\hbar}{2m}\mathbf{k}\delta[t-t_f]
-\frac{\hbar}{2m}\mathbf{k}\delta[t-t_i]
+R_C[t ; t_f, t_i]\frac{\hbar}{2m}\mathbf{k}\cdot \boldsymbol{\alpha}^{T}
&
\mathcal{T} = \text{e}\rightarrow\text{e}
\end{matrix}
\right.
\end{split}
\end{equation}

\begin{equation}\label{eq:appendix_C_tilde_equation_1}
\tilde{\mathbf{C}}\left[\mathbf{k}, \mathcal{T}, t_f, t_i, t\right] =
\frac{\left(\hbar \boldsymbol{\xi}_b \odot \mathbf{k} \right)^2}{2m}
+
\frac{\left(\hbar \mathbf{k} \right)^2}{8m}
+
\left\{
\begin{matrix}
R_C[t ; t_f, t_i]\frac{\hbar^2}{2m}\left(\boldsymbol{\xi}_b\odot \mathbf{k}\right)\cdot\mathbf{k}
-\dot{R}_C[t ; t_f, t_i]\frac{\hbar}{2}\phi_L[t]
&
\mathcal{T} = \text{g}\rightarrow\text{g}
\\
R_S[t ; t_f, t_i]\frac{\hbar^2}{2m}\left(\boldsymbol{\xi}_b\odot \mathbf{k}\right)\cdot\mathbf{k}
-\dot{R}_S[t ; t_f, t_i]\frac{\hbar}{2}\phi_L[t]
&
\mathcal{T} = \text{e}\rightarrow\text{g}
\\
-R_S[t ; t_f, t_i]\frac{\hbar^2}{2m}\left(\boldsymbol{\xi}_b\odot \mathbf{k}\right)\cdot\mathbf{k}
+\dot{R}_S[t ; t_f, t_i]\frac{\hbar}{2}\phi_L[t]
&
\mathcal{T} = \text{g}\rightarrow\text{e}
\\
-R_C[t ; t_f, t_i]\frac{\hbar^2}{2m}\left(\boldsymbol{\xi}_b\odot \mathbf{k}\right)\cdot\mathbf{k}
+\dot{R}_C[t ; t_f, t_i]\frac{\hbar}{2}\phi_L[t]
&
\mathcal{T} = \text{e}\rightarrow\text{e}
\end{matrix}
\right.
\end{equation}

where we have made use of the identity of Eq.~\eqref{eq:identity_for_alpha_rotation}.

The expression above applies to a single pulse, and is accurate only to first order in the pulse duration. Since we generally want to capture phase shift dependence to arbitrary order in free propagation times, while remaining accurate only to first order in pulse duration times, we generalize the Hamiltonian of Eq. \eqref{eq:appendix_lab_frame_H_elements} to the case of a Hamiltonian under which a full interferometer arm $j$ evolves:

\begin{equation}\label{eq:appendix_Hi}
\hat{H}_{j}[t] = 
\underbrace{\frac{\hat{\mathbf{p}}^2}{2m} + V\left[\hat{\mathbf{r}}, t\right] - \hat{\mathbf{r}} \cdot \boldsymbol{\alpha} \cdot \hat{\mathbf{p}}}_{\text{free prop}}
+
\underbrace{\tilde{\mathbf{F}}_j\left[t\right]\cdot \hat{\mathbf{p}}
-m \tilde{\mathbf{J}}_j\left[t\right]\cdot \hat{\mathbf{r}}}_{\text{laser kicks}}
+ \underbrace{\tilde{C}_j[t]}_{\text{clock phase}}
\end{equation}

with

\begin{equation}\label{eq:appendix_tilde_F_definition}
\tilde{\mathbf{F}}_j[t] = \sum_{n=1}^{N_j}
\Pi\left[t ; t_{j, n}^{\text{end}}, t_{j, n}^{\text{start}}\right]
\tilde{\mathbf{F}}\left[\mathbf{k}_{j, n}, \mathcal{T}_{j, n}, t_{j, n}^{\text{end}}, t_{j, n}^{\text{start}}, t\right]
\end{equation}

\begin{equation}\label{eq:appendix_tilde_J_definition}
\tilde{\mathbf{J}}_j[t] = \sum_{n=1}^{N_j}
\Pi\left[t ; t_{j, n}^{\text{end}}, t_{j, n}^{\text{start}}\right]
\tilde{\mathbf{J}}\left[\mathbf{k}_{j, n}, \mathcal{T}_{j, n}, t_{j, n}^{\text{end}}, t_{j, n}^{\text{start}}, t\right]
\end{equation}

\begin{equation}\label{eq:appendix_tilde_C_definition}
\tilde{C}_j[t] = \sum_{n=1}^{N_j}
\Pi\left[t ; t_{j, n}^{\text{end}}, t_{j, n}^{\text{start}}\right]
\tilde{C}\left[\mathbf{k}_{j, n}, \mathcal{T}_{j, n}, t_{j, n}^{\text{end}}, t_{j, n}^{\text{start}}, t\right]
\end{equation}

where $\mathbf{k}_{j,n}$ denotes the orientation of the laser wavevector during the $n$th atom-optics operation on trajectory $j$, and $N_j$ is the total number of atom-light interactions associated with trajectory $j$. $\mathcal{T}_{j,n}$ denotes the direction of population transfer for the $n$th pulse on trajectory $j$, taking values $g\rightarrow g$, $g\rightarrow e$, $e\rightarrow g$, or $e\rightarrow e$, according to the internal state the population occupies at the start and end of that pulse. $t_{j,n}^{\text{start}}$ and $t_{j,n}^{\text{end}}$ denote, respectively, the start and end times of each of the $N_j$ pulses associated with trajectory $j$, and $t$ is time.

These arrays ($\mathbf{k}_{j,n}$, $\mathcal{T}_{j,n}$, $t_{j,n}^{\text{start}}$, $t_{j,n}^{\text{end}}$) define the interferometer sequence, and are typically specified as a first step in the phase-shift calculation.

$\hat{H}_j[t]$ (Eq.~\eqref{eq:appendix_Hi}) denotes the effective Hamiltonian under which a single interferometer arm, indexed by $j$, evolves, yielding the correct phase shift to first order in the duration of any pulse, and to all orders in any free-evolution time. In our definitions of Eqs.~\eqref{eq:appendix_tilde_F_definition}, \eqref{eq:appendix_tilde_J_definition}, and \eqref{eq:appendix_tilde_C_definition}, we have used the rectangular function $\Pi[t; t_f, t_i]$, defined as

\begin{equation}
\Pi\left[t ; t_f, t_i\right] = 
\left\{
\begin{matrix}
1 & t_i \leq t \leq t_f
\\
0 & \big(t < t_i\big) || \big(t_f < t\big)
\end{matrix}
\right.
\end{equation}

Its derivative is defined to be a pair of delta functions, a positive delta at the rising edge and a negative delta at the falling edge of the rectangular function.

\begin{equation}
\partial_t \Pi\left[t ; t_f, t_i\right] = 
\delta\left[t-t_i\right] - \delta\left[t-t_f\right]
\end{equation}

We now follow the usual semiclassical formalism for computing atom interferometer phase shifts, and demote our position and momentum operators to classical position and canonical momentum variables. The classical analog of the finite-pulse-modified Hamiltonian $\hat{H}_j$, i.e., the effective Hamiltonian under which trajectory $j$ evolves, can then be written as a function of classical position and momentum coordinates,

\begin{equation}\label{eq:semiclassical_hamiltonian_w_rotations}
H_j\left[\mathbf{r}, \mathbf{p}, t\right] = \frac{\mathbf{p}^2}{2m} + V[\mathbf{r}, t] - \mathbf{r}\cdot\boldsymbol{\alpha}\cdot\mathbf{p}
+ \tilde{\mathbf{F}}_j[t] \cdot \mathbf{p} - m \tilde{\mathbf{J}}_j[t]\cdot \mathbf{r} + \tilde{C}_j[t]
\end{equation}

\subsection{Legendre transform of the effective Hamiltonian into an effective Lagrangian}\label{sec:appendix_legendre_transformation_of_Heff_to_Leff}

The traditional semiclassical formalism for computing phase shifts in atom interferometry rests on the principle that the phase accumulated along a given trajectory is proportional to the classical action of that trajectory. To compute this action, we perform a Legendre transform on the Hamiltonian of Eq.~\eqref{eq:semiclassical_hamiltonian_w_rotations}, obtaining a Lagrangian from which the action can be evaluated.The overall phase shift between two arms of the interferometer (arm $j = 1$ and arm $j=2$), within the semiclassical formalism, can be written as

\begin{equation}\label{eq:appendix_general_semiclassical_phase_shift_expression}
\begin{split}
\Delta\phi =& \frac{1}{\hbar}\int_{t_I}^{t_F}
\!\!\!
\left(
L_1
\!
\left[
\dot{\mathbf{r}}_1[t], \mathbf{r}_1[t], t
\right]
- L_2 \! \left[
\dot{\mathbf{r}}_2[t], \mathbf{r}_2[t], t
\right]
\right)dt
\\
&
+ \Delta\phi_{\text{separation}}
\end{split}
\end{equation}

where the separation phase is

\begin{equation}\label{eq:appendix_expression_for_separation_phase_1}
\Delta\phi_{\text{separation}} = 
-\frac{1}{\hbar}\left(\mathbf{r}_{1}[t_F] - \mathbf{r}_{2}[t_F]\right)
\cdot
\frac{
\left(\mathbf{p}_{1}[t_F] + \mathbf{p}_{2}[t_F]\right)}
{2}
\end{equation}

\noindent
and $\mathbf{p}$ is canonical momentum, defined as 

\begin{equation}\label{eq:appendix_canonical_momentum_definition}
\mathbf{p}_{j}[t] = \left.\frac{\partial L_j\left[\dot{\mathbf{r}}, \mathbf{r}, t\right]}{\partial \dot{\mathbf{r}}} \right|_{
\dot{\mathbf{r}} = \dot{\mathbf{r}}_j[t], \; \mathbf{r} = \mathbf{r}_j[t]
}
\end{equation}

Performing this Legendre transform is, to our knowledge, a step not taken in any previous finite-pulse treatment, and represents a new connection between a finite-pulse formalism and the traditional semiclassical approach to computing phase shifts.

We now perform the Legendre transform. First, we relate the velocity coordinate to derivatives of $H_j$ with respect to the canonical momentum,

\begin{equation}\label{eq:appendix_rdot_j_relation_to_p_derivatives_of_Hi}
\dot{r}_k = \frac{\partial H_j\left[\mathbf{r}, \mathbf{p}, t\right]}{\partial p_k}
\end{equation}

where $\dot{r}_k$ is a velocity and $p_k$ is the canonical momentum along the $k$-axis. To obtain the Lagrangian, we substitute $H_j[\mathbf{r},\mathbf{p},t]$ of Eq.~\eqref{eq:semiclassical_hamiltonian_w_rotations} into Eq.~\eqref{eq:appendix_rdot_j_relation_to_p_derivatives_of_Hi}, solve the resulting system of three equations for the three components of the canonical momentum $p_k$ ($k=1,2,3$), and substitute these solutions into the equation

\begin{equation}
L_j[\mathbf{r}, \dot{\mathbf{r}}, t] = \mathbf{p} \cdot \dot{\mathbf{r}} - H_j\left[\mathbf{r}, \mathbf{p}, t\right]
\end{equation}

which gives us

\begin{equation}\label{eq:lagrangian_w_rotations_1}
\begin{split}
\begin{split}
L_j\left[\mathbf{r}, \dot{\mathbf{r}}, t\right] =& \underbrace{\frac{m}{2} \dot{\mathbf{r}}^2}_{\substack{\text{kinetic}\\\text{energy}}}
- 
\Big(
\underbrace{V[\mathbf{r},t]}_{\substack{\text{potential}\\\text{energy}}}
-\underbrace{\frac{m}{2}\left(\mathbf{r}\cdot\boldsymbol{\alpha}\right)^2}_{\text{centrifugal force}}
\Big)
+ \underbrace{m \mathbf{r}\cdot\boldsymbol{\alpha}\cdot \dot{\mathbf{r}}}_{\text{Coriolis force}}
\\
&
\;\;\;\;\;\;\;\;\;\;
- \underbrace{m \tilde{\mathbf{F}}_j[t] \cdot \dot{\mathbf{r}} + m \left(\tilde{\mathbf{J}}_j[t] - \tilde{\mathbf{F}}_j[t] \cdot \boldsymbol{\alpha}^{T}\right)\cdot \mathbf{r}}_{\text{recoil kicks from the laser}} + \underbrace{\frac{m}{2}\tilde{\mathbf{F}}_j[t]^2 - \tilde{C}_j[t]}_{
\text{clock contributions}}
\end{split}
\end{split}
\end{equation}

We now make another important simplification. As part of computing the semiclassical phase shift from Eq.~\eqref{eq:appendix_general_semiclassical_phase_shift_expression}, we integrate the term $\tilde{\mathbf{F}}_j[t]\cdot\dot{\mathbf{r}}$, appearing in the `recoil-kicks from the laser' contribution of Eq.~\eqref{eq:lagrangian_w_rotations_1}, by parts.
From Eq.~\eqref{eq:appendix_tilde_F_definition}, $\tilde{\mathbf{F}}_j[t]$ vanishes at times $t_I$ and $t_F$, since it is nonzero only while a pulse is on, and no pulse is on before the interferometer sequences starts (time $t=t_I$) or after it ends (time $t=t_F$). Integrating this term by parts in Eq.~\eqref{eq:appendix_general_semiclassical_phase_shift_expression} therefore gives

\begin{equation}
\begin{split}
\int_{t_I}^{t_F}
\left(
-m\tilde{\mathbf{F}}_j[t]\cdot\dot{\mathbf{r}}_j[t]
\right)
dt
=&
\left(-m\tilde{\mathbf{F}}_j[t_F]\cdot\mathbf{r}_j[t_F]\right)
-
\left(-m\tilde{\mathbf{F}}_j[t_I]\cdot\mathbf{r}_j[t_I]\right)
-
\int_{t_I}^{t_F}
\left(
-m\dot{\tilde{\mathbf{F}}}_j[t]\cdot\mathbf{r}_j[t]
\right)
\\
=& 
\int_{t_I}^{t_F}
\left(
m\dot{\tilde{\mathbf{F}}}_j[t]\cdot\mathbf{r}_j[t]
\right)
\end{split}
\end{equation}

so that, as far as the phase shift is concerned, the Lagrangian of Eq.~\eqref{eq:lagrangian_w_rotations_1} is equivalent to the Lagrangian

\begin{equation}\label{eq:lagrangian_w_rotations_2}
\begin{split}
L_j\left[\mathbf{r}, \dot{\mathbf{r}}, t\right] =& \underbrace{\frac{m}{2} \dot{\mathbf{r}}^2}_{\substack{\text{kinetic}\\\text{energy}}}
- 
\Big(
\underbrace{V[\mathbf{r},t]}_{\substack{\text{potential}\\\text{energy}}}
-\underbrace{\frac{m}{2}\left(\mathbf{r}\cdot\boldsymbol{\alpha}\right)^2}_{\text{centrifugal force}}
\Big)
+ \underbrace{m \mathbf{r}\cdot\boldsymbol{\alpha}\cdot \dot{\mathbf{r}}}_{\text{Coriolis force}}
\\
&
\;\;\;\;\;\;\;\;\;\;
+ \underbrace{m \left(\tilde{\mathbf{J}}_j[t] - \tilde{\mathbf{F}}_j[t] \cdot \boldsymbol{\alpha}^{T} + \dot{\tilde{\boldsymbol{F}}}_j[t]\right)\cdot \mathbf{r}}_{\text{recoil kicks from the laser}} + \underbrace{\frac{m}{2}\tilde{\mathbf{F}}_j[t]^2 - \tilde{C}_j[t]}_{
\text{clock contributions}}
\end{split}
\end{equation}

The Lagrangians of Eqs.~\eqref{eq:lagrangian_w_rotations_2} and \eqref{eq:lagrangian_w_rotations_1} produce exactly the same semiclassical trajectories through the Euler-Lagrange equations of motion, and since $\tilde{\mathbf{F}}_j[t_F] = 0$, they produce exactly the same separation phase as well. The overall phase shift of Eq.~\eqref{eq:appendix_general_semiclassical_phase_shift_expression} is therefore identical whether computed from either Lagrangian.

Expressing the Lagrangian in the form of Eq.~\eqref{eq:lagrangian_w_rotations_2}, that is, performing this integration by parts, simplifies phase-shift calculations, and makes explicit that the phase shift is independence of $\boldsymbol{\xi}_b$.
Regardless of how the calculation is performed, the overall phase shift never depends on $\boldsymbol{\xi}_b$, but this form of the Lagrangian makes that fact manifest, since the Lagrangian itself, from which the semiclassical phase shift is derived, no longer depends on $\boldsymbol{\xi}_b$.

The impact of the laser kicks, including finite-pulse corrections to first order in the pulse duration, is now confined to a position-dependent `force' term associated with recoil kicks from the laser, and a `clock' term.
We can absorb the position-dependent centrifugal term of $L_j[\mathbf{r},\dot{\mathbf{r}},t]$, $\frac{m}{2}(\mathbf{r}\cdot\boldsymbol{\alpha})^2$, into the definition of the position-dependent external potential $V[\mathbf{r},t]$, and express the effective Lagrangian of Eq.~\eqref{eq:lagrangian_w_rotations_2} even more simply as

\begin{equation}\label{eq:lagrangian_w_rotations_3}
L_j\left[\mathbf{r}, \dot{\mathbf{r}}, t\right] = 
\underbrace{\frac{m}{2} \dot{\mathbf{r}}^2
- 
V[\mathbf{r},t]
+ m \mathbf{r}\cdot\boldsymbol{\alpha}\cdot \dot{\mathbf{r}}
}_{\text{free propagation}}
+
\underbrace{m \boldsymbol{J}_j[t]\cdot \mathbf{r}}_{\text{laser kicks}}
+ 
\underbrace{C_j[t]}_{\text{clock phase}}
\end{equation}

with

\begin{equation}
\mathbf{J}_j[t] = 
\tilde{\mathbf{J}}_j[t] - \tilde{\mathbf{F}}_j[t] \cdot \boldsymbol{\alpha}^{T} + \dot{\tilde{\boldsymbol{F}}}_j[t]
\end{equation}

\begin{equation}
C_j[t] = \frac{m}{2}\tilde{\mathbf{F}}_j[t]^2 - \tilde{C}_j[t]
\end{equation}

Using Eqs. \eqref{eq:appendix_F_tilde_equation_1}, \eqref{eq:appendix_J_tilde_equation_1}, and \eqref{eq:appendix_C_tilde_equation_1}, we can write 

\begin{equation}\label{eq:appendix_Ji_1}
\mathbf{J}_j[t] = 
\sum_{n=1}^{N_j}
\Pi\left[t ; t_{j, n}^{\text{start}}, t_{j, n}^{\text{end}} \right]
\mathbf{J}[\mathbf{k}_{j, n}, \mathcal{T}_{j, n}, t_{j, n}^{\text{end}}, t_{j, n}^{\text{start}}, t]
\end{equation}

\begin{equation}\label{eq:appendix_Ci_1}
C_j[t] = 
\sum_{n=1}^{N_j}
\Pi\left[t ; t_{j, n}^{\text{start}}, t_{j, n}^{\text{end}} \right]
C[\mathbf{k}_{j, n}, \mathcal{T}_{j, n}, t_{j, n}^{\text{end}}, t_{j, n}^{\text{start}}, t]
\end{equation}

with

\begin{equation}\label{eq:appendix_J_1}
\mathbf{J}\left[\mathbf{k}, \mathcal{T}, t_f, t_i, t\right] =
\left\{
\begin{matrix}
-\dot{R}_C[t ; t_f, t_i]\frac{\hbar}{2m}\mathbf{k}
&
\mathcal{T} = \text{g}\rightarrow\text{g}
\\
-\dot{R}_S[t ; t_f, t_i]\frac{\hbar}{2m}\mathbf{k}
&
\mathcal{T} = \text{e}\rightarrow\text{g}
\\
\dot{R}_S[t ; t_f, t_i]\frac{\hbar}{2m}\mathbf{k}
&
\mathcal{T} = \text{g}\rightarrow\text{e}
\\
\dot{R}_C[t ; t_f, t_i]\frac{\hbar}{2m}\mathbf{k}
&
\mathcal{T} = \text{e}\rightarrow\text{e}
\end{matrix}
\right.
\end{equation}

\begin{equation}\label{eq:appendix_C_1}
C\left[\mathbf{k}, \mathcal{T}, t_f, t_i, t\right] =
-\frac{\left(\hbar \mathbf{k}\right)^2}{8m}
+
\left\{
\begin{matrix}
\frac{\left(\hbar \mathbf{k}\right)^2}{8m}
\left(R_C[t ; t_f, t_i]\right)^2
+\frac{\hbar}{2}\dot{R}_C[t ; t_f, t_i]\phi_L[t]
&
\mathcal{T} = \text{g}\rightarrow\text{g}
\\
\frac{\left(\hbar \mathbf{k}\right)^2}{8m}
\left(R_S[t ; t_f, t_i]\right)^2
+\frac{\hbar}{2}\dot{R}_C[t ; t_f, t_i]\phi_L[t]
&
\mathcal{T} = \text{e}\rightarrow\text{g}
\\
\frac{\left(\hbar \mathbf{k}\right)^2}{8m}
\left(R_S[t ; t_f, t_i]\right)^2
-\frac{\hbar}{2}\dot{R}_C[t ; t_f, t_i]\phi_L[t]
&
\mathcal{T} = \text{g}\rightarrow\text{e}
\\
\frac{\left(\hbar \mathbf{k}\right)^2}{8m}
\left(R_C[t ; t_f, t_i]\right)^2
-\frac{\hbar}{2}\dot{R}_C[t ; t_f, t_i]\phi_L[t]
&
\mathcal{T} = \text{e}\rightarrow\text{e}
\end{matrix}
\right.
\end{equation}

which are completely independent of our frame terms $\boldsymbol{\xi}_b$ and $\xi_r$. We can also write, using Eq. \eqref{eq:appendix_QS_and_QC} and Eq. \eqref{eq:appendix_A_pulse_area}

\begin{equation}
\dot{R}_C[t ; t_f, t_i] = \Omega[t]
\frac{
\sin\left[\frac{1}{2}\left(A[t_f, t] - A[t, t_i]\right)\right]
}{
\cos\left[\frac{1}{2}A[t_f, t_i]\right]
}
\end{equation}

\begin{equation}
\dot{R}_S[t ; t_f, t_i] = \Omega[t]
\frac{
\cos\left[\frac{1}{2}\left(A[t_f, t] - A[t, t_i]\right)\right]
}{
\sin\left[\frac{1}{2}A[t_f, t_i]\right]
}
\end{equation}

which are related to the laser phase sensitivity functions for an interferometer sequence. These equations are written in the main text as Eq.~\eqref{eq:J_definition} and Eq.~\eqref{eq:C_definition}.

The semiclassical phase shift can then be obtained directly from the Lagrangian above, via Eq.~\eqref{eq:appendix_general_semiclassical_phase_shift_expression}.
In the main text, the Lagrangian of Eq.~\eqref{eq:lagrangian_w_rotations_3} is instead written in Eq.~\eqref{eq:lagrangian_w_rotations_3_in_terms_of_Omega} in terms of the rotation vector $\boldsymbol{\Omega}$ rather than $\boldsymbol{\alpha}$, using the identity that, for rotation about this vector, we have

\begin{equation}
\mathbf{r}\cdot\boldsymbol{\alpha}\cdot\dot{\mathbf{r}}
=
\dot{\mathbf{r}}\cdot\left(\boldsymbol{\Omega}\times\mathbf{r}\right)
\end{equation}

since in matrix form, for a single rotation vector, we have

\begin{equation}
\mathbf{r}\cdot\boldsymbol{\alpha}\cdot\dot{\mathbf{r}}
=
\begin{pmatrix}
x & y &z
\end{pmatrix}
\begin{pmatrix}
0 & \Omega_z & -\Omega_y
\\
-\Omega_z & 0 & \Omega_x
\\
\Omega_y & -\Omega_x & 0
\end{pmatrix}
\begin{pmatrix}
\dot{x} \\ \dot{y} \\ \dot{z}
\end{pmatrix}
\end{equation}

\section{Using the Semiclassical Lagrangian to Compute Phase Shifts}
\label{sec:appendix_one_approach_to_computing_phase_shifts}

This appendix section is organized as follows. In Appendix~\ref{sec:appendix_separating_into_inertial_and_clock_components}, we split the phase shift into an `inertial' component and a `clock' component. In Appendix~\ref{sec:computing_the_inertial_phase_shift_to_first_order_in_epsilonV_and_epsilonAlpha}, we derive closed form integrals expressions for computing the inertial component of the phase shift. In Appendix~\ref{sec:appendix_simplifying_first_order_Ci_and_Ji}, we simplify the full phase-shift calculation by rewriting $\mathbf{J}_j$ and $C_j$ in forms that are equivalent, to first order in the pulse duration, to those derived above, but that are better suited to performing phase-shift calculations.

\subsection{Separating the calculation into an `inertial' component and a `clock' component}\label{sec:appendix_separating_into_inertial_and_clock_components}

We can split up the Lagrangian $L_j[\dot{\mathbf{r}}, \mathbf{r}, t]$ of Eq. \eqref{eq:lagrangian_w_rotations_3} into an `inertial' component that depends on position and velocity coordinates, and a `clock' component that does not

\begin{equation}
L_j[\dot{\mathbf{r}}, \mathbf{r}, t] = L_j^{\text{inertial}}[\dot{\mathbf{r}}, \mathbf{r}, t] + L_j^{\text{clock}}[t]
\end{equation}

\noindent
where

\begin{equation}\label{eq:appendix_Linertial_and_Lclock}
\begin{split}
L_j^{\text{inertial}}[\dot{\mathbf{r}}, \mathbf{r}, t] &= \frac{m}{2} \dot{\mathbf{r}}^2
- 
V[\mathbf{r},t]
+ m \mathbf{r}\cdot\boldsymbol{\alpha}\cdot \dot{\mathbf{r}}
+ m \mathbf{J}_j[t]\cdot \mathbf{r}
\\
L_j^{\text{clock}}[t] &= C_j[t]
\end{split}
\end{equation}

where the corresponding inertial and clock components of the phase shift can be written as 

\begin{equation}
\Delta\phi = \Delta\phi_{\text{inertial}} + \Delta\phi_{\text{clock}}
\end{equation}

with

\begin{equation}\label{eq:appendix_clock_and_inertial_phase_shifts_1}
\begin{split}
\Delta\phi_{\text{inertial}} =& \frac{1}{\hbar}\int_{t_I}^{t_F}
\!\!\!
\left(
L_1^{\text{inertial}}
\!
\left[
\dot{\mathbf{r}}_1[t], \mathbf{r}_1[t], t
\right]
- L_2^{\text{inertial}} \! \left[
\dot{\mathbf{r}}_2[t], \mathbf{r}_2[t], t
\right]
\right)dt
\\
&
+ \Delta\phi_{\text{separation}}
\\
\Delta\phi_{\text{clock}} =& \frac{1}{\hbar}\int_{t_I}^{t_F} \left(L_1^{\text{clock}}[t] - L_2^{\text{clock}}[t]\right)dt
\end{split}
\end{equation}

The inertial component of the phase shift consists of contributions to the interferometer phase shift that depend on the actual shape of the trajectory of the interferometer arms. The clock component accounts for all contributions that do not depend on the atomic trajectory, under the three approximations to $\hat{H}_{\text{interaction}}$ made in Sec.~\ref{sec:building_the_effective_lagrangian}.

The clock component, $\Delta\phi_{\text{clock}}$, can be evaluated directly by integrating Eq.~\eqref{eq:appendix_clock_and_inertial_phase_shifts_1}, using Eqs. \eqref{eq:appendix_Linertial_and_Lclock}, \eqref{eq:appendix_Ci_1}, and \eqref{eq:appendix_C_1},
though a simpler approach that avoids performing this integral explicitly is presented in Appendix~\ref{sec:appendix_simplifying_first_order_Ci_and_Ji}. The inertial component, $\Delta\phi_{\text{inertial}}$, can be evaluated by using the `inertial' component of the effective Lagrangian (Eq.\eqref{eq:appendix_Linertial_and_Lclock}) to compute the semiclassical trajectories, substituting those trajectories back into the Lagrangian, and integrating in time (Eq. \eqref{eq:appendix_clock_and_inertial_phase_shifts_1}). In Appendix~\ref{sec:appendix_simplifying_first_order_Ci_and_Ji}, we present a simpler form for $\mathbf{J}_j[t]$ that makes this part of the calculation easier. In Appendix~\ref{sec:computing_the_inertial_phase_shift_to_first_order_in_epsilonV_and_epsilonAlpha}, we express the solution for $\Delta\phi_{\text{inertial}}$ perturbatively in the external potential $V[\mathbf{r},t]$ and the rotation term $\boldsymbol{\alpha}$.

\subsection{Computing $\Delta\phi_{\text{inertial}}$ perturbatively in an external potential and a Coriolis force}\label{sec:computing_the_inertial_phase_shift_to_first_order_in_epsilonV_and_epsilonAlpha}

Here we compute $\Delta\phi_{\text{inertial}}$ to first order in a position-dependent potential $V[\mathbf{r}]$ and to first order in a rotation term $\boldsymbol{\alpha}$, deriving Eqs.~\eqref{eq:DeltaphiA00_simplified_phase_shift}, \eqref{eq:phiA10_expression_simple}, and \eqref{eq:phiA01_first_order_in_Omega} of the main text.
The perturbative contributions to the phase shift will be expressed as integrals over time,  with integrands built from the unperturbed semiclassical trajectories of the two interferometer arms, i.e., the semiclassical trajectories obtained by evolving under the Lagrangian with $V[\mathbf{r},t] = \boldsymbol{\alpha} = 0$.

Consider the inertial component of the full Lagrangian (Eq.~\eqref{eq:appendix_Linertial_and_Lclock}), with perturbative coefficients $\epsilon_V$ and $\epsilon_{\boldsymbol{\alpha}}$ placed in front of the external potential and rotation term, respectively. The Lagrangian under which arm $j$ of the interferometer evolves is then given by

\begin{equation}\label{eq:appendix_inertial_lagrangian_w_epsilonV_and_epsilonAlpha}
L_j^{\text{inertial}}[\dot{\mathbf{r}}, \mathbf{r}, t] = \frac{m}{2} \dot{\mathbf{r}}^2
- 
\epsilon_V V[\mathbf{r},t]
+ \epsilon_{\boldsymbol{\alpha}}
m \mathbf{r}\cdot\boldsymbol{\alpha}\cdot \dot{\mathbf{r}}
+ m \mathbf{J}_j[t]\cdot \mathbf{r}
\end{equation}

We use $\epsilon_V$ and $\epsilon_{\boldsymbol{\alpha}}$ to keep track of the order of the expansion of $\Delta\phi_{\text{inertial}}$ in $V[\mathbf{r},t]$ and $\boldsymbol{\alpha}$, respectively. The inertial component of the interferometer phase shift can then be expressed as a Taylor series in these two perturbative parameters,

\begin{equation}
\Delta\phi_{\text{inertial}} = \sum_{k=0}^{\infty}\sum_{l=0}^{\infty}\left(\epsilon_V\right)^k \left(\epsilon_\alpha\right)^l \Delta\phi_{\text{inertial}}^{(k,l)}
\end{equation}

The goal of this section will be to come up with simple analytic expressions for $\Delta\phi^{(0,0)}_{\text{inertial}}$, $\Delta\phi^{(1,0)}_{\text{inertial}}$, and $\Delta\phi^{(0,1)}_{\text{inertial}}$ for arbitrary pulse sequences in a way that captures finite pulse effects to first order in the pulse duration.

Referencing Eq.~\eqref{eq:appendix_clock_and_inertial_phase_shifts_1}, $\Delta\phi_{\text{inertial}}$ can be written as

\begin{equation}\label{eq:phi_inertial_as_integral}
\Delta\phi_{\text{inertial}} = \frac{1}{\hbar}\int_{t_I}^{t_F}dt \; \left(
L_1^{\text{inertial}}\left[
\dot{\mathbf{r}}_1[t], \mathbf{r}_1[t], t
\right] - L_2^{\text{inertial}}\left[
\dot{\mathbf{r}}_2[t], \mathbf{r}_2[t], t
\right] + \hbar \partial_t\Delta\phi_{\text{sep}}[t]
\right)
\end{equation}

\noindent
where we have used the fundamental theorem of calculus to insert the separation phase term into the integrand of the integral 

\begin{equation}
\Delta\phi_{\text{sep}}[t_F] = 
\Delta\phi_{\text{sep}}[t_F]-\Delta\phi_{\text{sep}}[t_I]
=\int_{t_I}^{t_F}dt \; \partial_t\Delta\phi_{\text{sep}}[t]
\end{equation}

The separation phase, in general, depends on the time at which it is evaluated after the final pulse in the interferometer sequence, even though the total phase shift should not depend on this time. For a time $t_F$ after the interferometer sequence, the $t_F$-dependence of the propagation phase cancels against the $t_F$-dependence of the separation phase, leaving the overall phase shift independent of $t_F$ even though the separation phase can retain dependence on $t_F$. At the initial time $t_I$, however, the separation phase vanishes, $\Delta\phi_{\text{sep}}[t_I] = 0$, since the two arms of the interferometer have not yet been split by the first beamsplitter pulse and remain perfectly overlapped.

The separation phase can be written referencing Eq. \eqref{eq:appendix_expression_for_separation_phase_1} and Eq. \eqref{eq:appendix_canonical_momentum_definition} for the Lagrangian of Eq. \eqref{eq:appendix_inertial_lagrangian_w_epsilonV_and_epsilonAlpha} as

\begin{equation}\label{eq:separation_phase_w_epsilonAlpha}
\Delta\phi_{\text{sep}}[t_F] = -\frac{m}{2\hbar}\left(
\mathbf{r}_1[t_F]-\mathbf{r}_2[t_F]
\right)
\cdot
\left(
\dot{\mathbf{r}}_1[t_F]+\dot{\mathbf{r}}_2[t_F]
\right)
-
\epsilon_{\alpha}
\left(
\mathbf{r}_1[t_F]+\mathbf{r}_2[t_F]
\right)
\cdot
\boldsymbol{\alpha}
\cdot
\left(
\mathbf{r}_1[t_F]-\mathbf{r}_2[t_F]
\right)
\end{equation}

We begin by evaluating the zeroth-order solution $\Delta\phi^{(0,0)}_{\text{inertial}}$, the solution in the absence of any external potential $V[\mathbf{r},t]$ or rotation term $\boldsymbol{\alpha}$. Substituting Eqs.~\eqref{eq:appendix_inertial_lagrangian_w_epsilonV_and_epsilonAlpha} and \eqref{eq:separation_phase_w_epsilonAlpha} into Eq.~\eqref{eq:phi_inertial_as_integral}, Taylor expanding in $\epsilon_V$ and $\epsilon_{\boldsymbol{\alpha}}$, and taking the zeroth-order term in both, we arrive at

\begin{equation}\label{eq:phiA00_term}
\begin{split}
\Delta\phi^{(0,0)}_{\text{inertial}} = 
\frac{1}{\hbar}
\int_{t_I}^{t_F}dt \; \bigg(
&
-
\frac{m}{2}
\left(
\mathbf{r}_1^{(0,0)}[t]-\mathbf{r}_2^{(0,0)}[t]
\right)
\cdot
\left(
\ddot{\mathbf{r}}_1^{(0,0)}[t] + \ddot{\mathbf{r}}_2^{(0,0)}[t]
\right)
\\
&
+
m\left(
\mathbf{J}_1[t]\cdot\mathbf{r}_1^{(0,0)}[t]
-
\mathbf{J}_2[t]\cdot\mathbf{r}_2^{(0,0)}[t]
\right)
\bigg)
\end{split}
\end{equation}

\noindent
Where the classical trajectory for arm $j$, $\mathbf{r}_{j}[t]$ is expressed also as a Taylor series in $\epsilon_V$ and $\epsilon_{\alpha}$

\begin{equation}
\mathbf{r}_{j}[t] = \sum_{k=0}^{\infty}\sum_{l=0}^{\infty} \left(\epsilon_V\right)^{k}\left(\epsilon_{\alpha}\right)^{l} \mathbf{r}_j^{(k,l)}[t]
\end{equation}

so that $\mathbf{r}_j^{(0,0)}[t]$ denotes the `unperturbed' classical trajectory, i.e., the trajectory obtained under a Lagrangian without an external potential or rotation term, which can be found by solving

\begin{equation}\label{eq:unperturbed_EOMs}
\ddot{\mathbf{r}}_j^{(0,0)}[t] = 
\mathbf{J}_j[t]
\end{equation}

with the initial atom kinematics encoded in this unperturbed solution, since the initial kinematics cannot depend on $\epsilon_V$ or $\epsilon_{\boldsymbol{\alpha}}$. $\mathbf{r}_j^{(0,0)}[t_I] = \mathbf{r}_0$ and $\dot{\mathbf{r}}_j^{(0,0)}[t_I] = \mathbf{v}_0$, where $\mathbf{r}_0$ and $\mathbf{v}_0$ are the initial position and velocity of the wavefunction, respectively, at time $t_I$, before the first beamsplitter pulse.

We now simplify Eq.~\eqref{eq:phiA00_term}. Replacing the second-derivative terms in Eq.~\eqref{eq:phiA00_term} using Eq.~\eqref{eq:unperturbed_EOMs}, we arrive at

\begin{equation}
\Delta\phi^{(0,0)}_{\text{inertial}} = 
\frac{m}{2\hbar}
\int_{t_I}^{t_F}dt \; 
\left(\mathbf{r}_1^{(0,0)}[t]+\mathbf{r}_2^{(0,0)}[t]\right)
\cdot
\left(
\mathbf{J}_1[t]
-
\mathbf{J}_2[t]
\right)
\end{equation}

\noindent
which is the expression written in the main text (Eq. \eqref{eq:DeltaphiA00_simplified_phase_shift}), and which we use as part of the calculations of Sec \ref{sec:applications}.

We now move on to computing the first-order corrections, $\Delta\phi^{(1,0)}_{\text{inertial}}$ and $\Delta\phi^{(0,1)}_{\text{inertial}}$. As before, we substitute Eqs.~\eqref{eq:appendix_inertial_lagrangian_w_epsilonV_and_epsilonAlpha} and \eqref{eq:separation_phase_w_epsilonAlpha} into Eq.~\eqref{eq:phi_inertial_as_integral} and Taylor expand in $\epsilon_V$ and $\epsilon_{\boldsymbol{\alpha}}$, but this time take the first-order terms in these two variables, arriving at

\begin{equation}\label{eq:phiA10_and_phiA01_terms}
\begin{split}
\Delta\phi^{(1,0)}_{\text{inertial}} &= 
\frac{1}{\hbar}
\int_{t_I}^{t_F}dt \;
\bigg(
-\left(V\left[\mathbf{r}^{(0,0)}_1[t]\right] - V\left[\mathbf{r}^{(0,0)}_2[t]\right]\right)
\\
&
\;\;\;\;\;\;\;\;\;\;\;\;\;\;\;\;\;\;\;\;\;\;\;
+m\left(\mathbf{J}_1[t]\cdot\mathbf{r}_{1}^{(1,0)}[t]
-
\mathbf{J}_2[t]\cdot\mathbf{r}_{2}^{(1,0)}[t]\right)
\\
&
\;\;\;\;\;\;\;\;\;\;\;\;\;\;\;\;\;\;\;\;\;\;\;
-\frac{m}{2}
\left(\mathbf{r}_1^{(1,0)}[t]-\mathbf{r}_2^{(1,0)}[t]\right)
\cdot
\left(\ddot{\mathbf{r}}_1^{(0,0)}[t] + \ddot{\mathbf{r}}^{(0,0)}_2[t]\right)
\\
&
\;\;\;\;\;\;\;\;\;\;\;\;\;\;\;\;\;\;\;\;\;\;\;
-\frac{m}{2}
\left(\mathbf{r}_1^{(0,0)}[t] - \mathbf{r}_2^{(0,0)}[t]\right)
\cdot
\left(\ddot{\mathbf{r}}_1^{(1,0)}[t] + \ddot{\mathbf{r}}_2^{(1,0)}[t]\right)
\bigg)
\\
\Delta\phi^{(0,1)}_{\text{inertial}} &= 
\frac{1}{\hbar}
\int_{t_I}^{t_F}dt \;
\bigg(
\frac{m}{2}
\left(\mathbf{r}_{1}^{(0,0)}[t] - \mathbf{r}_{2}^{(0,0)}[t]\right)
\cdot
\left(\boldsymbol{\alpha}-\boldsymbol{\alpha}^{T}\right)
\cdot
\left(\dot{\mathbf{r}}_1^{(0,0)}[t] + \dot{\mathbf{r}}_2^{(0,0)}[t]\right)
\\
&
\;\;\;\;\;\;\;\;\;\;\;\;\;\;\;\;\;\;\;\;\;\;\;
+ m\left(\mathbf{J}_1[t]\cdot\mathbf{r}_{1}^{(0,1)}[t]
-
\mathbf{J}_2[t]\cdot\mathbf{r}_{2}^{(0,1)}[t]\right)
\\
&
\;\;\;\;\;\;\;\;\;\;\;\;\;\;\;\;\;\;\;\;\;\;\;
-\frac{m}{2}
\left(\mathbf{r}_1^{(0,1)}[t]-\mathbf{r}_2^{(0,1)}[t]\right)
\cdot
\left(\ddot{\mathbf{r}}_1^{(0,0)}[t] + \ddot{\mathbf{r}}^{(0,0)}_2[t]\right)
\\
&
\;\;\;\;\;\;\;\;\;\;\;\;\;\;\;\;\;\;\;\;\;\;\;
-
\frac{m}{2}
\left(\mathbf{r}_1^{(0,0)}[t] - \mathbf{r}_2^{(0,0)}[t]\right)
\cdot
\left(\ddot{\mathbf{r}}_1^{(0,1)}[t] + \ddot{\mathbf{r}}_2^{(0,1)}[t]\right)
\bigg)
\end{split}
\end{equation}

We now apply a similar simplification to the expressions for $\Delta\phi^{(1,0)}_{\text{inertial}}$ and $\Delta\phi^{(0,1)}_{\text{inertial}}$ in Eq.~\eqref{eq:phiA10_and_phiA01_terms}, replacing $\mathbf{J}_j[t] \rightarrow \ddot{\mathbf{r}}_j^{(0,0)}[t]$ using Eq.~\eqref{eq:unperturbed_EOMs}. This is the reverse of the substitution used for the zeroth-order term, where we replaced the second time derivative with $\mathbf{J}_j[t]$. Jere, we instead replace $\mathbf{J}_j[t]$ with a second time derivative. This gives

\begin{equation}\label{eq:phiA10_and_phiA01_intermediate_step_1}
\begin{split}
\Delta\phi^{(1,0)}_{\text{inertial}} &= 
\frac{1}{\hbar}
\int_{t_I}^{t_F}dt \;
\bigg(
-\left(V\left[\mathbf{r}^{(0,0)}_1[t]\right] - V\left[\mathbf{r}^{(0,0)}_2[t]\right]\right)
\\
&
\;\;\;\;\;\;\;\;\;\;\;\;\;\;\;\;\;\;\;\;\;\;\;\;
-\frac{m}{2}
\left(\mathbf{r}_1^{(0,0)}[t] - \mathbf{r}_2^{(0,0)}[t]\right)
\cdot
\left(\ddot{\mathbf{r}}_1^{(1,0)}[t] + \ddot{\mathbf{r}}_2^{(1,0)}[t]\right)
\\
&
\;\;\;\;\;\;\;\;\;\;\;\;\;\;\;\;\;\;\;\;\;\;\;\;
+\frac{m}{2}
\left(\mathbf{r}_1^{(1,0)}[t] + \mathbf{r}_2^{(1,0)}[t]\right)
\cdot
\left(\ddot{\mathbf{r}}_1^{(0,0)}[t] - \ddot{\mathbf{r}}_2^{(0,0)}[t]\right)
\bigg)
\\
\Delta\phi^{(0,1)}_{\text{inertial}} &= 
\frac{1}{\hbar}
\int_{t_I}^{t_F}dt \;
\bigg(
\frac{m}{2}
\left(\mathbf{r}_{1}^{(0,0)}[t] - \mathbf{r}_{2}^{(0,0)}[t]\right)
\cdot
\left(\boldsymbol{\alpha}-\boldsymbol{\alpha}^{T}\right)
\cdot
\left(\dot{\mathbf{r}}_1^{(0,0)}[t] + \dot{\mathbf{r}}_2^{(0,0)}[t]\right)
\\
&
\;\;\;\;\;\;\;\;\;\;\;\;\;\;\;\;\;\;\;\;\;\;\;\;
-\frac{m}{2}
\left(\mathbf{r}_1^{(0,0)}[t] - \mathbf{r}_2^{(0,0)}[t]\right)
\cdot
\left(\ddot{\mathbf{r}}_1^{(0,1)}[t] + \ddot{\mathbf{r}}_2^{(0,1)}[t]\right)
\\
&
\;\;\;\;\;\;\;\;\;\;\;\;\;\;\;\;\;\;\;\;\;\;\;\;
+\frac{m}{2}
\left(\mathbf{r}_1^{(0,1)}[t] + \mathbf{r}_2^{(0,1)}[t]\right)
\cdot
\left(\ddot{\mathbf{r}}_1^{(0,0)}[t] - \ddot{\mathbf{r}}_2^{(0,0)}[t]\right)
\bigg)
\end{split}
\end{equation}

Now the integrands in the second and third lines in both of the expressions of Eq. \eqref{eq:phiA10_and_phiA01_intermediate_step_1} can be integrated in closed form so that we have

\begin{equation}
\begin{split}
\Delta\phi^{(1,0)}_\text{inertial} =& 
\frac{1}{\hbar}
\int_{t_I}^{t_F}dt \;
\bigg(
-\left(V\left[\mathbf{r}^{(0,0)}_1[t]\right] - V\left[\mathbf{r}^{(0,0)}_2[t]\right]\right)
\bigg)
\\
&
-\frac{m}{2\hbar}
\left[
\left(\mathbf{r}_1^{(0,0)}[t] - \mathbf{r}_2^{(0,0)}[t]\right)
\cdot
\left(\dot{\mathbf{r}}_1^{(1,0)}[t] + \dot{\mathbf{r}}_2^{(1,0)}[t]\right)
-
\left(\dot{\mathbf{r}}_1^{(0,0)}[t] - \dot{\mathbf{r}}_2^{(0,0)}[t]\right)
\cdot
\left(\mathbf{r}_1^{(1,0)}[t] + \mathbf{r}_2^{(1,0)}[t]\right)
\right]_{t=t_I}^{t_F}
\\
\Delta\phi^{(0,1)}_{\text{inertial}} =&
\frac{1}{\hbar}
\int_{t_I}^{t_F}dt \;
\bigg(
\frac{m}{2}
\left(\mathbf{r}_{1}^{(0,0)}[t] - \mathbf{r}_{2}^{(0,0)}[t]\right)
\cdot
\left(\boldsymbol{\alpha}-\boldsymbol{\alpha}^{T}\right)
\cdot
\left(\dot{\mathbf{r}}_1^{(0,0)}[t] + \dot{\mathbf{r}}_2^{(0,0)}[t]\right)
\bigg)
\\
&
-\frac{m}{2\hbar}
\left[
\left(\mathbf{r}_1^{(0,0)}[t] - \mathbf{r}_2^{(0,0)}[t]\right)
\cdot
\left(\dot{\mathbf{r}}_1^{(0,1)}[t] + \dot{\mathbf{r}}_2^{(0,1)}[t]\right)
-
\left(\dot{\mathbf{r}}_1^{(0,0)}[t] - \dot{\mathbf{r}}_2^{(0,0)}[t]\right)
\cdot
\left(\mathbf{r}_1^{(0,1)}[t] + \mathbf{r}_2^{(0,1)}[t]\right)
\right]_{t=t_I}^{t_F}
\end{split}
\end{equation}

The second term outside the integral, vanishes when the unperturbed trajectories of the two interferometer arms overlap at the end of the interferometer sequence because before the first beamsplitter pulse, the unperturbed trajectories are overlapped in position and velocity, since at that time both arms correspond to a single, common trajectory.

\begin{equation}
\begin{split}
\mathbf{r}_1^{(0,0)}[t_I] - \mathbf{r}_2^{(0,0)}[t_I] &= 0
\\
\dot{\mathbf{r}}_1^{(0,0)}[t_I] - \dot{\mathbf{r}}_2^{(0,0)}[t_I] &= 0
\end{split}
\end{equation}

So that in general, we have

\begin{equation}
\begin{split}
\Delta\phi^{(1,0)}_{\text{inertial}} &=
-\frac{1}{\hbar}
\int_{t_I}^{t_F}dt \;
\bigg(
V\left[\mathbf{r}_1^{(0,0)}[t]\right] - V\left[\mathbf{r}^{(0,0)}_2[t]\right]
\bigg)
\\
&
-\frac{m}{2\hbar}
\left(
\left(\mathbf{r}_1^{(0,0)}[t_F] - \mathbf{r}_2^{(0,0)}[t_F]\right)
\cdot
\left(\dot{\mathbf{r}}_1^{(1,0)}[t_F] + \dot{\mathbf{r}}_2^{(1,0)}[t_F]\right)
-
\left(\dot{\mathbf{r}}_1^{(0,0)}[t_F] - \dot{\mathbf{r}}_2^{(0,0)}[t_F]\right)
\cdot
\left(\mathbf{r}_1^{(1,0)}[t_F] + \mathbf{r}_2^{(1,0)}[t_F]\right)
\right)
\\
\Delta\phi^{(0,1)}_{\text{inertial}} &=
\frac{1}{\hbar}
\int_{t_I}^{t_F}dt \;
\bigg(
\frac{m}{2}
\left(\mathbf{r}_{1}^{(0,0)}[t] - \mathbf{r}_{2}^{(0,0)}[t]\right)
\cdot
\left(\boldsymbol{\alpha}-\boldsymbol{\alpha}^{T}\right)
\cdot
\left(\dot{\mathbf{r}}_1^{(0,0)}[t] + \dot{\mathbf{r}}_2^{(0,0)}[t]\right)
\bigg)
\\
&
-\frac{m}{2\hbar}
\left(
\left(\mathbf{r}_1^{(0,0)}[t_F] - \mathbf{r}_2^{(0,0)}[t_F]\right)
\cdot
\left(\dot{\mathbf{r}}_1^{(0,1)}[t_F] + \dot{\mathbf{r}}_2^{(0,1)}[t_F]\right)
-
\left(\dot{\mathbf{r}}_1^{(0,0)}[t_F] - \dot{\mathbf{r}}_2^{(0,0)}[t_F]\right)
\cdot
\left(\mathbf{r}_1^{(0,1)}[t_F] + \mathbf{r}_2^{(0,1)}[t_F]\right)
\right)
\end{split}
\end{equation}

In the special case where the unperturbed trajectories overlap perfectly, that is, where the two arms overlap in both position and velocity at the end of the interferometer sequence, we have

\begin{equation}
\begin{split}
\mathbf{r}_1^{(0,0)}[t_F] - \mathbf{r}_2^{(0,0)}[t_F] &= 0
\\
\dot{\mathbf{r}}_1^{(0,0)}[t_F] - \dot{\mathbf{r}}_2^{(0,0)}[t_F] &= 0
\end{split}
\end{equation}

\noindent
then these first order correction in $V$ can be expressed a bit more simply as

\begin{equation}
\begin{split}
\Delta\phi^{(1,0)}_{\text{inertial}} = 
&
-\frac{1}{\hbar}
\int_{t_I}^{t_F}dt \;
\bigg(
V\left[\mathbf{r}^{(0,0)}_1[t]\right] - V\left[\mathbf{r}^{(0,0)}_2[t]\right]
\bigg)
\end{split}
\end{equation}

which is Eq.~\eqref{eq:phiA10_expression_simple} of the main text. This expression takes the same form as the known first-order correction from a spatially dependent potential, but the new feature here is that finite-pulse corrections enter through modifications to the semiclassical trajectories $\mathbf{r}_j^{(0,0)}[t]$. The simplified first-order correction from the rotation term $\boldsymbol{\alpha}$ is

\begin{equation}\label{eq:first_order_in_alpha_phase_shift}
\begin{split}
\Delta\phi^{(0,1)}_{\text{inertial}} = 
&
\frac{m}{2\hbar}
\int_{t_I}^{t_F}dt \;
\left(
\mathbf{r}_{1}^{(0,0)}[t] - \mathbf{r}_{2}^{(0,0)}[t]
\right)
\cdot
\left(\boldsymbol{\alpha}-\boldsymbol{\alpha}^{T}\right)
\cdot
\left(\dot{\mathbf{r}}_1^{(0,0)}[t] + \dot{\mathbf{r}}_2^{(0,0)}[t]\right)
\end{split}
\end{equation}

It can be productive to consider phase shifts under rotations defined by a single rotation vector. Consider a rotation vector $\mathbf{\Omega}$ defined by

\begin{equation}
\boldsymbol{\Omega} = \Omega_x \mathbf{e}_x + \Omega_y \mathbf{e}_y + \Omega_z \mathbf{e}_z
\end{equation}

\noindent
for which we have

\begin{equation}
\begin{pmatrix}
\alpha_{11} & \alpha_{12} & \alpha_{13}
\\
\alpha_{21} & \alpha_{22} & \alpha_{23}
\\
\alpha_{31} & \alpha_{32} & \alpha_{33}
\end{pmatrix}
=
\begin{pmatrix}
0 & \Omega_z & -\Omega_y
\\
-\Omega_z & 0 & \Omega_x
\\
\Omega_y & -\Omega_x & 0
\end{pmatrix}
\end{equation}

\noindent
and 

\begin{equation}
\left(\boldsymbol{\alpha}-\boldsymbol{\alpha}^{T}\right)\cdot \mathbf{u} = -2\boldsymbol{\Omega}\times\mathbf{u}
\end{equation}

\noindent
so that Eq. \eqref{eq:first_order_in_alpha_phase_shift} becomes

\begin{equation}
\begin{split}
\Delta\phi^{(0,1)}_{\text{inertial}} = 
&
-\frac{m}{\hbar}
\int_{t_I}^{t_F}dt \;
\left(
\mathbf{r}_{1}^{(0,0)}[t] - \mathbf{r}_{2}^{(0,0)}[t]
\right)
\cdot
\boldsymbol{\Omega}
\times
\left(\dot{\mathbf{r}}_1^{(0,0)}[t] + \dot{\mathbf{r}}_2^{(0,0)}[t]\right)
\end{split}
\end{equation}

which is Eq. \eqref{eq:phiA01_first_order_in_Omega} of the main text.

\subsection{Simplifying $\mathbf{J}_j[t]$ and the integrals over $C_j[t]$, and outlining general functions for the phase shift calculation}\label{sec:appendix_simplifying_first_order_Ci_and_Ji}

The approach to computing phase shifts described earlier can be difficult to apply in practice owing to the general time dependence of the $R_{K}$ functions, with $K \in \{S, C\}$. Here we adopt a slightly modified form of the $J_j[t]$ and $C_j[t]$ functions (previously defined in Eqs.~\eqref{eq:appendix_Ji_1}, \eqref{eq:appendix_Ci_1}, \eqref{eq:appendix_J_1}, and \eqref{eq:appendix_C_1}) which makes performing these phase-shift calculations a little easier, while still yielding the same, correct result to first order in the pulse duration.

Consider the time-evolution operator of Eq.~\eqref{eq:appendix_U_elements_1}, together with the corresponding effective Hamiltonians of Eq.~\eqref{eq:appendix_effective_H_values_1} and the expressions for $\hat{P}_1[t]\pm\hat{P}_2[t]$ in Eq.~\eqref{eq:appendix_simplified_P1P2_values}. The potentially complicated form of $R_{K}[t; t_f, t_i]$ can make perturbative phase-shift calculations difficult. However, these functions only ever multiply the difference $\hat{P}_1[t] - \hat{P}_2[t]$, and the only time-dependent term within this difference is the one associated with the laser phase $\phi_L[t]$. The simplification we make here is to directly integrate the $R_{K}$ functions against every term in $\hat{P}_1[t] - \hat{P}_2[t]$ that is time-independent, that is, every term except the one that depends on the laser phase. This allows us to still obtain the correct net effective Hamiltonian after the pulse is complete. In other words, to first order in $\epsilon$, the time-evolution operator for a single pulse, from $t_i$ to $t_f$, is unchanged after applying the following identity:

\begin{equation}\label{eq:appendix_QSC_integral_simplification_to_eta}
\int_{t_i}^{t_f}dt_1 R_{K}[t_1 ; t_f, t_i] = \int_{t_i}^{t_f}dt_1 \eta_{K}[t_f, t_i]
=
\eta_{K}[t_f, t_i]\left(t_f-t_i\right)
\end{equation}

with

\begin{equation}\label{eq:appendix_eta_SC_definition}
\eta_{K}[t_f, t_i] = \frac{1}{(t_f-t_i)}\int_{t_i}^{t_f} dt_2 Q_{K}[t_2 ; t_f, t_i]
\end{equation}

where $\eta_{K}[t_f, t_i]$
is independent of the integration variable $t_1$.
Applying Eq. \eqref{eq:appendix_QSC_integral_simplification_to_eta} changes the effective semiclassical trajectory during a pulse, but yields the same, correct first-order-in-pulse-duration corrections to the phase shift.
As an example, we will go through the application of this identity to $\left(\hat{U}_{g\rightarrow g}\right)_{\text{r+b}}[t_f, t_i]$ in Eq. \eqref{eq:appendix_U_elements_1}
Here, the exponential component of the time evolution has the form

\begin{equation}
\begin{split}
&
\exp\left[-\epsilon\frac{i}{\hbar}\int_{t_i}^{t_f}\left(\hat{H}_{g \rightarrow g}[t_1]\right)_{\text{r+b}} dt_1\right]
=
\exp\left[-\epsilon\frac{i}{\hbar}\int_{t_i}^{t_f}\left(\frac{\hat{P}_1[t_1]+\hat{P}_2[t_1]}{2}
+
R_C[t_1, t_f, t_i]
\frac{\hat{P}_1[t_1]-\hat{P}_2[t_1]}{2}\right) dt_1\right]
\\
& = 
\exp\left[-\epsilon\frac{i}{\hbar}\int_{t_i}^{t_f}\left(\frac{\hat{P}_1[t_1]+\hat{P}_2[t_1]}{2}
+
R_C[t_1, t_f, t_i]
\left(
-\frac{\hbar}{2m}\mathbf{k}\cdot\left(\hat{\mathbf{p}} - \hbar \boldsymbol{\xi}_b \odot \mathbf{k}\right)
+\frac{\hbar}{2}\hat{\mathbf{r}}\cdot \boldsymbol{\alpha} \cdot \mathbf{k}
+
\frac{1}{2} \hbar \dot{\phi}_L[t]
\right)
\right) dt_1\right]
\\
& =
\exp\left[-\epsilon\frac{i}{\hbar}\int_{t_i}^{t_f}\left(\frac{\hat{P}_1[t_1]+\hat{P}_2[t_1]}{2}
+
\eta_C[t_f, t_i]
\left(
-\frac{\hbar}{2m}\mathbf{k}\cdot\left(\hat{\mathbf{p}} - \hbar \boldsymbol{\xi}_b \odot \mathbf{k}\right)
+\frac{\hbar}{2}\hat{\mathbf{r}}\cdot \boldsymbol{\alpha} \cdot \mathbf{k}
\right)
+
R_C[t_1, t_f, t_i]
\frac{1}{2} \hbar \dot{\phi}_L[t]
\right) dt_1
\right]
\end{split}
\end{equation}

We apply Eq.~\eqref{eq:appendix_QSC_integral_simplification_to_eta} to all the effective-Hamiltonian terms associated with the time-evolution operator of Eq.~\eqref{eq:appendix_U_elements_1}, except the term depending on the laser phase $\phi_L[t]$. Converting everything into the lab frame, in the same way as before, we arrive at the same effective lab-frame Hamiltonian of Eq.~\eqref{eq:appendix_lab_frame_H_elements}, but with $\tilde{\mathbf{F}}$, $\tilde{\mathbf{J}}$, and $\tilde{C}$ (Eqs. \eqref{eq:appendix_F_tilde_equation_1}, \eqref{eq:appendix_J_tilde_equation_1}, and \eqref{eq:appendix_C_tilde_equation_1}), modified so that every instance of $R_{K}[t; t_f, t_i]$, aside from the term that goes as $\dot{R}_{K}[t; t_f, t_i]\phi_L[t]$ in $\tilde{C}[t]$, is replaced by the corresponding $\eta_{K}[t_f, t_i]$. For example, the modified form of $\tilde{\mathbf{F}}$ is, comparing to Eq.~\eqref{eq:appendix_F_tilde_equation_1},

\begin{equation}
\tilde{\mathbf{F}}\left[\mathbf{k}, \mathcal{T}, t_f, t_i, t\right] =
-\left(\boldsymbol{\xi}_b\odot\frac{\hbar}{m}\mathbf{k}\right) 
+
\left\{
\begin{matrix}
-\eta_C[t_f, t_i]\frac{\hbar}{2m}\mathbf{k}
&
\mathcal{T} = \text{g}\rightarrow\text{g}
\\
-\eta_S[t_f, t_i]\frac{\hbar}{2m}\mathbf{k}
&
\mathcal{T} = \text{e}\rightarrow\text{g}
\\
\eta_S[t_f, t_i]\frac{\hbar}{2m}\mathbf{k}
&
\mathcal{T} = \text{g}\rightarrow\text{e}
\\
\eta_C[t_f, t_i]\frac{\hbar}{2m}\mathbf{k}
&
\mathcal{T} = \text{e}\rightarrow\text{e}
\end{matrix}
\right.
\end{equation}

which is now constant in time, so that the only time dependence of $\tilde{\mathbf{F}}_j[t]$ now emerges from the dependence on square function $\Pi[t ; t_f, t_i]$ (see Eq.\eqref{eq:appendix_tilde_F_definition}).

Following the same sequence of operations associated with the Legendre transform and the integration by parts of the $-m\tilde{\mathbf{F}}_j[t]\cdot\dot{\mathbf{r}}$ term (from Appendix \ref{sec:appendix_legendre_transformation_of_Heff_to_Leff}), we arrive at the same Lagrangian as Eq.~\eqref{eq:lagrangian_w_rotations_3},
we obtain the same cancellation of the frame-dependent $\boldsymbol{\xi}_b$ term, and Eqs.~\eqref{eq:appendix_Ji_1} and \eqref{eq:appendix_Ci_1} for $\mathbf{J}_j[t]$ and $C_j[t]$ remain unchanged, but Eqs.~\eqref{eq:appendix_J_1} and \eqref{eq:appendix_C_1}, for $\mathbf{J}[t]$ and $C[t]$, are modified so that they now read

\begin{equation}\label{eq:appendix_J_2}
\mathbf{J}\left[\mathbf{k}, \mathcal{T}, t_f, t_i, t\right] =
\left\{
\begin{matrix}
\;\;\;
\frac{\eta_C[t_f, t_i]-1}{2}\frac{\hbar}{m}\mathbf{k} \delta[t-t_f]
-\frac{\eta_C[t_f, t_i]-1}{2}\frac{\hbar}{m}\mathbf{k} \delta[t-t_i]
&
\mathcal{T} = \text{g}\rightarrow\text{g}
\\
-\frac{1-\eta_S[t_f, t_i]}{2}\frac{\hbar}{m}\mathbf{k} \delta[t-t_f]
-\frac{1+\eta_S[t_f, t_i]}{2}\frac{\hbar}{m}\mathbf{k} \delta[t-t_i]
&
\mathcal{T} = \text{e}\rightarrow\text{g}
\\
\;\;\;
\frac{1-\eta_S[t_f, t_i]}{2}\frac{\hbar}{m}\mathbf{k} \delta[t-t_f]
+\frac{1+\eta_S[t_f, t_i]}{2}\frac{\hbar}{m}\mathbf{k} \delta[t-t_i]
&
\mathcal{T} = \text{g}\rightarrow\text{e}
\\
-\frac{\eta_C[t_f, t_i]-1}{2}\frac{\hbar}{m}\mathbf{k} \delta[t-t_f]
+\frac{\eta_C[t_f, t_i]-1}{2}\frac{\hbar}{m}\mathbf{k} \delta[t-t_i]
&
\mathcal{T} = \text{e}\rightarrow\text{e}
\end{matrix}
\right.
\end{equation}

\begin{equation}\label{eq:appendix_C_2}
C\left[\mathbf{k}, \mathcal{T}, t_f, t_i, t\right] =
-\frac{\left(\hbar \mathbf{k}\right)^2}{8m}
+
\left\{
\begin{matrix}
\frac{\left(\hbar \mathbf{k}\right)^2}{8m}
\left(\eta_C[t_f, t_i]\right)^2
+\frac{\hbar}{2}\dot{R}_C[t ; t_f, t_i]\phi_L[t]
&
\mathcal{T} = \text{g}\rightarrow\text{g}
\\
\frac{\left(\hbar \mathbf{k}\right)^2}{8m}
\left(\eta_S[t_f, t_i]\right)^2
+\frac{\hbar}{2}\dot{R}_C[t ; t_f, t_i]\phi_L[t]
&
\mathcal{T} = \text{e}\rightarrow\text{g}
\\
\frac{\left(\hbar \mathbf{k}\right)^2}{8m}
\left(\eta_S[t_f, t_i]\right)^2
-\frac{\hbar}{2}\dot{R}_C[t ; t_f, t_i]\phi_L[t]
&
\mathcal{T} = \text{g}\rightarrow\text{e}
\\
\frac{\left(\hbar \mathbf{k}\right)^2}{8m}
\left(\eta_C[t_f, t_i]\right)^2
-\frac{\hbar}{2}\dot{R}_C[t ; t_f, t_i]\phi_L[t]
&
\mathcal{T} = \text{e}\rightarrow\text{e}
\end{matrix}
\right.
\end{equation}

so that $\mathbf{J}[t]$ now consists entirely of delta functions in time. 
Eq. \eqref{eq:appendix_J_2} is \eqref{eq:J_definition_2} of the main text.
For every pulse, we have one delta-function kick at the start of the pulse and one at the end, and the effective instantaneous kick strengths depending on the pulse shape.
This form simplifies the calculation of the inertial component of the phase shift, since it renders $\mathbf{r}_j^{(0,0)}[t]$ a piecewise function, with each piecewise component describing free evolution. The dependence on pulse shape then enters only through the magnitude of the instantaneous kicks at the start and end of each pulse.
Since $\Delta\phi_{\text{inertial}}$ is computed by integrating over $\mathbf{r}_j^{(0,0)}[t]$, this simpler, piecewise form makes these integrals considerably easier to evaluate for arbitrary pulse shapes.

We could have adopted this description from the outset, in Sec.~\ref{sec:building_Heff_and_finite_pulse_modified_Seff}, but we find it more instructive to first present the semiclassical trajectories in their smoother form (i.e. with $\mathbf{J}[t]$ and $C[t]$ given by Eqs. \eqref{eq:appendix_J_1} and \eqref{eq:appendix_C_1}), without instantaneous kicks. This smoother form is more natural for two reasons: (1) it seems more physical for the semiclassical trajectories not to undergo instantaneous shifts in velocity at the start and end of a pulse, independent of the pulse shape, and, (2) in this smooth form, the pulse area is equal to the g-sensitivity scale factor at second order in the pulse duration for square pulse shapes. That said, computing phase shifts using Eqs.~\eqref{eq:appendix_J_2} and \eqref{eq:appendix_C_2} makes the actual calculation of finite-pulse corrections for arbitrary pulse shapes more tractable.
After applying the approximation of Eq.~\eqref{eq:appendix_QSC_integral_simplification_to_eta}, the resulting semiclassical trajectories no longer have the property that the pulse area equals the acceleration-sensitivity scale factor to second order in the pulse duration, though the pulse area remains correct to first order in the pulse duration. Since we are only attempting to compute first-order corrections here, this is sufficient.

Having simplified $\mathbf{J}_j[t]$, and with it, the calculation of $\Delta\phi_{\text{inertial}}$, we now turn to simplifying the computation of $\Delta\phi_{\text{clock}}$. We will now evaluate the integrals over $C[t]$ in Eq.~\eqref{eq:appendix_C_2} in closed form, perturbatively to first order in the pulse duration, for arbitrary pulse shapes. Rather than integrating over a potentially complicated $\dot{R}_K[t; t_f, t_i] \phi_L[t]$ function, we can write the `clock' contribution to the interferometer phase shift, to first order in the pulse duration, as independent of any integrals.
Consider the integral

\begin{equation}\label{eq:appendix_QK_integral_1}
\frac{1}{2}\int_{t_i}^{t_f}dt \dot{R}_K[t ; t_f, t_i] \phi_L[t]
\end{equation}

with $K \in \{S, C\}$. Consider now a change of variables from $t$ to $x$, where $x = \frac{(t-t_i)}{t_f-t_i}$. The above equation becomes

\begin{equation}\label{eq:appendix_Sclock_intermediate_expression_1}
(t_f-t_i)\int_{0}^{1}dx \dot{R}_{K}\left[(t_f-t_i)x + t_i; t_f, t_i\right]\phi_L\left[(t_f-t_i)x+t_i\right]
\end{equation}

We now expand $\phi_L[t]$ to first order in $x$. Since every instance of $x$ in Eq. \eqref{eq:appendix_Sclock_intermediate_expression_1} is multiplied by a pulse duration $(t_f-t_i)$, expanding $\phi_L$ to first order in $x$ has the effect of expanding the original integral of Eq.~\eqref{eq:appendix_QK_integral_1} to first order in the pulse duration $(t_f - t_i)$:

\begin{equation}
(t_f-t_i)\int_{0}^{1}dx \dot{R}_{K}\left[(t_f-t_i)x + t_i; t_f, t_i\right]\left(
\phi_L\left[t_i\right]
+
\dot{\phi}_L[t_i](t_f-t_i)x + \mathcal{O}\left[x^2\right]
\right)
\end{equation}

Performing a change of variables from $x$ back to $t$, and expanding the two terms in the expression above, we obtain

\begin{equation}
\underbrace{\int_{t_i}^{t_f}dt \dot{R}_{K}\left[t; t_f, t_i\right]
\phi_L\left[t_i\right]}_{\text{Term 1}}
+ 
\underbrace{
\int_{t_i}^{t_f}dt 
\dot{R}_{K}\left[t; t_f, t_i\right]
\dot{\phi}_L\left[t_i\right](t-t_i)
}_{\text{Term 2}} + \mathcal{O}\left[(t_f - t_i)^2\right]
\end{equation}

Term 1 can be integrated directly, since only $R_K$ depends on the integration variable $t$, and Eq.~\eqref{eq:edge_values_for_QK} can be used to simplify the result. Term 2 can be integrated by parts,

\begin{equation}
\begin{split}
\int_{t_i}^{t_f}dt 
\dot{R}_{K}\left[t; t_f, t_i\right]
\dot{\phi}_L\left[t_i\right](t-t_i)
&=
\Big[
R_K[t ; t_f, t_i]\dot{\phi}_L[t_i](t-t_i)
\Big]_{t=t_i}^{t_f}
-
\int_{t_i}^{t_f}R_K[t ; t_f, t_i]\dot{\phi}_L[t_i]
\\
&=
\dot{\phi}_L[t_i](t_f-t_i)
-
\eta_{K}[t_f, t_i]\dot{\phi}_L[t_i] (t_f-t_i)
\end{split}
\end{equation}

where in the second line, we made use of Eq.~\eqref{eq:edge_values_for_QK} and Eq. \eqref{eq:appendix_QSC_integral_simplification_to_eta}. The overall integral of Eq. \eqref{eq:appendix_QK_integral_1} can be written to first order in the pulse duration as

\begin{equation}\label{eq:appendix_clock_phase_simplification}
\frac{1}{2}\int_{t_i}^{t_f}dt_1 \dot{R}_{K}[t_1; t_f, t_i]\phi_L[t_1]
=
\left\{
\begin{matrix}
\phi_L[t_i] + \dot{\phi}_L\left[t_i\right]
\frac{1 - \eta_{S}[t_f, t_i]}{2}
(t_f-t_i) & K = S
\\
\dot{\phi}_L\left[t_i\right]
\frac{1 - \eta_{C}[t_f, t_i]}{2}
(t_f-t_i)
&K = C
\end{matrix}
\right.
\end{equation}

with $\eta_{K}[t_f, t_i]$ given by Eq. \eqref{eq:appendix_eta_SC_definition}. With these simplifications, we can now perform the phase shift calculations. We now use Eq. \eqref{eq:appendix_clock_phase_simplification}

\begin{equation}
\frac{1}{\hbar}\int_{t_I}^{t_F} L_j^{\text{clock}}[t]
=
\frac{1}{\hbar}
\sum_{n=1}^{N_j}
S^{\text{clock}}\left[\mathbf{k}_{j, n}, \mathcal{T}_{j, n}, t_{j, n}^{\text{end}}, t_{j, n}^{\text{start}}\right]
\end{equation}

where $S^{\text{clock}}$ is the action associated with the clock phase for a single pulse (see Eqs. \eqref{eq:appendix_Linertial_and_Lclock}, \eqref{eq:appendix_clock_and_inertial_phase_shifts_1}, and \eqref{eq:appendix_C_2}).

\begin{equation}\label{eq:appendix_Sclock}
S^{\text{clock}}[\mathbf{k}, \mathcal{T}, t_f, t_i]
=
\left\{
\begin{matrix}
\frac{\left(\hbar \mathbf{k}\right)^2}{8m}
\left(\left(\eta_C[t_f, t_i]\right)^2 - 1\right)
\left(t_f-t_i\right)
+
\hbar
\left(
\dot{\phi}_L[t_i]
\frac{1-\eta_C[t_f, t_i]}{2}
(t_f-t_i)
\right)
&
\mathcal{T} = g \rightarrow g
\\
-\frac{\left(\hbar \mathbf{k}\right)^2}{8m}
\left(1 - \left(\eta_S[t_f, t_i]\right)^2\right)
\left(t_f-t_i\right)
+
\hbar
\left(
\phi_L[t_i]+
\dot{\phi}_L[t_i]
\frac{1-\eta_S[t_f, t_i]}{2}
(t_f-t_i)
\right)
&
\mathcal{T} = e \rightarrow g
\\
-\frac{\left(\hbar \mathbf{k}\right)^2}{8m}
\left(1 - \left(\eta_S[t_f, t_i]\right)^2\right)
\left(t_f-t_i\right)
-
\hbar
\left(
\phi_L[t_i]+
\dot{\phi}_L[t_i]
\frac{1-\eta_S[t_f, t_i]}{2}
(t_f-t_i)
\right)
&
\mathcal{T} = g \rightarrow e
\\
\frac{\left(\hbar \mathbf{k}\right)^2}{8m}
\left(\left(\eta_C[t_f, t_i]\right)^2 - 1\right)
\left(t_f-t_i\right)
-
\hbar
\left(
\dot{\phi}_L[t_i]
\frac{1-\eta_C[t_f, t_i]}{2}
(t_f-t_i)
\right)
&
\mathcal{T} = e \rightarrow e
\end{matrix}
\right.
\end{equation}

which gives us the correct clock contribution to the overall phase shift to first order in the pulse duration $\left(t_f-t_i\right)$. Eq. \eqref{eq:appendix_Sclock} is Eq.\eqref{eq:Sclock_equation_1} of the main text.

\section{
Phase shifts at Second Order in the Pulse Duration for a Spatially Dependent Potential
}\label{sec:second_order_in_epsilon_computation}

In this appendix section, we outline an approach to computing phase shifts to second order in the pulse duration, assuming square pulses. The objective of this section is to indicate that the same general method of Appendix \ref{sec:more_details_calculation_rules} can be extended to capture higher-order finite-pulse corrections, but we will not present derivations with the same level of physical generality as the first-order calculation of Appendix~\ref{sec:more_details_calculation_rules}. In this section, we restrict our attention to square pulses, rather than arbitrary pulse shapes, we neglect the time dependence of the external potential, and we neglect rotation effects. Extending the method to arbitrary pulse shapes is possible, but would require more careful treatment than we give here.

We consider a lab-frame Hamiltonian of the form

\begin{equation}\label{eq:lab_frame_hamiltonian_second_order}
\hat{H}_{\text{lab}} = \begin{pmatrix}
\frac{\hat{\mathbf{p}}^2}{2m} + V[\hat{\mathbf{r}}]
&
\frac{\hbar}{2} \Omega e^{-i \mathbf{k}\cdot\hat{\mathbf{r}}} e^{i\phi_L[t]}
\\
\frac{\hbar}{2} \Omega e^{i \mathbf{k}\cdot \hat{\mathbf{r}}} e^{-i\phi_L[t]}
&
\frac{\hat{\mathbf{p}}^2}{2m} + V[\hat{\mathbf{r}}]
\end{pmatrix}
\end{equation}

where the Rabi frequency $\Omega$ is taken to be constant in time for each pulse, or piecewise constant over the full interferometer sequence.

We start by transforming the Hamiltonian into the `r+b' frame, with $\boldsymbol{\xi}_b = \xi_r = 0$, but now with a constant Rabi frequency, $\Omega[t] = \Omega$. For simplicity, we take the laser phase to vary linearly in time, at some fixed detuning $\delta$,

\begin{equation}
\phi_L[t] = \delta ~ t
\end{equation}

so that the diagonal component of the Hamiltonian in the `r+b' frame is independent of time. In this case, we can define the frame transformation variables

\begin{equation}\label{eq:appendix_second_order_Qr&b}
\hat{Q}_{\text{r+b}}[t]= 
\hat{Q}_{k^2}[t]
\hat{Q}_r[t]
\hat{Q}_b
\end{equation}

with

\begin{equation}
\begin{split}
\hat{Q}_b &= 
\begin{pmatrix}
e^{i \frac{1}{2}\mathbf{k}\cdot \hat{\mathbf{r}}} & 0 \\
0 & e^{-i \frac{1}{2}\mathbf{k}\cdot \hat{\mathbf{r}}}
\end{pmatrix}
\\
\hat{Q}_r[t] &= 
\begin{pmatrix}
e^{-i \frac{1}{2}\delta t} & 0 \\
0 & e^{i \frac{1}{2}\delta t}
\end{pmatrix}
\\
\hat{Q}_{k^2}[t] &= 
\begin{pmatrix}
e^{i \frac{\hbar}{8m}\mathbf{k}^2 t} & 0 \\
0 & e^{i \frac{\hbar}{8m}\mathbf{k}^2 t}
\end{pmatrix}
\end{split}
\end{equation}

where we have included another frame transformation term $\hat{Q}_{k^2}[t]$ for simplicity, which just removes the term $\propto \mathbf{k}^2$, common to both diagonal matrix elements. Our hamiltonian in this new frame can be written as

\begin{equation}\label{eq:H_r+b_Appendix_second_order}
\hat{H}_{\text{r+b}} = \begin{pmatrix}
\hat{P}_1
&
\frac{\hbar}{2} \Omega
\\
\frac{\hbar}{2} \Omega
&
\hat{P}_2
\end{pmatrix}
\end{equation}

which is constant in time, with

\begin{equation}\label{eq:P1_P2_expression_appendix_second_order}
\begin{split}
\hat{P}_1 & = \frac{\hat{\mathbf{p}}^2}{2m}-\frac{\hbar}{2m}\mathbf{k}\cdot\hat{\mathbf{p}} 
+ V\left[\hat{\mathbf{r}}\right] + \frac{\hbar}{2}\delta
\\
\hat{P}_2 & = \frac{\hat{\mathbf{p}}^2}{2m} + \frac{\hbar}{2m}\mathbf{k}\cdot\hat{\mathbf{p}}
+ V\left[\hat{\mathbf{r}}\right] - \frac{\hbar}{2}\delta
\end{split}
\end{equation}

As before, we will solve for the time evolution operator of this Hamiltonian in the `rotated and boosted' frame perturbatively in the diagonal elements, where

\begin{equation}
\hat{H}_{\text{r+b}} = \hat{H}_{OD} + \epsilon \hat{H}_{D}
\end{equation}

and

\begin{equation}
\hat{H}_{OD} = \begin{pmatrix}
0
&
\frac{\hbar}{2}\Omega
\\
\frac{\hbar}{2}\Omega
 & 0
\end{pmatrix}
\end{equation}

\begin{equation}
\hat{H}_{\text{D}} =
\begin{pmatrix}
\hat{P}_1 & 0
\\
0 & \hat{P}_2
\end{pmatrix}
\end{equation}

We will use some of the same approach to perturbatively computing the time evolution operator as in previous sections, but with a constant Rabi frequency $\Omega[t] = \Omega$, for which the time evolution operator can be written as a function of the pulse duration

\begin{equation}
\tau = t_f-t_i
\end{equation}

The zeroth order solution to the time evolution operator can be written as

\begin{equation}
\hat{U}^{(0)}[\tau] = \begin{pmatrix}
\cos\left[\frac{1}{2}\Omega \tau \right] & -i  \sin\left[\frac{1}{2}\Omega \tau\right]\\
-i \sin\left[\frac{1}{2}\Omega \tau\right] & \cos\left[\frac{1}{2}\Omega \tau \right]
\end{pmatrix}
\end{equation}

and we can use Eqs. \eqref{eq:appendix_U_expansion_1} and \eqref{eq:appendix_Un_integral} to write out the time evolution operator to second order in $\epsilon$ as

\begin{equation}\label{eq:appendix_second_order_time_evolution_operator}
\begin{split}
\hat{U}[\tau] =
\hat{U}^{(0)}[\tau] & + 
\left(\!-\frac{i}{\hbar}\epsilon\right)\!
\int_{t_i}^{t_f} \!\!dt_1 \; \hat{U}^{(0)}[t_f-t_1] \hat{H}_{\text{D}} \hat{U}^{(0)}[t_1-t_i]
\\
&
+
\left(\!-\frac{i}{\hbar}\epsilon \right)^2\!\!
\int_{t_i}^{t_f} \!\!dt_2 
\!\!
\int_{t_i}^{t_2} \!\! dt_1 
\; \hat{U}^{(0)}[t_f-t_2] \hat{H}_{\text{D}} \hat{U}^{(0)}[t_2-t_1] \hat{H}_{\text{D}} \hat{U}^{(0)}[t_1-t_i]
\\
&
+ \mathcal{O}[\epsilon^3]
\end{split}
\end{equation}

If we take the pulse area to be $\pi a$, so that $a=1$ corresponds to a mirror pulse, and $a=1/2$ corresponds to a beamsplitter pulse, and $\Omega = \pi a/\tau$, then for this time-independent Hamiltonian in the `r+b' frame, the order in $\epsilon$ is also the order in $\tau$. We therefore drop the $\epsilon$ designation and instead keep track of the expansion order directly in $\tau$. Evaluating the integrals of Eq.\eqref{eq:appendix_second_order_time_evolution_operator}, taking care to preserve operator ordering, the time-evolution operator takes the form

\begin{equation}
\hat{U}_{\text{r+b}}[\tau] = \begin{pmatrix}
\left(\hat{U}_{g \rightarrow g}\right)_{\text{r+b}}[\tau] & \left(\hat{U}_{e \rightarrow g}\right)_{\text{r+b}}[\tau]
\\
\left(\hat{U}_{g \rightarrow e}\right)_{\text{r+b}}[\tau] & \left(\hat{U}_{e \rightarrow e}\right)_{\text{r+b}}[\tau]
\end{pmatrix}
\end{equation}

where

\begin{equation}\label{eq:appendix_U_second_order_in_tau}
\begin{split}
& \left(\hat{U}_{g \rightarrow g}\right)_{\text{r+b}}[\tau]
=
\left(
1 - \frac{i\left(\hat{P}_1 \!+\! \hat{P}_2\right)\tau}{2\hbar}
-\frac{\left(\hat{P}_1 \!+\! \hat{P}_2\right)\left(\hat{P}_1 \!+\! \hat{P}_2\right)\tau^2}{8 \hbar^2}
\right)
\cos\left[
\frac{a\pi}{2}
\right]
+
\left(
-\frac{i\left(\hat{P}_1 \!-\! \hat{P}_2\right)\tau}{a\pi\hbar}
+ \frac{\hat{Y}_{1, 1} \tau^2}{4 a \pi \hbar^2}
\right)
\sin\left[\frac{a\pi}{2}\right]
\\
&
\left(\hat{U}_{e \rightarrow g}\right)_{\text{r+b}}[\tau] = 
-i
\left(
\!\!
\left(
\frac{\hat{Y}_{2, 1} \tau^2}{4 a \pi \hbar^2}
\right)
\cos\left[
\frac{a\pi}{2}
\right]
+
\left(
1 \!-\! \frac{i\left(\hat{P}_1 \!+\! \hat{P}_2\right)\tau}{2\hbar}
\!-\!
\left(
\frac{\left(\hat{P}_1 \!+\! \hat{P}_2\right)\left(\hat{P}_1 \!+\! \hat{P}_2\right)\tau^2}{8}
+\frac{\hat{Y}_{2, 1}}{2 \pi^2 a^2}
\right)
\frac{\tau^2}{\hbar^2}
\right)
\sin\left[\frac{a\pi}{2}\right]
\right)
\\
&
\left(\hat{U}_{g \rightarrow e}\right)_{\text{r+b}}[\tau] = 
-i 
\left(
\!\!
\left(
\frac{\hat{Y}_{1, 2} \tau^2}{4 a \pi \hbar^2}
\right)
\cos\left[
\frac{a\pi}{2}
\right]
+
\left(
1 \!-\! \frac{i\left(\hat{P}_1 \!+\! \hat{P}_2\right)\tau}{2\hbar}
\!-\!
\left(
\frac{\left(\hat{P}_1 \!+\! \hat{P}_2\right)\left(\hat{P}_1 \!+\! \hat{P}_2\right)\tau^2}{8}
+\frac{\hat{Y}_{1, 2}}{2 \pi^2 a^2}
\right)
\frac{\tau^2}{\hbar^2}
\right)
\sin\left[\frac{a\pi}{2}\right]
\right)
\\
&
\left(\hat{U}_{e \rightarrow e}\right)_{\text{r+b}}[\tau]
= \left(
1 - \frac{i\left(\hat{P}_1 \!+\! \hat{P}_2\right)\tau}{2\hbar}
-\frac{\left(\hat{P}_1 \!+\! \hat{P}_2\right)\left(\hat{P}_1 \!+\! \hat{P}_2\right)\tau^2}{8 \hbar^2}
\right)
\cos\left[
\frac{a\pi}{2}
\right]
+
\left(
\frac{i\left(\hat{P}_1 \!-\! \hat{P}_2\right)\tau}{a\pi\hbar}
+ \frac{\hat{Y}_{2, 2} \tau^2}{4 a \pi \hbar^2}
\right)
\sin\left[\frac{a\pi}{2}\right]
\end{split}
\end{equation}

and

\begin{equation}
\hat{Y}_{i, j} = 
\left(\hat{P}_1 + \hat{P}_2\right)
\left(\hat{P}_1 + \hat{P}_2\right)
- 4 \hat{P}_i \cdot \hat{P}_j
\end{equation}

\noindent
Where we have neglected the third order contributions in $\tau$. We can use the commutation relations associated with position and momentum operators to simplify

\begin{equation}
\begin{split}
\hat{Y}_{1, 1} &= 
\left(\frac{\hbar}{m}\mathbf{k}\cdot \hat{\mathbf{p}} - \hbar \delta \right)
\left(\frac{2\hat{\mathbf{p}}^2}{m} - \frac{\hbar}{m}\mathbf{k}\cdot\hat{\mathbf{p}} + \hbar \delta \right)
-4 \hbar \delta V[\hat{\mathbf{r}}]
+\frac{2 \hbar}{m}
\left(
\left(\mathbf{k}\cdot\hat{\mathbf{p}}\right)V[\hat{\mathbf{r}}]
+
V[\hat{\mathbf{r}}]\left(\mathbf{k}\cdot\hat{\mathbf{p}}\right)
\right)
\\
\hat{Y}_{2, 1} &= 
\left(
\frac{\hbar}{m}\mathbf{k}\cdot\hat{\mathbf{p}} - \hbar \delta
\right)^2
+ i 2 \hbar \left(\frac{\hbar}{m}\mathbf{k}\cdot\nabla\right)V[\hat{\mathbf{r}}]
\\
\hat{Y}_{1, 2} &= 
\left(
\frac{\hbar}{m}\mathbf{k}\cdot\hat{\mathbf{p}} - \hbar \delta
\right)^2
- i 2 \hbar \left(\frac{\hbar}{m}\mathbf{k}\cdot\nabla\right)V[\hat{\mathbf{r}}]
\\
\hat{Y}_{2, 2} &= 
\left(\frac{\hbar}{m}\mathbf{k}\cdot \hat{\mathbf{p}} - \hbar \delta \right)
\left(-\frac{2\hat{\mathbf{p}}^2}{m} - \frac{\hbar}{m}\mathbf{k}\cdot\hat{\mathbf{p}} + \hbar \delta \right)
+4 \hbar \delta V[\hat{\mathbf{r}}]
-\frac{2 \hbar}{m}
\left(
\left(\mathbf{k}\cdot\hat{\mathbf{p}}\right)V[\hat{\mathbf{r}}]
+
V[\hat{\mathbf{r}}]\left(\mathbf{k}\cdot\hat{\mathbf{p}}\right)
\right)
\end{split}
\end{equation}

Exponentiating, and expressing the $\hat{P}_i$ and $\hat{Y}_{i,j}$ terms in terms of position and momentum operators, we arrive at

\begin{equation}\label{eq:appendix_U_second_order_in_epsilon_exponentiated}
\begin{split}
\left(\hat{U}_{g \rightarrow g}\right)_{\text{r+b}}[\tau] &= \cos\left[\frac{a\pi}{2}\right]
\underbrace{
\exp\left[\eta_{i \rightarrow i}[a]\left(\frac{\hbar}{m}\mathbf{k}\cdot\hat{\mathbf{p}} - \hbar \delta\right)^2\frac{\tau^2}{\hbar^2}
\right]
}_{
\substack{\text{finite pulse corrections}\\\text{to the population}}
}
\underbrace{
\exp\left[-i\frac{\eta[a]}{a\pi}\delta \; \tau-\frac{i}{\hbar}
\left(\frac{\hat{\mathbf{p}}^2}{2m} + V[\hat{\mathbf{r}}] - \frac{\eta[a]}{a\pi}\frac{\hbar}{m}\mathbf{k}\cdot\hat{\mathbf{p}}\right)\tau
\right]
}_{
\substack{\text{finite pulse corrections}\\\text{to the phase}}
}
\\
\left(\hat{U}_{e \rightarrow g}\right)_{\text{r+b}}[\tau] &= -i 
\sin\left[\frac{a\pi}{2}\right]
\underbrace{
\exp\left[-\eta_{i \rightarrow j}[a] \left(\frac{\hbar}{m} \mathbf{k}\cdot\hat{\mathbf{p}} - \hbar \delta \right)^2\frac{\tau^2}{\hbar^2}
\right]
}_{
\substack{\text{finite pulse corrections}\\\text{to the population}}
}
\underbrace{
\exp\left[-\frac{i}{\hbar}
\left(
\frac{\hat{\mathbf{p}}^2}{2m} + V[\hat{\mathbf{r}}] + 2\eta_{i \rightarrow j}[a] \frac{\hbar}{m}\mathbf{k}\cdot\nabla V[\hat{\mathbf{r}}]
\tau
\right)\tau
\right]
}_{
\substack{\text{finite pulse corrections}\\\text{to the phase}}
}
\\
\left(\hat{U}_{g \rightarrow e}\right)_{\text{r+b}}[\tau] &= -i 
\sin\left[\frac{a\pi}{2}\right]
\underbrace{
\exp\left[
-\eta_{i \rightarrow j}[a] \left(\frac{\hbar}{m} \mathbf{k}\cdot\hat{\mathbf{p}} - \hbar \delta \right)^2\frac{\tau^2}{\hbar^2}
\right]
}_{
\substack{\text{finite pulse corrections}\\\text{to the population}}
}
\underbrace{
\exp\left[-\frac{i}{\hbar}
\left(
\frac{\hat{\mathbf{p}}^2}{2m} + V[\hat{\mathbf{r}}] - 2\eta_{i \rightarrow j}[a] \frac{\hbar}{m}\mathbf{k}\cdot\nabla V[\hat{\mathbf{r}}]
\tau
\right)\tau
\right]
}_{
\substack{\text{finite pulse corrections}\\\text{to the phase}}
}
\\
\left(\hat{U}_{e \rightarrow e}\right)_{\text{r+b}}[\tau]&= \cos\left[\frac{a\pi}{2}\right]
\underbrace{
\exp\left[\eta_{i \rightarrow i}[a]\left(\frac{\hbar}{m}\mathbf{k}\cdot\hat{\mathbf{p}} - \hbar \delta\right)^2\frac{\tau^2}{\hbar^2}
\right]
}_{
\substack{\text{finite pulse corrections}\\\text{to the population}}
}
\underbrace{
\exp\left[
i\frac{\eta[a]}{a\pi}\delta \; \tau
-\frac{i}{\hbar}
\left(\frac{\hat{\mathbf{p}}^2}{2m} + V[\hat{\mathbf{r}}] + \frac{\eta[a]}{a\pi}\frac{\hbar}{m}\mathbf{k}\cdot\hat{\mathbf{p}}\right)\tau
\right]
}_{
\substack{\text{finite pulse corrections}\\\text{to the phase}}
}
\end{split}
\end{equation}

\noindent
with

\begin{equation}\label{eq:appendix_second_order_eta_functions}
\begin{split}
\eta[a] &= \frac{\sin\left[\frac{a \pi}{2}\right]}{\cos\left[\frac{a\pi}{2}\right]}
\\
\eta_{i \rightarrow i}[a] &= \frac{\left(2\eta- a\pi\right)\eta[a]}{4\pi^2a^2}
\\
\eta_{i \rightarrow j}[a] &= \frac{1}{4 a^2 \pi^2}\left(2-\frac{a \pi}{\eta[a]}\right)
\end{split}
\end{equation}

\noindent
so that Eq. \eqref{eq:appendix_U_second_order_in_epsilon_exponentiated} agrees with Eq. \eqref{eq:appendix_U_second_order_in_tau} up to second order in $\tau$.

In this section, we will neglect the real-valued terms that correct the amplitude of the wavefunction, retaining only the terms that modify its phase. In the full quantum treatment, these amplitude corrections describe deformation of the wavepacket. In the semiclassical picture, they can be interpreted as a manifestation of velocity selectivity, with longer pulse durations $\tau$ (i.e. smaller Rabi frequencies $\Omega$), giving rise to increasingly narrow velocity selection. It is possible to capture these amplitude effects within the semiclassical formalism by allowing the semiclassical trajectories ($\mathbf{r}_j[t]$) to become complex-valued, with the imaginary part of a trajectory encoding the inefficiency of population transfer due to an off-resonant pulse, but we leave a more complete exploration of this to future work. Ignoring these amplitude, or wavepacket-deformation, terms for now, the time-evolution operators above can be expressed in terms of time-independent effective semiclassical Hamiltonians in the `r+b' frame,

\begin{equation}
\begin{split}
\left(\hat{U}_{g \rightarrow g}\right)_{\text{r+b}}[\tau] &= \cos\left[\frac{a\pi}{2}\right]
\exp\left[-\frac{i}{\hbar}
\left(\hat{H}_{g \rightarrow g}\right)_{\text{r+b}}
\tau
\right]
\\
\left(\hat{U}_{e \rightarrow g}\right)_{\text{r+b}}[\tau] &= -i 
\sin\left[\frac{a\pi}{2}\right]
\exp\left[-\frac{i}{\hbar}
\left(\hat{H}_{e \rightarrow g}\right)_{\text{r+b}}
\tau
\right]
\\
\left(\hat{U}_{g \rightarrow e}\right)_{\text{r+b}}[\tau] &= -i 
\sin\left[\frac{a\pi}{2}\right]
\exp\left[-\frac{i}{\hbar}
\left(\hat{H}_{g \rightarrow e}\right)_{\text{r+b}}
\tau
\right]
\\
\left(\hat{U}_{e \rightarrow e}\right)_{\text{r+b}}[\tau]&= \cos\left[\frac{a\pi}{2}\right]
\exp\left[-\frac{i}{\hbar}
\left(\hat{H}_{e \rightarrow e}\right)_{\text{r+b}}
\tau
\right]
\end{split}
\end{equation}

with

\begin{equation}
\begin{split}
\left(\hat{H}_{g \rightarrow g}\right)_{\text{r+b}} &= 
\frac{\hat{\mathbf{p}}^2}{2m} + V[\hat{\mathbf{r}}] - \frac{\eta[a]}{a\pi}\frac{\hbar}{m}\mathbf{k}\cdot\hat{\mathbf{p}}
+\hbar\frac{\eta[a]}{a\pi}\delta
\\
\left(\hat{H}_{e \rightarrow g}\right)_{\text{r+b}}  &= 
\frac{\hat{\mathbf{p}}^2}{2m} + V[\hat{\mathbf{r}}] + 2\eta_{i \rightarrow j}[a] \frac{\hbar}{m}\mathbf{k}\cdot\nabla V[\hat{\mathbf{r}}]
\tau
\\
\left(\hat{H}_{g \rightarrow e}\right)_{\text{r+b}}  &= 
\frac{\hat{\mathbf{p}}^2}{2m} + V[\hat{\mathbf{r}}] - 2\eta_{i \rightarrow j}[a] \frac{\hbar}{m}\mathbf{k}\cdot\nabla V[\hat{\mathbf{r}}]
\tau
\\
\left(\hat{H}_{e \rightarrow e}\right)_{\text{r+b}} &=
\frac{\hat{\mathbf{p}}^2}{2m} + V[\hat{\mathbf{r}}] + \frac{\eta[a]}{a\pi}\frac{\hbar}{m}\mathbf{k}\cdot\hat{\mathbf{p}}
-\hbar\frac{\eta[a]}{a\pi}\delta 
\end{split}
\end{equation}

We treat the effective Hamiltonians under which these four time-evolution operators evolve in the `r+b' frame as constant in time, where the form of the Hamiltonian depend on the pulse duration through second-order contributions. This is similar in spirit to the first-order approach described in \ref{sec:appendix_simplifying_first_order_Ci_and_Ji}, but it is not the only way to compute finite pulse corrections to second order in the pulse duration. Treating the effective hamiltonian as constant in time allows us to directly relate the time-evolution operator $(\hat{U}_{\mathcal{T}})_{\text{r+b}}[\tau]$ to evolution under an effective Hamiltonian $(\hat{H}_{\mathcal{T}})_{\text{r+b}}$, without needing to invoke the time-ordering operator $\mathcal{T}$ in

\begin{equation}\label{eq:appendix_full_time_evolution_operator}
U[t_f, t_i] = \mathcal{T}\left[\exp\left[-\frac{i}{\hbar}\int_{t_i}^{t_f} \hat{H}_{\text{r+b}}[t]\,dt\right]\right]
\end{equation}

where $\mathcal{T}[\hat{O}]$ is the time ordering operator. Relating $\hat{U}$ to $\hat{H}$ would require more care if, for example, $V[\mathbf{r}]$ or $\phi_L[t]$ had arbitrary time dependence, but for purpose of demonstrating that the general approach developed here extends to second order in the pulse duration, we take the effective Hamiltonian to be constant in time. We leave the more general case of a time-dependent effective Hamiltonian at second order to future work.

We now transform back into the lab frame using Eq.~\eqref{eq:appendix_transformation_back_into_lab_frame}, with the transformation operator $Q_{\text{r+b}}[t]$ given in Eq.~\eqref{eq:appendix_second_order_Qr&b}.

\begin{equation}
\hat{U}_{\text{lab}}[\tau] = 
\left(\hat{Q}_{\text{r+b}}[t_f]\right)^{\dagger}
\hat{U}_{\text{r+b}}[\tau]
\hat{Q}_{\text{r+b}}[t_i]
\end{equation}

Now that we have transformed back into the lab frame, where the Hamiltonian has explicit time dependence through the $\hat{Q}_b$ and $\hat{Q}_r$ operators, the time-evolution operator can no longer be written purely in terms of the elapsed time $\tau$, and must instead be expressed in terms of $t_i$ and $t_f$ individually. After performing this frame transformation, we arrive at a lab-frame time-evolution operator of the form

\begin{equation}
\hat{U}_{\text{lab}}[t_f, t_i] = \begin{pmatrix}
\left(\hat{U}_{g \rightarrow g}\right)_{\text{lab}}[t_f, t_i] & \left(\hat{U}_{e \rightarrow g}\right)_{\text{lab}}[t_f, t_i]
\\
\left(\hat{U}_{g \rightarrow e}\right)_{\text{lab}}[t_f, t_i] & \left(\hat{U}_{e \rightarrow e}\right)_{\text{lab}}[t_f, t_i]
\end{pmatrix}
\end{equation}

where

\begin{equation}\label{eq:appendix_second_order_transfer_channel_operator}
\begin{split}
\left(\hat{U}_{g \rightarrow g}\right)_{\text{lab}}[t_f, t_i] &= \cos\left[\frac{a\pi}{2}\right]
\exp\left[-i \frac{\hbar}{8m}\mathbf{k}^2 \left(t_f-t_i\right)\right]
\exp\left[i\frac{1}{2}\delta \left(t_f-t_i\right)\right]
\\
&
\;\;\;\;\;\;\;\;\;\;\;\;\;\;\;\;\;\;\;\;\;\;\;\;\;\;\;\;\;\;\;\;
\times
\exp\left[-i\frac{1}{2}\mathbf{k}\cdot \hat{\mathbf{r}}\right]
\exp\left[-\frac{i}{\hbar}
\left(\hat{H}_{g \rightarrow g}\right)_{\text{r+b}}(t_f - t_i)
\right]
\exp\left[i\frac{1}{2}\mathbf{k}\cdot \hat{\mathbf{r}}\right]
\\
\left(\hat{U}_{e \rightarrow g}\right)_{\text{lab}}[t_f, t_i] &= -i 
\sin\left[\frac{a\pi}{2}\right]
\exp\left[-i \frac{\hbar}{8m}\mathbf{k}^2 \left(t_f-t_i\right)\right]
\exp\left[i\frac{1}{2}\delta\left(t_i+t_f\right)\right]
\\
&
\;\;\;\;\;\;\;\;\;\;\;\;\;\;\;\;\;\;\;\;\;\;\;\;\;\;\;\;\;\;\;\;
\times
\exp\left[-i\frac{1}{2}\mathbf{k}\cdot \hat{\mathbf{r}}\right]
\exp\left[-\frac{i}{\hbar}
\left(\hat{H}_{e \rightarrow g}\right)_{\text{r+b}}(t_f - t_i)
\right]
\exp\left[-i\frac{1}{2}\mathbf{k}\cdot \hat{\mathbf{r}}\right]
\\
\left(\hat{U}_{g \rightarrow e}\right)_{\text{lab}}[t_f, t_i] &= -i 
\sin\left[\frac{a\pi}{2}\right]
\exp\left[-i \frac{\hbar}{8m}\mathbf{k}^2 \left(t_f-t_i\right)\right]
\exp\left[-i\frac{1}{2}\delta\left(t_i+t_f\right)\right]
\\
&
\;\;\;\;\;\;\;\;\;\;\;\;\;\;\;\;\;\;\;\;\;\;\;\;\;\;\;\;\;\;\;\;
\times
\exp\left[i\frac{1}{2}\mathbf{k}\cdot \hat{\mathbf{r}}\right]
\exp\left[-\frac{i}{\hbar}
\left(\hat{H}_{g \rightarrow e}\right)_{\text{r+b}}(t_f - t_i)
\right]
\exp\left[i\frac{1}{2}\mathbf{k}\cdot \hat{\mathbf{r}}\right]
\\
\left(\hat{U}_{e \rightarrow e}\right)_{\text{lab}}[t_f, t_i] &= \cos\left[\frac{a\pi}{2}\right]
\exp\left[-i \frac{\hbar}{8m}\mathbf{k}^2 \left(t_f-t_i\right)\right]
\exp\left[-i\frac{1}{2}\delta \left(t_f-t_i\right)\right]
\\
&
\;\;\;\;\;\;\;\;\;\;\;\;\;\;\;\;\;\;\;\;\;\;\;\;\;\;\;\;\;\;\;\;
\times
\exp\left[i\frac{1}{2}\mathbf{k}\cdot \hat{\mathbf{r}}\right]
\exp\left[-\frac{i}{\hbar}
\left(\hat{H}_{e \rightarrow e}\right)_{\text{r+b}}(t_f - t_i)
\right]
\exp\left[-i\frac{1}{2}\mathbf{k}\cdot \hat{\mathbf{r}}\right]
\end{split}
\end{equation}

As with the first-order terms, we account for the $e^{\pm i\frac{1}{2}\mathbf{k}\cdot\hat{\mathbf{r}}}$ kick operators in Eq.~\eqref{eq:appendix_second_order_transfer_channel_operator} by adding delta-function kicks to the effective Hamiltonian at times $t_i$ and $t_f$ (Eq.~\eqref{eq:appendix_hamiltonian_delta_trick}), so that the time evolution operator elements in the lab frame can be written as

\begin{equation}\label{eq:appendix_lab_frame_time_evolution_elements_second_order}
\begin{split}
\left(\hat{U}_{g\rightarrow g}\right)_{\text{lab}}[t_f, t_i] &= \cos\left[
\frac{a \pi}{2}
\right]
\mathcal{T}\left[
\exp\left[-\frac{i}{\hbar}\int_{t_i}^{t_f}\left(\hat{H}_{g \rightarrow g}[t_1]\right)_{\text{lab}} dt_1\right]
\right]
+ \mathcal{O}\left[\tau^3\right]
\\
\left(\hat{U}_{e \rightarrow g}\right)_{\text{lab}}[t_f, t_i] &= -i \sin\left[
\frac{a\pi}{2}
\right]
\mathcal{T}\left[
\exp\left[-\frac{i}{\hbar}\int_{t_i}^{t_f}\left(\hat{H}_{e \rightarrow g}[t_1]\right)_{\text{lab}} dt_1\right]
\right]
+ \mathcal{O}\left[\tau^3\right]
\\
\left(\hat{U}_{g \rightarrow e}\right)_{\text{lab}}[t_f, t_i] &= -i \sin\left[
\frac{a \pi}{2}
\right]
\mathcal{T}\left[
\exp\left[-\frac{i}{\hbar}\int_{t_i}^{t_f}\left(\hat{H}_{g \rightarrow e}[t_1]\right)_{\text{lab}} dt_1\right]
\right]
+ \mathcal{O}\left[\tau^3\right]
\\
\left(\hat{U}_{e \rightarrow e}\right)_{\text{lab}}[t_f, t_i] &=\cos\left[
\frac{a \pi}{2}
\right]
\mathcal{T}\left[
\exp\left[-\frac{i}{\hbar}\int_{t_i}^{t_f}\left(\hat{H}_{e \rightarrow e}[t_1]\right)_{\text{lab}} dt_1\right]
\right]
+ \mathcal{O}\left[\tau^3\right]
\end{split}
\end{equation}

with

\begin{equation}\label{eq:appendix_lab_frame_H_elements_second_order}
\left(\hat{H}_{\mathcal{T}}[t]\right)_{\text{lab}} = 
\frac{\hat{\mathbf{p}}^2}{2m} + V\left[\hat{\mathbf{r}}\right]
+
\tilde{\mathbf{F}}\left[\mathbf{k}, \mathcal{T}, t_f, t_i, t\right]\cdot \hat{\mathbf{p}}
-m \tilde{\mathbf{J}}\left[\mathbf{k}, \mathcal{T}, t_f, t_i, t\right]\cdot \hat{\mathbf{r}}
+ \tilde{C}[\mathbf{k}, \mathcal{T}, t_f, t_i, t]
- \mathbf{G}[\mathbf{k}, \mathcal{T}, t_f, t_i, t]\cdot \nabla V[\mathbf{r}]
\end{equation}

where

\begin{equation}\label{eq:appendix_F_tilde_equation_second_order_1}
\tilde{\mathbf{F}}\left[\mathbf{k}, \mathcal{T}, t_f, t_i, t\right] =
\frac{\hbar}{2m}\mathbf{k}
\left\{
\begin{matrix}
-\frac{2\eta[a]}{a \pi}
&
\mathcal{T} = \text{g}\rightarrow\text{g}
\\
0
&
\mathcal{T} = \text{e}\rightarrow\text{g}
\\
0
&
\mathcal{T} = \text{g}\rightarrow\text{e}
\\
\frac{2\eta[a]}{a \pi}
&
\mathcal{T} = \text{e}\rightarrow\text{e}
\end{matrix}
\right.
\end{equation}

\begin{equation}
\tilde{\mathbf{J}}\left[\mathbf{k}, \mathcal{T}, t_f, t_i, t\right] =
\frac{\hbar}{2m}\mathbf{k}
\left\{
\begin{matrix}
-\delta[t-t_f]
+\delta[t-t_i]
&
\mathcal{T} = \text{g}\rightarrow\text{g}
\\
-\delta[t-t_f]
-\delta[t-t_i]
&
\mathcal{T} = \text{e}\rightarrow\text{g}
\\
\delta[t-t_f]
+\delta[t-t_i]
&
\mathcal{T} = \text{g}\rightarrow\text{e}
\\
\delta[t-t_f]
-\delta[t-t_i]
&
\mathcal{T} = \text{e}\rightarrow\text{e}
\end{matrix}
\right.
\end{equation}

\begin{equation}
\tilde{\mathbf{C}}\left[\mathbf{k}, \mathcal{T}, t_f, t_i, t\right] =
\frac{\left(\hbar \mathbf{k} \right)^2}{8m}
+
\left\{
\begin{matrix}
\left(\frac{\eta[a]}{a \pi} - \frac{1}{2}\right)\hbar \delta
&
\mathcal{T} = \text{g}\rightarrow\text{g}
\\
-\frac{1}{2} \frac{t_f+t_i}{t_f-t_i} \hbar \delta
&
\mathcal{T} = \text{e}\rightarrow\text{g}
\\
\frac{1}{2} \frac{t_f+t_i}{t_f-t_i} \hbar \delta
&
\mathcal{T} = \text{g}\rightarrow\text{e}
\\
-\left(\frac{\eta[a]}{a \pi} - \frac{1}{2}\right)\hbar \delta
&
\mathcal{T} = \text{e}\rightarrow\text{e}
\end{matrix}
\right.
\end{equation}

\begin{equation}
\mathbf{G}[\mathbf{k}, \mathcal{T}, t_f, t_i, t] = 
\frac{\hbar}{m}\mathbf{k}
\left\{
\begin{matrix}
0 & \mathcal{T} = \text{g}\rightarrow\text{g}
\\
-2\eta_{i\rightarrow j}[a] (t_f-t_i) & \mathcal{T} = \text{e}\rightarrow\text{g}
\\
2\eta_{i\rightarrow j}[a] (t_f-t_i) & \mathcal{T} = \text{g}\rightarrow\text{e}
\\
0 & \mathcal{T} = \text{e}\rightarrow\text{e}
\end{matrix}
\right.
\end{equation}

so that the effective Hamiltonian under which a single interferometer arm $j$ evolves is, to second order in the pulse duration,

\begin{equation}
H_j[\mathbf{r}, \mathbf{p}, t] = \frac{\mathbf{p}^2}{2m} + V[\mathbf{r}] + \tilde{\mathbf{F}}_j[t] \cdot \mathbf{p} - m \tilde{\mathbf{J}}_j[t] \cdot \mathbf{r}
+ \tilde{C}_j[t]
- \mathbf{G}_j[t]\cdot \nabla V[\mathbf{r}]
\end{equation}

where

\begin{equation}
\tilde{\mathbf{F}}_j[t] = \sum_{n=1}^{N_j}
\Pi\left[t ; t_{j, n}^{\text{end}}, t_{j, n}^{\text{start}}\right]
\tilde{\mathbf{F}}\left[\mathbf{k}_{j, n}, \mathcal{T}_{j, n}, t_{j, n}^{\text{end}}, t_{j, n}^{\text{start}}, t\right]
\end{equation}

\begin{equation}
\tilde{\mathbf{J}}_j[t] = \sum_{n=1}^{N_j}
\Pi\left[t ; t_{j, n}^{\text{end}}, t_{j, n}^{\text{start}}\right]
\tilde{\mathbf{J}}\left[\mathbf{k}_{j, n}, \mathcal{T}_{j, n}, t_{j, n}^{\text{end}}, t_{j, n}^{\text{start}}, t\right]
\end{equation}

\begin{equation}
\tilde{C}_j[t] = \sum_{n=1}^{N_j}
\Pi\left[t ; t_{j, n}^{\text{end}}, t_{j, n}^{\text{start}}\right]
\tilde{C}\left[\mathbf{k}_{j, n}, \mathcal{T}_{j, n}, t_{j, n}^{\text{end}}, t_{j, n}^{\text{start}}, t\right]
\end{equation}

\begin{equation}
G_j[t] = \sum_{n=1}^{N_j}
\Pi\left[t ; t_{j, n}^{\text{end}}, t_{j, n}^{\text{start}}\right]
G\left[\mathbf{k}_{j, n}, \mathcal{T}_{j, n}, t_{j, n}^{\text{end}}, t_{j, n}^{\text{start}}, t\right]
\end{equation}

Performing the usual Legendre transform to convert this effective Hamiltonian into an effective Lagrangian, and applying the same integration-by-parts trick on the $\mathbf{F}\cdot\dot{\mathbf{r}}$ term used in Sec.~\ref{sec:appendix_legendre_transformation_of_Heff_to_Leff}, we arrive at

\begin{equation}\label{eq:appendix_effective_lagrangian_second_order}
L_j[\dot{\mathbf{r}}, \mathbf{r},t] =
\frac{m}{2}\dot{\mathbf{r}}^2 
- V\left[\mathbf{r}\right]
+ m \mathbf{J}_j[t]\cdot \mathbf{r}
+ C_j[t]
+ \mathbf{G}_j[t]\cdot \nabla V[\mathbf{r}]
\end{equation}

with

\begin{equation}
\mathbf{J}_j[t] = 
\tilde{\mathbf{J}}_j[t] + \dot{\tilde{\boldsymbol{F}}}_j[t]
\end{equation}

\begin{equation}
C_j[t] = \frac{m}{2}\tilde{\mathbf{F}}_j[t]^2 - \tilde{C}_j[t]
\end{equation}

so that

\begin{equation}
\mathbf{J}_j[t] = \sum_{n=1}^{N_j}
\Pi\left[t ; t_{j, n}^{\text{end}}, t_{j, n}^{\text{start}}\right]
\mathbf{J}\left[\mathbf{k}_{j, n}, \mathcal{T}_{j, n}, t_{j, n}^{\text{end}}, t_{j, n}^{\text{start}}, t\right]
\end{equation}

\begin{equation}
C_j[t] = \sum_{n=1}^{N_j}
\Pi\left[t ; t_{j, n}^{\text{end}}, t_{j, n}^{\text{start}}\right]
C\left[\mathbf{k}_{j, n}, \mathcal{T}_{j, n}, t_{j, n}^{\text{end}}, t_{j, n}^{\text{start}}, t\right]
\end{equation}

with

\begin{equation}\label{eq:appendix_second_order_J}
\mathbf{J}\left[\mathbf{k}, \mathcal{T}, t_f, t_i, t\right] =
\frac{\hbar}{m}\mathbf{k}
\left\{
\begin{matrix}
\left(\frac{\eta[a]}{a \pi} - \frac{1}{2}\right)\delta[t-t_f]
-\left(\frac{\eta[a]}{a \pi} - \frac{1}{2}\right)\delta[t-t_i]
&
\mathcal{T} = \text{g}\rightarrow\text{g}
\\
-\frac{1}{2}\delta[t-t_f]
-\frac{1}{2}\delta[t-t_i]
&
\mathcal{T} = \text{e}\rightarrow\text{g}
\\
\frac{1}{2}\delta[t-t_f]
+\frac{1}{2}\delta[t-t_i]
&
\mathcal{T} = \text{g}\rightarrow\text{e}
\\
-\left(\frac{\eta[a]}{a \pi} - \frac{1}{2}\right)\delta[t-t_f]
+\left(\frac{\eta[a]}{a \pi} - \frac{1}{2}\right)\delta[t-t_i]
&
\mathcal{T} = \text{e}\rightarrow\text{e}
\end{matrix}
\right.
\end{equation}

\begin{equation}\label{eq:appendix_second_order_C}
\mathbf{C}\left[\mathbf{k}, \mathcal{T}, t_f, t_i, t\right] =
-\frac{\left(\hbar \mathbf{k} \right)^2}{8m}
+
\left\{
\begin{matrix}
\frac{\left(\eta[a] \hbar \mathbf{k}\right)^2}{2 m \left(a \pi \right)^2}-\left(\frac{\eta[a]}{a \pi} - \frac{1}{2}\right)\hbar \delta
&
\mathcal{T} = \text{g}\rightarrow\text{g}
\\
\frac{1}{2} \frac{t_f+t_i}{t_f-t_i} \hbar \delta
&
\mathcal{T} = \text{e}\rightarrow\text{g}
\\
-\frac{1}{2} \frac{t_f+t_i}{t_f-t_i} \hbar \delta
&
\mathcal{T} = \text{g}\rightarrow\text{e}
\\
\frac{\left(\eta[a] \hbar \mathbf{k}\right)^2}{2 m \left(a \pi \right)^2}+\left(\frac{\eta[a]}{a \pi} - \frac{1}{2}\right)\hbar \delta
&
\mathcal{T} = \text{e}\rightarrow\text{e}
\end{matrix}
\right.
\end{equation}

The Lagrangian of Eq.~\eqref{eq:appendix_effective_lagrangian_second_order} is Eq.~\eqref{eq:effective_Li_for_second_order_corrections} of the main text. The functions $\mathbf{J}$ and $C$ of Eqs.~\eqref{eq:appendix_second_order_J} and \eqref{eq:appendix_second_order_C} turn out to be equivalent to the usual functions of Eqs.~\eqref{eq:appendix_J_2} and \eqref{eq:appendix_C_2} for the case of a square pulse and for this particular choice of laser phase, $\phi_L[t] = \delta t$, 
so that Eqs.~\eqref{eq:clock_phase_shift_helper_1}, \eqref{eq:Sclock_equation_1}, and \eqref{eq:DeltaphiA00_simplified_phase_shift} can still be used to compute $\Delta\phi_{\text{clock}}$ and $\Delta\phi^{(0,0)}_{\text{inertial}}$ to second order in the pulse duration, under this constraint on $\phi_L[t]$ and restricting to square pulse shapes.

Since the $\mathbf{G}_j[t]$-dependent term depends on the external potential $V$, this new term modifies the form of $\Delta\phi^{(1,0)}_{\text{inertial}}$. We follow the same procedure as in Sec.~\ref{sec:computing_the_inertial_phase_shift_to_first_order_in_epsilonV_and_epsilonAlpha}, but now including this new second-order $V[\mathbf{r}]$-dependent term as part of the perturbation, with perturbative parameter $\epsilon_V$. Making the same assumption that the unperturbed trajectories overlap in position and velocity, i.e., $\mathbf{r}_1^{(0,0)}[t_F] = \mathbf{r}_2^{(0,0)}[t_F]$ and $\dot{\mathbf{r}}_1^{(0,0)}[t_F] = \dot{\mathbf{r}}_2^{(0,0)}[t_F]$,  $\Delta\phi^{(1,0)}_{\text{inertial}}$ is

\begin{equation}
\Delta\phi^{(1,0)}_{\text{inertial}} = 
-\frac{1}{\hbar}
\!
\int_{t_I}^{t_F}\!\!\! dt 
\bigg(
V\left[\mathbf{r}^{(0,0)}_1[t]\right] - V\left[\mathbf{r}^{(0,0)}_2[t]\right]
\bigg)
+\frac{1}{\hbar}
\!
\int_{t_I}^{t_F}\!\!\! dt \!
\left(
\mathbf{G}_1[t]
\!\cdot\!
\nabla V\!\left[\mathbf{r}^{(0,0)}_1[t]\right]
\!-\!
\mathbf{G}_2[t]
\!\cdot\!
\nabla V\!\left[\mathbf{r}^{(0,0)}_2[t]\right]
\right)
\end{equation}

In the main text, we consider only mirror pulses of duration $\tau_{\pi}$ and beamsplitter pulses of duration $\tau_{\pi}/2$, for which we have $a=1/2$ for beamsplitter pulses, and $a = 1$ for mirror pulses, and referencing Eq. \eqref{eq:appendix_second_order_eta_functions}, we have

In the main text, we consider only mirror pulses of duration $\tau_\pi$ ($a = 1$) and beamsplitter pulses of duration $\tau_\pi/2$ ($a = 1/2$). Referencing Eq.~\eqref{eq:appendix_second_order_eta_functions}, we have

\begin{equation}
\begin{split}
\eta[1/2] &= 1
\\
\eta_{i \rightarrow j}[1/2] &= \frac{4-\pi}{2\pi^2}
\\
\eta_{i \rightarrow j}[1] &= \frac{1}{2\pi^2}
\end{split}
\end{equation}

so that we have

\begin{equation}\label{eq:appendix_G_definition_for_mirror_and_beamsplitter_pulses}
\mathbf{G}[\mathbf{k}, \mathcal{T}, t_f, t_i, t] = 
\frac{\hbar}{m}\mathbf{k}
\left\{
\begin{matrix}
0 & \mathcal{T} = \text{g}\rightarrow\text{g}, \left(t_f-t_i\right) = \tau_{\pi}/2
\\
\frac{4-\pi}{\pi^2} \tau_{\pi/2} & \mathcal{T} = \text{g}\rightarrow\text{e} , \left(t_f-t_i\right) = \tau_{\pi}/2
\\
\frac{1}{\pi^2} \tau_{\pi} & \mathcal{T} = \text{g}\rightarrow\text{e}, \left(t_f-t_i\right) = \tau_{\pi}
\\
-\frac{4-\pi}{\pi^2} \tau_{\pi/2} & \mathcal{T} = \text{e}\rightarrow\text{g}, \left(t_f-t_i\right) = \tau_{\pi}/2
\\
-\frac{1}{\pi^2}  \tau_{\pi} & \mathcal{T} = \text{e}\rightarrow\text{g}, \left(t_f-t_i\right) = \tau_{\pi}
\\
0 & \mathcal{T} = \text{e}\rightarrow\text{e}, \left(t_f-t_i\right) = \tau_{\pi}/2
\end{matrix}
\right.
\end{equation}

Eq. \eqref{eq:appendix_G_definition_for_mirror_and_beamsplitter_pulses} is Eq. \eqref{eq:G_definition_for_mirror_and_beamsplitter_pulses} of the main text.

\section{Details of the Numerical Calculator Used to Validate Certain Phase Shift Terms in Secs. \ref{sec:applications}}\label{sec:wavepacket_calculator_details}

Let us consider the Hamiltonian of Eq. \eqref{eq:lab_frame_hamiltonian_1}, but in only one spatial dimension $z$, and with $V[\hat{\mathbf{r}}, \hat{\mathbf{p}}, t] = m g \hat{z}$.

\begin{equation}
\hat{H}_{\text{lab}} = \begin{pmatrix}
\frac{\hat{p}_z^2}{2m} + m g \hat{z}
&
\frac{\hbar}{2} \Omega[t] e^{-i k_z \hat{z}} e^{i\phi_L[t]}
\\
\frac{\hbar}{2} \Omega[t] e^{i k_z \hat{z}} e^{-i\phi_L[t]}
&
\frac{\hat{p}_z^2}{2m} + m g \hat{z}
\end{pmatrix}
\end{equation}

Transforming into the `r+b' frame with

\begin{equation}
\hat{Q}_{\text{r+b}}[t]= 
\hat{Q}_{k^2}[t]
\hat{Q}_r[t]
\hat{Q}_b
\end{equation}

where

\begin{equation}
\begin{split}
\hat{Q}_{b} &= \begin{pmatrix}
e^{i \frac{1}{2} k_z \hat{z}}
&
0
\\
0
&
e^{-i \frac{1}{2} k_z \hat{z}}
\end{pmatrix}
\\
\hat{Q}_{r}[t] &= \begin{pmatrix}
e^{-i \frac{1}{2} \phi_L[t]}
&
0
\\
0
&
e^{i \frac{1}{2} \phi_L[t]}
\end{pmatrix}
\\
\hat{Q}_{k^2}[t] &= 
\begin{pmatrix}
e^{i \frac{\hbar}{8m}k_z^2 t} & 0 \\
0 & e^{i \frac{\hbar}{8m}k_z^2 t}
\end{pmatrix}
\end{split}
\end{equation}

we have

\begin{equation}
\hat{H}_{\text{r+b}} = \begin{pmatrix}
\frac{\hat{p}_z^2}{2m}-\frac{\hbar}{2m}k_z\hat{p}_z + m g \hat{z} + \frac{\hbar}{2}\dot{\phi}_L[t]
&
\frac{\hbar}{2}\Omega[t]
\\
\frac{\hbar}{2}\Omega[t]
 & \frac{\hat{p}_z^2}{2m} + \frac{\hbar}{2m}k_z\hat{p}_z + m g \hat{z} - \frac{\hbar}{2}\dot{\phi}_L[t]
 \end{pmatrix}
\end{equation}

The Hamiltonian in this frame is somewhat tricky to work with, since it involves both $\hat{p}$ and $\hat{z}$ operators, which would otherwise require a split-step approach~\cite{feit_solution_1982}. It is easier to work in a frame containing only the $\hat{p}$ operator, so that the system can be evolved entirely in momentum space ($k$-space). We therefore perform an additional transformation that removes $\hat{z}$-dependence from the Hamiltonian. We will call this new frame the `$k$-space' frame.

\begin{equation}
\hat{Q}_{\text{$k$-space}}[t]= 
\hat{Q}_7[t]
\hat{Q}_6[t]
\hat{Q}_5[t]
\hat{Q}_4[t]
\end{equation}

\noindent
with

\begin{equation}
\begin{split}
\hat{Q}_4[t] &= \begin{pmatrix}
e^{i \frac{1}{\hbar}\left(m g \hat{z}\right) t} & 0 \\
0 & e^{i \frac{1}{\hbar}\left(m g \hat{z}\right) t}
\end{pmatrix}
\\
\hat{Q}_5[t] &= \begin{pmatrix}
e^{i \frac{1}{\hbar}\left(- g \hat{p}_z\right) \frac{t^2}{2}} & 0 \\
0 & e^{i \frac{1}{\hbar}\left(- g \hat{p}_z\right) \frac{t^2}{2}}
\end{pmatrix}
\\
\hat{Q}_6[t] &= \begin{pmatrix}
e^{i \frac{1}{\hbar}\left(\frac{1}{2}m g^2\right) \frac{t^3}{3}} & 0 \\
0 & e^{i \frac{1}{\hbar}\left(\frac{1}{2}m g^2\right) \frac{t^3}{3}}
\end{pmatrix}
\\
\hat{Q}_7[t] &= \begin{pmatrix}
e^{i \frac{1}{\hbar}\left(\frac{\hat{p}_z^2}{2m}\right) t} & 0 \\
0 & e^{i \frac{1}{\hbar}\left(\frac{\hat{p}_z^2}{2m}\right) t}
\end{pmatrix}
\end{split}
\end{equation}

\noindent
which gives us

\begin{equation}
\hat{H}_{\text{$k$-space}} = \begin{pmatrix}
-\frac{1}{2}v_r\hat{p}_z + \frac{1}{2}g \hbar k_z t + \frac{\hbar}{2}\dot{\phi}_L[t]
&
\frac{\hbar}{2}\Omega[t]
\\
\frac{\hbar}{2}\Omega[t]
 & \frac{1}{2}v_r\hat{p}_z - \frac{1}{2}g \hbar k_z t - \frac{\hbar}{2}\dot{\phi}_L[t]
 \end{pmatrix}
\end{equation}

In k-space, this can be expressed as

\begin{equation}\label{eq:new_frame_hamiltonian}
\left(\langle k|\hat{H}|k\rangle\right)_{\text{$k$-space}} = 
\hbar
\begin{pmatrix}
-\frac{1}{2}v_r k + \frac{1}{2}g k_z t + \frac{1}{2}\dot{\phi}_L[t]
&
\frac{1}{2}\Omega[t]
\\
\frac{1}{2}\Omega[t]
 & \frac{1}{2}v_r k  - \frac{1}{2}g k_z t - \frac{1}{2}\dot{\phi}_L[t]
 \end{pmatrix}
\end{equation}

We simulate sequences for which the $k$-vector does not change direction. We also do not capture LMT operations implemented via sequential pulses.

Consider an initial wavepacket in the lab frame at time $t=0$. In the $z$ basis, it has the form

\begin{equation}
\langle z | \Psi [t=0]\rangle_{\text{lab}} =
\begin{pmatrix}
\left(\frac{2}{\pi w_0^2}\right)^{1/4} e^{-\frac{1}{w_0^2}z^2}e^{i\frac{m}{\hbar}v_z z} 
\\
0
\end{pmatrix}
\end{equation}

and in a $k$-space basis, this is

\begin{equation}\label{eq:initial_wavepacket_k_in_lab_frame}
\langle k | \Psi [t=0]\rangle_{\text{lab}} =
\begin{pmatrix}
\left(\frac{w_0^2}{2 \pi}\right)^{1/4} e^{-\frac{w_0^2}{4}\left(k - \frac{m}{\hbar}v_z\right)^2}
\\
0
\end{pmatrix}
\end{equation}

We perform all of our numerics in the `$k$-space' frame. We therefore transform this initial wavefunction into that frame at time $t=0$. At $t=0$, only the time-independent $\hat{Q}_b$ and $\hat{Q}_r$ transformation matrix is relevant. We have

\begin{equation}\label{eq:initial_wavepacket_in_new_frame}
| \Psi [t=0]\rangle_{\text{$k$-space}} = e^{-i \frac{1}{2} \phi_L[0]}e^{i \frac{1}{2}k_z \hat{z}} | \Psi [t=0]\rangle_{\text{lab}}
\end{equation}

And since $\langle k|\hat{z}|k\rangle = i\partial_k$, we have

\begin{equation}\label{eq:initial_wavepacket_in_the_k_space_frame}
\langle k | \Psi [t=0]\rangle_{\text{$k$-space}} = e^{-i \frac{1}{2} \phi_L[0]}e^{-\frac{1}{2}k_z \partial_k}\langle k | \Psi [t=0]\rangle_{\text{lab}} = e^{-i \frac{1}{2} \phi_L[0]} \langle k -\frac{1}{2}k_z | \Psi [t=0]\rangle_{\text{lab}}
\end{equation}

We compute the time evolution in this `$k$-space' frame. We read out the phase shift at the end of the interferometer sequence, $t = T_{\text{end}}$, by measuring the population in the excited state, $\langle \psi_e[t=T_{\text{end}}]|\psi_e[t=T_{\text{end}}]\rangle$, where $|\psi_e[t]\rangle = \langle e|\Psi\rangle$. Transforming back into the lab frame at this time gives

\begin{equation}
\begin{split}
| \psi_e [t=T_{\text{end}}]\rangle_{\text{lab}}
= &
\left(e^{i \frac{1}{2}k_z \hat{z}}\right)
\left(e^{-i\frac{1}{2}\phi_L[T_{\text{end}}]}\right)
\left(e^{-i \frac{\hbar}{8m} k_z^2 T_{\text{end}}}\right)
\left(e^{-i \frac{1}{\hbar}\left(m g \hat{z}\right) T_{\text{end}}}\right)
\\
&
\;\;\;\;\;\;
\times
\left(e^{-i \frac{1}{\hbar}\left(- g \hat{p}_z\right) \frac{T_{\text{end}}^2}{2}}\right)
\left(e^{-i \frac{1}{\hbar}\left(\frac{1}{2}m g^2\right) \frac{T_{\text{end}}^3}{3}}\right)
\left(e^{-i \frac{1}{\hbar}\left(\frac{\hat{p}_z^2}{2m}\right) T_{\text{end}}}\right)
| \psi_e [t=T_{\text{end}}]\rangle_{\text{$k$-space}}
\end{split}
\end{equation}

When taking the inner product, all of the exponential terms in $|\psi_e[t=T_{\text{end}}]\rangle_{\text{lab}}$ cancel against those in $\langle\psi_e[t=T_{\text{end}}]|_{\text{lab}}$, so that

\begin{equation}
\langle \psi_e [t=T_{\text{end}} | \psi_e [t=T_{\text{end}}]\rangle_{\text{lab}}
= 
\langle
\psi_e [t=T_{\text{end}}]
| \psi_e [t=T_{\text{end}}]\rangle_{\text{$k$-space}}
\end{equation}

If we evolve our wavepacket in the `$k$-space' frame to obtain the excited-state wavefunction $\langle k|\psi_e[t=T_{\text{end}}]\rangle_{\text{$k$-space}} = \psi_e[k, t=T_{\text{end}}]$, then the excited-state population in the lab frame, $P_e$, is equal to the integral over the absolute value squared of this excited-state wavefunction in the `$k$-space' frame.

\begin{equation}
P_e = \int_{-\infty}^{\infty}dk \; \left|\psi_e[k,t=T_{\text{end}}]\right|^2
\end{equation}

The idea behind this calculator is as follows. We start with a Gaussian initial wavepacket in the `$k$-space' frame, given by Eqs.~\eqref{eq:initial_wavepacket_k_in_lab_frame} and \eqref{eq:initial_wavepacket_in_the_k_space_frame}. We then numerically solve for the time-evolution operator $\hat{U}[k, T_{\text{end}}]$, a $2\times2$ matrix, for a range of $k$ values spanning where the initial wavepacket has non-negligible amplitude, by numerically integrating the Schr\"odinger equation with the Hamiltonian of Eq.~\eqref{eq:new_frame_hamiltonian} in Mathematica. The integral over $k$ is then evaluated as a discrete sum over these $k$ values.

\begin{equation}
P_e = \int_{-\infty}^{\infty}dk \; \left|\psi_e[k,t=T_{\text{end}}]\right|^2
\approx 
\Delta k
\sum_{k}\left|\psi_e[k,t=T_{\text{end}}] \right|^2
\end{equation}

To extract the interferometer phase shift and visibility from these numerical calculations, we compute $P_e$ over a range of final beamsplitter pulse phases, $\phi_B$, and fit the resulting fringe to a function of the form

\begin{equation}
P_e = \frac{1}{2}\left(1 + v \cos\left[\Delta\phi + \phi_B\right]\right) + b
\end{equation}

\noindent
with fit parameters for the visibility $v$, the phase shift $\Delta\phi$, and a possible baseline offset $b$.

This is how the numerical calculations of Sec.~\ref{sec:applications} are performed.

\section{Relating the Hamiltonian of a Two-Photon Transition to the Two-level System Hamiltonian of Eq. \eqref{eq:lab_frame_hamiltonian_2}}\label{sec:relating_multiphoton_H_to_two_level_H}

We can build the Hamiltonian for a three-level system to capture the dynamics of a two-photon transition in exactly the same way as we built two-level Hamiltonian in the main text (Sec.~\ref{sec:building_the_effective_lagrangian}) to capture the dynamics of a single-photon transition. Here we assume that higher momentum states are not relevant, e.g., for Bragg pulses, that the Rabi frequency is small enough that no population is excited into other higher momentum states.

\begin{equation}
\hat{H} = \hat{H}_\text{internal} + \hat{H}_\text{external} + \hat{H}_\text{interaction}
\end{equation}

It takes two lasers to form a two-photon transition. Consider two electric fields of the form

\begin{equation}
\mathbf{E}_n[\mathbf{r},t] = E_{0, n}[t]\, \boldsymbol{\varepsilon}_n \cos\left[\omega_{L, n} t - \mathbf{k}_n\cdot\mathbf{r} + \phi_{L,n}[t]\right]
\end{equation}

Where $n \in \{ 1, 2\}$, $\varepsilon_n$ is the polarization vector, $\omega_{L, n} t + \phi_{L, n}[t]$ is the position-independent part of the phase, and $-\mathbf{k}_n\cdot r$ is the position dependent part of the phase for the $n$th beam.
The form of E is justified in exactly the same way as it is in the main text Sec. \ref{sec:building_the_effective_lagrangian}.

The different components of our Hamiltonian can be written as

\begin{equation}
\hat{H}_\text{internal} = 
\begin{pmatrix}
E_1 & 0 & 0 \\
0 & E_2 & 0 \\ 
0 & 0 & E_3
\end{pmatrix}
\end{equation}

Where for a Bragg pulse, $E_3=E_1$, and for a Raman pulse, $E_1$ and $E_3$ are often energies of two different long-lived hyperfine sublevels of a ground state manifold,

\begin{equation}
\hat{H}_\text{external} = 
\begin{pmatrix}
\frac{\hat{\mathbf{p}}^2}{2m} + V[\hat{\mathbf{r}}] & 0 & 0
\\
0 & \frac{\hat{\mathbf{p}}^2}{2m} + V[\hat{\mathbf{r}}] & 0
\\
0 & 0 & \frac{\hat{\mathbf{p}}^2}{2m} + V[\hat{\mathbf{r}}]
\end{pmatrix}
\end{equation}

And

\begin{equation}
\hat{H}_{\text{interaction}} = 
\begin{pmatrix}
0 & \hbar \Omega_1[t] \cos \left[\omega_{L,1} t \!-\! \mathbf{k}_1 \!\cdot\! \hat{\mathbf{r}} \!+\! \phi_{L,1}[t]\right] & 0
\\
\hbar \Omega_1[t] \cos \left[\omega_{L, 1} t \!-\! \mathbf{k}_1 \!\cdot\! \hat{\mathbf{r}} \!+\! \phi_{L,1}[t]\right] & 0 & \hbar \Omega_2[t] \cos \left[\omega_{L, 2} t \!-\! \mathbf{k}_2 \!\cdot\! \hat{\mathbf{r}} \!+\! \phi_{L,2}[t]\right]
\\
0 & \hbar \Omega_2[t] \cos \left[\omega_{L, 2} t \!-\! \mathbf{k}_2 \!\cdot\! \hat{\mathbf{r}} \!+\! \phi_{L,2}[t]\right] & 0
\end{pmatrix}
\end{equation}

with 

\begin{equation}
\Omega_n[t] = \frac{1}{\hbar}E_{0, n}[t]\left|\boldsymbol{\varepsilon}_n\cdot\mathbf{d}_{n}\right|
\end{equation}

where $\mathbf{d}_{1}$ is the dipole matrix element associated with the $E_1 \leftrightarrow E_2$ transition, and $\mathbf{d}_{2}$ is the dipole matrix element associated with the $E_2 \leftrightarrow E_3$ transition.

Here, unlike in the single-photon case, we leave the $\omega_{L,n}$ terms unspecified, that is, not equal to the $E_1\leftrightarrow E_2$ or $E_2\leftrightarrow E_3$ resonance as in Sec.~\ref{sec:building_the_effective_lagrangian}, since the two-photon transition relies on a large detuning from resonance to avoid significantly populating the excited intermediate state.
The full Hamiltonian for this two-photon transition is

\begin{equation}
\hat{H} = 
\begin{pmatrix}
E_1 + \frac{\hat{\mathbf{p}}^2}{2m} + V[\hat{\mathbf{r}}] & \hbar \Omega_1[t] \cos \left[\omega_{L,1} t - \mathbf{k}_1 \cdot \hat{\mathbf{r}} + \phi_{L,1}[t]\right] & 0
\\
\hbar \Omega_1[t] \cos \left[\omega_{L, 1} t - \mathbf{k}_1 \cdot \hat{\mathbf{r}} + \phi_{L,1}[t]\right] & E_2+\frac{\hat{\mathbf{p}}^2}{2m} + V[\hat{\mathbf{r}}] & \hbar \Omega_2[t] \cos \left[\omega_{L, 2} t - \mathbf{k}_2 \cdot \hat{\mathbf{r}} + \phi_{L,2}[t]\right]
\\
0 & \hbar \Omega_2[t] \cos \left[\omega_{L, 2} t - \mathbf{k}_2 \cdot \hat{\mathbf{r}} + \phi_{L,2}[t]\right] & E_3+\frac{\hat{\mathbf{p}}^2}{2m} + V[\hat{\mathbf{r}}]
\end{pmatrix}
\end{equation}

We begin with a transformation that brings the energy terms onto the off-diagonal

\begin{equation}
\hat{Q}[t] = 
\begin{pmatrix}
e^{\frac{i}{\hbar}E_1 t} & 0 & 0
\\
0 & e^{\frac{i}{\hbar}E_2 t} & 0
\\
0 & 0 & e^{\frac{i}{\hbar}E_3 t}
\end{pmatrix}
\end{equation}

so that the transformed Hamiltonian takes the form

\begin{equation}
\begin{split}
&\hat{H}' = 
\\
&
\begin{pmatrix}
\frac{\hat{\mathbf{p}}^2}{2m} + V[\hat{\mathbf{r}}] & e^{-i \omega_{21} t}\hbar \Omega_1[t] \cos \left[\omega_{L,1} t \!-\! \mathbf{k}_1 \!\cdot\! \hat{\mathbf{r}} \!+\! \phi_{L,1}[t]\right] & 0
\\
e^{i \omega_{21} t}
\hbar \Omega_1[t] \cos \left[\omega_{L, 1} t \!-\! \mathbf{k}_1 \!\cdot\! \hat{\mathbf{r}} \!+\! \phi_{L,1}[t]\right] & \frac{\hat{\mathbf{p}}^2}{2m} + V[\hat{\mathbf{r}}] & e^{i \omega_{23} t} \hbar \Omega_2[t] \cos \left[\omega_{L, 2} t \!-\! \mathbf{k}_2 \!\cdot\! \hat{\mathbf{r}} \!+\! \phi_{L,2}[t]\right]
\\
0 & e^{-i \omega_{23} t} \hbar \Omega_2[t] \cos \left[\omega_{L, 2} t \!-\! \mathbf{k}_2 \!\cdot\! \hat{\mathbf{r}} \!+\! \phi_{L,2}[t]\right] & \frac{\hat{\mathbf{p}}^2}{2m} + V[\hat{\mathbf{r}}]
\end{pmatrix}
\end{split}
\end{equation}

where

\begin{equation}
\begin{split}
\omega_{21} = \frac{1}{\hbar}\left(E_2-E_1\right)
\\
\omega_{23} = \frac{1}{\hbar}\left(E_2-E_3\right)
\end{split}
\end{equation}

are the resonance frequencies of the two relevant transitions. For Bragg pulses, which operate on the same internal transition $\omega_{21} = \omega_{23}$. We now take the rotating wave approximation,

\begin{equation}
\hat{H}' = 
\begin{pmatrix}
\frac{\hat{\mathbf{p}}^2}{2m} + V[\hat{\mathbf{r}}] &
\frac{\hbar}{2} \Omega_1[t]
e^{- i \mathbf{k}_1 \cdot \hat{\mathbf{r}}}
e^{i \delta_1 t}
e^{i \phi_{L,1}[t]}
& 0
\\
\frac{\hbar}{2} \Omega_1[t]
e^{i \mathbf{k}_1 \cdot \hat{\mathbf{r}}}
e^{-i \delta_1 t}
e^{-i \phi_{L,1}[t]}
&
\frac{\hat{\mathbf{p}}^2}{2m} + V[\hat{\mathbf{r}}]
&
\frac{\hbar}{2} \Omega_2[t]
e^{i \mathbf{k}_2 \cdot \hat{\mathbf{r}}}
e^{-i \delta_2 t}
e^{-i \phi_{L,2}[t]}
&
\\
0
&
\frac{\hbar}{2} \Omega_2[t]
e^{-i \mathbf{k}_2 \cdot \hat{\mathbf{r}}}
e^{i \delta_2 t}
e^{i \phi_{L,2}[t]}
&
\frac{\hat{\mathbf{p}}^2}{2m} + V[\hat{\mathbf{r}}]
\end{pmatrix}
\end{equation}

where

\begin{equation}
\begin{split}
\delta_{1} = \omega_{L, 1} - \omega_{21}
\\
\delta_{2} = \omega_{L, 2} - \omega_{23}
\end{split}
\end{equation}

are the detunings of the two lasers relevant to this two-photon process. We now perform a transformation to bring just the detuning terms onto the diagonal

\begin{equation}
\hat{Q}[t] = 
\begin{pmatrix}
1 & 0 & 0
\\
0 & e^{i \delta_1 t} & 0
\\
0 & 0 & e^{i \left(\delta_1 - \delta_2\right) t}
\end{pmatrix}
\end{equation}

so that the Hamiltonian in this new frame is

\begin{equation}
\hat{H}'' = 
\begin{pmatrix}
\frac{\hat{\mathbf{p}}^2}{2m} + V[\hat{\mathbf{r}}] &
\frac{\hbar}{2} \Omega_1[t]
e^{- i \mathbf{k}_1 \cdot \hat{\mathbf{r}}}
e^{i \phi_{L,1}[t]}
& 0
\\
\frac{\hbar}{2} \Omega_1[t]
e^{i \mathbf{k}_1 \cdot \hat{\mathbf{r}}}
e^{-i \phi_{L,1}[t]}
&
\frac{\hat{\mathbf{p}}^2}{2m} + V[\hat{\mathbf{r}}] - \hbar \delta_1
&
\frac{\hbar}{2} \Omega_2[t]
e^{i \mathbf{k}_2 \cdot \hat{\mathbf{r}}}
e^{-i \phi_{L,2}[t]}
&
\\
0
&
\frac{\hbar}{2} \Omega_2[t]
e^{-i \mathbf{k}_2 \cdot \hat{\mathbf{r}}}
e^{i \phi_{L,2}[t]}
&
\frac{\hat{\mathbf{p}}^2}{2m} + V[\hat{\mathbf{r}}] - \hbar \left(\delta_1-\delta_2\right)
\end{pmatrix}
\end{equation}

Now consider the wavefunction for this system
$|\Psi\rangle =
|1\rangle \otimes |\psi_1\rangle 
+
|2\rangle \otimes |\psi_2\rangle 
+
|3\rangle \otimes |\psi_3\rangle$ which can be written in matrix form as 

\begin{equation}
|\Psi\rangle = \begin{pmatrix}
|\psi_1\rangle
\\
|\psi_2\rangle
\\
|\psi_3\rangle
\end{pmatrix}
\end{equation}

where, for the case of Raman transitions, $|\psi_1\rangle$, $|\psi_2\rangle$, and $|\psi_3\rangle$ can be thought of as the `spatial' parts of the wavefunction associated with each of the three internal states of the atom, i.e., the components on which the position and momentum operators act. For a two-photon Bragg pulse, $|\psi_1\rangle$ and $|\psi_3\rangle$ correspond to the same internal state, so that in this picture, the subscript instead indexes the net number of recoil kicks imparted by the two lasers. For example $|\psi_1\rangle$ could represent to the state that has undergone zero net recoils, $|\psi_2\rangle$ the state recoiled once by the $j=1$ laser, and $|\psi_3\rangle$ corresponds to the state that has received one recoil from both lasers.

The Schr\"odinger equation for this system, $i\hbar\partial_t|\Psi\rangle = \hat{H}''|\Psi\rangle$, can be written out as

\begin{subequations}\label{eq:3_level_system_of_equations}
\begin{align}
&
i \hbar \partial_t |\psi_1\rangle = 
\left(
\frac{\hat{\mathbf{p}}^2}{2m} + V[\hat{\mathbf{r}}]
\right)|\psi_1\rangle
+
\left(\frac{\hbar}{2} \Omega_1[t]
e^{- i \mathbf{k}_1 \cdot \hat{\mathbf{r}}}
e^{i \phi_{L,1}[t]}\right)
|\psi_2\rangle
\\
&
i \hbar \partial_t |\psi_2\rangle = 
\left(\frac{\hbar}{2} \Omega_1[t]
e^{i \mathbf{k}_1 \cdot \hat{\mathbf{r}}}
e^{-i \phi_{L,1}[t]}
\right)
|\psi_1\rangle
+
\left(\frac{\hat{\mathbf{p}}^2}{2m} + V[\hat{\mathbf{r}}] - \hbar \delta_1\right)
|\psi_2\rangle
+
\left(
\frac{\hbar}{2} \Omega_2[t]
e^{i \mathbf{k}_2 \cdot \hat{\mathbf{r}}}
e^{-i \phi_{L,2}[t]}
\right)
|\psi_3\rangle
\label{eq:equation_for_psi_2}
\\
&
i \hbar \partial_t |\psi_3\rangle = 
\left(
\frac{\hbar}{2} \Omega_2[t]
e^{-i \mathbf{k}_2 \cdot \hat{\mathbf{r}}}
e^{i \phi_{L,2}[t]}
\right)|\psi_2\rangle
+
\left(
\frac{\hat{\mathbf{p}}^2}{2m} + V[\hat{\mathbf{r}}] - \hbar \left(\delta_1-\delta_2\right)
\right)|\psi_3\rangle
\end{align}
\end{subequations}

We can adiabatically eliminate the ‘2’ state under the assumption that $\delta_1$ is so large that the derivative of $|\psi_2\rangle$ is effectively zero

\begin{equation}
i \hbar \partial_t |\psi_2\rangle = 0
\end{equation}

This allows us to solve explicitly for $|\psi_2\rangle$ in terms of $|\psi_1\rangle$ and $|\psi_3\rangle$, using Eq. \eqref{eq:equation_for_psi_2}:

\begin{equation}
|\psi_2\rangle = 
\frac{
-\left(\frac{\hbar}{2} \Omega_1[t]
e^{i \mathbf{k}_1 \cdot \hat{\mathbf{r}}}
e^{-i \phi_{L,1}[t]}
\right)
|\psi_1\rangle
-
\left(
\frac{\hbar}{2} \Omega_2[t]
e^{i \mathbf{k}_2 \cdot \hat{\mathbf{r}}}
e^{-i \phi_{L,2}[t]}
\right)
|\psi_3\rangle
}
{
\left(\frac{\hat{\mathbf{p}}^2}{2m} + V[\hat{\mathbf{r}}] - \hbar \delta_1\right)
}
\end{equation}

Now suppose the detuning $\delta_1$ is large enough to dominate over the kinetic and potential energy operators in the denominator, so that we have

\begin{equation}
|\psi_2\rangle \approx
\left(\frac{\Omega_1[t]}{2\delta_1}
e^{i \mathbf{k}_1 \cdot \hat{\mathbf{r}}}
e^{-i \phi_{L,1}[t]}
\right)
|\psi_1\rangle
+
\left(
\frac{\Omega_2[t]}{2\delta_1}
e^{i \mathbf{k}_2 \cdot \hat{\mathbf{r}}}
e^{-i \phi_{L,2}[t]}
\right)
|\psi_3\rangle
\end{equation}

Eq. \eqref{eq:3_level_system_of_equations} can then be reduced to a system of two equations,

\begin{equation}\label{eq:2_level_system_of_equations}
\begin{split}
& i \hbar \partial_t |\psi_1\rangle = 
\left(
\frac{\hat{\mathbf{p}}^2}{2m} + V[\hat{\mathbf{r}}]
+\hbar\frac{\left(\Omega_1[t]\right)^2}{4\delta_1}
\right)|\psi_1\rangle
+
\left(\frac{\hbar}{2} \frac{\Omega_1[t]\Omega_2[t]}{2\delta_1}
e^{- i \left(\mathbf{k}_1-\mathbf{k}_2\right) \cdot \hat{\mathbf{r}}}
e^{i \left(\phi_{L,1}[t]-\phi_{L,2}[t]\right)}\right)
|\psi_3\rangle
\\
& i \hbar \partial_t |\psi_3\rangle = 
\left(
\frac{\hbar}{2}
\frac{\Omega_1[t] \Omega_2[t]}{2 \delta_1}
e^{i\left(\mathbf{k}_1-\mathbf{k}_2\right) \cdot \hat{\mathbf{r}}}
e^{-i \left(\phi_{L,1}[t]-\phi_{L,2}[t]\right)}
\right)|\psi_1\rangle
+
\left(
\frac{\hat{\mathbf{p}}^2}{2m} + V[\hat{\mathbf{r}}] - \hbar \left(\delta_1-\delta_2\right)
+\hbar\frac{\left(\Omega_2[t]\right)^2}{4\delta_1}
\right)|\psi_3\rangle
\end{split}
\end{equation}

If we re-define our wavefunction $|\Psi\rangle$ to consist of only the two long-lived $|\psi_1\rangle$ and $|\psi_3\rangle$ states,

\begin{equation}
|\Psi\rangle = \begin{pmatrix}
|\psi_1\rangle
\\
|\psi_3\rangle
\end{pmatrix}
\end{equation}

then the effective Hamiltonian $\hat{H}_{\text{eff}}''$, obtained after adiabatically eliminating the excited $\psi_2$ state, is such that Eq.~\eqref{eq:2_level_system_of_equations} is equivalent to the Schr\"odinger equation $i\hbar\partial_t|\Psi\rangle = \hat{H}_{\text{eff}}''|\Psi\rangle$, with $\hat{H}_{\text{eff}}''$ given by

\begin{equation}\label{eq:two_photon_Heff}
\hat{H}_{\text{eff}}'' =
\begin{pmatrix}
\frac{\hat{\mathbf{p}}^2}{2m} + V[\hat{\mathbf{r}}]
+\hbar\frac{\left(\Omega_1[t]\right)^2}{4\delta_1}
&
\frac{\hbar}{2} \Omega_{\text{eff}}[t]
e^{-i \mathbf{k}_{\text{eff}} \cdot \hat{\mathbf{r}}}
e^{i \phi_{L,\text{eff}}[t]}
\\
\frac{\hbar}{2}
\Omega_{\text{eff}}[t]
e^{i \mathbf{k}_{\text{eff}} \cdot \hat{\mathbf{r}}}
e^{-i \phi_{L,\text{eff}}[t]}
&
\frac{\hat{\mathbf{p}}^2}{2m} + V[\hat{\mathbf{r}}] - \hbar \left(\delta_1-\delta_2\right)
+\hbar\frac{\left(\Omega_2[t]\right)^2}{4\delta_1}
\end{pmatrix}
\end{equation}

where

\begin{equation}
\begin{split}
\Omega_{\text{eff}} &= \frac{\Omega_1[t] \Omega_2[t]}{2 \delta_1}
\\
\mathbf{k}_{\text{eff}} &= \mathbf{k}_1-\mathbf{k}_2
\\
\phi_{L,\text{eff}}[t] &= \phi_{L,1}[t]-\phi_{L,2}[t]
\end{split}
\end{equation}

are the effective two-photon Rabi frequency, effective two-photon wavevector, and effective two-photon phase, respectively. Typically, $\mathbf{k}_2 = -\mathbf{k}_1$.

Equation~\eqref{eq:two_photon_Heff} has the same form as Eq.~\eqref{eq:lab_frame_hamiltonian_2} of the main text, with the Rabi frequency, wavevector, and phase replaced by their effective two-photon counterparts.
The additional AC Stark shift terms, and the additional detuning-difference term, can all be absorbed into the definitions of $P_1$ and $P_2$, Since these terms are independent of the position and momentum operators, they modify only the clock phase $\Delta\phi_{\text{clock}}$.

A similar analysis can be carried out for higher order Bragg transitions\cite{muller_atom-wave_2008}, where, in addition to adiabatically eliminating the excited internal state, the intermediate momentum states associated with the multi-photon process are also adiabatically eliminated to construct the effective two-level system.

\end{widetext}

\end{document}